\documentclass[11pt]{article}
\usepackage[margin=1in]{geometry}
\usepackage{amsmath,amssymb,amsthm,mathtools,enumitem,booktabs,array,bbm}
\usepackage{algorithm,algpseudocode}
\usepackage[colorlinks=true,linkcolor=blue,urlcolor=blue]{hyperref}
\usepackage{aliascnt}
\usepackage[nameinlink,capitalise]{cleveref}
\usepackage{xcolor}
\usepackage{graphicx}
\usepackage{capt-of}
\usepackage{tikz}
\usetikzlibrary{arrows.meta}
\usepackage{placeins}
\usepackage{tabularx}
\usepackage{microtype}
\usepackage{comment}
\makeatletter
\providecommand*{\theHalgorithm}{\arabic{algorithm}}
\providecommand*{\theHALG@line}{}
\renewcommand*{\theHALG@line}{\theHalgorithm.\arabic{ALG@line}}
\makeatother

\newtheorem{theorem}{Theorem}[section]
\newaliascnt{lemma}{theorem}
\newtheorem{lemma}[lemma]{Lemma}
\aliascntresetthe{lemma}
\newaliascnt{proposition}{theorem}

\aliascntresetthe{proposition}
\newaliascnt{corollary}{theorem}
\newtheorem{corollary}[corollary]{Corollary}
\aliascntresetthe{corollary}
\newaliascnt{claim}{theorem}
\newtheorem{claim}[claim]{Claim}
\aliascntresetthe{claim}
\theoremstyle{definition}
\newaliascnt{definition}{theorem}
\newtheorem{definition}[definition]{Definition}
\aliascntresetthe{definition}
\newaliascnt{remark}{theorem}
\newtheorem{remark}[remark]{Remark}
\aliascntresetthe{remark}
\usepackage{thm-restate}

\crefname{theorem}{Theorem}{Theorems}
\Crefname{theorem}{Theorem}{Theorems}
\crefname{lemma}{Lemma}{Lemmas}
\Crefname{lemma}{Lemma}{Lemmas}

\crefname{proposition}{Proposition}{Propositions}
\Crefname{proposition}{Proposition}{Propositions}

\crefname{corollary}{Corollary}{Corollaries}
\Crefname{corollary}{Corollary}{Corollaries}

\crefname{claim}{Claim}{Claims}
\Crefname{claim}{Claim}{Claims}

\crefname{definition}{Definition}{Definitions}
\Crefname{definition}{Definition}{Definitions}

\crefname{remark}{Remark}{Remarks}
\Crefname{remark}{Remark}{Remarks}

\newcommand{\resultpartref}[2]{\Cref{#1},~\textbf{(\ref{#2})}}

\newcounter{citedparagraph}[section]

\crefname{citedparagraph}{paragraph}{paragraphs}
\Crefname{citedparagraph}{Paragraph}{Paragraphs}
\newcommand{\paragraphlabel}[1]{
  \leavevmode\refstepcounter{citedparagraph}\label{#1}
}

\newcommand{\op}{\mathrm{op}}

\newcommand{\RW}{\mathrm{RW}}
\newcommand{\WalkBlock}{\textnormal{\scshape WalkBlock}}
\newcommand{\ComputeCorrelation}{\textnormal{\scshape ComputeCorrelation}}
\newcommand{\SampleCollision}{\textnormal{\scshape SampleCollision}}
\newcommand{\Cluster}{\textnormal{\scshape Cluster}}
\newcommand{\Children}{\textnormal{\scshape Children}}
\newcommand{\Child}{\textnormal{\scshape Child}}
\newcommand{\WalkTree}{\textnormal{\scshape WalkTree}}
\floatstyle{ruled}
\newfloat{idealalgorithm}{tbp}{loia}
\floatname{idealalgorithm}{Algorithm}

\crefname{idealalgorithm}{Algorithm}{Algorithms}
\Crefname{idealalgorithm}{Algorithm}{Algorithms}

\newcommand{\1}{\ensuremath{\mathbbm{1}}}
\newcommand{\keep}{\textnormal{\scshape Keep}}
\title{Sublinear Time Clustering: Taming Random Walks in Arbitrary Noise}
\author{Michael Kapralov \\ EPFL \and Ekaterina Kochetkova \\EPFL}
\date{}
\begin{document}
\pagenumbering{roman}
\maketitle

\begin{abstract}
    Given two vertices $u, v$ in a graph $G$, can one quickly tell if both belong to a community $S$ or one is inside $S$ and the other outside $S$? Formally, a community $S$ is a vertex-induced expander separated by an $\epsilon$-sparse cut from $V\setminus S$. A classical birthday-paradox argument, following Goldreich and Ron'1997, shows that at least $\Omega(\sqrt{|S|})$ queries to the graph $G$ are needed, but is there an algorithm that matches this bound? One might hope that collision statistics of $\approx \sqrt{|S|}$ random walks of logarithmic length from $u$ and $v$ respectively will be a distinguisher, but this is not the case. Such statistics are heavily polluted by noise coming from $V\setminus S$, essentially due to the unstable $\ell_2$ nature of collision counting.

    In this paper we give an algorithm that for small $\epsilon\in (0, 1)$ distinguishes between the two cases using $\approx |S|^{1/2+\widetilde O(1/\log(1/\epsilon))}$ time and queries to $G$ (which is tight up to the exact dependence on $\epsilon$ by Yoshida'2011, Chiplunkar-Kapralov-Khanna-Mousavifar-Peres'2018). Our result rests on a new view of the polynomial filtering idea recently introduced by~Kapralov, Kochetkova and Wrzos-Kaminska'2026, which, together with the observation that the classical birthday paradox style random walk sampling is best done in a somewhat dependent tree fashion, yields a novel {\em walk-tree sampling procedure} that, for any given noise tolerance, effectively removes noisy vertices from the graph while preserving clusters above the noise level.

    Our walk-tree sampling procedure applies directly to any number of communities: if the graph $G$ contains communities $C_1, \ldots, C_k$, we can determine if $u$ and $v$ belong to the same community or different ones in time about the square root of their cluster size, even in the presence of arbitrary noise, with no dependence on $k$. This yields a nearly optimal (up to the dependence on $1/\epsilon$) robust version of the long line of work on spectral clustering oracles~(Czumaj, Peng and Sohler'2015 and follow-up works).
\end{abstract}

\newpage 

\begingroup
\small
\tableofcontents
\endgroup
\clearpage
\pagenumbering{arabic}

\section{Introduction}
\label{sec:result}
\label{sec:noise-extension}
Spectral clustering is a widely used approach to identifying communities
in graphs: groups of vertices with strong internal connectivity and
relatively few connections to the rest of the graph. Its central idea
is to embed vertices into a low-dimensional Euclidean space using
eigenvectors of a graph Laplacian, and then cluster the resulting
points~\cite{ng2002spectral,vonluxburg2007tutorial}.
This approach has found applications in image
segmentation~\cite{shi2000normalized}, speech
separation~\cite{bach2006learning}, and clustering protein
sequences~\cite{paccanaro2006spectral}.
A direct implementation of spectral clustering requires at least a partial SVD of the input graph to obtain embeddings of vertices into Euclidean space (spectral embeddings). This can be prohibitively expensive when the graph is large and
only a few cluster-membership or same-cluster queries need to be answered. This motivates
the study of sublinear-time clustering oracles~\cite{GKLMS21}:
can we determine whether two queried vertices belong to the same
community while inspecting only a small portion of the graph? Formally, 
\begin{definition}
A community, or {\em cluster}, in the $d$-regular input graph $G=(V, E)$ is a subset $C\subseteq V$ that is internally well-connected, i.e. induces a $\phi$-expander for some $\phi>0$ and is sparsely connected to the rest of the graph, i.e. induces an $\epsilon$-sparse cut.    
\end{definition}  

The central question that we ask in our paper is:
\begin{center}
  {\em Can one distinguish, given two vertices $u, v\in V$, between both vertices belonging to a cluster $C\subseteq V$, and exactly one of $u$ and $v$ being in $C$ and one in $V\setminus C$, in time sublinear in $|C|$? The algorithm must work even if $V\setminus C$ is an arbitrary graph, i.e., noise.}
\end{center}

Which query time bound should we hope for? The natural target is $\approx \sqrt{|C|}$, since our problem bears quite some resemblance to the well-studied problem of expansion testing/recovering planted cluster structure in graphs whose study was initiated by Goldreich and Ron~\cite{goldreich1997property,goldreich2000testing} and continued in a rather long line of work~\cite{czumaj2015testing,chiplunkar2018testing,peng2020robust,GKLMS21,shen2023sublinear,
kapralov2026spectral,shen2026sublinear, fichtenberger2026spectral}.  In this planted model the input graph is $(k,\epsilon,\phi)$-clusterable, which means that  its
vertices can be partitioned into $k$ clusters, each with inner
conductance at least $\phi$ and outer conductance at most
$\epsilon$. Thus each cluster is a $\phi$-expander with an
$\epsilon$-sparse boundary. The task (mostly) is to construct a clustering oracle, i.e. a small space data structure that supports fast cluster membership queries. In this model, crucially, all clusters are assumed to be of size $\Theta(n/k)$, and the oracle must classify vertices in time $\approx \sqrt{n/k}$, i.e. in time $\approx \sqrt{|C|}$ for a cluster $C$ in the input graph. More formally, in a $(k,\epsilon,\phi)$-clusterable graph these algorithms  provide a clustering oracle with query time $\approx (n/k)^{1/2+O(\epsilon \log(1/\epsilon))}$ and the approximate clustering given by the oracle misclassifies an $\epsilon^{\Omega(1)}$ fraction of vertices of the graph (here and below we assume that $\phi=\Omega(1)$ for simplicity). Thus, the more formal version of our problem is what we call the {\em pair classifier} problem:

\begin{center}
  {\em Can one distinguish, given two vertices $u, v\in V$, between both vertices belonging to a cluster $C\subseteq V$, and exactly one of $u$ and $v$ being in $C$ and one in $V\setminus C$, in time  $\approx |C|^{1/2+\epsilon^{\Omega(1)}}$ and misclassify at most $\epsilon^{\Omega(1)} |C|$ vertices?}
\end{center} 
We allow our algorithm \underline{no preprocessing}; it must be truly local: it must work for every (potentially small) cluster $C$, so it seems unlikely that some sublinear space data structure would help. Our main result is exactly such a pair classifier, and more: we can cluster any number of clusters with $\epsilon$-sparse boundaries plus arbitrary noise, in nearly square-root time in the size of the cluster.

We now define our model (clusters with noise) and state the result formally. For disjoint vertex sets $A,B$, let $E_G(A,B)$ be the edges joining $A$ to $B$, and write $\partial_G C=E_G(C,V\setminus C)$.

\begin{definition}[Clusters plus noise]
\label{def:noise-model}
Let $G=(V,E)$ be an undirected $d$-regular graph on $n$ vertices. Let $\epsilon>0$ and $0<\phi\le1$.
A family $\mathcal C$ of disjoint nonempty vertex sets is a family
of \emph{clusters} if every $C\in\mathcal C$ satisfies the following
two conditions:
\begin{enumerate}[label=\textbf{(\arabic*)},ref=\arabic*,leftmargin=*]
\item\label{item:noise-model-inner} \textbf{Internal expansion}
The induced graph $G[C]$ is a $\phi$-expander, i.e.  $\frac{|E_G(T,C\setminus T)|}{d|T|}\ge\phi$
for every $T\subseteq C,\ 0<|T|\le\frac{|C|}{2}$.
\item\label{item:noise-model-outer} \textbf{Sparse boundary}
The external conductance of $C$ is at most $\epsilon$, i.e. 
 $\frac{|\partial_G C|}{d|C|}\le\epsilon$.
\end{enumerate}

Write $S=\bigcup_{C\in\mathcal C}C$ and let $C(x)$ denote the
cluster containing $x\in S$.
\underline{Cluster sizes are arbitrary}, and there is \underline{no assumption
on $G[V\setminus S]$} or lower bound on $|S|/n$.
\end{definition}

Our goal is to answer whether two given vertices belong to the
same cluster, provided at least one belongs to $S$.
The algorithm need not know which endpoint is clustered.
We allow a small exceptional set of vertices (these vertices may be misclassified).

\begin{restatable}[Pair classifier]{theorem}{mainpairclassifier}
\label{thm:main}
\label{thm:noise-extension}
There are absolute constants $c_0\in(0,1/4)$ and $C_0\ge1$ and a
randomized algorithm with the following guarantee.
Let $n\ge2$, $d\ge1$, $0<\phi\le1$, and
$0<\epsilon\le c_0\phi^2$. Let $G$ and $\mathcal C$ satisfy
\Cref{def:noise-model}, and write $S=\bigcup_{C\in\mathcal C}C$.
The algorithm is given $n,d,\epsilon,\phi$ and neighbor-query access
to $G$ (see \Cref{sec:preliminaries}), and uses no preprocessing.

There exists a set $B\subseteq V$ (the set of bad vertices that may be misclassified) such that
$$
 |B\cap C|\le C_0(\epsilon/\phi^2)^{1/50}|C|
 \quad(\text{for every~}C\in\mathcal C)
$$
and 
$$
|B|\le C_0(\epsilon/\phi^2)^{1/1000}|S|.
$$
For each pair $u,v\in V\setminus B$ with $\{u,v\}\cap S\ne\varnothing$,
the algorithm correctly decides whether $u$ and $v$ belong to the
same cluster with probability at least $0.9$ over the randomness
of that query. Writing
$r=\min\{|C|:C\in\mathcal C,\ C\cap\{u,v\}\ne\varnothing\}$ to denote the size of the smallest cluster that $u$ or $v$ belongs to,
its expected number of graph queries and expected running time are
at most
\[
 C_0(\epsilon^{-1}\phi^{-1})^{C_0}
 r^{\frac12+C_0\frac{\log\log(\phi^2/\epsilon)}{\log(\phi^2/\epsilon)}}.
\]
\end{restatable}

Our algorithm does not need to know $k$, the number of clusters, or which endpoint belongs
to $S$: it examines increasing size scales
until its samples give a reliable pair decision. The same exceptional set applies to every pair and
includes noise vertices: its total size is bounded relative
to $|S|$, even when most of $G$ is noise.
We make no guarantee for pairs with both endpoints outside $S$.

\paragraph{The main challenge and our techniques.} The key distinction between our work and the line of work on $(k, \epsilon, \phi)$-clusterable graphs is that our algorithm must work for clusters of arbitrary size, handle small constant outer conductance $\epsilon$ and work even in the presence of arbitrary noise, and no techniques are available in the literature to handle this regime. The main challenge can be illustrated by simply considering a large (say, of size $n/2$) expander $C$ sparsely connected to small (say, of size $1/\epsilon$) expanders occupying the rest of the $n/2$ vertices -- these small expanders constitute the `noise' (see Fig.~\ref{fig:intro-collision-noise} below). All prior techniques would use collision statistics to distinguish between vertices in $C$ and not in $C$. In the expander $C$ alone (i.e., with the `noise' removed) the probability of self-collision is about $2/n$, but once the `noise' has been attached this probability goes up to $\epsilon^{O(1)}$ for most vertices inside $C$. This is because a random walk reaches a small cluster with at least $\epsilon^{O(1)}$ probability as there is an $\epsilon$ fraction of cross edges from $C$ to the `noise' part of the graph, and since the `noise' consists of very small regions, it contributes significantly more collisions than the large expander $C$ itself. We note that this effect of noise vertices is extremely strong, a factor $\epsilon^{O(1)} n\approx n$ increase in collision probability, -- and it  dilutes the useful signal from the expander completely. One can verify that this is inherent to normal random walks, and the core issue is the well-known instability of $\ell_2$ norms to noise. Our main contribution is a new concept of a random walk that we refer to as a {\em walk tree}. The walk tree
\begin{enumerate}
    \item can be tuned to reduce self-collision probability down to a desired `noise level';
    \item preserves induced expanders below the noise level (this allows their recovery)
    \item allows for very efficient, namely $\sqrt{\text{cluster size}}$ sampling.
\end{enumerate}

\begin{figure}[!htbp]
\centering\includegraphics[width=.94\linewidth]{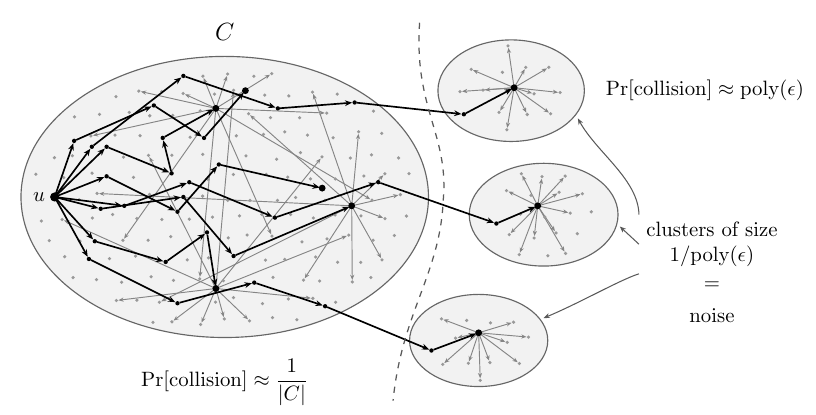}
\caption{Schematic walks from $u\in C$: most stay in $C$, but those (an $\approx \epsilon$ fraction)
entering smaller clusters can dominate the collision count.
Black paths show sampled walks; grey arrows suggest their subsequent
mixing within each destination cluster.}
\label{fig:intro-collision-noise}
\end{figure}
\FloatBarrier

\begin{remark}[A sparse boundary around the union of clusters]
\label{rem:noise-whole-cut}
\Cref{thm:main} requires every cluster to have a sparse boundary in the
whole graph and bounds the exceptional fraction in each cluster.
Alternatively, keep the same internal expansion assumption and require
\[
 |E_G(C,S\setminus C)|\le\epsilon d|C|
 \quad(C\in\mathcal C),\qquad
 |\partial_G S|\le\epsilon d|S|.
\]
Edges to the noise may then be concentrated on a few clusters.
We can give up on clusters with more than $\sqrt\epsilon\,d|C|$
edges to the noise: together they contain at most $\sqrt\epsilon\,|S|$
vertices. For the remaining clusters, \Cref{thm:main} applies with
boundary parameter $\epsilon+\sqrt\epsilon$, provided
$\epsilon\le c_0^2\phi^4/4$.
\end{remark}

\paragraph{Related work.}
Our result is at its core based on spectral clustering ideas, but goes beyond them to achieve its robustness guarantees. Spectral clustering on its own has received a lot of attention in the literature,  including conductance-based guarantees of Kannan, Vempala and
Vetta~\cite{kannan2004clusterings}, higher-order Cheeger inequalities
and their algorithmic extensions by Louis, Raghavendra, Tetali and
Vempala~\cite{louis2011algorithmic,louis2012many} and Lee, Oveis Gharan
and Trevisan~\cite{lee2014multiway}, and analyses
of spectral clustering on well-clustered graphs by Peng, Sun
and Zanetti~\cite{peng2017partitioning}.
Particularly relevant to clusters of unequal sizes,
Sinop~\cite{sinop2016round} developed a subspace-rounding algorithm
with recovery guarantees that impose no restrictions on cluster sizes.
In the sublinear setting, clusterability testing and spectral clustering
oracles have been studied extensively, with progressively stronger
guarantees on conductance gaps, recovery accuracy, and query
complexity~\cite{czumaj2015testing,chiplunkar2018testing,GKLMS21,kapralov2026spectral}.
Beyond clustering, Peng and Yoshida~\cite{peng2023sublinear} use
random-walk and spectral techniques to approximate the MAX-CUT value
on expanders in sublinear time, achieving approximation ratios above
$1/2$. Jha and Kumar~\cite{jha2024sublinear} extend this line of work
to MAX-CUT testing on clusterable graphs.
Robustness to noise was studied by Kale, Peres and
Seshadhri~\cite{kale2013noise}, who analyzed random walks on noisy
expanders and gave a sublinear local reconstruction algorithm.
Their reconstruction guarantee incurs a logarithmic loss in expansion:
when the target conductance is $\phi$, the reconstructed graph has
conductance $\Omega(\phi^2/\log n)$.
Building on this work, Pan Peng~\cite{peng2020robust} developed robust
clustering oracles and local reconstructors for graphs obtained by
adversarially modifying edges within the clusters of a clusterable graph;
his robust oracle requires outer conductance $O(1/\log n)$ when the
other parameters are fixed.

\section{Technical overview}\label{sec:tech_overview}

A first step towards the robust spectral methods in
\Cref{sec:result} is to recognize a single cluster surrounded
by arbitrary noise. Consider an
$\Omega(1)$-expander $C$ with an $\epsilon$-sparse boundary
and arbitrary structure outside $C$.
For now, assume $\epsilon\ll1/\log n$.\footnote{This is a much simpler
setting than constant $\epsilon$. We discuss the additional ideas needed
for constant $\epsilon$ in \Cref{subsec:tech-polynomial}.}
How can we distinguish typical pairs $u,v\in C$ from pairs
$u\in C$, $v\notin C$? As discussed in \Cref{sec:result},
the traditional spectral approach would run random walks of length
$\approx\log n$ and count their collisions. Here, collisions of
walks that leave $C$ can dominate the count, making the collision
statistic uninformative. 

\paragraph{Noise with bounded self-collisions.} Let $M$ be the lazy random-walk matrix from \Cref{eq:noise-walk-matrix}
and fix $L\approx\log n$. Write $u_C=\1_C/|C|$ for the cluster mean.
Suppose that every vertex $z$ in
the noise had bounded self-collision probability:
\begin{equation}\label{eq:tech-noise-self-collisions}
 \|M^L\1_z\|_2^2\lesssim\frac1{|C|}.
\end{equation}
Consider length-$2L$ walks from $C$. Those that stay in
$C$ for the first $L$ steps have nearly mixed there; those
that leave still have at least $L$ steps remaining, so their
endpoint distributions have $\ell_2$ norm $\lesssim1/\sqrt{|C|}$.
Only an $O(\epsilon L)$ fraction leave on average, giving
\begin{equation}\label{eq:tech-two-block-mixing}
 \frac1{|C|}\sum_{u\in C}
 \left\|M^{2L}\1_u-u_C\right\|_2^2
 \lesssim
 \epsilon L\left(
 \frac1{|C|}+\max_{z\notin C}\|M^L\1_z\|_2^2
 \right)
 \lesssim\frac{\epsilon L}{|C|}.
\end{equation}
Thus walks from typical vertices of $C$ are nearly uniform on $C$.
By symmetry, the sparse boundary also limits walks entering $C$,
so walks from typical outside vertices have little overlap with them.
Consequently, outside small exceptional sets,
\begin{equation}\label{eq:tech-walk-collisions}
 \langle M^{2L}\1_u,M^{2L}\1_v\rangle
 \begin{cases}
 \approx 1/|C|,&\text{typical }v\in C,\\
 \ll 1/|C|,&\text{typical }v\notin C.
 \end{cases}
\end{equation}
Now suppose that the noise is arbitrary. With a cheap oracle
$\keep:V\to\{0,1\}$ finding all vertices in the noise violating \Cref{eq:tech-noise-self-collisions}, we could apply the same idea by first \emph{erasing} those vertices.
\begin{remark}[Erasing vertices without reweighting other walks]
\label{rem:tech-erasing-vertices}
Think of adding a very large clique of dummy vertices, say $n^{100}$,
as an effectively infinite pool. To erase a vertex $z$ with
$\keep(z)=0$, replace every edge leading to $z$ by fractional edges
of the same total weight, spread uniformly over the pool.
Each retained vertex still has weighted degree $d$, so its other
transition probabilities are unchanged. In particular, every walk
avoiding erased vertices keeps its original probability.
A walk that would enter an erased vertex is instead sent to a
uniformly random dummy vertex. With negligible probability of
returning from the pool, its endpoint is uniform there.
Thus rerouted walks essentially never collide, and self-collision
probabilities at retained vertices can only decrease, up to a
negligible error from the finite pool.
\end{remark}

We formalize this idea in \Cref{alg:cloud_idealized}.

\providecommand{\Walk}{\textnormal{\scshape Walk}}

\begin{idealalgorithm}[H]
\makeatletter
\renewcommand*{\theHALG@line}{tech-walk.\arabic{ALG@line}}
\makeatother
\caption{$\Walk(u,\keep)$: a walk with a keep oracle}
\label{alg:cloud_idealized}
\begin{algorithmic}[1]
\State $z\gets u$
\For{$h=1,\ldots,2L$}
    \State sample $z'\sim M\1_z$ and set $z\gets z'$
        \label{line:tech-cloud-walk}
    \If{$\keep(z)=0$}
        \State \Return $\bot$\Comment{erase the vertex $z$}
            \label{line:tech-cloud-erase}
    \EndIf
\EndFor
\State \Return $z$
    \label{line:tech-cloud-recurse}
\end{algorithmic}
\end{idealalgorithm}
How do we construct this oracle? As discussed in
\Cref{sec:result}, erasing every vertex with
self-collisions above $1/|C|$ could erase most of $C$. However, the self-collisions at typical vertices
of $C$ are much less likely than the largest self-collisions
in the noise. More precisely, from
\Cref{eq:tech-two-block-mixing} 
\begin{equation}\label{eq:tech-collision-max}
 \|M^{2L}\1_u\|_2^2
 \lesssim \frac1{|C|}
 +\epsilon L\max_{z\notin C}\|M^L\1_z\|_2^2
 \qquad\text{for typical }u\in C.
\end{equation}

For this heuristic, assume that self-collision probabilities at lengths
$L$ and $2L$ are comparable, as they would be for typical cluster vertices without arbitrary noise.
Set $\keep(z)=0$ whenever the self-collision probability at $z$ exceeds
the bound in \Cref{eq:tech-collision-max}, leaving $\keep(u)=1$
for typical $u\in C$.
This reduces the maximum remaining self-collision probability and
hence the bound in \Cref{eq:tech-collision-max}.
Since $\epsilon L\ll1$, we can lower the threshold by a factor
$\alpha>1$ with $\alpha\epsilon L\ll1$ and repeat.

Each test is a \emph{stage}. At stage $i$, we run walks with $\keep(\cdot,i-1)$ and erase those with self-collision probability exceeding $\alpha^{-i}$ (line~\eqref{line:tech-keep-threshold}). For now, assume
the collision estimates are exact.

\begin{idealalgorithm}[H]
\makeatletter
\renewcommand*{\theHALG@line}{tech-keep.\arabic{ALG@line}}
\makeatother
\caption{$\keep(u,i)$: an idealized keep score}
\label{alg:keep_idealised}
\begin{algorithmic}[1]
\State \textbf{input:} vertex $u$, stage $i$, sample count $N$
\State if $i=0$, return $1$
\State independently sample
    $z_\ell,z'_\ell\gets\Walk(u,\keep(\cdot,i-1))$,
    $\ell=1,\ldots,N$
    \label{line:tech-keep-samples}
\State $\widehat c\gets N^{-2}\sum_{\ell,r=1}^N
    \1_{\{z_\ell=z'_r\ne\bot\}}$
    \label{line:tech-keep-collision}
\State \Return
    $\keep(u,i-1)\1_{\{\widehat c\le\alpha^{-i}\}}$
    \label{line:tech-keep-threshold}
\end{algorithmic}
\end{idealalgorithm}

For $j\ge1$, write
\[
 \RW(u,j)(z)
 =\Pr[\Walk(u,\keep(\cdot,j-1))=z]
\]
for the endpoint distribution, excluding erased mass,
and set $\RW(u,0)=M^{2L}\1_u$.

The next lemma states the collision bounds we want from $\keep$ and
$\Walk$. The final $\keep$ and walk-tree procedures
(\Cref{alg:noise-keep,alg:noise-cloud}) satisfy analogous bounds;
see \Cref{lem:noise-moment-bounds}.

\begin{lemma}[informal]
\label{lem:tech-collision-bounds}
For every vertex $u$ and $j\ge0$,
\begin{enumerate}[label=\textbf{(\arabic*)},ref=\arabic*,leftmargin=*]
\item\label{item:tech-retained-collision-cap}
\begin{tabularx}{\linewidth}[t]{@{}X@{\hspace{1.5em}}r@{}}
[Vertices with large self-collision probabilities are erased]:
&
$\|\keep(u,j)\RW(u,j)\|_2^2\lesssim\alpha^{-j}.$
\end{tabularx}

\item\label{item:tech-next-stage-collision-cap}
\begin{tabularx}{\linewidth}[t]{@{}X@{\hspace{1.5em}}r@{}}
[Walks at the next stage inherit this collision bound]:
&
$\|\RW(u,j+1)\|_2^2\lesssim\alpha^{-j}.$
\end{tabularx}
\end{enumerate}
\end{lemma}

The second lemma protects vertices whose collisions are
well below the threshold.

\begin{lemma}[informal]
\label{lem:tech-keep-retention}
For every vertex $u$ and $j\ge1$,
\[
 \|\RW(u,j)\|_2^2\ll\alpha^{-j}
 \quad\Longrightarrow\quad
 \keep(u,j)=\keep(u,j-1).
\]
\end{lemma}

Choosing $\alpha^{-(i-1)}\approx1/|C|$ ensures that walks from every
vertex satisfy the self-collision bound in \Cref{eq:tech-noise-self-collisions}.
We can therefore run walks on the filtered graph and count their collisions,
just as in \Cref{eq:tech-walk-collisions}.
This primitive is formalized by $\ComputeCorrelation$ in
\Cref{alg:collfilter_ideal}.

\begin{idealalgorithm}[H]
\makeatletter
\renewcommand*{\theHALG@line}{tech-correlation.\arabic{ALG@line}}
\makeatother
\caption{$\ComputeCorrelation(u,v,i)$: an idealized collision estimate}
\label{alg:collfilter_ideal}
\begin{algorithmic}[1]
\State \textbf{input:} sample count $N$
\State sample
    $z_\ell\gets\Walk(u,\keep(\cdot,i-1))$,
    $z'_\ell\gets\Walk(v,\keep(\cdot,i-1))$,
    $\ell=1,\ldots,N$
    \label{line:tech-correlation-samples}
\State \Return
    $N^{-2}\sum_{\ell,r=1}^{N}
    \1_{\{z_\ell=z'_r\ne\bot\}}$
    \Comment{normalized collision count}
    \label{line:tech-correlation-collision}
\end{algorithmic}
\end{idealalgorithm}

\paragraph{Roadmap.} Below we illustrate the key technical ideas involved in making the scheme we just outlined work. An obvious issue with the simplified outline above is that its error scales as $\epsilon L$, where $L$ must be at least $\Omega(\log n)$. Thus, this error guarantee is meaningless for small constant $\epsilon$. In Section~\ref{subsec:tech-polynomial} we explain a new view of collision counting that we take in this paper towards making our approach above feasible for merely small constant $\epsilon$. Specifically, we take a new look at the polynomial filtering approach to sublinear time spectral clustering recently proposed in~\cite{kapralov2026spectral}, replacing the filtering polynomial with sampling process on filter paths of a filter bank from the classical signal processing (specifically, wavelet) literature. This leads to a new birthday paradox style estimation primitive thart we refer to as {\em filter path collision estimation}. Then in Section~\ref{subsec:tech-tree-idea} we explain how incorporate the idea of \keep primitives from the outline above into this estimation while keeping sample complexity low -- this leads to the key idea of performing estimation through a {\em tree of random walks} as opposed to a collection of independent walks. The tree construction intricately interacts with the filter bank construction and the new collision counting primitive. In order to control the variance, some discounting terms need to be introduced to the estimator -- these are presented in Section~\ref{subsec:tech-recursion}.

\subsection{Filter path collision estimation}
\label{subsec:tech-polynomial}
In our simple outline above denoised length-$2L$ walks
approximated $u_C$ because $\epsilon L\ll1$
(\Cref{eq:tech-two-block-mixing}). For constant $\epsilon$,
however, a walk long enough to mix within $C$ may leave it
with high probability. Collisions in the rest of the graph can
then dominate the statistic and obscure the cluster structure.
For constant $\epsilon$, the right quantities to estimate are inner
products of \emph{spectral embeddings}, rather than of walk
distributions~\cite{GKLMS21,shen2023sublinear,kapralov2026spectral}. The spectral embedding of a vertex $u\in V$ is the orthogonal projection of $\1_u$ onto the eigenspace spanned by eigenvectors with eigenvalues $\geq 1-O(\epsilon)$. Here the threshold is chosen as $1-O(\epsilon)$ since every induced expander $S$ with an $\epsilon$-sparse boundary contributes an eigenvalue in the range $[1-O(\epsilon), 1]$\footnote{One notes that $M^{2L}\1_u$ acts as a natural surrogate for such a projection when $\epsilon L\ll 1$, which is the underlying reason behind the success of pure random walk based approaches for small $\epsilon$.} The recent work of \cite{kapralov2026spectral} introduced the idea of approximating the spectral embedding in sublinear time via {\em polynomial filtering}. 
 One designs a polynomial $p(\lambda)$ that stays close to $1$ on the entire interval $[1-O(\epsilon), 1]$ and decays quickly to $0$ beyond it. This means that one can use
$\langle \1_u,p(M)\1_v\rangle$ as a proxy for the dot products of spectral embeddings of $u$ and $v$ instead of
$\langle M^{2L}\1_u,M^{2L}\1_v\rangle$ in
\Cref{eq:tech-walk-collisions}. Since $p(M)$ is a sum of random walk matrices (crucially, with nicely bounded coefficients -- see Claim~\ref{clm:tech-filter-polynomial} below) inner products can be estimated efficiently
by weighting random-walk collision counts \cite[Theorem~2.10]{kapralov2026spectral}.

\paragraph{Choosing the right polynomial basis.} The monomial basis is used in
\cite[Theorem~2.10]{kapralov2026spectral}, which is natural since it corresponds directly to
random walks. We instead use the Bernstein basis, which expresses the filter
through low-pass and high-pass factors, as is common in signal processing.\footnote{It may seem problematic that the low-pass and high-pass factors, especially the high-pass one, do not obviously correspond to random walks. This, as we show later, is not a problem -- the corresponding filter can be implemented with random walks nonetheless.}
The squared low-pass and high-pass responses sum to $1$ at every frequency,
as required by the classical power-complementarity
condition~\cite{vaidyanathan1985power}.
We choose $\lambda^2$ and $1-\lambda^2$ as these squared responses; note that $\lambda^2$ preserves eigenvalues close to $1$, whose eigenvectors change slowly (and can thus be thought of as low frequencies), and $1-\lambda^2$ preserves eigenvalues close to $0$, whose eigenvectors are oscillatory (i.e., high frequency). Formally, for a small constant $a\in (0, 1)$ (later chosen to be a small polynomial in $\epsilon$) define for integer $i\geq 1$
\begin{equation}\label{eq:tech-filter-polynomial}
 \widehat F_i(\lambda)
 =\sum_{s=0}^{i}\binom is
   a^{\max\{0,s-ai\}}
   \lambda^{2(i-s)}(1-\lambda^2)^s
\end{equation}
and set $\widehat F_0(\lambda)=1$. 
\begin{claim}[The weighted filtering polynomial]
\label{clm:tech-filter-polynomial}
Let $0<a\le1/2$ and let $i\ge0$ be an integer.
The polynomial $\widehat F_i$ in \Cref{eq:tech-filter-polynomial}
has degree at most $2i$, takes values in $[0,1]$ on $[0,1]$,
and satisfies
\[
\begin{aligned}
 |\widehat F_i(\lambda)-1|&\le4a^3
 &&\text{for }1-2a^4\le\lambda\le1,\\
 |\widehat F_i(\lambda)|&\le e^{-ai/4}
 &&\text{for }0\le\lambda\le\sqrt{1-2a}.
\end{aligned}
\]
Writing $\widehat F_i(\lambda)=\sum_k\widehat f_{i,k}\lambda^k$,
its coefficients satisfy $\sum_k|\widehat f_{i,k}|\le(e^2/a)^{ai}$.
For $\alpha=\Theta(a^{-2})$ as in \Cref{tab:noise-parameters},
the coefficient bound is $(\alpha^i)^{O(a)}$, a small power of the size scale.
\end{claim}

The filter admits a beautiful probabilistic analysis inspired by the
signal-processing literature on wavelets~\cite{daubechies1988orthonormal,akansu1993binomial}.
Our analysis adapts the classical binomial viewpoint to the geometric
weighting in \Cref{eq:tech-filter-polynomial}, which also allows us to establish the bound on coefficient sizes crucially needed for our application. We give the proof of \Cref{clm:tech-filter-polynomial} in
\Cref{app:tech-filter-polynomial}.

\paragraph{Filter paths and a matrix version of the filter.}
Consider the matrix polynomial $\widehat F_i(M)$ from
\Cref{eq:tech-filter-polynomial}. We first write it as a sum indexed
by binary words $\boldsymbol{\sigma}=(\sigma_i,\ldots,\sigma_1)
\in\{\texttt{L},\texttt{H}\}^i$, which we call \emph{filter paths}.
We record letters from the root towards the leaves: $\sigma_i$ is
sampled first, followed by $\sigma_{i-1},\ldots,\sigma_1$.
A node with path $\boldsymbol\sigma$ has children
with paths $\boldsymbol\sigma\texttt L$ or $\boldsymbol\sigma\texttt H$.
Write $|\boldsymbol{\sigma}|$ for the number of $\texttt{H}$ steps.
Since there are $\binom is$ filter paths with $s$ such steps,
\begin{equation}\label{eq:tech-filter-word-expansion}
 \widehat F_i(M)
 =\sum_{\boldsymbol{\sigma}\in\{\texttt{L},\texttt{H}\}^i}
   a^{\max\{0,|\boldsymbol{\sigma}|-ai\}}
   M^{2(i-|\boldsymbol{\sigma}|)}(I-M^2)^{|\boldsymbol{\sigma}|}.
\end{equation}
The matrix factor in each term is the square of a product with one factor $M$
for every $\texttt{L}$ and one factor $\sqrt{I-M^2}$ for every
$\texttt{H}$. Define the low-pass and high-pass factors, for $j\ge1$, by
\begin{equation}\label{eq:tech-matrix-factors}
 \mathsf A_j(\texttt{L})=M,\qquad
 \mathsf A_j(\texttt{H})=\sqrt{I-M^2}.
\end{equation}
Assign each filter path the weight
$\widehat\omega(\boldsymbol{\sigma})=a^{\max\{0,|\boldsymbol{\sigma}|-ai\}}$.
The factors act on column vectors from right to left, so
$\sigma_i$ selects $\mathsf A_i$, the first factor applied.
Since these matrices are symmetric and commute,
\Cref{eq:tech-filter-word-expansion} becomes
\begin{equation}\label{eq:tech-filter-correlation}
 \widehat F_i(M)
 =\sum_{\boldsymbol{\sigma}\in\{\texttt{L},\texttt{H}\}^i}
   \widehat\omega(\boldsymbol{\sigma})
   \bigl[\mathsf A_1(\sigma_1)\cdots
         \mathsf A_i(\sigma_i)\bigr]^2.
\end{equation}
The pair in \Cref{eq:tech-matrix-factors} preserves squared norms:
$\|Mf\|_2^2+\|\sqrt{I-M^2}f\|_2^2=\|f\|_2^2$.
It is therefore an operator analogue of classical power-complementary
filters~\cite{vaidyanathan1985power}; products indexed by binary words
also appear in graph wavelet packets~\cite[Section~4]{bulai2023packets}.
\begin{remark}
We note that $A_j$ defined above is a function that maps $\{\texttt{L},\texttt{H}\}$, and as defined above $A_j$ does not depend on $j$. The dependence on the stage $j$ will come from computed \keep{} scores later -- see~\Cref{subsec:tech-recursion}, \Cref{eq:tech-stage-matrix-factors}.
\end{remark}
\paragraph{Approximating $\widehat F$ with random walks.}
As discussed at the beginning of this subsection, we would like
to estimate inner products of spectral embeddings via
$\langle\1_u,\widehat F_i(M)\1_v\rangle$.
One option is to expand \Cref{eq:tech-filter-polynomial} into
monomials, all of even degree:
$\widehat F_i(\lambda)=\sum_{k=0}^i\widehat f_{i,2k}\lambda^{2k}$.
For each monomial, $\langle\1_u,M^{2k}\1_v\rangle
 =\langle M^k\1_u,M^k\1_v\rangle,$
which is the collision probability of independent length-$k$
walks from $u$ and $v$. Combining these collision estimates with
the coefficients $\widehat f_{i,2k}$ estimates the desired entry.
This is exactly the approach used in
\cite[Section~2.1]{kapralov2026spectral}.

Instead, we will use the decomposition in \Cref{eq:tech-filter-correlation}.
For each sample from $u$, we first select a filter path $\boldsymbol{\sigma}$,
then sample from $\mathsf A_1(\sigma_1)\cdots\mathsf A_i(\sigma_i)\1_u$
by applying its factors from right to left.
For the low-pass factor $\mathsf A_j(\texttt L)=M$, we take one
random-walk step. For the high-pass factor, we use
\[
 \sqrt{1-\lambda^2}=1-\frac12\lambda^2-\frac18\lambda^4-\frac1{16}\lambda^6-\cdots.
\]
Each term corresponds to an even walk length, with the constant term
meaning zero steps. We select a term at random and run a walk of that
length; each sample carries the sign of the selected term.
Our sampler will also assign weights to the samples, as described in
\Cref{subsec:tech-recursion}.

We can do the same independently for $v$, use the samples to estimate
\[
 \bigl\langle
   \mathsf A_1(\sigma_1)\cdots\mathsf A_i(\sigma_i)\1_u,\,
   \mathsf A_1(\sigma_1)\cdots\mathsf A_i(\sigma_i)\1_v
 \bigr\rangle,
\]
for each filter path $\boldsymbol{\sigma}$ and sum these estimates over filter paths with weights $\widehat\omega(\boldsymbol{\sigma})$.
By \Cref{eq:tech-filter-correlation}, this gives an unbiased estimator
of $\langle\1_u,\widehat F_i(M)\1_v\rangle$.
Unlike ordinary walk collisions, our two walks collide
only if they have both the same endpoint and the same filter path. We therefore
record the sampled endpoints and their weights in a matrix indexed
by filter paths and vertices.
\begin{definition}[Filter path walks]
\label{def:tech-polynomial-aggregate}
Let $\mathcal T=[(\boldsymbol\sigma_\ell,c_\ell,z_\ell)]_\ell$ be a
collection of walks from $u$. Each walk records its filter path
$\boldsymbol\sigma_\ell\in\{\texttt L,\texttt H\}^i$, signed weight
$c_\ell$, and endpoint $z_\ell$; we call these \emph{filter path walks}.
The transformation $X$ summarizes the collection in a matrix
$X(\mathcal T)\in\mathbb R^{\{\texttt L,\texttt H\}^i\times V}$,
with one row per filter path and one column per vertex:
\[
 X(\mathcal T)(\boldsymbol\sigma,z)
 :=\sum_{\ell:\,\boldsymbol\sigma_\ell=\boldsymbol\sigma,\ z_\ell=z}c_\ell.
\]
For such a collection from $u$, we write $X_{u,i}=X(\mathcal T)$,
where $i$ is the length of its filter paths.
For $\mathcal T=[(\varnothing,1,u)]$, this gives
$X_{u,0}(\varnothing,z)=\1_{\{z=u\}}$;
the empty matrix product is $I$.
\end{definition}

Our estimator is the number of filter path collisions between the
filter path walks from $u$ and $v$, expressed using their matrices
$X_{u,i}$ and $X'_{v,i}$.

\begin{definition}[Filter path collisions]
\label{def:tech-polynomial-weighted-collision}
Let $\omega:\{\texttt{L},\texttt{H}\}^i\to(0,\infty)$ assign a positive
weight to each filter path. The \emph{number of filter path collisions}
between independent samples $X_{u,i}$ and $X'_{v,i}$ is
\[
 \langle X_{u,i},X'_{v,i}\rangle_w
 :=
 \sum_{\boldsymbol{\sigma}\in\{\texttt{L},\texttt{H}\}^i}\sum_{z\in V}
 \omega(\boldsymbol{\sigma})\,
 X_{u,i}(\boldsymbol{\sigma},z)X'_{v,i}(\boldsymbol{\sigma},z).
\]
The prime denotes an independent sample, including when $u=v$.
The associated weighted Frobenius norm is
$\|X\|_{\mathrm F,w}^2:=\langle X,X\rangle_w$.
\end{definition}

Thus, taking $\omega=\widehat\omega$ and the matrices in
\Cref{eq:tech-filter-correlation}, our construction gives
\begin{equation}\label{eq:tech-polynomial-collision-mean}
 \mathbb E[\langle X_{u,i},X'_{v,i}\rangle_w]
 =\langle\1_u,\widehat F_i(M)\1_v\rangle.
\end{equation}

\subsection{Maintaining $\sqrt{C}$ sample complexity: a tree of random walks}
\label{subsec:tech-tree-idea}

Recall our goal from the beginning of the section: to choose $\keep$
scores that \emph{denoise} collision statistics by reweighting the walks'
contributions. At scale $|C|\approx\alpha^i$, we want the endpoint
distributions $\RW(u,i)$ of $\Walk(u,\keep(\cdot,i-1))$ to satisfy
the collision bounds suggested by \Cref{eq:tech-walk-collisions}:
\[
 \langle\RW(u,i),\RW(v,i)\rangle
 \begin{cases}
 \approx 1/|C|\approx\alpha^{-i},&\text{for typical }u,v\in C,\\
 \ll\alpha^{-i},&\text{for typical }u\in C,\ v\notin C.
 \end{cases}
\]
The scores should suppress vertices with self-collisions much larger
than $\alpha^{-i}$ while preserving typical vertices of $C$
(\Cref{lem:tech-collision-bounds,lem:tech-keep-retention}).

We would like the final version of $\Walk$ at stage $i$
to generate $\approx\sqrt{\alpha^i}$ random walks.
Indeed, for a typical vertex $u\in C$, we want the number
of filter path self-collisions
(\Cref{def:tech-polynomial-weighted-collision}) to be
$\lesssim\alpha^{-i}$ in expectation:
\[
 \mathbb E[\langle X_{u,i},X'_{u,i}\rangle_w]
 \lesssim\alpha^{-i}.
\]
At the same time, for typical $u,v\in C$, we want
$\mathbb E[\langle X_{u,i},X'_{v,i}\rangle_w]\approx\alpha^{-i}$
to let us recognize that they belong to the same cluster.
Even if the walks mixed perfectly within $C$, comparing
$N$ endpoints from each vertex, as in
\Cref{alg:collfilter_ideal}, would give only
\[
 \mathbb E[\text{number of collisions}]
 =\frac{N^2}{|C|}\approx N^2\alpha^{-i}.
\]
With $N\ll\sqrt{\alpha^i}$, we would usually see no collision
at all, even when both vertices belong to $C$.
This is the birthday-paradox scale for collision-based
clustering \cite[Section~1]{kapralov2026spectral}.

\paragraph{Why independent sampling is too costly.}
The naive procedures in
\Cref{alg:cloud_idealized,alg:keep_idealised} use collisions of
stage-$(i-1)$ walks to compute $\keep(\cdot,i-1)$ scores,
which then reweight stage-$i$ walks.
The birthday-paradox algorithm of \cite{kapralov2026spectral}
samples its walks independently, but doing so here would repeat
this recursive computation for every walk.
Each stage-$i$ walk would require at least one fresh call to
$\keep(\cdot,i-1)$, which in turn needs
$\gtrsim\sqrt{\alpha^{i-1}}$ walks to estimate collisions.
Generating the $\sqrt{\alpha^i}$ walks needed at stage $i$
would therefore cost at least
$\sqrt{\alpha^i}\sqrt{\alpha^{i-1}}=\alpha^{i-1/2}$ queries,
exceeding the $\alpha^{i(1/2+o(1))}$ target in \Cref{thm:main}.

 \paragraph{A {\em walk tree} $\mathcal{T}$ to reduce sample complexity.} Instead, our algorithm generates a \emph{walk tree}.
A walk tree $\mathcal T(u,h)$ has total depth $h$. We use $i$ for the
number of generations remaining and $\ell$ to index sampled children.
Its root generates
$q\approx\sqrt\alpha$ independent random walks from $u$
(\Cref{tab:noise-parameters}). If these walks reach
$v_1,\ldots,v_q$, we make a fresh recursive call
$\mathcal T(v_\ell,h-1)$ for each $\ell$.
The recursion stops at $\mathcal T(v,0)$, which simply returns $v$,
so $\mathcal T(u,h)$ contains $q^h\approx\sqrt{\alpha^h}$ walks,
one for each root-to-leaf path.
Sampling the tree's $q+\cdots+q^h\approx q^h$ walk segments
also takes $\approx\sqrt{\alpha^h}$ work, since no further
sampling is needed at the leaves.
These walks share prefixes and are no longer independent,
so showing that their collisions still approximate our target
requires a careful analysis, which we give in \Cref{sec:moments}.

\paragraph{Sample complexity of $\keep$.}
Each call to $\mathcal T(u,h)$ already generates $q\approx\sqrt\alpha$
children. To keep the total work near $\sqrt{\alpha^h}$, we limit both
the keep calls used to generate each child and the trees sampled by
each keep call. Specifically, each of the $q$ sampled branches makes
$O(1)$ keep calls in expectation (\Cref{eq:tech-discount-keep-calls}).
Each $\keep(v,h-1)$ uses $B=\Theta(\log(2\alpha))$ independent
pairs of $\mathcal T(v,h-1)$ samples, as specified in
\Cref{tab:noise-parameters}.
Together, these choices give a work factor of
\[
 O(qB)=\alpha^{1/2+o(1)}
\]
per stage, as required. We justify the choice of $B$ in
\cref{par:tech-choosing-tau} below.

\subsection{The construction of the filter}
\label{subsec:tech-recursion}
\begin{figure}[H]
\centering
\includegraphics[width=.75\linewidth]{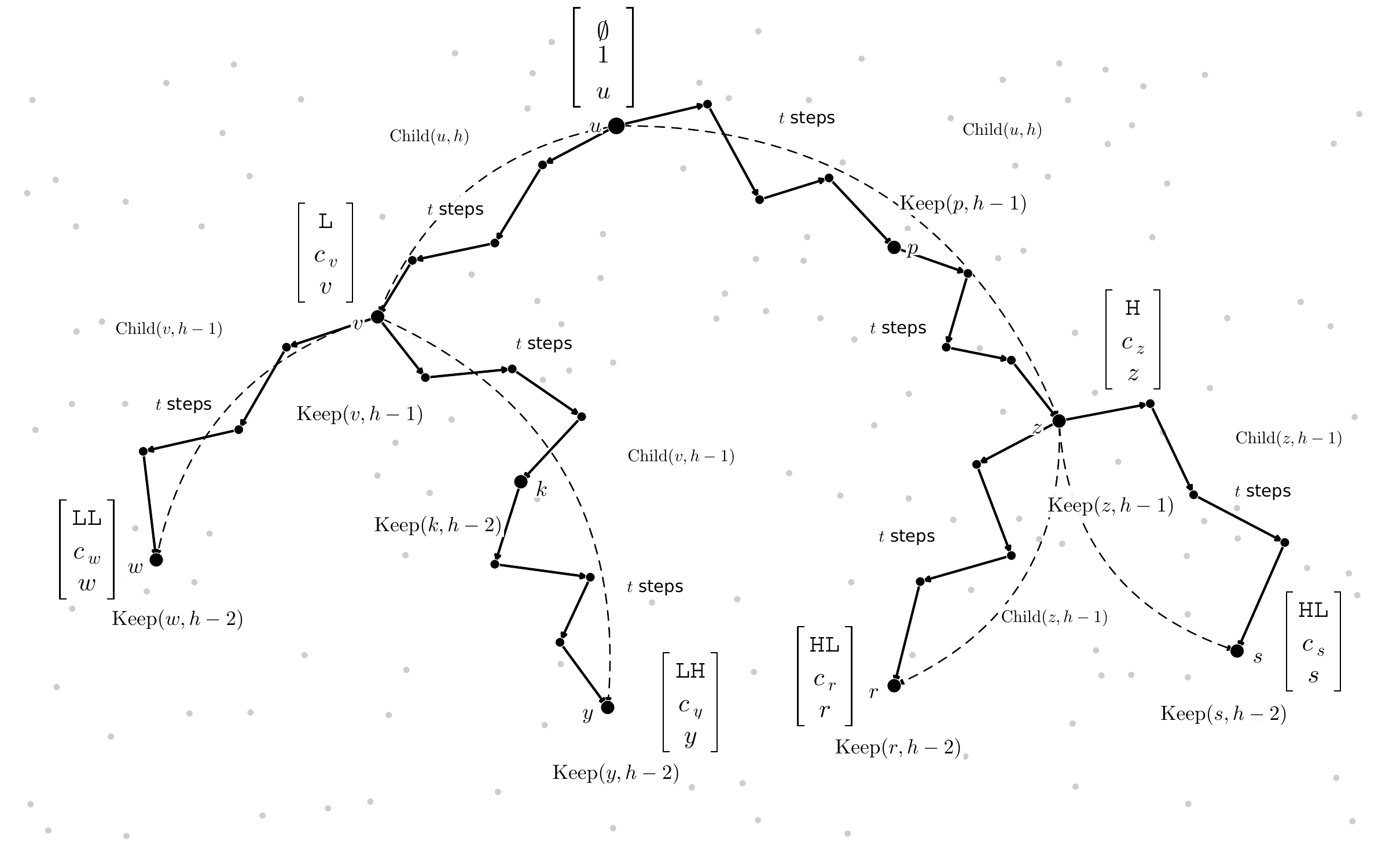}
\caption{Walk tree $\mathcal T(u,h)$ (\Cref{alg:noise-cloud}).
Dashed edges mark $\Child$ calls; solid edges show graph steps.
Every $t$ steps, $\keep$ is called, with a discount $1-\delta$ per block.
Node labels are $(\boldsymbol\sigma,c,z)$.}
\label{fig:tech-walk-tree}
\end{figure}

Our filter $F_i$ (\Cref{def:tech-filter}) combines polynomial filtering
from \Cref{subsec:tech-polynomial} with downweighting walks by their
$\keep$ scores. We index the factors by the remaining stage $j$:
in a tree of depth $h$, the root uses $\mathsf A_h$, followed by
$\mathsf A_{h-1},\ldots,\mathsf A_1$.
We replace the low-pass and high-pass terms in
\Cref{eq:tech-matrix-factors}, for $j\ge1$, by
\begin{equation}\label{eq:tech-stage-matrix-factors}
\begin{aligned}
 \mathsf A_j(\texttt{L})&=D_jM^t,\\
 \mathsf A_j(\texttt{H})&=\sqrt{I-[D_jM^t]^2}
 =I-\sum_{s\ge1}d_s[\mathsf A_j(\texttt{L})]^{2s},
 \qquad d_s=\frac{\binom{2s}{s}}{4^s(2s-1)}.
\end{aligned}
\end{equation}
The diagonal matrix
$D_j=(1-\delta)\operatorname{diag}(\mathbb E[\keep(z,j-1)])$
incorporates the keep scores. In the next paragraph, we explain why we choose to let the random walk run for $t = \Theta(\log(1/a))$(\Cref{fig:tech-walk-tree}) before aggregating the $\keep$ scores, as upposed to applying them at every step. 
We explain the discount $1-\delta$ in the paragraph after that.

\paragraph{Sampling the filter using walk trees.}
As in \Cref{eq:tech-filter-correlation}, we sample filter paths
$\boldsymbol\sigma$ and signed, weighted endpoints from
$\mathsf A_1(\sigma_1)\cdots\mathsf A_h(\sigma_h)\1_u$.
We aggregate them into $X_{u,h}$ by filter path and endpoint
(\Cref{def:tech-polynomial-aggregate}), repeat independently from $v$,
and estimate correlations of $F_h$ by counting collisions,
weighted by $\omega(\boldsymbol\sigma)$.

We sample the filter path as we run the walk: choose $\sigma_h$ and a
weighted endpoint $v$ from $\mathsf A_h(\sigma_h)\1_u$, then $\sigma_{h-1}$
and an endpoint from $\mathsf A_{h-1}(\sigma_{h-1})\1_v$, and continue.
$\Child$ (\Cref{alg:noise-children}) performs each step:
$\mathsf A_j(\texttt L)$ takes $t$ walk steps then applies $\keep$;
$\mathsf A_j(\texttt H)$ chooses the identity or a negative series term,
with $s$ drawn proportionally to $d_s$ (\Cref{eq:tech-stage-matrix-factors}).
Each $t$-step walk and its keep multiplier, together with the discount
$1-\delta$, form one call to $\WalkBlock$ (\Cref{alg:noise-block}).

\WalkTree{} builds $\mathcal T(u,h)$ (\Cref{alg:noise-cloud}): it makes $q$ calls to $\Child$
at its root, then $q$ fresh calls at each new node, up to depth $h$ (\Cref{fig:tech-walk-tree}). Each leaf records
$(\boldsymbol\sigma,c,z)$. Its signed weight $c$ is the product of the
keep scores (one per completed $t$-step walk) and the sampling coefficients
correcting for the unequal $\texttt L/\texttt H$ probabilities, specified
shortly, divided by $q^h$. This averages the samples, counting discounted
walks as zero. \Cref{lem:means} proves:
\begin{equation}\label{eq:tech-changing-score-filter}
 \mathbb E[X_{u,h}(\boldsymbol{\sigma},\cdot)]^\top
 =\mathsf A_1(\sigma_1)\cdots\mathsf A_h(\sigma_h)\1_u.
\end{equation}

\paragraph{Choosing the walk length}
\paragraphlabel{subsec:tech-walk-length}
Our filter $F_i$ should preserve clusters whose size is large compared with
$\alpha^i$~-- the keep scores $\keep(u, i)$ should stay close to 1 for $u \in C$. As we will see in the proof of \resultpartref{lem:noise-protection}{item:noise-protected-center}, it suffices to ensure
\[
 1-\frac1{|C|}\sum_{u\in C}\mathbb E[\keep(u,i)]<a^2
 \qquad\text{when }\alpha^i\le a^{10}|C|.
\]
Our construction of updates to keep scores, introduced in \Cref{subsec:tech-keep-scores}, allows us to bound the left hand side in terms of the second moments of the filter path collisions
\begin{equation}\label{eq:tech-average-keep-loss}
 1-\frac1{|C|}\sum_{u\in C}\mathbb E[\keep(u,i)]
 \le\frac{32}{|C|}\sum_{u\in C}\sum_{j=1}^i
 \alpha^{2j}\mathbb E\!\left[\langle X_{u,j},X'_{u,j}\rangle_w^2\right].
\end{equation}
The moment bounds we prove in \Cref{sec:general-cloud-keep}, \Cref{lem:noise-occupation}, which works for arbitrary graphs and their subsets and doesn't rely on the choice of $t$, can bound the right hand side by
$1 \ll O(a^{-10})$. This gives no useful guarantee, but it would suffice to gain a sufficiently high power of $a = \text{poly}(\epsilon)$.

Letting the random walk mix for $t = \Theta(\log(1/a))$ steps
(\Cref{tab:noise-parameters}) before applying $\keep$ allows us to do exactly that.
For an $\Omega(1)$-expander $C$, sparsely connected to the rest of the graph, the endpoint distribution of a $t$-step walk from a typical vertex $u \in C$ is close to the uniform: $\|M^t\1_u - u_C\|_2 \lesssim \epsilon t+ (1-\Omega(1))^t = \text{poly}(a)$. Indeed, the probability to leave the cluster at every step is typically about $\epsilon$, and the rest of the walks mix well inside $C$. 
The general moment bounds (\Cref{lem:noise-occupation}) control the
small deviation from the cluster mean.
The uniform part is small because, as we show in
\Cref{claim:noise-average-source}, the average of the kept samples'
second moments over a sufficiently large set is small.

The same mixing helps keep $F_i\1_u$ close to $F_iu_C$ for most vertices
in $C$~-- we show this formally in
\Cref{lem:noise-local-bounds},
part~\textbf{(\ref{item:noise-local-geometry})}.

\paragraph{Discounting the walks}
\paragraphlabel{par:tech-sampling-terms}
To sample the high-pass series in \Cref{eq:tech-stage-matrix-factors},
we choose $s$ with probability $d_s$. This requires $2s$ walks of
length $t$, each followed by a keep call. Since $d_s=\Theta(s^{-3/2})$,
the average number of these walks, $\sum_{s\ge1}2s\,d_s$, diverges. Yet \Cref{subsec:tech-tree-idea} allows only $O(1)$ such walks
and keep calls per child in expectation.
Before each $t$-step walk, we set the walk's weight to zero with
probability $\delta$. It then contributes nothing to $X_{u,i}$,
so we need not simulate the rest of the walk.
This gives the discount $1-\delta$ in $D_j$. For a sampled series term,
the expected number of attempts is
\[
 \sum_{s\ge1}d_s\sum_{m=0}^{2s-1}(1-\delta)^m
 =\sqrt{\frac{2-\delta}{\delta}}.
\]
To ensure that each child uses only $O(1)$ such walks in expectation,
we choose the high-pass term with probability $\sqrt\delta$,
split equally between $I$ and the series. To make the estimator unbiased, we divide each term's
signed coefficient by its sampling probability:
\begin{equation}\label{eq:tech-term-sampling}
\setlength{\arraycolsep}{4pt}
\begin{array}{@{}c|c|c|c@{}}
 \text{symbol}&\text{term}&\text{probability}&\text{coefficient}\\ \hline
 \texttt{L}&\mathsf A_j(\texttt{L})
   &1-\sqrt\delta&\tfrac{1}{1-\sqrt\delta}\\[3pt]
 \texttt{H}&I
   &\tfrac{\sqrt\delta}{2}&\tfrac{2}{\sqrt\delta}\\[3pt]
 \texttt{H}&[\mathsf A_j(\texttt{L})]^{2s},\ s\ge1
   &\tfrac{\sqrt\delta\,d_s}{2}&-\tfrac{2}{\sqrt\delta}
\end{array}
\end{equation}
The low-pass term attempts one $t$-step walk and $I$ none;
each attempt that is not discounted makes one keep call. Thus
\begin{align}
 \mathbb E[\text{walk attempts per child}]
 &=1-\sqrt\delta+\frac{\sqrt{2-\delta}}2<2,
 \label{eq:tech-new-factor-work}\\
 \mathbb E[\text{keep calls per child}]
 &=(1-\delta)\mathbb E[\text{walk attempts per child}]<2.
 \label{eq:tech-discount-keep-calls}
\end{align}
With the parameters in \Cref{tab:noise-parameters}, we set
$\delta=a^2$ and $\Pr[\sigma=\texttt H]=\sqrt\delta=a$.

One detail remains: we replace the weights $\widehat\omega$ by $\omega$ below.

\begin{definition}[The filter $F_i$ and its collision weights]
\label{def:tech-filter}
\label{def:tech-allowance}
For $i\ge0$, define $F_i f$ by its rows, indexed by
$\boldsymbol\sigma\in\{\texttt L,\texttt H\}^i$:
\begin{equation}\label{eq:tech-filter}
 (F_i f)(\boldsymbol\sigma,\cdot)^\top
 =\mathsf A_1(\sigma_1)\cdots\mathsf A_i(\sigma_i)f,
 \qquad F_0=I.
\end{equation}
Our target is $\langle F_i f,F_i f\rangle_w$, with the weighted inner product
from \Cref{def:tech-polynomial-weighted-collision} and weights
\begin{equation}\label{eq:tech-allowance}
 \omega(\boldsymbol\sigma)=a^{40\theta(\boldsymbol\sigma)},
 \qquad
 \theta(\boldsymbol\sigma)=
 \max_{0\le r\le i}
 \left(|\sigma_i\cdots\sigma_{i-r+1}|-ar\right)_+,
\end{equation}
where $|\sigma_i\cdots\sigma_{i-r+1}|$ counts high-pass symbols
and $(x)_+=\max\{x,0\}$.
The deterministic collision weight $\omega(\boldsymbol\sigma)$ is distinct
from the random weight $c$ of an individual sampled walk.
\end{definition}

The earlier weight $\widehat\omega(\boldsymbol\sigma)=a^{(|\boldsymbol\sigma|-ai)_+}$
is weaker: it only penalizes violations of the last prefix constraint,
$|\sigma_i\cdots\sigma_1|\le ai$, rather than checking every prefix.
We explain the need for this change in
\cref{par:tech-prefix-variance}.

\subsection{Defining \texorpdfstring{\keep}{Keep}}
\label{subsec:tech-keep-scores}
 Following the
intuition at the start of \Cref{sec:tech_overview}, we suppress vertices
with large self-collisions in stages using $\keep$ scores. Previously suppressed vertices
should stay suppressed, so we make $\mathbb E[\keep(u,i)]$
nonincreasing in $i$ by setting
\[
 \keep(u,0)=1,\qquad
 \keep(u,i)\overset{\mathrm d}=\keep(u,i-1)\tau_u(i),
\]
where the two factors are independent and $\tau_u(i)\in[0,1]$.
The new factor should be small when collisions are large and
close to one when they are small, as suggested by
\Cref{lem:tech-collision-bounds,lem:tech-keep-retention}.

Recall that $X_{u,i}$ aggregates the sampled filter path walks
(\Cref{def:tech-polynomial-aggregate}).
It is convenient to introduce notation for multiplying
this matrix by an independent output of $\keep$.

\begin{definition}[Filter path walks with \keep{} scores]
\label{def:kept-walks}
Sample $X_{u,i}$ as in \Cref{def:tech-polynomial-aggregate}
and independently draw $\kappa\gets\keep(u,i)$. Define
\begin{equation}\label{eq:noise-endpoint-weighted-sample}
 X^{\mathrm{keep}}_{u,i}=\kappa X_{u,i}.
\end{equation}
Primes denote independent samples, including independent
keep factors.
\end{definition}

With this notation, the variance bounds we need are
\[
\begin{aligned}
 \operatorname{Var}(\langle X_{u,i},X'_{u,i}\rangle_w)
 \le64\alpha^{-2(i-1)},\quad 
 \operatorname{Var}(\langle X^{\mathrm{keep}}_{u,i},
        (X^{\mathrm{keep}}_{u,i})'\rangle_w)
 \le\alpha^{-2i}.
\end{aligned}
\]
We explain how the weights help obtain these bounds in
\cref{par:tech-prefix-variance}
at the end of this overview.
We control the mean and variance together by bounding
\[
 \mathbb E[\langle X_{u,i},X'_{u,i}\rangle_w^2]
 =\operatorname{Var}(\langle X_{u,i},X'_{u,i}\rangle_w)
  +\bigl(\mathbb E[\langle X_{u,i},X'_{u,i}\rangle_w]\bigr)^2.
\]
By independence in \Cref{def:kept-walks},
 $\mathbb E[\langle X^{\mathrm{keep}}_{u,i},
        (X^{\mathrm{keep}}_{u,i})'\rangle_w^2]
 =\bigl(\mathbb E[\keep(u,i)^2]\bigr)^2
   \mathbb E[\langle X_{u,i},X'_{u,i}\rangle_w^2].
$
The independent product in \Cref{alg:noise-keep} gives
$\mathbb E[\keep(u,i)^2]
 =\mathbb E[\keep(u,i-1)^2]\mathbb E[\tau_u(i)^2]
 \le\mathbb E[\tau_u(i)^2]$.
It therefore suffices to choose the new factor so that
\begin{equation}\label{eq:tech-keep-target}
 \bigl(\mathbb E[\tau_u(i)^2]\bigr)^2
 \mathbb E[\langle X_{u,i},X'_{u,i}\rangle_w^2]
 \le\alpha^{-2i}.
\end{equation}

\paragraph{Choosing $\tau$.}
\paragraphlabel{par:tech-choosing-tau}
If $\mathbb E[\langle X_{u,i},X'_{u,i}\rangle_w^2]$ were known,
we could choose $\tau_u(i)$ deterministically. Then
\Cref{eq:tech-keep-target} becomes $\tau_u(i)^4
 \mathbb E[\langle X_{u,i},X'_{u,i}\rangle_w^2]
 \le\alpha^{-2i}.$
To ensure $\tau_u(i)\le1$, we take the minimum with $1$:
\[
 \tau_u(i)=
 \min\!\left\{
  1,\,
  \left(
   \alpha^{2i}
   \mathbb E[\langle X_{u,i},X'_{u,i}\rangle_w^2]
  \right)^{-1/4}
 \right\}.
\]

We implement a smooth version of this normalization using
$B$ independent collision pairs, each from two independent walk trees:
\begin{equation}\label{eq:tech-keep-factor}
 \tau_u(i)=
 \left(
  1+\frac{64\alpha^{2i}}B
  \sum_{\ell=1}^B
  \langle X_{u,i,\ell},X'_{u,i,\ell}\rangle_w^2
 \right)^{-1/4}, \quad 
B=\lceil19200\log(6400\alpha^2)\rceil.
\end{equation}
All $2B$ samples are
independent. The constant $64$ leaves room for estimation error.

To show that $B$ samples give a good estimate, we again need a variance bound.
The average in \Cref{eq:tech-keep-factor} estimates the expected squared
collision, so its sampling error depends on
$\operatorname{Var}(\langle X_{u,i},X'_{u,i}\rangle_w^2)$,
not just $\operatorname{Var}(\langle X_{u,i},X'_{u,i}\rangle_w)$.
We give the required bounds in \Cref{subsec:noise-main-results}.

\begin{remark}[What $\keep$ suppresses]
\label{rem:tech-keep-second-moment}
With this choice of $\tau$, $\keep$ suppresses vertices with large
$\mathbb E[\langle X_{u,i},X'_{u,i}\rangle_w^2]$, not just large
$\mathbb E[\langle X_{u,i},X'_{u,i}\rangle_w]$.
For this reason, \Cref{eq:tech-average-keep-loss} bounds how much $\keep$
suppresses a cluster by summing these second moments over stages, with
weights $\alpha^{2j}$, and averaging over its vertices.
\end{remark}

\subsection{Key properties of filter $F_i$ and the algorithm}
\label{subsec:tech-filter-properties}
\label{subsec:tech-weights}

\paragraph{Main filter properties.} At stage $i$, our filter suppresses
large self-collisions throughout the graph: for every vertex $u$,
\[
 \mathbb E[\langle X_{u,i},X'_{u,i}\rangle_w]
 =\|F_i\1_u\|_{\mathrm F,w}^2
 \lesssim\alpha^{-(i-1)}
\]
by \resultpartref{lem:noise-moment-bounds}{item:noise-moment-second}
and the mean identity in \Cref{lem:means}. At the same time, for clusters
large compared with $\alpha^i$, it has the properties we want from a
spectral embedding: cluster means retain their norms and are nearly
orthogonal, while almost all vertices stay close to their cluster mean.

\begin{lemma}[Cluster geometry; informal versions of
\Cref{lem:noise-protection,lem:noise-cluster-means,cor:noise-cluster-geometry}]
\label{lem:tech-filter-preservation}
Use the parameters in \Cref{tab:noise-parameters}, and put
$u_C=\1_C/|C|$ for each cluster $C$.
For $i\ge1$ with $\alpha^i\le a^{10}|C|$, the following hold.
\begin{enumerate}[label=\textbf{(\arabic*)},ref=\arabic*,leftmargin=*]
\item
\begin{tabularx}{\linewidth}[t]{@{}X@{\hspace{1.5em}}r@{}}
\textbf{Cluster-mean norms}
& $\displaystyle \|F_iu_C\|_{\mathrm F,w}^2=\frac{1\pm O(a)}{|C|}.$
\end{tabularx}
\item
\begin{tabularx}{\linewidth}[t]{@{}X@{\hspace{1.5em}}r@{}}
\textbf{Near orthogonality} For every cluster $D$, $\alpha^i\le a^{10}|D|$:
& $\displaystyle |\langle F_iu_C,F_iu_D\rangle_w|\lesssim\frac{a}{\sqrt{|C||D|}}.$
\end{tabularx}
\item \textbf{Concentration within a cluster} If $\alpha^i\ge a^{10}|C|/\alpha$, then for almost all
vertices $u\in C$, 
\[
 \|F_i\1_u-F_iu_C\|_{\mathrm F,w}^2
 \le\frac{a^{20}}{\alpha^i}
 \lesssim\frac{a^8}{|C|}
 \ll\|F_iu_C\|_{\mathrm F,w}^2.
\]
\end{enumerate}
\end{lemma}

\subsection{From the filter to a pair classifier}
\label{subsec:tech-correlation}

Filter path collisions play the same role here as random-walk
collision estimates in \cite{GKLMS21,kapralov2026spectral}: they let us
estimate inner products of the embedding without computing it explicitly.
With the geometry in \Cref{lem:tech-filter-preservation}, we can follow
the same testing principle. Filter path self-collisions estimate
$\|F_i\1_u\|_{\mathrm F,w}^2$ and $\|F_i\1_v\|_{\mathrm F,w}^2$, and
collisions between samples from $u$ and $v$ estimate their inner product.
Together, these give the squared distance:
\[
 \|F_i\1_u-F_i\1_v\|_{\mathrm F,w}^2
 =\|F_i\1_u\|_{\mathrm F,w}^2+\|F_i\1_v\|_{\mathrm F,w}^2
  -2\langle F_i\1_u,F_i\1_v\rangle_w.
\]
At the appropriate scale, we check that the squared norms are large enough
and that the squared distance is small compared with them.
$\ComputeCorrelation$ (\Cref{alg:noise-correlation}) supplies the
estimates for both tests. Their correctness, including when one endpoint
lies in the noise, is proved outside a small exceptional set in
\Cref{lem:noise-first-record,lem:noise-one-cluster-decision}.

\paragraph{Searching over cluster sizes.}
Recall from \Cref{thm:main} that the running time should depend on
$\min\{\operatorname{cs}(u),\operatorname{cs}(v)\}$, where
$\operatorname{cs}(z)$ is the size of $z$'s cluster, or $\infty$ if
there is none. These sizes are unknown. Larger clusters require later
stages and more sampled walks to estimate their smaller squared norms
and within-cluster inner products. We therefore use a geometric search:
$\Cluster$ (\Cref{alg:noise-pair}) tries scales $\alpha,\alpha^2,\ldots$,
using $\ComputeCorrelation$ for the norm and distance tests and majority
voting over independent trials to boost the success probability.
\Cref{lem:noise-batches} proves the desired running-time bound.

\subsection{Prefix constraints on $\omega$}
\paragraphlabel{par:tech-prefix-variance}
The walk tree already has the right expectation:
$\mathbb E[X_{u,h}]=F_h\1_u$ by \Cref{lem:means}.
Counting filter path collisions between two independent trees then gives
an unbiased estimate of $\langle F_h\1_u,F_h\1_v\rangle_w$.
We also need the variance to be small, so that a few samples give an
accurate estimate. Consider a node in $\mathcal T(u,h)$ with $i\ge1$
stages remaining, at depth $h-i$ from the root, with filter path $\boldsymbol\sigma$ and endpoint $z$. Each child extends this path
by $\texttt L$ or $\texttt H$, as in \Cref{eq:tech-term-sampling};
the high-pass choice has an identity term and a negative term.
Once the sampled path to the node is fixed, its $q$ child contributions
are independent. The parent averages them, so we can bound its variance
through theirs, working from the leaves towards the root.
At a leaf, all walk steps and keep scores have already been sampled,
so the conditional variance is zero.

The desired collision scale decreases like $\alpha^{-i}$
(as suggested by \Cref{lem:tech-collision-bounds}), so the variance bound should decrease
by a factor $\alpha^2$ at each stage. For its stage-$i$ sample, our target is
\[
 \operatorname{Var}\!\left(\langle X_{z,i},X'_{z,i}\rangle_w\right)
 \lesssim \alpha^{-2(i-1)}.
\]

The identity term continues with $X_{z,i-1}$ at the same vertex $z$;
the low-pass and negative choices continue with
$\keep(v,i-1)X_{v,i-1}$ at their endpoint $v$.
The second-moment bounds in \Cref{lem:noise-moment-bounds},
parts~\textbf{(\ref{item:noise-moment-endpoint-second})} and
\textbf{(\ref{item:noise-moment-second})}, imply
\[
\begin{aligned}
 \operatorname{Var}\!\left(
 \langle \keep(v,i-1)X_{v,i-1},
         \keep'(v,i-1)X'_{v,i-1}\rangle_w\right)
 &\lesssim \alpha^{-2(i-1)},\\
 \operatorname{Var}\!\left(\langle X_{z,i-1},X'_{z,i-1}\rangle_w\right)
 &\lesssim \alpha^2\alpha^{-2(i-1)}.
\end{aligned}
\]
Primes denote independent copies. The kept sample already has the
target bound; the identity term needs an extra factor $\alpha^{-2}$.

The filter path collision also depends on $\omega$, so we must compare
the weights. Write $\boldsymbol{\sigma}'$ for the continuation sampled
within a child subtree. Attaching this continuation to the root choice
gives $\texttt L\boldsymbol{\sigma}'$ or $\texttt H\boldsymbol{\sigma}'$.
Here we put the root letter before the continuation; when growing an
existing path $\boldsymbol\sigma$, we append the child's letter,
as above. Including the sampling coefficients
from \Cref{eq:tech-term-sampling}, the collision contribution is multiplied
in magnitude by
$\omega(\texttt L\boldsymbol{\sigma}')/((1-\sqrt\delta)^2\omega(\boldsymbol{\sigma}'))$
or $4\omega(\texttt H\boldsymbol{\sigma}')/(\delta\omega(\boldsymbol{\sigma}'))$,
respectively. For $\texttt L$, the collision between kept samples already has
variance $O(\alpha^{-2(i-1)})$, our stage-$i$ target, so a
multiplier of $O(1)$ preserves this bound. The identity term in
$\texttt H$ has only the bound $O(\alpha^2\alpha^{-2(i-1)})$.
We therefore require its multiplier to be $O(1/\alpha)$,
since multiplying a collision by $1/\alpha$ divides its variance
by $\alpha^2$. The weight ratios must therefore satisfy
\[
 \frac{1}{(1-\sqrt\delta)^2}
 \frac{\omega(\texttt L\boldsymbol{\sigma}')}{\omega(\boldsymbol{\sigma}')}
 \lesssim1,
 \qquad
 \frac4\delta
 \frac{\omega(\texttt H\boldsymbol{\sigma}')}{\omega(\boldsymbol{\sigma}')}
 \lesssim\frac1\alpha.
\]
The precise weight bounds are in
\Cref{eq:noise-lowpass-second-moment-ratio,eq:noise-prefix-weights}.

The weights $\widehat\omega$ of $\widehat F_h$ do not quite satisfy
these requirements. The modified weights $\omega$ in
\Cref{def:tech-filter} satisfy them.

The prefix maximum in \Cref{eq:tech-allowance} gives
$\theta(\texttt L\boldsymbol{\sigma}')=(\theta(\boldsymbol{\sigma}')-a)_+$ and
$\theta(\texttt H\boldsymbol{\sigma}')=\theta(\boldsymbol{\sigma}')+1-a$.
Since $\omega=a^{40\theta}$, these give the required weight bounds:
\[
\begin{aligned}
 \frac4\delta
 \frac{\omega(\texttt H\boldsymbol{\sigma}')}
      {\omega(\boldsymbol{\sigma}')}
 =\frac{4a^{40(1-a)}}{\delta}
 \lesssim\frac1\alpha,\quad
 \frac1{(1-\sqrt\delta)^2}
 \frac{\omega(\texttt L\boldsymbol{\sigma}')}
      {\omega(\boldsymbol{\sigma}')}
 \le\frac{a^{-40a}}{(1-\sqrt\delta)^2}
 \lesssim1.
\end{aligned}
\]
The high-pass bound requires $\alpha a^{40(1-a)}\lesssim\delta$,
so $\alpha$ and $\delta$ must be chosen in relation to $a$.
The choices $\delta=a^2$ and $\alpha=\Theta(a^{-2})$ in
\Cref{tab:noise-parameters} satisfy both weight constraints.

\section{AI disclosure}
The authors worked on this project for a year with marginal use of AI and developed several key ideas, including the main recursive framework for filtering random walks and the applications of short ($\log(1/\epsilon)$ length) random walks to uniformize keep scores inside clusters. GPT Astra suggested the connection to filter banks, extending the polynomial filtering ideas of~\cite{kapralov2026spectral}, and we obtained the current (simplified) filter construction after substantial prompting and injection of human ideas. Our original recursion could only handle a finite number of cluster sizes, but was boosted to the more powerful one presented here by GPT Astra after the authors suggested that ideas similar to~\cite{matchings-in-iid-streams} should work. AI was used extensively to write the main body of the paper, with ample human supervision and large number of rewrites and rereads.  The authors take responsibility for all content presented in this paper.

\section{Preliminaries and notation}
\label{sec:preliminaries}

\paragraph{Graph notation.}
Throughout, $G=(V,E)$ is an undirected $d$-regular graph with $n=|V|$. For $U\subseteq V$, write $G[U]$ for
the induced graph. For disjoint $U,W\subseteq V$, let $E_G(U,W)$
be the edges joining them, and let $\partial_G U=E_G(U,V\setminus U)$.
We allow self-loops and count each self-loop once towards the degree.

\begin{remark}[Maximum degree suffices]
\label{rem:degree-padding}
As in \cite[Remark~1.3]{fichtenberger2026spectral}, an input graph
of maximum degree at most $d$ can be made $d$-regular by adding
self-loops at each vertex until its degree is $d$. This does not change
any edge crossing a cut. Both ratios in \Cref{def:noise-model} use
the same $d$ in their denominators,
so they are unchanged: sparse cluster boundaries remain sparse,
and each induced cluster remains a $\phi$-expander.
\end{remark}

\paragraph{Linear algebra notation.}
For $u\in V$ and $U\subseteq V$, let $\1_u\in\mathbb R^V$ be the
coordinate vector of $u$ and let $\1_U=\sum_{u\in U}\1_u$.
For each cluster $C$, write $u_C=\1_C/|C|$ for its mean, so
$\|u_C\|_2^2=1/|C|$.
We write $\|f\|_2$ for the Euclidean norm. For symmetric matrices,
$A\preceq B$ means that $B-A$ is positive semidefinite.
For the weighted inner product in
\Cref{def:tech-polynomial-weighted-collision}, we write
$\|X\|_{\mathrm F,w}^2=\langle X,X\rangle_w$.

\paragraph{Graph access model.}
The algorithm is given $n$ and $d$. A neighbor query takes a vertex $u$
and a number $r\in\{1,\ldots,d\}$ and returns its $r$-th neighbor in
constant time. Let $A$ be the adjacency matrix of $G$. The lazy
random-walk matrix is
\begin{equation}\label{eq:noise-walk-matrix}
 M=\frac12\left(I+\frac{A}{d}\right).
\end{equation}
It is symmetric, stochastic, and positive semidefinite.
Each step stays put with probability $1/2$ and otherwise chooses a
uniformly random neighbor, using at most one graph query.

\subsection{Facts from spectral graph theory}
\label{subsec:prelim-spectral}

\begin{lemma}[Cheeger's inequality for a lazy walk]
\label{lem:cheeger-gap}
Let $H$ be an undirected graph on $U$, with $|U|\ge2$ and maximum
degree at most $d>0$. Suppose that
\[
 |E_H(T,U\setminus T)|\ge\phi d|T|
 \qquad(0<|T|\le |U|/2).
\]
Let $P$ be the transition matrix of the $1/2$-lazy walk on $H$,
with degrees padded to $d$ by holding steps. Then
\[
 \lambda_2(P)\le1-\frac{\phi^2}{8},\qquad
 I-P\succeq\frac{\phi^2}{8}
 \left(I-\frac{\1_U\1_U^\top}{|U|}\right),
\]
where $\lambda_2(P)$ is the second-largest eigenvalue of $P$.
\end{lemma}

\begin{lemma}[Rayleigh and min--max principles~{\cite[Section~7.5, Eqs.~(7.5.4)--(7.5.5)]{meyer2000matrix}}]
\label{lem:rayleigh-minmax}
Let $A\in\mathbb R^{n\times n}$ be symmetric, with $n\ge1$ and
eigenvalues $\lambda_1(A)\ge\cdots\ge\lambda_n(A)$. Then
\[
\begin{aligned}
 \lambda_1(A)&=\max_{\|f\|_2=1}f^\top Af,\quad \lambda_k(A)&=\min_{\substack{U\text{ a subspace of }\mathbb R^n\\\dim U=n-k+1}}
       \ \max_{\substack{f\in U\\\|f\|_2=1}}f^\top Af
 \qquad(1\le k\le n).
\end{aligned}
\]
In particular, taking $k=2$ and writing each $(n-1)$-dimensional
subspace as $g^\perp$ for a unit vector $g$ gives
\[
 \lambda_2(A)=\min_{\|g\|_2=1}\ \max_{\substack{\|f\|_2=1\\ f\perp g}}f^\top Af
 \qquad(n\ge2).
\]
\end{lemma}

\subsection{Probability and norm inequalities}
\label{subsec:prelim-inequalities}

\begin{theorem}[Doob's maximal inequality~{\cite[Theorem~4.4.2]{durrett2019probability}}]
\label{thm:doob-maximal}
Let $(\mathcal F_k)_{k=0}^m$ be a filtration, that is, an increasing
sequence of $\sigma$-algebras $\mathcal F_0\subseteq\cdots\subseteq\mathcal F_m$
representing the information available at each time.
Let $(Y_k)_{k=0}^m$ be a nonnegative submartingale with respect to
this filtration. Then, for every $b>0$,
\[
 \Pr\!\left[\max_{0\le k\le m}Y_k\ge b\right]
 \le\frac{\mathbb E[Y_m]}{b}.
\]
\end{theorem}

We state the Riesz--Thorin theorem for finite sets with counting measure.
\begin{theorem}[Riesz--Thorin interpolation~{\cite[Chapter~2, Theorem~2.1, pp.~52--53]{stein2011functional}}]
\label{thm:riesz-thorin}
Let $T\in\mathbb C^{m\times n}$, and write
\[
 \|T\|_{p\to q}
 :=\sup_{x\in\mathbb C^n\setminus\{0\}}
       \frac{\|Tx\|_q}{\|x\|_p}.
\]
For $p_0,p_1,q_0,q_1\in[1,\infty]$ and $0<\vartheta<1$,
define $p_\vartheta,q_\vartheta$ by
$\frac1{p_\vartheta}
 =\frac{1-\vartheta}{p_0}+\frac{\vartheta}{p_1},$ $
 \frac1{q_\vartheta}
 =\frac{1-\vartheta}{q_0}+\frac{\vartheta}{q_1},$
with $1/\infty=0$. Then
\[
 \|T\|_{p_\vartheta\to q_\vartheta}
 \le\|T\|_{p_0\to q_0}^{1-\vartheta}
      \|T\|_{p_1\to q_1}^{\vartheta}.
\]
\end{theorem}

\section{Algorithms for sampling the filter}
\label{sec:sampling}

We now give the algorithms for sampling $F_i$, using the parameters in
\Cref{tab:noise-parameters}.

\begin{table}[!hbp]
\centering
\fbox{
\begin{minipage}{\dimexpr\linewidth-2\fboxsep-2\fboxrule\relax}
\raggedright
We fix $c_0=\frac18\min\{10^{-4},(128c_{\mathrm{loc}})^{-1/60}\}^{1000}$.
\par\smallskip
\begin{minipage}[t]{0.48\linewidth}
\vspace{0pt}
\raggedright
\begin{itemize}[leftmargin=*,itemsep=6pt,topsep=4pt,parsep=0pt]
    \item $c_{\mathrm{loc}}$ --- absolute constant in
    \Cref{lem:noise-local-bounds}
    \item $a=(8\epsilon/\phi^2)^{1/1000}\le10^{-4}$
    \item $0<\epsilon\le c_0\phi^2$
    \item $q=2000/a$ --- calls to $\Child$ per node
    in $\mathcal T$ (\Cref{alg:noise-cloud})
    \item $\alpha=q^2/10^6\le5a^{-2}$ --- size scale $\alpha^i$ at stage $i$
    \item $\delta=a^2$ --- discounting probability before each walk block
    (\Cref{par:tech-sampling-terms})
    \item $u_C=\1_C/|C|$ --- mean of cluster $C$
\end{itemize}
\end{minipage}\hfill
\begin{minipage}[t]{0.48\linewidth}
\vspace{0pt}
\raggedright
\begin{itemize}[leftmargin=*,itemsep=6pt,topsep=4pt,parsep=0pt]
    \item $B=\lceil19200\log(6400\alpha^2)\rceil$ --- independent
    tree pairs per keep call (\Cref{alg:noise-keep})
    \item $H=\max\{1,\lceil\log_\alpha n\rceil\}$ --- largest stage
    examined by $\Cluster$ (\Cref{alg:noise-pair})
    \item $t=4000\phi^{-2}\log(1/a)$ --- walk length in $\WalkBlock$
    (\Cref{alg:noise-block}, line~\ref{line:noise-block-walk})
    \item $D_j=(1-\delta)\operatorname{diag}_{u\in V}
    \bigl(\mathbb E[\keep(u,j-1)]\bigr)$, $j\ge1$ ---
    diagonal matrix of expected outputs of $\keep(\cdot,j-1)$
    with discount $1-\delta$
\end{itemize}
\end{minipage}
\end{minipage}
}
\caption{Parameters, notation, and bounds used by the algorithms.}
\label{tab:noise-parameters}
\label{subsec:algorithm-parameters}
\label{eq:noise-parameters}
\label{eq:noise-smallness}
\label{eq:noise-epsilon-restriction}
\end{table}

\subsection{Walk blocks (\Cref{alg:noise-block})}

$\WalkBlock(z,i)$ takes $t$ lazy random-walk steps from $z$ and
samples $\keep(v,i-1)$ at the endpoint $v$, returning $(v,\kappa)$
(\Cref{alg:noise-block}, lines~\ref{line:noise-block-walk}--\ref{line:noise-block-return}).
The discounting rule in line~\ref{line:noise-block-stop} supplies
the discount $1-\delta$. Counting a discounted walk as zero,
$\mathbb E[\kappa\1_v]=D_iM^t\1_z$.

\begin{algorithm}[!htbp]
\caption{$\WalkBlock(z,i)$: a stage-$i$ block}
\label{alg:noise-block}
\begin{algorithmic}[1]
\Statex \textbf{input:} $z\in V$ and $i\ge1$
\State with probability $\delta$, \Return $\bot$\Comment{discount the walk}\label{line:noise-block-stop}
\State $v\sim M^t\1_z$\Comment{$t$ lazy random-walk steps}\label{line:noise-block-walk}
\State $\kappa\gets\keep(v,i-1)$\label{line:noise-block-keeps}
\State \Return $(v,\kappa)$\label{line:noise-block-return}
\end{algorithmic}
\end{algorithm}

\subsection{Sampling one child (\Cref{alg:noise-children})}

The procedure $\Child(\mu,i)$ (\Cref{alg:noise-children}) generates one child of a node $\mu$ in the walk tree $\mathcal T(u,h)$, as described in \Cref{subsec:tech-recursion}. Here $i$ is the number of stages remaining: the node is at depth $h-i$ from the root. First, it chooses between the low-pass and high-pass terms with the probabilities in \Cref{eq:tech-term-sampling} (line~\ref{line:noise-children-choose-filter}). It then chooses how many walk blocks $D_iM^t$ to take. The low-pass term always takes one block, $k=1$ (\Cref{eq:tech-stage-matrix-factors}; line~\ref{line:noise-children-ordinary}). The high-pass choice either takes no blocks, $k=0$, for the \emph{identity term} $I$, or takes $k=2s$ blocks for one of the \emph{negative terms} (lines~\ref{line:noise-children-identity}--\ref{line:noise-children-length}).

Each block is sampled by $\WalkBlock$ (\Cref{alg:noise-block}, called in line~\ref{line:noise-children-block}). If a block is discounted, $\Child$ returns $\bot$ (line~\ref{line:noise-children-discard}). Otherwise, it returns the child's full label $(\boldsymbol\sigma b,c,v)$: the parent's filter path extended by $b$, the updated weight, and the endpoint. Starting from the parent's weight, we divide $c$ by $q$ in line~\ref{line:noise-children-normalize}, then multiply it by the sampling coefficient and each keep score (lines~\ref{line:noise-children-ordinary}, \ref{line:noise-children-choose-sign}, and~\ref{line:noise-children-keep-product}).

\begin{algorithm}[!htbp]
\caption{$\Child(\mu,i)$: generate one child of node $\mu$}
\label{alg:noise-children}
\begin{algorithmic}[1]
\Statex \textbf{input:} a node $\mu$ labelled $(\boldsymbol\sigma,c,z)$, with $i\ge1$ generations remaining
\State $v\gets z$, $c\gets c/q$\label{line:noise-children-normalize}
\State sample $b\in\{\texttt{L},\texttt{H}\}$ with $\Pr[b=\texttt{L}]=1-a$
    \label{line:noise-children-choose-filter}
\If{$b=\texttt{L}$}\Comment{low-pass term}
    \State $c\gets c/(1-a)$, $k\gets1$
        \label{line:noise-children-ordinary}
\Else
    \State sample $\eta\in\{-1,1\}$ uniformly; $c\gets2\eta c/a$
        \label{line:noise-children-choose-sign}
        \label{line:noise-children-correction}
    \If{$\eta=1$}\Comment{high-pass identity term}
        \State $k\gets0$\label{line:noise-children-identity}
    \Else\Comment{negative high-pass term}
        \State sample $s\ge1$ with $\Pr[s=m]=d_m$; $k\gets2s$
            \label{line:noise-children-length}
    \EndIf
\EndIf
\For{$m=1,\ldots,k$}
    \State $B\gets\WalkBlock(v,i)$
        \Comment{run $t$ steps; get the $\keep(v_{\rm new},i-1)$ score}
        \label{line:noise-children-block}
    \State \textbf{if} $B=\bot$ \textbf{then return} $\bot$
        \Comment{erase if discounted (Alg.~\ref{alg:noise-block}, line~\ref{line:noise-block-stop})}
        \label{line:noise-children-discard}
    \State $(v_{\rm new},\kappa)\gets B$
    \State $v\gets v_{\rm new}$, $c\gets\kappa c$
        \label{line:noise-children-keep-product}
\EndFor
\State \Return $(\boldsymbol\sigma b,c,v)$
    \label{line:noise-children-append}
\end{algorithmic}
\end{algorithm}

\subsection{Generating the walk tree (\Cref{alg:noise-cloud})}

\WalkTree{} starts at $u$ and grows $\mathcal T(u,h)$ one level at a time
(\Cref{alg:noise-cloud}, line~\ref{line:noise-cloud-initialize}).
For each node $\mu$ with $i$ stages remaining, at depth $h-i$ from the root,
it makes $q$ calls to $\Child(\mu,i)$
(lines~\ref{line:noise-cloud-split}--\ref{line:noise-cloud-children}),
adding each successful call's output as a child of $\mu$
(line~\ref{line:noise-cloud-next-stage}).
After $h$ levels, it returns the tree (line~\ref{line:noise-cloud-return}).
Summing the weights of its depth-$h$ leaves by filter path and endpoint
gives $X_{u,h}$ (\Cref{def:tech-polynomial-aggregate}).

\begin{algorithm}[!htbp]
\caption{$\WalkTree(u,h)$: generate a weighted walk tree}
\label{alg:noise-cloud}
\begin{algorithmic}[1]
\Statex \textbf{input:} a vertex $u\in V$ and a total depth $h\ge0$
\State Initialize a tree $\mathcal T(u,h)$ with root labelled $(\varnothing,1,u)$
    \label{line:noise-cloud-initialize}
\State $\Children(0)\gets[\text{root of }\mathcal T(u,h)]$
\For{$i=h,h-1,\ldots,1$}
    \State $\Children(h-i+1)\gets[\,]$
        \label{line:noise-cloud-next-list}
    \For{each node $\mu$ in $\Children(h-i)$}
        \Comment{depth-$(h-i)$ nodes of $\mathcal T(u,h)$}
        \For{$\ell=1,\ldots,q$}\Comment{fresh randomness for every call}
            \label{line:noise-cloud-split}\label{line:noise-children-split}
            \State $R\gets\Child(\mu,i)$
                \label{line:noise-cloud-children}
            \If{$R\ne\bot$}
                \Comment{if walk is not discounted (Alg.~\ref{alg:noise-block}, line~\ref{line:noise-block-stop})}
                \State Add a child labelled $R$ to $\mu$ and to $\Children(h-i+1)$
                    \label{line:noise-cloud-next-stage}\label{line:noise-cloud-continue}
            \EndIf
        \EndFor
    \EndFor
\EndFor
\State \Return $\mathcal T(u,h)$
    \label{line:noise-cloud-return}
\end{algorithmic}
\end{algorithm}

\subsection{Filter path collisions (\Cref{alg:noise-sample-collision})}

$\SampleCollision(u,v,h)$ generates two independent trees
in line~\ref{line:noise-sample-collision-clouds} of
\Cref{alg:noise-sample-collision}.
Lines~\ref{line:noise-keep-aggregate}--\ref{line:noise-keep-aggregate-prime}
sum the weights of depth-$h$ leaves at each $(\boldsymbol{\sigma},z)$ to form
$X_{u,h}$ and $X'_{v,h}$, as in
\Cref{def:tech-polynomial-aggregate}.
Line~\ref{line:noise-sample-collision-return} returns
$\langle X_{u,h},X'_{v,h}\rangle_w$, the filter path collision
from \Cref{def:tech-polynomial-weighted-collision}, using
$\omega(\boldsymbol{\sigma})$ from \Cref{def:tech-allowance}.

\begin{algorithm}[!htbp]
\caption{$\SampleCollision(u,v,h)$: one filter path collision}
\label{alg:noise-sample-collision}
\begin{algorithmic}[1]
\Statex \textbf{input:} $u,v\in V$ and $h\ge0$
\State $\mathcal T(u,h)\gets\WalkTree(u,h)$, $\mathcal T'(v,h)\gets\WalkTree(v,h)$
    \Comment{independent calls}
    \label{line:noise-sample-collision-clouds}
\State $X_{u,h}\gets X(\mathcal T(u,h))$
    \Comment{aggregate by filter path and endpoint (\Cref{def:tech-polynomial-aggregate})}
    \label{line:noise-keep-aggregate}
\State $X'_{v,h}\gets X(\mathcal T'(v,h))$
    \label{line:noise-keep-aggregate-prime}
\State \Return $\langle X_{u,h},X'_{v,h}\rangle_w$
    \Comment{\Cref{def:tech-polynomial-aggregate,def:tech-polynomial-weighted-collision}}
    \label{line:noise-sample-collision-return}
\end{algorithmic}
\end{algorithm}

\subsection{The procedure \keep{} (\Cref{alg:noise-keep})}

\keep{} (\Cref{alg:noise-keep}) follows the rule from
\Cref{subsec:tech-keep-scores}. It returns $1$ when $i=0$.
Otherwise, it first calls $\keep(u,i-1)$ to get a score $\kappa$
(line~\ref{line:noise-keep-older}). Independently, it samples $B$
filter path self-collisions and averages their squares
(lines~\ref{line:noise-keep-clouds}--\ref{line:noise-collision}).
It uses this average to compute $\tau_u(i)$ as in
\Cref{eq:tech-keep-factor} (line~\ref{line:noise-tau}), then returns
$\kappa\tau_u(i)$ (line~\ref{line:noise-keep-product}).

\begin{algorithm}[!htbp]
\caption{$\keep(u,i)$: a fractional retention value}
\label{alg:noise-keep}
\begin{algorithmic}[1]
\Statex \textbf{input:} $u\in V$ and $i\ge0$
\State \textbf{if} $i=0$ \textbf{then return} $1$
\State $\kappa\gets\keep(u,i-1)$, $B\gets\lceil19200\log(6400\alpha^2)\rceil$
    \label{line:noise-keep-older}
\State Sample $\langle X_{u,i,\ell},X'_{u,i,\ell}\rangle_w\gets\SampleCollision(u,u,i)$ independently for all $\ell\in[B]$
    \label{line:noise-keep-clouds}
\State $s\gets B^{-1}\displaystyle\sum_{\ell=1}^B\langle X_{u,i,\ell},X'_{u,i,\ell}\rangle_w^2$
    \label{line:noise-collision}
\State $\tau_u(i)\gets\left(1+64\alpha^{2i}s\right)^{-1/4}$
    \label{line:noise-tau}
\State \Return $\kappa\tau_u(i)$
    \label{line:noise-keep-product}
\end{algorithmic}
\end{algorithm}

\FloatBarrier
\section{Variance bounds for filter path collisions}
\label{sec:general-cloud-keep}
\label{sec:moments}
The expected self-collision of the filter path walks $X_{u,i}$
(\Cref{def:tech-polynomial-aggregate,def:tech-polynomial-weighted-collision})
should decrease exponentially with $i$. Let $X'_{u,i}$ be an independent copy
of $X_{u,i}$. Our target, for every vertex $u$ on every graph, is
\begin{equation}\label{eq:noise-self-collision-target}
 \|F_i\1_u\|_{\mathrm F,w}^2
 =\mathbb E[\langle X_{u,i},X'_{u,i}\rangle_w]
 \lesssim\alpha^{-(i-1)},
\end{equation}
as discussed in \Cref{subsec:tech-weights}.

\paragraph{Bounds on $\operatorname{Var}(\langle X,X'\rangle_w)$ and $\operatorname{Var}(\langle X,X'\rangle_w^2)$}
\label{par:noise-why-variance}
\Cref{lem:means} will show that $\mathbb E[X_{u,i}]=F_i\1_u$.
Together with independence, this gives the equality in
\Cref{eq:noise-self-collision-target}.
To classify $u,v$, $\ComputeCorrelation$ (\Cref{alg:noise-correlation}) estimates
\[\langle F_i\1_u,F_i\1_v\rangle_w
=\mathbb E[\langle X_{u,i},X'_{v,i}\rangle_w]\]
by averaging independent collisions. A bound on
$\operatorname{Var}(\langle X_{u,i},X'_{v,i}\rangle_w)$ therefore
lets us control its sampling error.

Moreover, \Cref{alg:noise-keep} defines
\[
 \tau_u(i)=\left(1+\frac{64\alpha^{2i}}{B}
   \sum_{\ell=1}^{B}\langle X_{u,i,\ell},X'_{u,i,\ell}\rangle_w^2
   \right)^{-1/4}.
\]
We also need to control the sampling error in $\tau_u(i)$.
Since it uses an average of squared collisions, this requires a bound on
$\operatorname{Var}(\langle X_{u,i},X'_{u,i}\rangle_w^2)$.

\subsection{Main results and proof outline}
\label{subsec:noise-main-results}

\begin{definition}[Tensor moments]
\label{def:noise-weighted-collisions}
\label{subsec:noise-collision-moments}
We use the weights $\omega(\boldsymbol\sigma)=a^{40\theta(\boldsymbol\sigma)}$
from \Cref{def:tech-allowance} in the inner product of
\Cref{def:tech-polynomial-weighted-collision}.
For tensor moments, we multiply the weights of the $r$ coordinates:
\[
 \left\|\mathbb E[X^{\otimes r}]\right\|_{\mathrm F,w}^2
 =\sum_{(\boldsymbol{\sigma}_1,z_1),\ldots,(\boldsymbol{\sigma}_r,z_r)}
   \left(\prod_{j=1}^r\omega(\boldsymbol{\sigma}_j)\right)
   \bigl(\mathbb E[X(\boldsymbol{\sigma}_1,z_1)\cdots X(\boldsymbol{\sigma}_r,z_r)]\bigr)^2.
\]
If $X'$ is an independent copy of $X$, expanding the collision gives
\begin{equation}\label{eq:noise-weighted-moments}
 \mathbb E[\langle X,X'\rangle_w^r]
 =\left\|\mathbb E[X^{\otimes r}]\right\|_{\mathrm F,w}^2
 \qquad(r\ge1).
\end{equation}
\end{definition}

\paragraph{Notation and conventions.}
By \Cref{eq:noise-weighted-moments}, collision moments and squared
norms of moment tensors are two expressions for the same quantities.
We use the tensor notation below for brevity.

For the rest of this section, fix an arbitrary starting vertex $u\in V$
and abbreviate
\[
 X_i=X_{u,i},\qquad X_i^{\mathrm{keep}}=X_{u,i}^{\mathrm{keep}},\qquad
 \tau(i)=\tau_u(i),\qquad \keep(i)=\keep(u,i).
\]

In each collision below, the primed and unprimed samples are independent.
Then \Cref{eq:noise-weighted-moments} and Cauchy--Schwarz give
\[
\begin{aligned}
 \operatorname{Var}(\langle X_{u,i},X'_{v,i}\rangle_w)
 &\le\left\|\mathbb E[X_{u,i}^{\otimes2}]\right\|_{\mathrm F,w}
       \left\|\mathbb E[X_{v,i}^{\otimes2}]\right\|_{\mathrm F,w},\\
 \operatorname{Var}(\langle X_{u,i},X'_{u,i}\rangle_w^2)
 &=\left\|\mathbb E[X_{u,i}^{\otimes4}]\right\|_{\mathrm F,w}^2
   -\left\|\mathbb E[X_{u,i}^{\otimes2}]\right\|_{\mathrm F,w}^4,\\
 \operatorname{Var}(\langle X^{\mathrm{keep}}_{u,i},(X^{\mathrm{keep}}_{u,i})'\rangle_w)
 &\le\left\|\mathbb E[(X^{\mathrm{keep}}_{u,i})^{\otimes2}]\right\|_{\mathrm F,w}^2.
\end{aligned}
\]
\Cref{lem:noise-moment-bounds} bounds the second and fourth moments of
$X_i$ and the second moment of $X_i^{\mathrm{keep}}$ appearing on the right. Applying $\keep$
improves the bound on the second-moment norm from $8\alpha\,\alpha^{-i}$
to $\alpha^{-i}$, a factor of order $\alpha$.

\begin{lemma}[Moments of filter path walks]
\label{lem:noise-moment-bounds}
\label{lem:noise-collision-bank}
For every stage $i\ge0$,
\begin{enumerate}[label=\textbf{(\arabic*)},ref=\arabic*,leftmargin=*]
\item\label{item:noise-moment-second} \textbf{Second moment}\hfill
$\left\|\mathbb E[X_{i}^{\otimes2}]\right\|_{\mathrm F,w}^2\le64\alpha^{2-2i}.$
\item\label{item:noise-moment-fourth} \textbf{Fourth moment}\hfill
$\left\|\mathbb E[X_{i}^{\otimes4}]\right\|_{\mathrm F,w}^2\le1200\Bigl(\alpha^{-2i}\left\|\mathbb E[X_{i}^{\otimes2}]\right\|_{\mathrm F,w}^2 +\left\|\mathbb E[X_{i}^{\otimes2}]\right\|_{\mathrm F,w}^4\Bigr).$
\item\label{item:noise-moment-endpoint-second} \textbf{Second moment after applying $\keep$}\hfill
$\left\|\mathbb E[\bigl(X^{\mathrm{keep}}_{i}\bigr)^{\otimes2}]\right\|_{\mathrm F,w}\le\alpha^{-i}.$
\end{enumerate}
\end{lemma}

\begin{figure}[!htb]
\centering
\begin{tikzpicture}[
 result/.style={draw=black!60,rounded corners=2pt,fill=white,
   align=center,inner sep=3.5pt,font=\footnotesize,text width=14.9cm,
   anchor=north},
 dependency/.style={-{Latex[length=1.6mm]},draw=black!65,line width=.55pt}
]
\node[result,fill=black!3] (moments) at (4,0) {
 \textbf{\Cref{lem:noise-moment-bounds}: collision moments}\\[2pt]
 Proof: \Cref{subsec:noise-complete-induction}\\[2pt]
 $\|\mathbb E[X_i^{\otimes2}]\|_{\mathrm F,w}^2\le64\alpha^{2-2i},\qquad
 \mathbb E[\keep(i)^2]\|\mathbb E[X_i^{\otimes2}]\|_{\mathrm F,w}
 =\|\mathbb E[(X_i^{\mathrm{keep}})^{\otimes2}]\|_{\mathrm F,w}\le\alpha^{-i}$\\[2pt]
 $\|\mathbb E[X_i^{\otimes4}]\|_{\mathrm F,w}^2
 \le1200\bigl(\alpha^{-2i}\|\mathbb E[X_i^{\otimes2}]\|_{\mathrm F,w}^2
              +\|\mathbb E[X_i^{\otimes2}]\|_{\mathrm F,w}^4\bigr)$
};
\node[result] (gate) at ([yshift=-3mm]moments.south) {
 \textbf{\Cref{lem:noise-fractional-gate}: bounds for $\tau$}\\[2pt]
 Proof: \Cref{subsec:noise-keep-step}, using \Cref{lem:noise-keep-step}\\[2pt]
 $\mathbb E[\tau(i)^4]\le12\bigl(\mathbb E[\tau(i)^2]\bigr)^2$\\[2pt]
 $1-\mathbb E[\tau(i)]\asymp\min\{1,\alpha^{2i}\|\mathbb E[X_i^{\otimes2}]\|_{\mathrm F,w}^2\}$
};
\node[result] (means) at ([yshift=-3mm]gate.south) {
 \textbf{\Cref{lem:means}: unbiased estimation of the filter}\\[2pt]
 Proof: \Cref{subsec:noise-means}\\[2pt]
 $\mathbb E[X_i]=F_i\1_u,\qquad
 \mathbb E[X_i^{\mathrm{keep}}]=(1-\delta)^{-1}F_iD_{i+1}\1_u$
};
\node[result] (sums) at ([yshift=-3mm]means.south) {
 \textbf{\Cref{lem:noise-occupation}: sums over stages}\\[2pt]
 Proof: \Cref{subsubsec:noise-stage-sums}\\[1pt]
 Also uses \Cref{eq:noise-lowpass-second-moment-ratio,eq:noise-prefix-weights,lem:noise-signed-second}\\[2pt]
 $\sum_{i\ge0}\alpha^{2i}\|\mathbb E[X_i^{\otimes2}]\|_{\mathrm F,w}^2\lesssim a^{-10},\qquad
 \sum_{i\ge0}\alpha^{2i}\|\mathbb E[(X_i^{\mathrm{keep}})^{\otimes2}]\|_{\mathrm F,w}^2\lesssim a^{-6}$
};
\coordinate (sumupper) at ([yshift=2mm]sums.west);
\draw[dependency] (moments.south) -- (gate.north);
\draw[dependency] (moments.west) -- (-4.1,0 |- moments.west)
 -- (-4.1,0 |- sums.west) -- (sums.west);
\draw[dependency] (gate.west) -- (-3.8,0 |- gate.west)
 -- (-3.8,0 |- sumupper) -- (sumupper);
\draw[dependency] (means.south) -- (means.south |- sums.north);
\end{tikzpicture}
\caption{Main results of \Cref{sec:general-cloud-keep} and relationships among them. Arrows indicate uses in the proofs.}
\label{fig:noise-main-dependencies}
\end{figure}
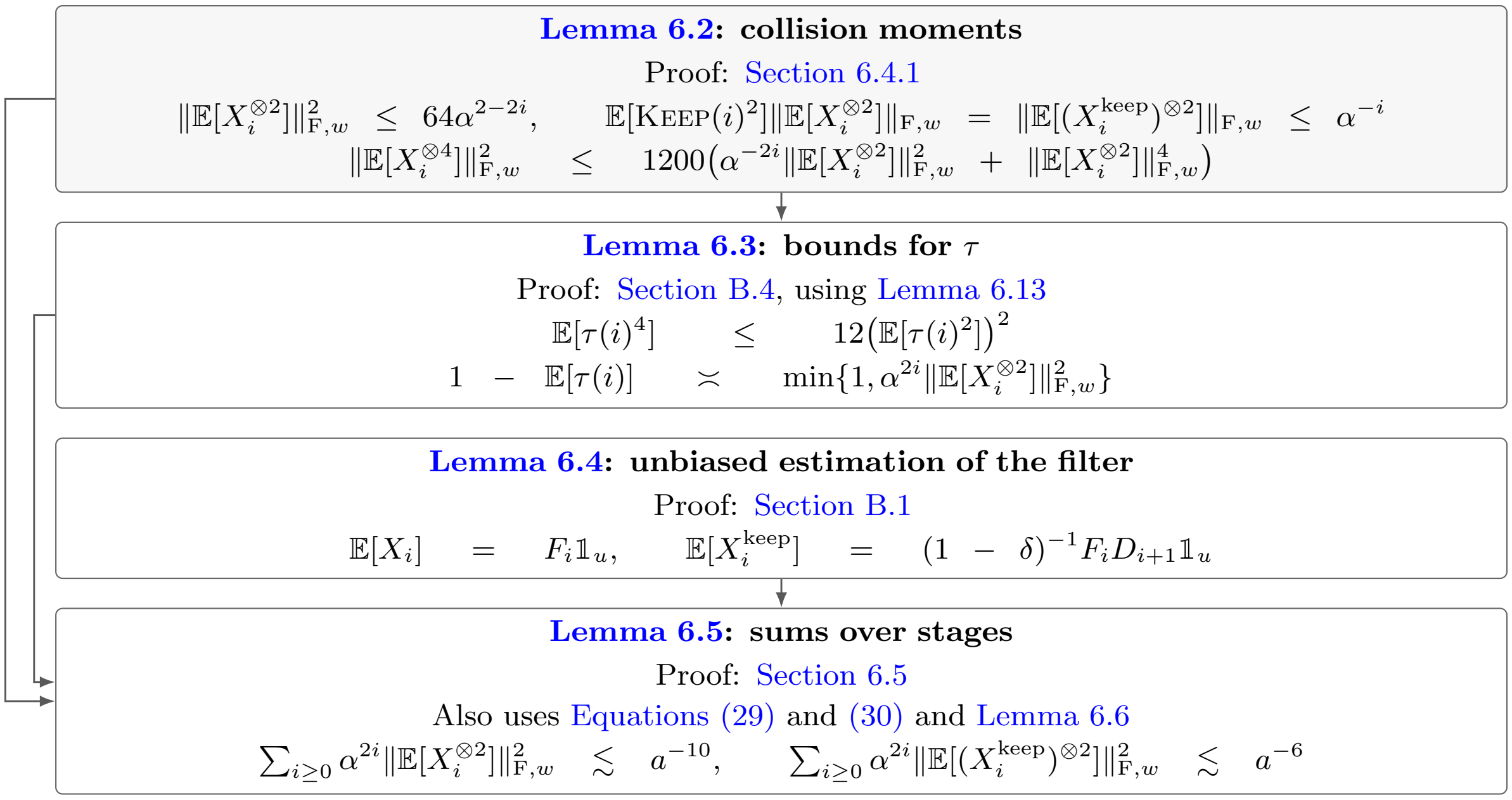

\Cref{lem:noise-fractional-gate} shows how much the expected keep score
drops at each stage. Since $\keep(i-1)$ and $\tau(i)$ are sampled
independently in \Cref{alg:noise-keep},
\begin{equation}\label{eq:noise-expected-keep-decrease}
\begin{aligned}
 \mathbb E[\keep(i-1)]-\mathbb E[\keep(i)]
 &=\mathbb E[\keep(i-1)]\bigl(1-\mathbb E[\tau(i)]\bigr)\\
 &\asymp\mathbb E[\keep(i-1)]
 \min\!\left\{1,\alpha^{2i}\left\|\mathbb E[X_{i}^{\otimes2}]\right\|_{\mathrm F,w}^2\right\}.
\end{aligned}
\end{equation}
As discussed in \Cref{rem:tech-keep-second-moment}, if
$\|\mathbb E[X_i^{\otimes2}]\|_{\mathrm F,w}^2\ge\alpha^{-2i}$,
then $\mathbb E[\keep(i)]\le(1-c)\mathbb E[\keep(i-1)]$
for an absolute constant $c>0$.

\begin{lemma}[Bounds for the fractional keep factor]
\label{lem:noise-fractional-gate}
Fix a stage $i\ge1$.
Let $B=\lceil19200\log(6400\alpha^2)\rceil$ and let
$(X_{i,r},X'_{i,r})$, $r=1,\ldots,B$, be independent
copies of $(X_{i},X'_{i})$.
The factor $\tau(i)=
 \left(1+\frac{64\alpha^{2i}}{B}\sum_{r=1}^B \langle{}X_{i,r},X'_{i,r}\rangle_w^2\right)^{-1/4}$
computed in \Cref{alg:noise-keep}, line~\ref{line:noise-tau}, satisfies
\begin{enumerate}[label=\textbf{(\arabic*)},ref=\arabic*,leftmargin=*]
\item\label{item:noise-gate-fourth} \textbf{Fourth moment}
\begin{equation}\label{eq:noise-gate-fourth-comparison}
 \mathbb E[\tau(i)^4]
 \le12\bigl(\mathbb E[\tau(i)^2]\bigr)^2.
\end{equation}
\item\label{item:noise-gate-loss} \textbf{Decrease caused by $\tau$}
\[
 \frac1{9604}\min\{1,\alpha^{2i}\left\|\mathbb E[X_{i}^{\otimes2}]\right\|_{\mathrm F,w}^2\}
 \le1-\mathbb E[\tau(i)]
 \le16\alpha^{2i}\left\|\mathbb E[X_{i}^{\otimes2}]\right\|_{\mathrm F,w}^2.
\]
Moreover,
\[
\begin{aligned}
 1-\mathbb E[\tau(i)]
 \le1-\mathbb E[\tau(i)^2]\le2\bigl(1-\mathbb E[\tau(i)]\bigr)
 \le32\alpha^{2i}\left\|\mathbb E[X_{i}^{\otimes2}]\right\|_{\mathrm F,w}^2.
\end{aligned}
\]
\end{enumerate}
\end{lemma}

The next lemma shows that $X_{i}$ and $X^{\mathrm{keep}}_{i}$
are unbiased estimators of $F_i\1_u$ and
$(1-\delta)^{-1}F_iD_{i+1}\1_u$, respectively.
For independent samples $X_{u,i}$ and $X'_{v,i}$, this also gives
$\mathbb E[\langle X_{u,i},X'_{v,i}\rangle_w]
=\langle F_i\1_u,F_i\1_v\rangle_w$:
counting filter path collisions therefore gives an unbiased estimator
of the inner product used by $\ComputeCorrelation$
(\Cref{alg:noise-correlation}).

\begin{restatable}[Unbiased estimation of the filter]{lemma}{noisefiltermeans}\label{lem:means}
Recall the definition of $X_{i}$, $X^{\mathrm{keep}}_{i}$ and filter $F_i$ from
\Cref{def:tech-polynomial-aggregate,def:kept-walks,def:tech-filter}.
For every $i\ge0$,
\begin{enumerate}[label=\textbf{(\arabic*)},ref=\arabic*,leftmargin=*]
\item\label{item:noise-mean-raw} \textbf{Filter path walks}\hfill
$\mathbb EX_{i}=F_i\1_u.$
\item\label{item:noise-mean-endpoint} \textbf{Endpoint-weighted samples}\hfill
$\mathbb EX^{\mathrm{keep}}_{i}=\frac1{1-\delta}F_i D_{i+1}\1_u.$
\end{enumerate}
\end{restatable}

The proof is deferred to \Cref{subsec:noise-means}.

\paragraph{Preserving large clusters.}
\paragraphlabel{par:noise-preserving-large-clusters}
The moment bounds in this section are useful for clustering only if
$F_i$ also preserves large clusters. The moment upper bounds
alone would hold for zero samples and the zero filter, which erase
every cluster.

As discussed in \Cref{subsec:tech-walk-length}, preserving a large cluster $C$
requires keeping the total decrease in $\mathbb E[\keep(h)]$ small
for most $u\in C$ before its size scale.
Since $\keep(0)=1$, \Cref{eq:noise-expected-keep-decrease} gives
\begin{equation}\label{eq:noise-total-keep-loss}
\begin{aligned}
 1-\mathbb E[\keep(h)]
 &=\sum_{i=1}^h\bigl(\mathbb E[\keep(i-1)]-\mathbb E[\keep(i)]\bigr)\\
 &\asymp\sum_{i=1}^h\mathbb E[\keep(i-1)]
 \min\!\left\{1,\alpha^{2i}
 \left\|\mathbb E[X_{i}^{\otimes2}]\right\|_{\mathrm F,w}^2\right\}.
\end{aligned}
\end{equation}
The first bound in
\resultpartref{lem:noise-occupation}{item:noise-sample-occupation}
therefore controls the cumulative decrease in the expected keep score
at every vertex.
We also need the analogous sum for $X_i^{\mathrm{keep}}$, since the
recursion expresses $X_i$ through both $X_{v,i-1}$ and
$X^{\mathrm{keep}}_{v,i-1}$ (\Cref{eq:noise-contribution-recursion}).
This is the second bound in part~\textbf{(\ref{item:noise-sample-occupation})}.

As in the birthday-paradox algorithm of
\cite[Section~2, Eq.~(5)]{kapralov2026spectral}, we want $F_i\1_u$
close to the cluster mean $F_iu_C$ for typical $u\in C$.
\resultpartref{lem:noise-local-bounds}{item:noise-local-geometry}
bounds this deviation over all stages using
\resultpartref{lem:noise-occupation}{item:noise-mean-occupation}.
We give the details in \Cref{sec:local}.

\begin{lemma}[Pointwise sums over all stages]
\label{lem:noise-occupation}
There is an absolute constant $C$ such that
\begin{enumerate}[label=\textbf{(\arabic*)},ref=\arabic*,leftmargin=*]
\item\label{item:noise-sample-occupation} \textbf{Sampled second moments}
\[
 \sum_{i\ge0}\alpha^{2i}\left\|\mathbb E[X_{i}^{\otimes2}]\right\|_{\mathrm F,w}^2\le Ca^{-10},\qquad
 \sum_{i\ge0}\alpha^{2i}
       \left\|\mathbb E[(X_i^{\mathrm{keep}})^{\otimes2}]\right\|_{\mathrm F,w}^2\le Ca^{-6}.
\]
\item\label{item:noise-mean-occupation} \textbf{Full weighted means}
\[
 \sum_{i\ge0}\alpha^{2i}\|F_i\1_u\|_{\mathrm F,w}^4\le Ca^{-10},\qquad \sum_{i\ge0}\alpha^{2i}\|F_i D_{i+1}\1_u\|_{\mathrm F,w}^4\le Ca^{-6}.
\]
\end{enumerate}
\end{lemma}

\paragraph{Proof outline.}
\paragraphlabel{par:noise-proof-plan}
\begin{itemize}[leftmargin=*]
\item In \Cref{subsec:sample-moments}, we express $X_i$ through
$X_{v,i-1}$ and $X^{\mathrm{keep}}_{v,i-1}$ using
\Cref{eq:noise-contribution-recursion}. Here $v$ is the endpoint
returned by one of the $q$ calls to $\Child$ used to form $X_i$;
the stage-$(i-1)$ subtree starts from $v$.
The second-moment bounds for these child samples give
$\|\mathbb E[X_i^{\otimes2}]\|_{\mathrm F,w}\le8\alpha\alpha^{-i}$,
as proved in \Cref{lem:noise-signed-second}.
\item Taking expectations in \Cref{eq:noise-contribution-recursion}
gives the unbiasedness identities in \Cref{lem:means}; the proof is in
\Cref{subsec:noise-means}.
\item We next want variance bounds for the filter path collisions.
We obtain them by induction from the leaves to the root of
$\mathcal T(u,h)$: once the path to a leaf has been sampled, its
contribution is fixed and its conditional variance is zero.
To carry out this induction, consider a node $\mu$ at depth $h-i$,
with endpoint $z$ and $i$ generations remaining.
The sample $X_{z,i}$ (or its kept version) describes the walks below
$\mu$, but does not record the filter path and weight accumulated
before reaching it. We therefore introduce $\Pi_i$, which includes
this earlier path and weight in the subtree's contribution
(\Cref{def:noise-weighted-subtree}).
We condition on the path to $\mu$, leaving only its endpoint keep call,
when present, and the sampling below it random.
The induction bounds the child contributions $\Pi_{i-1}$; averaging
over the next generation of choices and combining the $q$ children
then gives the bound for $\Pi_i$.
We introduce the weighted subtrees in \Cref{subsec:noise-tree-induction}
and complete the joint induction for \Cref{lem:noise-moment-bounds,lem:noise-recursive-fourth}
in \Cref{subsec:noise-complete-induction}. The intermediate induction steps
are stated in \Cref{subsec:noise-fourth-ancestry,subsec:noise-induction-steps},
with their proofs in \Cref{app:noise-one-summand-fourth,subsec:noise-fourth-averaging,subsec:noise-keep-step}.
At the root, $\Pi_h=X_h$, so the subtree bounds apply to the full sample.

\item \Cref{subsec:noise-sums-averages} proves \Cref{lem:noise-occupation},
which is needed to show that the filter preserves large clusters in
\Cref{sec:local}.
\end{itemize}
\FloatBarrier

\subsection{Relating \texorpdfstring{$X_{i}$ to $X_{v,i-1}$ and $X^{\mathrm{keep}}_{v,i-1}$}{X(i) to X(v,i-1) and Xkeep(v,i-1)}}
\label{subsec:sample-moments}

\subsubsection{The recursion and the prefix weights (\texorpdfstring{\Cref{lem:noise-signed-second}}{Lemma~\ref*{lem:noise-signed-second}})}
\label{subsubsec:noise-contribution-weights}

For $i\ge1$, index the $q$ calls to $\Child$ used to form $X_i$
by $\ell=1,\ldots,q$. In call $\ell$, write $b_\ell$, $\eta_\ell$,
and $s_\ell$ for the sampled choices, and
$(v_{\ell,m},\kappa_{\ell,m})$ for the endpoint and keep score returned
by its $m$th call to $\WalkBlock$, starting from $v_{\ell,0}=u$.
These choices, endpoints, and scores are all random variables.
The superscript $(\ell)$ denotes a fresh recursive sample from the
indicated endpoint; discounted calls contribute zero.
The three branches of \Cref{alg:noise-children}, with the division by $q$
in line~\ref{line:noise-children-normalize}, give
\begin{equation}\label{eq:noise-contribution-recursion}
\begin{aligned}
 X_{i}\overset{\mathrm d}={}&
 \frac{1}{q(1-a)}
 \sum_{\ell:\,b_\ell=\texttt{L}}
       \bigl(X^{\mathrm{keep},(\ell)}_{v_{\ell,1},i-1}\oplus0\bigr)+\frac{2}{qa}
 \sum_{\ell:\,b_\ell=\texttt{H},\,\eta_\ell=1}
       \bigl(0\oplus X^{(\ell)}_{i-1}\bigr)\\
 &-\frac{2}{qa}
 \sum_{\ell:\,b_\ell=\texttt{H},\,\eta_\ell=-1}
       \left(\prod_{m=1}^{2s_\ell-1}\kappa_{\ell,m}\right)
       \bigl(0\oplus X^{\mathrm{keep},(\ell)}_{v_{\ell,2s_\ell},i-1}\bigr).
\end{aligned}
\end{equation}
Here $X_i\in\mathbb R^{\{\texttt L,\texttt H\}^i\times V}$ has
$2^i$ rows, indexed by filter paths, and one column per vertex.
We order the rows with paths beginning with $\texttt L$ first and
those beginning with $\texttt H$ second.
Consider the low-pass samples in $X_i$, for which $b_\ell=\texttt L$.
Each such call takes $t$ walk steps to $v_{\ell,1}$ and obtains
$\kappa_{\ell,1}$ from $\keep(v_{\ell,1},i-1)$.
Multiplying the fresh recursive sample $X^{(\ell)}_{v_{\ell,1},i-1}$
by this score gives $X^{\mathrm{keep},(\ell)}_{v_{\ell,1},i-1}$.
Its contribution is
$(X^{\mathrm{keep},(\ell)}_{v_{\ell,1},i-1}\oplus0)/(q(1-a))$:
$1/[q(1-a)]$ is the weight assigned to every low-pass choice by
\Cref{alg:noise-children}, lines~\ref{line:noise-children-normalize}
and~\ref{line:noise-children-ordinary}, and $\oplus0$ puts the entries
in the $\texttt L$ half of $X_i$.

For the high-pass identity choice, $b_\ell=\texttt H$ and $\eta_\ell=1$.
The call takes no walk steps and makes no keep call, so the fresh
recursive sample is $X^{(\ell)}_{i-1}$, starting at $u$.
Its weight is $2/(qa)$ by \Cref{alg:noise-children},
lines~\ref{line:noise-children-normalize} and~\ref{line:noise-children-choose-sign}.
Thus it contributes $(2/(qa))(0\oplus X^{(\ell)}_{i-1})$,
where $0\oplus$ puts the entries in the $\texttt H$ half of $X_i$.

For the negative high-pass choice, $b_\ell=\texttt H$ and $\eta_\ell=-1$,
the assigned weight is $-2/(qa)$.
The call takes $2s_\ell$ walks of $t$ steps, multiplying its weight
by $\kappa_{\ell,m}=\keep(v_{\ell,m},i-1)$ at each endpoint
(\Cref{alg:noise-children}, line~\ref{line:noise-children-keep-product}).
The last score $\kappa_{\ell,2s_\ell}$ multiplies the fresh recursive
sample from $v_{\ell,2s_\ell}$ to give
$X^{\mathrm{keep},(\ell)}_{v_{\ell,2s_\ell},i-1}$.
The earlier scores remain in the factor
$\prod_{m=1}^{2s_\ell-1}\kappa_{\ell,m}$ outside this sample in the
third summand. As in the identity case, $0\oplus$ puts the entries
in the $\texttt H$ half of $X_i$.

\paragraph{Second moments of the three terms.}
For a stage-$(i-1)$ random matrix $X$, such as $X_{z,i-1}$ or
$X^{\mathrm{keep}}_{z,i-1}$, \Cref{def:noise-weighted-collisions} gives
\begin{equation}\label{eq:noise-second-moment-coordinates}
 \left\|\mathbb E[X^{\otimes2}]\right\|_{\mathrm F,w}^2
 =\sum_{\boldsymbol\sigma,\boldsymbol{\sigma}'}\sum_{v,y\in V}
   \omega(\boldsymbol\sigma)\omega(\boldsymbol{\sigma}')
   \bigl(\mathbb E[X(\boldsymbol\sigma,v)X(\boldsymbol{\sigma}',y)]\bigr)^2,
\end{equation}
where both filter paths have length $i-1$.
We first bound each contribution before division by $q$.
In \Cref{eq:noise-contribution-recursion}, each carries an additional
factor $1/q$, and $X_i$ averages the $q$ independent contributions.
For the low-pass choice, this contribution is $(X\oplus0)/(1-a)$,
with $X=X^{\mathrm{keep}}_{z,i-1}$ at its sampled endpoint $z$.
The coefficient is squared in the second-moment tensor:
\[
 \mathbb E\!\left[\left(\frac{X\oplus0}{1-a}\right)^{\otimes2}\right]
 =\frac{1}{(1-a)^2}\mathbb E[(X\oplus0)^{\otimes2}].
\]
Also, placing $X$ in $X\oplus0$ prepends $\texttt L$ to each filter path
$\boldsymbol\sigma$, changing its weight from $\omega(\boldsymbol\sigma)$
to $\omega(\texttt L\boldsymbol\sigma)$.
Applying this change to both weight factors in
\Cref{eq:noise-second-moment-coordinates} and taking square roots
bounds the ratio of the second-moment norms by the largest weight ratio.
Using $\omega(\boldsymbol\sigma)=a^{40\theta(\boldsymbol\sigma)}$
from \Cref{def:tech-allowance}, for $X$ not almost surely zero we get
\begin{equation}\label{eq:noise-lowpass-second-moment-ratio}
 \frac{\left\|\mathbb E\!\left[\left(\frac{X\oplus0}{1-a}\right)^{\otimes2}\right]\right\|_{\mathrm F,w}}
      {\left\|\mathbb E[X^{\otimes2}]\right\|_{\mathrm F,w}}
 \le\max_{\boldsymbol\sigma}
       \frac{\omega(\texttt L\boldsymbol\sigma)}{(1-a)^2\omega(\boldsymbol\sigma)}
 \le\frac{a^{-40a}}{(1-a)^2}
 =1+O(a\log(1/a)).
\end{equation}
Similarly, either high-pass choice has coefficient $\pm2/a$
and prepends $\texttt H$ to the filter paths. Hence
\begin{equation}\label{eq:noise-prefix-weights}
 \frac{\left\|\mathbb E\!\left[\left(\pm\frac2a(0\oplus X)\right)^{\otimes2}\right]\right\|_{\mathrm F,w}}
      {\left\|\mathbb E[X^{\otimes2}]\right\|_{\mathrm F,w}}
 \le\max_{\boldsymbol\sigma}
       \frac{4\omega(\texttt H\boldsymbol\sigma)}{a^2\omega(\boldsymbol\sigma)}
 =4a^{38-40a}\le\frac1{2\alpha}.
\end{equation}
The last inequality uses $a\le10^{-4}$ and $\alpha\le5a^{-2}$
from \Cref{tab:noise-parameters}.
For the identity term, $X=X_{u,i-1}$; for the negative term,
$X=X^{\mathrm{keep}}_{z,i-1}$ at the final endpoint.

\subsubsection{The second-moment induction step}
\label{subsec:noise-signed-second}

\begin{lemma}[The second moment of $X_{i}$]
\label{lem:noise-signed-second}
Fix $i\ge1$. Suppose that, at every vertex $z$,
\[
 \|\mathbb E[X_{z,i-1}^{\otimes2}]\|_{\mathrm F,w}
 \le8\alpha\alpha^{-(i-1)},\qquad
 \|\mathbb E[\bigl(X^{\mathrm{keep}}_{z,i-1}\bigr)^{\otimes2}]\|_{\mathrm F,w}
 \le\alpha^{-(i-1)}.
\]
Then
\[
 \|\mathbb E[X_{i}^{\otimes2}]\|_{\mathrm F,w}
 \le8\alpha\alpha^{-i}.
\]
\end{lemma}

\begin{proof}
The three sums in \Cref{eq:noise-contribution-recursion} collect the
low-pass, high-pass identity, and negative high-pass contributions,
respectively. For $\ell=1,\ldots,q$, let $Z_\ell$ be the contribution of
the $\ell$th call to $\Child$ and its recursive subtree, before division
by $q$. Explicitly,
\begin{equation}\label{eq:noise-child-contribution}
 Z_\ell=
 \begin{cases}
 \dfrac{X^{\mathrm{keep},(\ell)}_{v_{\ell,1},i-1}\oplus0}{1-a},
     &b_\ell=\texttt L,\\[3pt]
 \dfrac2a(0\oplus X^{(\ell)}_{i-1}),
     &b_\ell=\texttt H,\ \eta_\ell=1,\\[3pt]
 -\dfrac2a\left(\displaystyle\prod_{m=1}^{2s_\ell-1}\kappa_{\ell,m}\right)
     (0\oplus X^{\mathrm{keep},(\ell)}_{v_{\ell,2s_\ell},i-1}),
     &b_\ell=\texttt H,\ \eta_\ell=-1.
 \end{cases}
\end{equation}
If the $\ell$th call to $\Child$ is discounted, set $Z_\ell=0$.
Since $X_i\overset{\mathrm d}=q^{-1}\sum_{\ell=1}^q Z_\ell$ and the
$Z_\ell$ are independent copies, $\mathbb E[Z_1]=\mathbb E[X_i]$ and
\begin{equation}\label{eq:noise-sample-second-expansion}
 \mathbb E[X_{i}^{\otimes2}]
 =\frac1q\mathbb E[Z_1^{\otimes2}]
  +\left(1-\frac1q\right)(\mathbb E[Z_1])^{\otimes2}.
\end{equation}
We first show that $\|\mathbb E[X_{i}^{\otimes2}]\|_{\mathrm F,w}
 \le\|\mathbb E[Z_1^{\otimes2}]\|_{\mathrm F,w},$
so it suffices to bound one child's contribution.
Indeed, viewing the second-moment tensors as matrices indexed by
$(\boldsymbol\sigma,z)$, \Cref{eq:noise-sample-second-expansion} gives
\[
 \mathbb E[Z_1^{\otimes2}]-\mathbb E[X_i^{\otimes2}]
 =\left(1-\frac1q\right)
   \mathbb E[(Z_1-\mathbb E[Z_1])^{\otimes2}]\succeq0.
\]
The weighted Frobenius norm is monotone in this positive semidefinite
order: rescaling coordinate $(\boldsymbol\sigma,z)$ by
$\sqrt{\omega(\boldsymbol\sigma)}$ reduces this to the ordinary
Frobenius norm, for which $0\preceq A\preceq B$ implies
$\|B\|_{\mathrm F}^2-\|A\|_{\mathrm F}^2
=\operatorname{tr}((B-A)(B+A))\ge0$.

We now consider the three choices in \Cref{eq:noise-child-contribution}.

\emph{Low-pass term ($b_1=\texttt L$).}
The choice has probability $1-a$, and the walk is not discounted and reaches
$z$ with probability $(1-\delta)(M^t)_{zu}$.
The low-pass case of \Cref{eq:noise-child-contribution} therefore gives
\[
 \mathbb E[\mathbbm{1}_{\{b_1=\texttt L\}}Z_1^{\otimes2}]
 =(1-a)(1-\delta)\sum_{z\in V}(M^t)_{zu}
 \mathbb E\!\left[\left(
 \frac{X^{\mathrm{keep}}_{z,i-1}\oplus0}{1-a}
 \right)^{\otimes2}\right].
\]
Using \Cref{eq:noise-lowpass-second-moment-ratio} and
$a^{-40a}/(1-a)^2\le4$, the triangle inequality and the
induction hypothesis give
\begin{equation}\label{eq:noise-child-low-second}
\begin{aligned}
 \left\|\mathbb E[\mathbbm{1}_{\{b_1=\texttt L\}}Z_1^{\otimes2}]\right\|_{\mathrm F,w}
 &\le4(1-a)(1-\delta)\sum_{z\in V}(M^t)_{zu}
 \left\|\mathbb E[(X^{\mathrm{keep}}_{z,i-1})^{\otimes2}]\right\|_{\mathrm F,w}\\
 &\le4(1-a)(1-\delta)\alpha^{-(i-1)}
 \le4(1-a)\alpha^{-(i-1)},
\end{aligned}
\end{equation}
where $\sum_z(M^t)_{zu}=1$.

\emph{High-pass identity term ($b_1=\texttt H$, $\eta_1=1$).}
This choice has probability $a/2$, so the identity case of
\Cref{eq:noise-child-contribution} gives
\[
 \mathbb E[\mathbbm{1}_{\{b_1=\texttt H,\eta_1=1\}}Z_1^{\otimes2}]
 =\frac a2\mathbb E\!\left[
 \left(\frac2a(0\oplus X_{i-1})\right)^{\otimes2}\right].
\]
The high-pass bound in \Cref{eq:noise-prefix-weights} and the
induction hypothesis give
\begin{equation}\label{eq:noise-child-identity-second}
 \left\|\mathbb E[\mathbbm{1}_{\{b_1=\texttt H,\eta_1=1\}}Z_1^{\otimes2}]\right\|_{\mathrm F,w}
 \le\frac a{4\alpha}\left\|\mathbb E[X_{i-1}^{\otimes2}]\right\|_{\mathrm F,w}
 \le\frac a{4\alpha}\,8\alpha\alpha^{-(i-1)}
 =2a\alpha^{-(i-1)}.
\end{equation}

\emph{Negative high-pass term ($b_1=\texttt H$, $\eta_1=-1$).}
Put $z_0=u$. This branch with $s_1=s$ has probability $ad_s/2$;
the probability that none of the $2s$ walks is discounted and their
endpoints are $z_1,\ldots,z_{2s}$ is
$(1-\delta)^{2s}\prod_{m=1}^{2s}(M^t)_{z_mz_{m-1}}$.
The last case of \Cref{eq:noise-child-contribution}, together with
independence of the keep calls and the subtree, gives
\[
\begin{aligned}
 &\mathbb E[\mathbbm{1}_{\{b_1=\texttt H,\eta_1=-1\}}Z_1^{\otimes2}]=\frac a2\sum_{s\ge1}d_s(1-\delta)^{2s}
 \sum_{z_1,\ldots,z_{2s}\in V}
 \left(\prod_{m=1}^{2s}(M^t)_{z_mz_{m-1}}\right)
 \left(\prod_{m=1}^{2s-1}\mathbb E[\keep(z_m,i-1)^2]\right)\\
 &\qquad\qquad\cdot\mathbb E\!\left[
 \left(\frac2a(0\oplus X^{\mathrm{keep}}_{z_{2s},i-1})\right)^{\otimes2}\right].
\end{aligned}
\]
The minus sign disappears upon squaring. By
\Cref{eq:noise-prefix-weights} and the induction hypothesis,
\[
 \left\|\mathbb E\!\left[
 \left(\frac2a(0\oplus X^{\mathrm{keep}}_{z,i-1})\right)^{\otimes2}
 \right]\right\|_{\mathrm F,w}
 \le\frac1{2\alpha}
 \left\|\mathbb E[(X^{\mathrm{keep}}_{z,i-1})^{\otimes2}]\right\|_{\mathrm F,w}
 \le\frac{\alpha^{-(i-1)}}{2\alpha}.
\]
Now use $\mathbb E[\keep(z_m,i-1)^2]\le1$,
$\sum_{z_1,\ldots,z_{2s}}\prod_{m=1}^{2s}(M^t)_{z_mz_{m-1}}=1$,
and $\sum_{s\ge1}d_s=1$. The triangle inequality yields
\begin{equation}\label{eq:noise-child-negative-second}
 \left\|\mathbb E[\mathbbm{1}_{\{b_1=\texttt H,\eta_1=-1\}}Z_1^{\otimes2}]\right\|_{\mathrm F,w}
 \le\frac a2\sum_{s\ge1}d_s(1-\delta)^{2s}
       \frac{\alpha^{-(i-1)}}{2\alpha}
 \le\frac a{4\alpha}\alpha^{-(i-1)}.
\end{equation}
Adding the bounds in
\Cref{eq:noise-child-low-second,eq:noise-child-identity-second,eq:noise-child-negative-second}
by the triangle inequality gives
\[
\begin{aligned}
 \|\mathbb E[X_{i}^{\otimes2}]\|_{\mathrm F,w}
 \le\left\|\mathbb E[\mathbbm{1}_{\{b_1=\texttt L\}}Z_1^{\otimes2}]\right\|_{\mathrm F,w}
     +\left\|\mathbb E[\mathbbm{1}_{\{b_1=\texttt H,\eta_1=1\}}Z_1^{\otimes2}]\right\|_{\mathrm F,w}+\left\|\mathbb E[\mathbbm{1}_{\{b_1=\texttt H,\eta_1=-1\}}Z_1^{\otimes2}]\right\|_{\mathrm F,w}\\
 \le\left(4(1-a)+2a+\frac{a}{4\alpha}\right)\alpha^{-(i-1)}
 \le8\alpha\alpha^{-i},
\end{aligned}
\]
since $\alpha\ge1$. 
\end{proof}

\subsection{Weighted subtrees \texorpdfstring{$\Pi_i$}{Pi}}
\label{subsec:noise-tree-induction}

Fix an arbitrary total depth $h$ throughout this subsection.
Following the proof plan in \cref{par:noise-proof-plan}, we prove
the moment bounds for $\mathcal T(u,h)$ from the leaves to the root.
We start with $X_{z,0}=\1_z$, then use the bounds for each node's
$q$ children to bound their average. 

\subsubsection{Fourth moment bounds for weighted subtrees (\texorpdfstring{\Cref{lem:noise-recursive-fourth}}{Lemma~\ref*{lem:noise-recursive-fourth}})}
\label{subsubsec:noise-prefix-history}
\label{par:noise-actual-prefixes}

Number the $q$ calls to $\Child$ at each node by $1,\ldots,q$.
To follow one branch of $\mathcal T(u,h)$, fix
$\boldsymbol\ell=(\ell_1,\ldots,\ell_h)\in\{1,\ldots,q\}^h$
before sampling. Starting at the root, follow call $\ell_1$, then
call $\ell_2$ from the child it produces, and so on.
Only the call indices are fixed; their filter symbols, endpoints,
and weights remain random.
For $0\le i\le h$, following the first $h-i$ indices reaches a node
at depth $h-i$, with $i$ generations remaining, unless the path
has been discounted.
Let $z_i$, $\boldsymbol\sigma_i$, and $\beta_i$ be the random endpoint,
filter path, and accumulated weight on this path. The weight includes the
sampling coefficients, factors $1/q$, and earlier outputs of $\keep$,
but excludes the final endpoint output of $\keep(z_i,i)$.
\begin{definition}[Weighted subtree]
\label{def:noise-weighted-subtree}
The \emph{weighted subtree} $\Pi_i$ selected by
$(\ell_1,\ldots,\ell_{h-i})$ is the random matrix of the remaining
walks, with $\boldsymbol\sigma_i$ added to their filter paths and their
weights multiplied by $\beta_i$. For $i<h$, let
$\chi_i\in\{\texttt L,+,-\}$ denote the last term sampled:
$+$ is $(\texttt H,\eta=1)$ and $-$ is $(\texttt H,\eta=-1)$.
Equivalently, for $i<h$, $\boldsymbol{\sigma}'\in\{\texttt L,\texttt H\}^i$, and $v\in V$, we have
\begin{equation}\label{eq:noise-history-map}
 \Pi_i(\boldsymbol\sigma_i\boldsymbol{\sigma}',v)
 =\beta_i\left(
   \1_{\{\chi_i=+\}}X_{z_i,i}(\boldsymbol{\sigma}',v)
   +\1_{\{\chi_i\in\{\texttt L,-\}\}}
       X^{\mathrm{keep}}_{z_i,i}(\boldsymbol{\sigma}',v)\right).
\end{equation}
At the root, $\Pi_h=X_h$ and $z_h=u$.

Let $\mathcal F_i$ record all sampling along the branch of $\mathcal T(u,h)$
selected by $(\ell_1,\ldots,\ell_{h-i})$, excluding the final endpoint
keep call. It fixes $z_i$, $\boldsymbol\sigma_i$, and $\beta_i$,
leaving $\Pi_i$ random, and
$\mathcal F_h\subseteq\cdots\subseteq\mathcal F_0$.

For $i<h$, $\chi_i$ is the last $\Child$ choice recorded in
$\mathcal F_i$: the choice that reaches the node at depth $h-i$.
A weighted subtree with a \emph{fixed last choice} has this value of
$\chi_i$ specified. Earlier term choices along the same branch may also
be specified and remain fixed when passing to a child. All other
sampling, including the remaining subtree and its endpoint keep call,
follows the original rules.
We distinguish this last choice in the induction because the identity
term leaves $X_{z_i,i}$, whereas the low-pass and negative terms leave
$X^{\mathrm{keep}}_{z_i,i}$, whose moment bound is smaller.
\end{definition}

For the induction in \cref{par:noise-proof-plan}, we condition throughout
on $\mathcal F_{i_0}$ and work upward from the leaves, bounding each
$\Pi_i$ through its $q$ children $\Pi_{i-1}$.
All sampling below depth $h-i_0$ is averaged.

\begin{figure}[!htb]
\centering
\begin{tikzpicture}[x=1cm,y=1cm,
  font=\fontsize{10}{12}\selectfont,
  walk/.style={line width=.8pt,-{Stealth[length=1.65mm,width=1.1mm]},shorten >=1.2pt},
  child/.style={line width=.55pt,-{Stealth[length=1.5mm,width=1mm]},shorten >=2pt},
  labelbg/.style={fill=white,inner sep=1.8pt}]
  \path[use as bounding box] (0,-.05) rectangle (12.4,4.30);
  \path[fill=black!4,draw=black!15,line width=.45pt]
    (2.87,2.24) .. controls (2.22,2.02) and (.59,1.20) .. (.49,.30)
    .. controls (1.65,-.03) and (4.25,-.02) .. (5.37,.24)
    .. controls (5.20,1.02) and (3.70,2.05) .. (2.87,2.24);
  \coordinate (root) at (5.55,3.78);
  \coordinate (nu) at (2.87,2.17);
  \coordinate (other) at (9.30,2.12);
  \coordinate (lzero) at (.76,.37);
  \coordinate (lone) at (5.06,.31);
  \coordinate (rzero) at (7.56,.35);
  \coordinate (rone) at (11.65,.44);
  \draw[child,black!25] (root) .. controls (4.13,3.84) and (3.30,3.01) .. (nu);
  \draw[child,black!25] (root) .. controls (7.47,3.88) and (8.72,3.03) .. (other);
  \draw[child,black!25] (nu) .. controls (1.65,2.00) and (.96,1.02) .. (lzero);
  \draw[child,black!25] (nu) .. controls (4.41,1.91) and (4.87,1.14) .. (lone);
  \draw[child,black!25] (other) .. controls (9.38,1.13) and (8.36,.60) .. (rzero);
  \draw[child,black!25] (other) .. controls (10.12,1.22) and (10.84,.56) .. (rone);
  \foreach \a/\b in {{5.55,3.78}/{4.82,3.49},
    {4.82,3.49}/{4.40,2.91},{4.40,2.91}/{3.43,2.79},
    {3.43,2.79}/{2.87,2.17}} {
    \draw[walk,black,line width=1.25pt] (\a)--(\b);
  }
  \foreach \p in {(4.82,3.49),(4.40,2.91),(3.43,2.79)}
    \fill[black] \p circle (1.3pt);
  \foreach \a/\b in {{5.55,3.78}/{6.49,3.98},
    {6.49,3.98}/{7.01,3.23},{7.01,3.23}/{7.72,3.40},
    {7.72,3.40}/{8.31,2.84},{8.31,2.84}/{8.87,2.72},
    {8.87,2.72}/{8.69,2.33},{8.69,2.33}/{9.30,2.12},
    {9.30,2.12}/{8.51,1.77},{8.51,1.77}/{8.83,1.18},
    {8.83,1.18}/{7.83,.93},{7.83,.93}/{7.56,.35},
    {9.30,2.12}/{10.21,2.25},{10.21,2.25}/{10.68,1.50},
    {10.68,1.50}/{11.85,1.12},{11.85,1.12}/{11.65,.44}} {
    \draw[walk,black,dashed] (\a)--(\b);
  }
  \foreach \p in {(6.49,3.98),(7.01,3.23),(7.72,3.40),(8.31,2.84),
    (8.87,2.72),(8.69,2.33),(8.51,1.77),(8.83,1.18),(7.83,.93),
    (10.21,2.25),(10.68,1.50),(11.85,1.12)}
    \fill[black] \p circle (1.15pt);
  \foreach \a/\b in {{2.87,2.17}/{1.94,1.86},
    {1.94,1.86}/{1.48,1.18},{1.48,1.18}/{.64,1.04},
    {.64,1.04}/{.76,.37},{2.87,2.17}/{3.37,1.66},
    {3.37,1.66}/{4.29,1.78},{4.29,1.78}/{4.79,1.30},
    {4.79,1.30}/{4.26,.99},{4.26,.99}/{4.80,.69},
    {4.80,.69}/{5.06,.31}} {
    \draw[walk,black] (\a)--(\b);
  }
  \foreach \p in {(1.94,1.86),(1.48,1.18),(.64,1.04),
    (3.37,1.66),(4.29,1.78),(4.79,1.30),(4.26,.99),(4.80,.69)}
    \fill[black] \p circle (1.15pt);
  \foreach \p in {root,other,lzero,lone,rzero,rone}
    \fill[black] (\p) circle (2pt);
  \fill[black] (nu) circle (2.4pt);
  \node[above=3pt,text=black] at (root) {$u$};
  \node[labelbg,text=black,align=center] at (3.02,3.35)
    {$\mathcal F_i$\\[-1pt]$(\boldsymbol\sigma_i,\beta_i)$};
  \node[anchor=east,labelbg,text=black] at (2.64,2.35) {$z_i$};
  \node[text=black,font=\fontsize{12}{14}\selectfont] at (2.88,.88) {$\Pi_i$};
\end{tikzpicture}
\caption{Solid black edges show the selected branch from $u$ to $z_i$
and its weighted subtree $\Pi_i$; dashed black edges show the other walks.
The history $\mathcal F_i$ fixes the branch, its filter path
$\boldsymbol\sigma_i$, and weight $\beta_i$.
Conditional on $\mathcal F_i$, the subtree remains random, including
its endpoint keep call when $\chi_i\in\{\texttt L,-\}$.}
\label{fig:noise-sampled-prefix}
\end{figure}
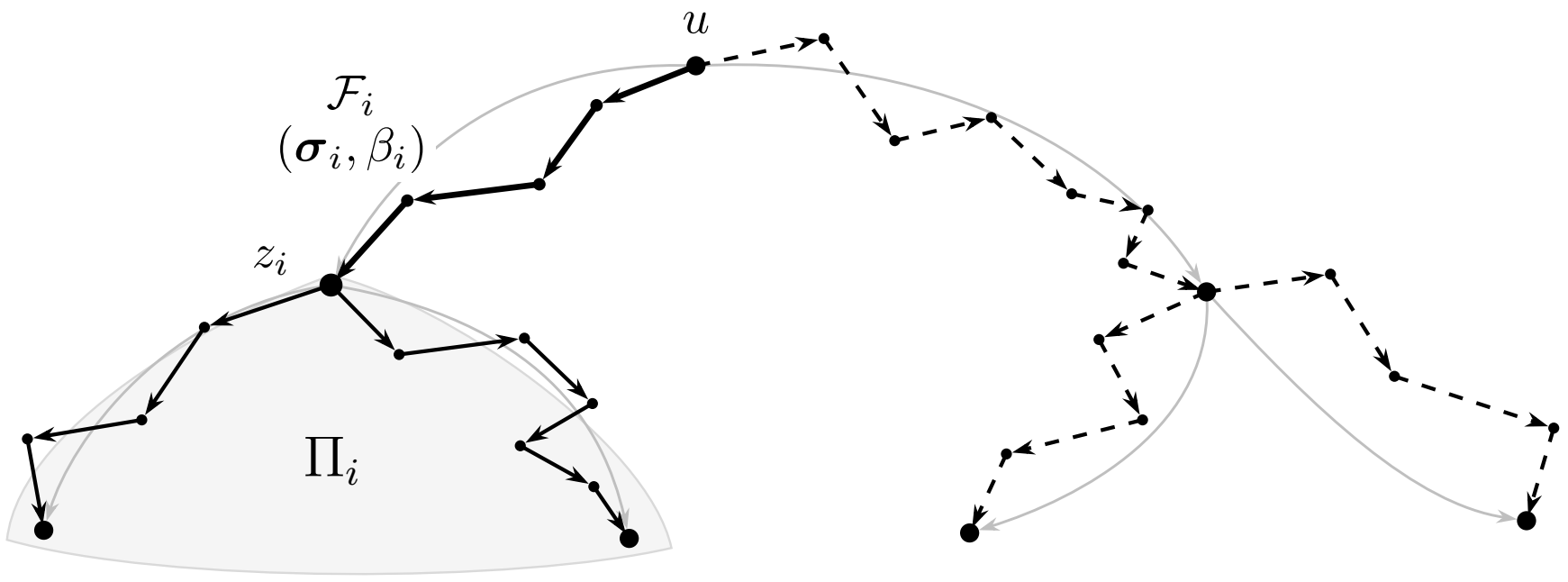

At depth $h-i$, write $\Pi_i^{(\boldsymbol r)}$ for the weighted
subtree selected by $\boldsymbol r\in\{1,\ldots,q\}^{h-i}$. This way,
\begin{equation}\label{eq:noise-prefix-decomposition}
 X_h=\sum_{\boldsymbol r\in\{1,\ldots,q\}^{h-i}}\Pi_i^{(\boldsymbol r)}.
\end{equation}
 The factors $1/q$ in the path
weights already perform the averaging.

\paragraph{Weights along the sampled path.}
\Cref{eq:noise-history-map} relates the moments of $\Pi_i$ to those of
its remaining sample $X_{z_i,i}$ or $X^{\mathrm{keep}}_{z_i,i}$.
Condition on $\mathcal F_i$ and write $X$ for this sample.
Its rows have filter paths $\boldsymbol\sigma$, whereas the corresponding
rows of $\Pi_i$ have the longer paths $\boldsymbol\sigma_i\boldsymbol\sigma$.
Just as in \Cref{eq:noise-lowpass-second-moment-ratio}, the largest
weight ratio controls the change in the moment norm: for $p=2,4$,
\begin{equation}\label{eq:noise-subtree-moment-comparison}
 \left\|\mathbb E[\Pi_i^{\otimes p}\mid\mathcal F_i]\right\|_{\mathrm F,w}^{2/p}
 \le
 \left(\max_{\boldsymbol\sigma\in\{\texttt L,\texttt H\}^i}
   \frac{\beta_i^2\omega(\boldsymbol\sigma_i\boldsymbol\sigma)}
        {\omega(\boldsymbol\sigma)}\right)
 \left\|\mathbb E[X^{\otimes p}\mid\mathcal F_i]\right\|_{\mathrm F,w}^{2/p}.
\end{equation}
For a single low-pass or high-pass choice,
\Cref{eq:noise-lowpass-second-moment-ratio,eq:noise-prefix-weights}
give the following factors, now including the normalization $1/q$:
\begin{equation}\label{eq:noise-path-step-weights}
\begin{aligned}
 \text{Low-pass:}\quad
 \max_{\boldsymbol\sigma}
   \frac{\omega(\texttt L\boldsymbol\sigma)}
        {q^2(1-a)^2\omega(\boldsymbol\sigma)}
 &\le\frac4{q^2},\quad
 \text{High-pass:}\quad
 \max_{\boldsymbol\sigma}
   \frac{4\omega(\texttt H\boldsymbol\sigma)}
        {q^2a^2\omega(\boldsymbol\sigma)}
 &\le\frac1{2\alpha q^2}.
\end{aligned}
\end{equation}
The keep scores lie in $[0,1]$ and can only reduce these factors.
Multiplying the bounds along the sampled path gives a bound on the
maximum in \Cref{eq:noise-subtree-moment-comparison}.
We call this product $\rho$: it records how the sampling before a subtree
affects its moment bounds, so the induction can carry this information
alongside the remaining depth $i$.
For a filter path $\boldsymbol\sigma$ with
$|\boldsymbol\sigma|_{\texttt L}$ low-pass letters and
$|\boldsymbol\sigma|_{\texttt H}$ high-pass letters, set
\begin{equation}\label{eq:noise-word-weight-bound}
 \rho(\boldsymbol\sigma)
 =\left(\frac4{q^2}\right)^{|\boldsymbol\sigma|_{\texttt L}}
  \left(\frac1{2\alpha q^2}\right)^{|\boldsymbol\sigma|_{\texttt H}}.
\end{equation}

We record this property of $\rho$ in \Cref{clm:noise-path-weights}.

\begin{claim}[Weight bounds for every sampled path]
\label{clm:noise-path-weights}
For every $0\le i\le h$, every sampled path reaching depth $h-i$,
and every $\boldsymbol{\sigma}'\in\{\texttt L,\texttt H\}^i$,
\begin{equation}\label{eq:noise-verified-path-weight}
 \beta_i^2\omega(\boldsymbol\sigma_i\boldsymbol{\sigma}')
 \le\rho(\boldsymbol\sigma_i)\omega(\boldsymbol{\sigma}').
\end{equation}
\end{claim}

\begin{proof}
As explained above, multiply the bounds in \Cref{eq:noise-path-step-weights}
along the sampled path, using that all keep scores lie in $[0,1]$.
Discounted paths contribute zero.
\end{proof}

Write $\mathcal F=\mathcal F_{i_0}$ for the fixed history.
It determines $\boldsymbol\sigma_{i_0}$, the filter path to depth $h-i_0$.
For $i<i_0$, the longer path $\boldsymbol\sigma_i$ contains $i_0-i$
further letters that have not yet been sampled. We need one bound on
the accumulated weight for all these extensions, so we set
\begin{equation}\label{eq:noise-rho-definition}
 \rho_i(\mathcal F):=
 \max_{\substack{\boldsymbol\sigma\in\{\texttt L,\texttt H\}^{h-i}\\
   \Pr[\boldsymbol\sigma_i=\boldsymbol\sigma\mid\mathcal F]>0}}
       \rho(\boldsymbol\sigma).
\end{equation}
Here the probability follows the sampling law of the weighted subtree,
with all specified term choices kept fixed
(\Cref{def:noise-weighted-subtree}).
Recall that $z_i$ is the graph vertex reached at depth $h-i$, where
$\Pi_i$ begins. Given $z_i$, the remaining tree and any final endpoint
keep call use fresh randomness.
By \Cref{clm:noise-path-weights},
\begin{equation}\label{eq:noise-history-normalization}
 \beta_i^2\omega(\boldsymbol\sigma_i\boldsymbol{\sigma}')
 \le\rho_i(\mathcal F)\omega(\boldsymbol{\sigma}')
 \qquad(\boldsymbol{\sigma}'\in\{\texttt L,\texttt H\}^i).
\end{equation}
In particular, $\rho_h(\mathcal F)=1$.

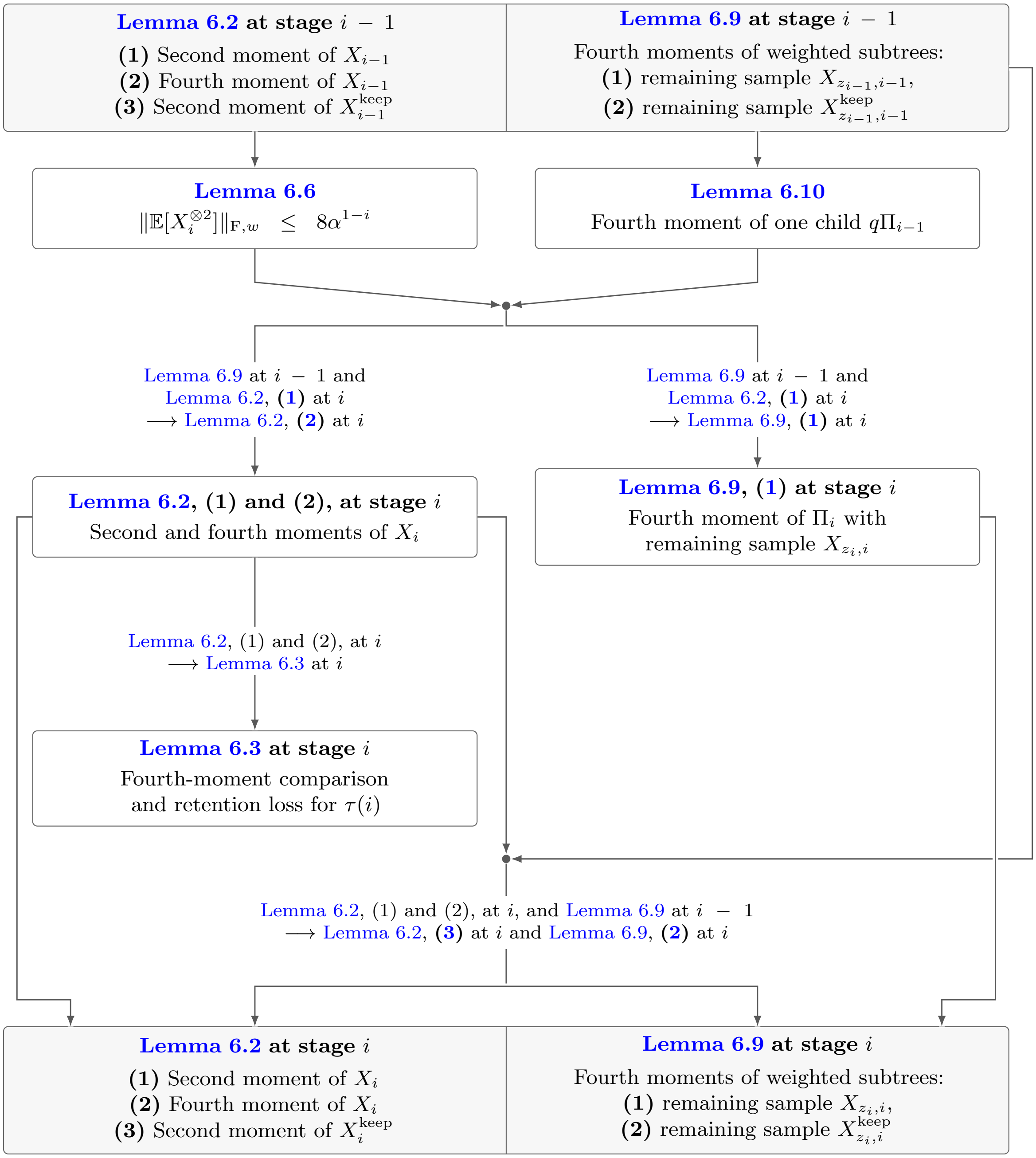
\begin{figure}[!htb]
\centering
\begin{tikzpicture}[
  x=1cm,y=1cm,
  result/.style={draw=black!60,rounded corners=2pt,fill=white,
    align=center,inner sep=4pt,font=\footnotesize,
    text width=6.35cm,minimum height=1.2cm},
  band/.style={align=center,inner sep=3pt,font=\footnotesize,
    text width=6.8cm},
  implication/.style={fill=white,align=center,inner sep=2.5pt,
    font=\fontsize{8}{9.5}\selectfont,text width=6.25cm},
  dependency/.style={-{Latex[length=1.6mm]},draw=black!65,line width=.55pt,
    preaction={draw=white,line width=2.4pt,-}},
  junction/.style={circle,fill=black!65,inner sep=1.25pt}
]
\path[draw=black!60,rounded corners=2pt,fill=black!3]
  (0,0) rectangle (15,-1.9);
\draw[black!60] (7.5,0)--(7.5,-1.9);
\node[band] at (3.75,-.95) {
  \textbf{\Cref{lem:noise-moment-bounds} at stage $i-1$}\\[3pt]
  \textbf{(1)} Second moment of $X_{i-1}$\\
  \textbf{(2)} Fourth moment of $X_{i-1}$\\
  \textbf{(3)} Second moment of $X^{\mathrm{keep}}_{i-1}$
};
\node[band] at (11.25,-.95) {
  \textbf{\Cref{lem:noise-recursive-fourth} at stage $i-1$}\\[3pt]
  Fourth moments of weighted subtrees:\\
  \textbf{(1)} remaining sample $X_{z_{i-1},i-1}$,\\
  \textbf{(2)} remaining sample $X^{\mathrm{keep}}_{z_{i-1},i-1}$
};
\node[result] (second) at (3.75,-3.05) {
  \textbf{\Cref{lem:noise-signed-second}}\\[2pt]
  $\|\mathbb E[X_i^{\otimes2}]\|_{\mathrm F,w}\le8\alpha^{1-i}$
};
\node[result] (summand) at (11.25,-3.05) {
  \textbf{\Cref{lem:noise-one-summand-fourth}}\\[2pt]
  Fourth moment of one child $q\Pi_{i-1}$
};
\draw[dependency] (3.75,-1.9)--(second.north);
\draw[dependency] (11.25,-1.9)--(summand.north);

\node[junction] (average) at (7.5,-4.5) {};
\draw[dependency] (second.south)--(3.75,-4.15)--(average);
\draw[dependency] (summand.south)--(11.25,-4.15)--(average);
\node[result] (raw) at (3.75,-7.65) {
  \textbf{\Cref{lem:noise-moment-bounds}, (1) and (2), at stage $i$}\\[2pt]
  Second and fourth moments of $X_i$
};
\node[result] (prefixed) at (11.25,-7.65) {
  \textbf{\resultpartref{lem:noise-recursive-fourth}{item:noise-recursive-fourth-raw}
  at stage $i$}\\[2pt]
  Fourth moment of $\Pi_i$ with remaining sample $X_{z_i,i}$
};
\draw[dependency] (average)--(7.5,-4.8)--(3.75,-4.8)--(raw.north);
\node[implication] at (3.75,-5.9) {
  \Cref{lem:noise-recursive-fourth} at $i-1$ and\\
  \resultpartref{lem:noise-moment-bounds}{item:noise-moment-second} at $i$\\
  $\longrightarrow$ \resultpartref{lem:noise-moment-bounds}{item:noise-moment-fourth} at $i$
};
\draw[dependency] (average)--(7.5,-4.8)--(11.25,-4.8)--(prefixed.north);
\node[implication] at (11.25,-5.9) {
  \Cref{lem:noise-recursive-fourth} at $i-1$ and\\
  \resultpartref{lem:noise-moment-bounds}{item:noise-moment-second} at $i$\\
  $\longrightarrow$ \resultpartref{lem:noise-recursive-fourth}{item:noise-recursive-fourth-raw} at $i$
};

\node[result] (gate) at (3.75,-11.55) {
  \textbf{\Cref{lem:noise-fractional-gate} at stage $i$}\\[2pt]
  Fourth-moment comparison and retention loss for $\tau(i)$
};
\draw[dependency] (raw.south)--(gate.north);
\node[implication] at (3.75,-9.65) {
  \Cref{lem:noise-moment-bounds}, (1) and (2), at $i$\\
  $\longrightarrow$ \Cref{lem:noise-fractional-gate} at $i$
};

\node[junction] (kept) at (7.5,-12.75) {};
\draw[dependency] (raw.east)--(7.5,-7.65)--(kept);
\draw[dependency] (15,-.95)--(15.35,-.95)--(15.35,-12.75)--(kept);

\path[draw=black!60,rounded corners=2pt,fill=black!3]
  (0,-15.25) rectangle (15,-17.15);
\draw[black!60] (7.5,-15.25)--(7.5,-17.15);
\node[band] at (3.75,-16.2) {
  \textbf{\Cref{lem:noise-moment-bounds} at stage $i$}\\[3pt]
  \textbf{(1)} Second moment of $X_i$\\
  \textbf{(2)} Fourth moment of $X_i$\\
  \textbf{(3)} Second moment of $X_i^{\mathrm{keep}}$
};
\node[band] at (11.25,-16.2) {
  \textbf{\Cref{lem:noise-recursive-fourth} at stage $i$}\\[3pt]
  Fourth moments of weighted subtrees:\\
  \textbf{(1)} remaining sample $X_{z_i,i}$,\\
  \textbf{(2)} remaining sample $X^{\mathrm{keep}}_{z_i,i}$
};
\draw[dependency] (raw.west)--(.2,-7.65)--(.2,-14.85)--(1,-14.85)--(1,-15.25);
\draw[dependency] (prefixed.east)--(14.8,-7.65)--(14.8,-14.85)--(14,-14.85)--(14,-15.25);
\draw[black!65,line width=.55pt] (kept)--(7.5,-14.65);
\node[implication,text width=11.7cm] at (7.5,-13.7) {
  \Cref{lem:noise-moment-bounds}, (1) and (2), at $i$, and
  \Cref{lem:noise-recursive-fourth} at $i-1$\\
  $\longrightarrow$ \resultpartref{lem:noise-moment-bounds}{item:noise-moment-endpoint-second} at $i$
  and \resultpartref{lem:noise-recursive-fourth}{item:noise-recursive-fourth-keep} at $i$
};
\draw[dependency] (7.5,-14.65)--(3.75,-14.65)--(3.75,-15.25);
\draw[dependency] (7.5,-14.65)--(11.25,-14.65)--(11.25,-15.25);
\end{tikzpicture}
\caption{The induction step from stage $i-1$ to stage $i$, with $i_0$
and $\mathcal F_{i_0}$ fixed. The four labeled implications are stated as
\Cref{lem:noise-average-fourth,cor:noise-raw-fourth,lem:noise-keep-step,lem:noise-selected-moments}
in \Cref{subsec:noise-induction-steps}, with proofs in
\Cref{subsec:noise-fourth-averaging,subsec:noise-keep-step}. Lines meeting at a dot supply
joint assumptions.}
\label{fig:noise-moment-induction}
\end{figure}

\paragraph{The simultaneous induction.}
\label{par:noise-simultaneous-induction}
We prove the moment bounds for $X_i$ and $X_i^{\mathrm{keep}}$
in \Cref{lem:noise-moment-bounds} simultaneously with the moment bounds
for $\Pi_i$ in \Cref{lem:noise-recursive-fourth}, by induction on $i$. For the weighted subtrees, fix
$i_0$ and $\mathcal F_{i_0}$ throughout the induction, with $i=0,\ldots,i_0$.
The step from $i-1$ to $i$ uses the children's moments
$\mathbb E[\Pi_{i-1}^{\otimes p}\mid\mathcal F_{i_0}]$ to bound
$\mathbb E[\Pi_i^{\otimes p}\mid\mathcal F_{i_0}]$, for $p=2,4$
(\Cref{fig:noise-moment-induction}). Thus $i_0$ stays fixed; only $i$ changes.

\begin{lemma}[Fourth moments of weighted subtrees]
\label{lem:noise-recursive-fourth}
In the setup of \Cref{def:noise-weighted-subtree}, fix
$0\le i\le i_0\le h$ and the history $\mathcal F=\mathcal F_{i_0}$.
With $\rho_i(\mathcal F)$ defined by \Cref{eq:noise-rho-definition}, the following
bounds hold. The weight estimate is proved in \Cref{clm:noise-path-weights}.
\begin{enumerate}[label=\textbf{(\arabic*)},ref=\arabic*,leftmargin=*]
\item\label{item:noise-recursive-fourth-raw} \textbf{Remaining sample $X_{z_i,i}$}
If $i<h$ and the \hyperref[def:noise-weighted-subtree]{fixed last choice}
is $\chi_i=+$,
or $i=h$ and $\Pi_h=X_h$, then
\[
 \|\mathbb E[\Pi_i^{\otimes4}\mid\mathcal F_{i_0}]\|_{\mathrm F,w}
 \le\frac{800\alpha\rho_i(\mathcal F)}{\alpha^i}
       \|\mathbb E[\Pi_i^{\otimes2}\mid\mathcal F_{i_0}]\|_{\mathrm F,w}.
\]
\item\label{item:noise-recursive-fourth-keep} \textbf{Remaining sample $X^{\mathrm{keep}}_{z_i,i}$}
If $i<h$ and the \hyperref[def:noise-weighted-subtree]{fixed last choice}
is $\chi_i=\texttt L$ or $-$, then
\[
 \|\mathbb E[\Pi_i^{\otimes4}\mid\mathcal F_{i_0}]\|_{\mathrm F,w}
 \le\frac{10^5\rho_i(\mathcal F)}{\alpha^i}
       \|\mathbb E[\Pi_i^{\otimes2}\mid\mathcal F_{i_0}]\|_{\mathrm F,w}.
\]
\end{enumerate}
\end{lemma}

\paragraphlabel{par:noise-conditioning}
Below, write $\mathcal F=\mathcal F_{i_0}$ for the fixed history, with
$i\le i_0\le h$.
We first bound the fourth moment of one child contribution in
\Cref{lem:noise-one-summand-fourth}, then combine the $q$ children
in \Cref{lem:noise-average-fourth,cor:noise-raw-fourth} to bound their parent.

\subsubsection{The fourth moment of one child (\Cref{lem:noise-one-summand-fourth})}
\label{subsec:noise-fourth-ancestry}

Recall from \Cref{eq:noise-history-map} that, for $i<h$,
\[
 \Pi_i(\boldsymbol\sigma_i\boldsymbol{\sigma}',v)
 =\beta_i
 \begin{cases}
  X_{z_i,i}(\boldsymbol{\sigma}',v),&\chi_i=+,\\
  X^{\mathrm{keep}}_{z_i,i}(\boldsymbol{\sigma}',v),
     &\chi_i\in\{\texttt L,-\}.
 \end{cases}
\]
At the root, $\Pi_h=X_h$. The $q$ child contributions inherit the
filter path $\boldsymbol\sigma_i$ and weight $\beta_i$, as well as the
endpoint keep factor when present. Denote them by
$\Pi_{i-1}^{(1)},\ldots,\Pi_{i-1}^{(q)}$, with each already containing
its factor $1/q$. The recursion in \Cref{eq:noise-contribution-recursion}
therefore gives
\begin{equation}\label{eq:noise-subtree-child-sum}
 \Pi_i=\sum_{\ell=1}^q\Pi_{i-1}^{(\ell)}
       =\frac1q\sum_{\ell=1}^q q\Pi_{i-1}^{(\ell)}.
\end{equation}
Thus $q\Pi_{i-1}$ is one summand in this average. The next lemma
bounds its fourth moment from the stage-$(i-1)$ bounds.
We use the weight bounds already proved in \Cref{clm:noise-path-weights}.

\begin{restatable}[The fourth moment of one sampled term]{lemma}{noiseonesummandfourth}
\label{lem:noise-one-summand-fourth}
Fix $i\ge1$ and assume both bounds in \Cref{lem:noise-recursive-fourth}
at stage $i-1$. Let $\Pi_i$ have \hyperref[def:noise-weighted-subtree]{fixed last choice}
$\chi_i\in\{\texttt L,+,-\}$, or let $\Pi_h=X_h$ at the root.
Let $\mathcal F$ be as in
\cref{par:noise-conditioning}.
Use $\rho_i(\mathcal F)$ from \Cref{eq:noise-rho-definition}; its weight bound
is given by \Cref{clm:noise-path-weights}.
For its child $\Pi_{i-1}$ selected by $\ell_{h-i+1}$, we have
\[
 \left\|\mathbb E[(q\Pi_{i-1})^{\otimes4}\mid\mathcal F]\right\|_{\mathrm F,w}
 \le\frac{400400\rho_i(\mathcal F)}{\alpha^{i-1}}
       \left\|\mathbb E[(q\Pi_{i-1})^{\otimes2}\mid\mathcal F]\right\|_{\mathrm F,w}.
\]
\end{restatable}

The proof is deferred to \Cref{app:noise-one-summand-fourth}.

\subsection{Averaging and applying \texorpdfstring{\keep}{Keep} (\texorpdfstring{\Cref{fig:noise-moment-induction}}{Figure~\ref*{fig:noise-moment-induction}})}
\label{subsec:noise-induction-steps}

The following four lemmas are the implications shown in
\Cref{fig:noise-moment-induction}. We use the weighted subtrees from
\Cref{def:noise-weighted-subtree}, with $\mathcal F=\mathcal F_{i_0}$ for
$i\le i_0\le h$ and $\rho_i(\mathcal F)$ from \Cref{eq:noise-rho-definition}.

\begin{restatable}[Fourth moments of weighted averages]{lemma}{noiseaveragefourth}
\label{lem:noise-average-fourth}
Fix $i\ge1$. Assume that \Cref{lem:noise-recursive-fourth} holds
at stage $i-1$. Assume also that
\resultpartref{lem:noise-moment-bounds}{item:noise-moment-second}
holds at stage $i$ for every vertex; specifically,
\[
 \left\|\mathbb E[X_{v,i}^{\otimes2}]\right\|_{\mathrm F,w}
 \le8\alpha^{1-i}\qquad(v\in V).
\]
Then \resultpartref{lem:noise-recursive-fourth}{item:noise-recursive-fourth-raw}
holds at stage $i$. Specifically, if $\Pi_i$ has fixed last choice $\chi_i=+$ for $i<h$, or
$\Pi_i=X_i$ for $i=h$, then
\[
 \left\|\mathbb E[\Pi_i^{\otimes4}\mid\mathcal F]\right\|_{\mathrm F,w}
 \le800\alpha\rho_i(\mathcal F)\alpha^{-i}
       \left\|\mathbb E[\Pi_i^{\otimes2}\mid\mathcal F]\right\|_{\mathrm F,w}.
\]
\end{restatable}

The proof is deferred to \Cref{subsec:noise-fourth-averaging}.

\begin{restatable}[Fourth moments of filter path walks]{lemma}{noiserawfourth}
\label{cor:noise-raw-fourth}
Fix $i\ge1$. Assume that \Cref{lem:noise-recursive-fourth} holds
at stage $i-1$. Assume also that
\resultpartref{lem:noise-moment-bounds}{item:noise-moment-second}
holds at stage $i$ for every vertex; specifically,
\[
 \left\|\mathbb E[X_{v,i}^{\otimes2}]\right\|_{\mathrm F,w}
 \le8\alpha^{1-i}\qquad(v\in V).
\]
Then \resultpartref{lem:noise-moment-bounds}{item:noise-moment-fourth}
holds at stage $i$ for every starting vertex; specifically,
\[
 \left\|\mathbb E[X_i^{\otimes4}]\right\|_{\mathrm F,w}^2
 \le1200\left(\alpha^{-2i}\left\|\mathbb E[X_i^{\otimes2}]\right\|_{\mathrm F,w}^2
       +\left\|\mathbb E[X_i^{\otimes2}]\right\|_{\mathrm F,w}^4\right).
\]
\end{restatable}

The proof is deferred to \Cref{subsec:noise-fourth-averaging}.

\begin{restatable}[Bounds for the new fractional factor]{lemma}{noisekeepstep}
\label{lem:noise-keep-step}
Fix $i\ge1$. Assume that parts~\textbf{(\ref{item:noise-moment-second})} and
\textbf{(\ref{item:noise-moment-fourth})} of \Cref{lem:noise-moment-bounds}
hold at stage $i$; specifically, for every $v\in V$,
\[
\begin{aligned}
 \left\|\mathbb E[X_{v,i}^{\otimes2}]\right\|_{\mathrm F,w}
 &\le8\alpha^{1-i},\quad
 \left\|\mathbb E[X_{v,i}^{\otimes4}]\right\|_{\mathrm F,w}^2
 &\le1200\left(\alpha^{-2i}\left\|\mathbb E[X_{v,i}^{\otimes2}]\right\|_{\mathrm F,w}^2
       +\left\|\mathbb E[X_{v,i}^{\otimes2}]\right\|_{\mathrm F,w}^4\right).
\end{aligned}
\]
Let $B$, the sampled pairs, and $\tau(i)$ be as in
\Cref{lem:noise-fractional-gate}.
Then \Cref{lem:noise-fractional-gate} holds at stage $i$ for every vertex.
Specifically,
\[
 \mathbb E[\tau(i)^4]\le12\bigl(\mathbb E[\tau(i)^2]\bigr)^2,
\]
\[
 \frac1{9604}\min\{1,\alpha^{2i}\left\|\mathbb E[X_i^{\otimes2}]\right\|_{\mathrm F,w}^2\}
 \le1-\mathbb E[\tau(i)]
 \le16\alpha^{2i}\left\|\mathbb E[X_i^{\otimes2}]\right\|_{\mathrm F,w}^2,
\]
and
\[
 1-\mathbb E[\tau(i)]\le1-\mathbb E[\tau(i)^2]
 \le2\bigl(1-\mathbb E[\tau(i)]\bigr)
 \le32\alpha^{2i}\left\|\mathbb E[X_i^{\otimes2}]\right\|_{\mathrm F,w}^2.
\]
\end{restatable}

The proof is deferred to \Cref{subsec:noise-keep-step}.

\begin{restatable}[Moments of kept samples]{lemma}{noiseselectedmoments}
\label{lem:noise-selected-moments}
Fix $i\ge1$. Assume that \Cref{lem:noise-recursive-fourth} holds
at stage $i-1$. Assume also that parts~\textbf{(\ref{item:noise-moment-second})} and
\textbf{(\ref{item:noise-moment-fourth})} of \Cref{lem:noise-moment-bounds}
hold at stage $i$; specifically, for every $v\in V$,
\[
\begin{aligned}
 \left\|\mathbb E[X_{v,i}^{\otimes2}]\right\|_{\mathrm F,w}
 &\le8\alpha^{1-i},\quad
 \left\|\mathbb E[X_{v,i}^{\otimes4}]\right\|_{\mathrm F,w}^2  \le1200\left(\alpha^{-2i}\left\|\mathbb E[X_{v,i}^{\otimes2}]\right\|_{\mathrm F,w}^2
       +\left\|\mathbb E[X_{v,i}^{\otimes2}]\right\|_{\mathrm F,w}^4\right).
\end{aligned}
\]
Then \resultpartref{lem:noise-moment-bounds}{item:noise-moment-endpoint-second}
holds at stage $i$; specifically,
\[
 \left\|\mathbb E[(X^{\mathrm{keep}}_{v,i})^{\otimes2}]\right\|_{\mathrm F,w}
 \le\alpha^{-i}\qquad(v\in V).
\]
Also, \resultpartref{lem:noise-recursive-fourth}{item:noise-recursive-fourth-keep}
holds at stage $i$. Specifically, if $i<h$ and $\Pi_i$ has fixed last
choice $\chi_i\in\{\texttt L,-\}$, then
\[
 \left\|\mathbb E[\Pi_i^{\otimes4}\mid\mathcal F]\right\|_{\mathrm F,w}
 \le10^5\rho_i(\mathcal F)\alpha^{-i}
       \left\|\mathbb E[\Pi_i^{\otimes2}\mid\mathcal F]\right\|_{\mathrm F,w}.
\]
\end{restatable}

The proof is deferred to \Cref{subsec:noise-keep-step}.

\subsubsection{Completing the simultaneous induction (Proof of \Cref{lem:noise-moment-bounds,lem:noise-recursive-fourth})}
\label{subsec:noise-complete-induction}

\begin{proof}[Simultaneous proof of \Cref{lem:noise-moment-bounds,lem:noise-recursive-fourth}]
Fix $i_0\le h$ and keep $\mathcal F=\mathcal F_{i_0}$ fixed throughout.
We prove the subtree bounds for every specification of earlier term
choices allowed in \Cref{def:noise-weighted-subtree}.

\paragraph{The base cases for \Cref{lem:noise-moment-bounds,lem:noise-recursive-fourth}.}
At $i=0$, $\mathcal T(u,0)$ returns the single node
$(\varnothing,1,u)$, and $\keep(0)=1$. Thus
\[
 X_{0}=X^{\mathrm{keep}}_{0}=\1_u
 \quad\text{deterministically},\qquad
 \|X_{0}^{\otimes2}\|_{\mathrm F,w}
 =\langle{}X_{0},X'_{0}\rangle_w=1.
\]
Consequently,
\[
 \left\|\mathbb E[X_{0}^{\otimes4}]\right\|_{\mathrm F,w}^2
 =\left\|\mathbb E[X_{0}^{\otimes2}]\right\|_{\mathrm F,w}^2
 =\left\|\mathbb E[(X^{\mathrm{keep}}_{0})^{\otimes2}]\right\|_{\mathrm F,w}^2=1.
\]
This proves all three parts of \Cref{lem:noise-moment-bounds}
at stage zero.

Now consider a full path ending at $z_0$, with weighted subtree $\Pi_0$ consisting of a single leaf.
Recall that $\rho_i(\mathcal F)$ is the maximum filter path weight bound over the possible
prefixes at stage $i$ (\Cref{eq:noise-word-weight-bound,eq:noise-rho-definition}):
\[
 \rho_i(\mathcal F)=\max_{\boldsymbol\sigma}
 \left(\frac4{q^2}\right)^{|\boldsymbol\sigma|_{\texttt L}}
 \left(\frac1{2\alpha q^2}\right)^{|\boldsymbol\sigma|_{\texttt H}},
 \qquad \boldsymbol\sigma\in\{\texttt L,\texttt H\}^{h-i},
\]
where the maximum respects $\mathcal F$ and the fixed path restrictions.
Here $i=0$, so we use $\rho_0(\mathcal F)$ for full paths of length $h$.
Its remaining sample is $\1_{z_0}$ in either case,
since $X_{z_0,0}=X^{\mathrm{keep}}_{z_0,0}=\1_{z_0}$.
The only possibly nonzero entry of $\Pi_0$ is
$\Pi_0(\boldsymbol\sigma,z_0)=\beta$, so
\Cref{eq:noise-history-normalization} gives
\[
 \|\Pi_0^{\otimes2}\|_{\mathrm F,w}
 =\beta^2a^{40\theta(\boldsymbol{\sigma})}\le\rho_0(\mathcal F).
\]
Sample the unfrozen part of the path independently a second time,
keeping $\mathcal F$ fixed, to obtain $\Pi_0'$.
The same bound $\rho_0(\mathcal F)$ applies to both
copies. Weighted Cauchy--Schwarz gives
\[
 |\langle \Pi_0,\Pi_0'\rangle_w|^2
 \le\|\Pi_0^{\otimes2}\|_{\mathrm F,w}
       \|(\Pi_0')^{\otimes2}\|_{\mathrm F,w}\le\rho_0(\mathcal F)^2.
\]
Consequently,
\[
\begin{aligned}
 \left\|\mathbb E[\Pi_0^{\otimes4}\mid\mathcal F]\right\|_{\mathrm F,w}^2
 &=\mathbb E[\langle \Pi_0,\Pi_0'\rangle_w^4\mid\mathcal F]
 \le\rho_0(\mathcal F)^2\mathbb E[\langle \Pi_0,\Pi_0'\rangle_w^2\mid\mathcal F]
 =\rho_0(\mathcal F)^2\left\|\mathbb E[\Pi_0^{\otimes2}\mid\mathcal F]\right\|_{\mathrm F,w}^2.
\end{aligned}
\]
Taking square roots gives the bound with coefficient $\rho_0(\mathcal F)$.
At $i=0$, the factor $\alpha^{-i}$ in \Cref{lem:noise-recursive-fourth}
is $1$, so its two parts require coefficients $800\alpha\rho_0(\mathcal F)$
and $10^5\rho_0(\mathcal F)$. Both are at least $\rho_0(\mathcal F)$
since $\alpha\ge1$, so the bound just proved establishes both parts.

Fix $i\ge1$ and assume \Cref{lem:noise-moment-bounds,lem:noise-recursive-fourth}
hold at stage $i-1$.

\paragraph{Second moments of $X_i$ (Proof of \resultpartref{lem:noise-moment-bounds}{item:noise-moment-second}).}
By \Cref{lem:noise-signed-second}, the induction hypothesis for
\Cref{lem:noise-moment-bounds} at stage $i-1$ implies
\[
 \left\|\mathbb E[X_{i}^{\otimes2}]\right\|_{\mathrm F,w}
 \le8\alpha\,\alpha^{-i},\qquad
 \alpha^{2i}\left\|\mathbb E[X_{i}^{\otimes2}]\right\|_{\mathrm F,w}^2\le64\alpha^2.
\]

\paragraph{Fourth moments of $\Pi_i$ before $\keep$ (Proof of \resultpartref{lem:noise-recursive-fourth}{item:noise-recursive-fourth-raw}).}
Consider the case $\chi_i=+$ (the $\Child$ call from the parent node
with endpoint $z_{i+1}$ to the selected node with endpoint $z_i$
chose the identity term of the high-pass branch), or the root of a tree generating $X_i$.
By \Cref{lem:noise-average-fourth},
\[
 \left\|\mathbb E[\Pi_i^{\otimes4}\mid\mathcal F]\right\|_{\mathrm F,w}
 \le800\alpha\rho_i(\mathcal F)\,\alpha^{-i}
       \left\|\mathbb E[\Pi_i^{\otimes2}\mid\mathcal F]\right\|_{\mathrm F,w},
\]
where $\rho_i(\mathcal F)$ is the uniform weight bound defined in
\Cref{eq:noise-rho-definition}.
This proves the $X$ assertion of \Cref{lem:noise-recursive-fourth}
at stage $i$ for every prefix of this kind.

\paragraph{Fourth moments of $X_i$ (Proof of \resultpartref{lem:noise-moment-bounds}{item:noise-moment-fourth}).}
Specialize to $h=i$ and the empty path, so $\Pi_i=X_i$ and $z_i=u$.
\Cref{eq:noise-rho-definition} gives $\rho_i(\mathcal F)=\rho(\varnothing)=1$.
\Cref{cor:noise-raw-fourth} gives
\[
 \alpha^{4i}\left\|\mathbb E[X_{i}^{\otimes4}]\right\|_{\mathrm F,w}^2
 \le1200\left(\alpha^{2i}\left\|\mathbb E[X_{i}^{\otimes2}]\right\|_{\mathrm F,w}^2
       +\alpha^{4i}\left\|\mathbb E[X_{i}^{\otimes2}]\right\|_{\mathrm F,w}^4\right)
 .
\]

By \Cref{lem:noise-keep-step}, the second- and fourth-moment bounds
for $X_i$ also imply \Cref{lem:noise-fractional-gate} at stage $i$.

\paragraph{Second moments of $X_i^{\mathrm{keep}}$ (Proof of \resultpartref{lem:noise-moment-bounds}{item:noise-moment-endpoint-second}).}
By \Cref{lem:noise-selected-moments},
\[
 \left\|\mathbb E[(X_i^{\mathrm{keep}})^{\otimes2}]\right\|_{\mathrm F,w}
 \le\alpha^{-i}.
\]

\paragraph{Fourth moments of $\Pi_i$ after $\keep$ (Proof of \resultpartref{lem:noise-recursive-fourth}{item:noise-recursive-fourth-keep}).}
Consider the remaining cases $i<h$ with $\chi_i\in\{\texttt L,-\}$.
By \Cref{lem:noise-selected-moments},
\[
 \left\|\mathbb E[\Pi_i^{\otimes4}\mid\mathcal F]\right\|_{\mathrm F,w}
 \le10^5\rho_i(\mathcal F)\alpha^{-i}
       \left\|\mathbb E[\Pi_i^{\otimes2}\mid\mathcal F]\right\|_{\mathrm F,w}.
\]
\end{proof}

\subsection{Summing errors over stages (Proof of \texorpdfstring{\Cref{lem:noise-occupation}}{Lemma~\ref*{lem:noise-occupation}})}
\label{subsec:noise-sums-averages}

\label{subsubsec:noise-stage-sums}

We now use the moment and keep bounds to prove \Cref{lem:noise-occupation}.
As explained in \cref{par:noise-preserving-large-clusters} at the start of \Cref{sec:moments},
this lemma will be used in \Cref{sec:local} to show that $\keep$
removes little weight on average from large clusters before
their size scale.

\begin{proof}[Proof of \Cref{lem:noise-occupation}]
\leavevmode

\paragraph{The keep-weighted sum (Proof of \resultpartref{lem:noise-occupation}{item:noise-sample-occupation}).}
By independence in \Cref{def:kept-walks},
\[
 \left\|\mathbb E[(X_i^{\mathrm{keep}})^{\otimes2}]\right\|_{\mathrm F,w}^2
 =\bigl(\mathbb E[\keep(i)^2]\bigr)^2
  \left\|\mathbb E[X_i^{\otimes2}]\right\|_{\mathrm F,w}^2.
\]
The independent update in
\Cref{alg:noise-keep}, line~\ref{line:noise-keep-product}, gives
\begin{equation}\label{eq:noise-keep-second-update}
 \mathbb E[\keep(i)^2]=\mathbb E[\keep(i-1)^2]\mathbb E[\tau(i)^2],\qquad \mathbb E[\keep(0)^2]=1.
\end{equation}
By \resultpartref{lem:noise-moment-bounds}{item:noise-moment-second} and \Cref{lem:noise-fractional-gate},
\[
\begin{aligned}
 \alpha^{2i}\left\|\mathbb E[X_{i}^{\otimes2}]\right\|_{\mathrm F,w}^2
 &\le64\alpha^2,\quad
 1-\mathbb E[\tau(i)^2]
 &\ge\frac1{9604}\min\bigl\{1,\alpha^{2i}\left\|\mathbb E[X_{i}^{\otimes2}]\right\|_{\mathrm F,w}^2\bigr\}.
\end{aligned}
\]
Combining these two bounds and using $\alpha\ge1$ gives
\[
\begin{aligned}
 \alpha^{2i}\left\|\mathbb E[X_i^{\otimes2}]\right\|_{\mathrm F,w}^2
 &\le64\alpha^2\min\left\{1,\alpha^{2i}\left\|\mathbb E[X_i^{\otimes2}]\right\|_{\mathrm F,w}^2\right\}\le C_0\alpha^2\bigl(1-\mathbb E[\tau(i)^2]\bigr),
\end{aligned}
\]
where $C_0=64\cdot9604=614656$.
The keep update and $0\le\mathbb E[\tau(i)^2]\le1$ give
$\mathbb E[\keep(i)^2]\le\mathbb E[\keep(i-1)^2]$ and
$\bigl(\mathbb E[\tau(i)^2]\bigr)^2\le\mathbb E[\tau(i)^2]$.
Therefore, for $i\ge1$,
\[
\begin{aligned}
 \bigl(\mathbb E[\keep(i)^2]\bigr)^2\alpha^{2i}\left\|\mathbb E[X_{i}^{\otimes2}]\right\|_{\mathrm F,w}^2
 &\le C_0\alpha^2\bigl(\mathbb E[\keep(i-1)^2]\bigr)^2\bigl(1-\mathbb E[\tau(i)^2]\bigr)\\
 &\le C_0\alpha^2\bigl(\mathbb E[\keep(i-1)^2]\bigr)^2
          \left(1-\bigl(\mathbb E[\tau(i)^2]\bigr)^2\right)\\
 &=C_0\alpha^2\left(\bigl(\mathbb E[\keep(i-1)^2]\bigr)^2-\bigl(\mathbb E[\keep(i)^2]\bigr)^2\right).
\end{aligned}
\]
The final equality uses \Cref{eq:noise-keep-second-update}.
Summing over $i=1,\ldots,N$, the intermediate terms cancel:
\[
\begin{aligned}
 \sum_{i=1}^N\bigl(\mathbb E[\keep(i)^2]\bigr)^2\alpha^{2i}
       \left\|\mathbb E[X_i^{\otimes2}]\right\|_{\mathrm F,w}^2
 &\le C_0\alpha^2\sum_{i=1}^N
       \left(\bigl(\mathbb E[\keep(i-1)^2]\bigr)^2
             -\bigl(\mathbb E[\keep(i)^2]\bigr)^2\right)\\
 &=C_0\alpha^2\left(1-\bigl(\mathbb E[\keep(N)^2]\bigr)^2\right)
 \le C_0\alpha^2.
\end{aligned}
\]
Here $\mathbb E[\keep(0)^2]=1$.
Letting $N\to\infty$ and adding the stage-zero term, which equals $1$, gives
\begin{equation}\label{eq:noise-keep-weighted-sum}
 \sum_{i\ge0}\bigl(\mathbb E[\keep(i)^2]\bigr)^2\alpha^{2i}\left\|\mathbb E[X_{i}^{\otimes2}]\right\|_{\mathrm F,w}^2
 \le1+C_0\alpha^2\le(1+25C_0)a^{-6},
\end{equation}
where the last inequality uses
$\alpha\le5a^{-2}$ and $a\le1$ from \Cref{tab:noise-parameters}.
\paragraph{The unweighted sum (Proof of \resultpartref{lem:noise-occupation}{item:noise-sample-occupation}).}
Let $Z_1,\ldots,Z_q$ be the independent contributions of the calls to
$\Child$ used to form $X_i$ and their descendants,
before division by $q$, so that
$X_i\overset{\mathrm d}=q^{-1}\sum_{\ell=1}^q Z_\ell$.
By \Cref{eq:noise-sample-second-expansion},
\[
 \mathbb E[X_i^{\otimes2}]
 =\frac1q\mathbb E[Z_1^{\otimes2}]
  +\left(1-\frac1q\right)(\mathbb E Z_1)^{\otimes2}
 \preceq\mathbb E[Z_1^{\otimes2}],
\]
since $\mathbb E[Z_1^{\otimes2}]-(\mathbb E Z_1)^{\otimes2}$ is a
covariance matrix. Taking weighted Frobenius norms gives
$\|\mathbb E[X_i^{\otimes2}]\|_{\mathrm F,w}
\le\|\mathbb E[Z_1^{\otimes2}]\|_{\mathrm F,w}$.

For the first call to $\Child$, \Cref{eq:noise-child-contribution} gives
\[
 Z_1=
 \begin{cases}
 \dfrac{X^{\mathrm{keep},(1)}_{v_{1,1},i-1}\oplus0}{1-a},
     &b_1=\texttt L,\\[4pt]
 \dfrac2a(0\oplus X^{(1)}_{u,i-1}),
     &b_1=\texttt H,\ \eta_1=1,\\[4pt]
 -\dfrac2a\left(\displaystyle\prod_{m=1}^{2s_1-1}\kappa_{1,m}\right)
     (0\oplus X^{\mathrm{keep},(1)}_{v_{1,2s_1},i-1}),
     &b_1=\texttt H,\ \eta_1=-1,
 \end{cases}
\]
if the call is not discounted, and $Z_1=0$ otherwise.

We now consider how the endpoint $v$ is distributed in each case.
The low-pass choice has probability $1-a$;
conditional on this choice, the probability of reaching $v$ without
being discounted is $(1-\delta)(M^t)_{vu}$.
The negative high-pass choice with length parameter $s$ has probability
$ad_s/2$; conditional on this choice, the probability of reaching $v$
without being discounted during any of the $2s$ walks is
$(1-\delta)^{2s}(M^{2st})_{vu}$.
The identity choice has probability $a/2$ and takes no walk steps,
so its endpoint is $v=u$.
Thus the three cases of \Cref{eq:noise-child-contribution} and the weight
bounds in \Cref{eq:noise-lowpass-second-moment-ratio,eq:noise-prefix-weights}
give the following bounds; the second inequality in each of the first
two cases uses $0\le1-\delta\le1$:
\begin{equation}\label{eq:noise-occupation-child-bounds}
\begin{aligned}
 \left\|\mathbb E[\mathbbm{1}_{\{b_1=\texttt L\}}Z_1^{\otimes2}]\right\|_{\mathrm F,w}&\le4(1-a)(1-\delta)\sum_{v\in V}(M^t)_{vu}
       \left\|\mathbb E[(X^{\mathrm{keep}}_{v,i-1})^{\otimes2}]\right\|_{\mathrm F,w}
\\ &\le4(1-a)\sum_{v\in V}(M^t)_{vu}
       \left\|\mathbb E[(X^{\mathrm{keep}}_{v,i-1})^{\otimes2}]\right\|_{\mathrm F,w},\\
 \left\|\mathbb E[\mathbbm{1}_{\{b_1=\texttt H,\,\eta_1=-1\}}Z_1^{\otimes2}]\right\|_{\mathrm F,w}
 &\le\tfrac a{4\alpha}\sum_{s\ge1}d_s(1-\delta)^{2s}\sum_{v\in V}(M^{2st})_{vu}
       \left\|\mathbb E[(X^{\mathrm{keep}}_{v,i-1})^{\otimes2}]\right\|_{\mathrm F,w}\\
 &\le\tfrac a{4\alpha}\sum_{s\ge1}d_s\sum_{v\in V}(M^{2st})_{vu}
       \left\|\mathbb E[(X^{\mathrm{keep}}_{v,i-1})^{\otimes2}]\right\|_{\mathrm F,w},\\[2pt]
 \left\|\mathbb E[\mathbbm{1}_{\{b_1=\texttt H,\,\eta_1=1\}}Z_1^{\otimes2}]\right\|_{\mathrm F,w}
 &\le\tfrac a{4\alpha}
       \left\|\mathbb E[X_{i-1}^{\otimes2}]\right\|_{\mathrm F,w}.
\end{aligned}
\end{equation}
For $u,v\in V$, define
\[
 c_{vu}:=(1-a)(M^t)_{vu}
       +\frac a2\sum_{s\ge1}d_s(M^{2st})_{vu}.
\]
These coefficients are nonnegative and do not depend on the stage $i$.
Since every power of $M$ is stochastic and $\sum_{s\ge1}d_s=1$,
\[
 \sum_{v\in V}c_{vu}=(1-a)+\frac a2=1-\frac a2\le1.
\]
Adding \Cref{eq:noise-occupation-child-bounds} by the triangle inequality,
using $a/(4\alpha)\le2a$ for the negative branch and
$a/(4\alpha)\le1/(2\alpha)$ for the identity branch, and multiplying
by $\alpha^i$ gives
\begin{equation}\label{eq:noise-occupation-recurrence}
\begin{aligned}
 \alpha^i\left\|\mathbb E[X_i^{\otimes2}]\right\|_{\mathrm F,w}
 &\le4\alpha\sum_{v\in V}c_{vu}\alpha^{i-1}
       \left\|\mathbb E[(X^{\mathrm{keep}}_{v,i-1})^{\otimes2}]\right\|_{\mathrm F,w}
 +\frac12\alpha^{i-1}
       \left\|\mathbb E[X_{i-1}^{\otimes2}]\right\|_{\mathrm F,w}.
\end{aligned}
\end{equation}
To square the sum over $v$, apply Cauchy--Schwarz with weights $c_{vu}$:
\[
\begin{aligned}
 \left(\sum_{v\in V}c_{vu}\alpha^{i-1}
       \left\|\mathbb E[(X^{\mathrm{keep}}_{v,i-1})^{\otimes2}]\right\|_{\mathrm F,w}\right)^2\le\left(\sum_{v\in V}c_{vu}\right)
       \sum_{v\in V}c_{vu}\alpha^{2(i-1)}
       \left\|\mathbb E[(X^{\mathrm{keep}}_{v,i-1})^{\otimes2}]\right\|_{\mathrm F,w}^2\\
       \le\sum_{v\in V}c_{vu}\alpha^{2(i-1)}
       \left\|\mathbb E[(X^{\mathrm{keep}}_{v,i-1})^{\otimes2}]\right\|_{\mathrm F,w}^2.
\end{aligned}
\]
The last inequality uses $\sum_v c_{vu}\le1$.
The square of the sum of the two terms on the right of
\Cref{eq:noise-occupation-recurrence} is at most twice the sum of their
squares. Hence
\begin{equation}\label{eq:noise-occupation-squared-recurrence}
\begin{aligned}
 \alpha^{2i}\left\|\mathbb E[X_i^{\otimes2}]\right\|_{\mathrm F,w}^2
 \le32\alpha^2\sum_{v\in V}c_{vu}\alpha^{2(i-1)}
       \left\|\mathbb E[(X^{\mathrm{keep}}_{v,i-1})^{\otimes2}]\right\|_{\mathrm F,w}^2+\frac12\alpha^{2(i-1)}
       \left\|\mathbb E[X_{i-1}^{\otimes2}]\right\|_{\mathrm F,w}^2,
\end{aligned}
\end{equation}
where $32\alpha^2=2(4\alpha)^2$ and $1/2=2(1/2)^2$.
Now sum over $i=1,\ldots,N$ and set $j=i-1$.
Because $c_{vu}$ does not depend on $j$, the sum involving the kept
samples becomes
\begin{equation}\label{eq:noise-occupation-mixed-keep-sum}
\begin{aligned}
 &\sum_{j=0}^{N-1}\sum_{v\in V}c_{vu}\alpha^{2j}
       \left\|\mathbb E[(X^{\mathrm{keep}}_{v,j})^{\otimes2}]\right\|_{\mathrm F,w}^2\\
 &\quad=\sum_{v\in V}c_{vu}\sum_{j=0}^{N-1}\alpha^{2j}
       \left\|\mathbb E[(X^{\mathrm{keep}}_{v,j})^{\otimes2}]\right\|_{\mathrm F,w}^2
 \le(1+25C_0)a^{-6}\sum_{v\in V}c_{vu}
 \le(1+25C_0)a^{-6}.
\end{aligned}
\end{equation}
The first inequality uses \Cref{eq:noise-keep-weighted-sum}
at each vertex $v$; the second uses $\sum_v c_{vu}\le1$.
Summing \Cref{eq:noise-occupation-squared-recurrence}, applying
\Cref{eq:noise-occupation-mixed-keep-sum}, and adding the stage-zero
term, which equals one, gives
\[
\begin{aligned}
 \sum_{i=0}^N\alpha^{2i}\left\|\mathbb E[X_i^{\otimes2}]\right\|_{\mathrm F,w}^2
 &\le1+32(1+25C_0)\alpha^2a^{-6}
       +\frac12\sum_{i=0}^{N-1}\alpha^{2i}
       \left\|\mathbb E[X_i^{\otimes2}]\right\|_{\mathrm F,w}^2\\
 &\le1+32(1+25C_0)\alpha^2a^{-6}
       +\frac12\sum_{i=0}^N\alpha^{2i}
       \left\|\mathbb E[X_i^{\otimes2}]\right\|_{\mathrm F,w}^2.
\end{aligned}
\]
The second inequality adds the nonnegative stage-$N$ term.
Moving the final sum to the left and using $\alpha\le5a^{-2}$ and
$a\le1$ from \Cref{tab:noise-parameters}, we obtain
\[
 \sum_{i=0}^N\alpha^{2i}\left\|\mathbb E[X_i^{\otimes2}]\right\|_{\mathrm F,w}^2
 \le2+64(1+25C_0)\alpha^2a^{-6}
 \le\bigl(2+1600(1+25C_0)\bigr)a^{-10}.
\]
Letting $N\to\infty$ proves the required bound.

\paragraph{The weighted means (Proof of \resultpartref{lem:noise-occupation}{item:noise-mean-occupation}).}
For any random vector $X$, positivity of its covariance gives
\[
 (\mathbb EX)^{\otimes2}
 \preceq\mathbb E[X^{\otimes2}],
 \qquad
 \|\mathbb EX\|_{\mathrm F,w}^4
 \le\|\mathbb E[X^{\otimes2}]\|_{\mathrm F,w}^2.
\]
Applying this inequality to the two samples in \Cref{lem:means} gives
\[
\begin{aligned}
 \|F_i\1_u\|_{\mathrm F,w}^4
 &=\|\mathbb E[X_i]\|_{\mathrm F,w}^4
 \le\|\mathbb E[X_i^{\otimes2}]\|_{\mathrm F,w}^2,\\ \|F_iD_{i+1}\1_u\|_{\mathrm F,w}^4
 &=(1-\delta)^4\|\mathbb E[X_i^{\mathrm{keep}}]\|_{\mathrm F,w}^4\le\left\|\mathbb E[(X_i^{\mathrm{keep}})^{\otimes2}]\right\|_{\mathrm F,w}^2
 =\bigl(\mathbb E[\keep(i)^2]\bigr)^2
       \left\|\mathbb E[X_i^{\otimes2}]\right\|_{\mathrm F,w}^2.
\end{aligned}
\]
For the second bound, we used $1-\delta\le1$ and the independent keep
factor in \Cref{def:kept-walks}.
Multiplying by $\alpha^{2i}$ and summing over $i\ge0$, the two bounds
already proved in \resultpartref{lem:noise-occupation}{item:noise-sample-occupation}
give \resultpartref{lem:noise-occupation}{item:noise-mean-occupation}.
\end{proof}

\section{Preservation of directions and cluster means}
\label{sec:preservation}
\label{sec:walk-preservation}

We would like our filter $F_i$ to be (approximately) a contraction without shrinking
clusters of size $|C|\gtrsim\alpha^i$.
\resultpartref{clm:noise-contractions}{item:noise-full-filter-bound}
shows that it is almost a contraction, with the Euclidean norm on the
input and the weighted norm on the output:
\[
 \|F_if\|_{\mathrm F,w}^2\le(1+9a^{40})\|f\|_2^2.
\]

The main result of this section, \Cref{lem:preservation}, and its
\Cref{cor:preservation-cluster} show that $F_i$ barely shrinks cluster
means if $D_i$ removes little weight on average over the cluster.
For $u_C=\1_C/|C|$, this gives
\[
 \|F_iu_C\|_{\mathrm F,w}\approx\|u_C\|_2=\frac1{\sqrt{|C|}}.
\]
In \Cref{sec:local}, we bound the variance of $F_i\1_u$
around the cluster mean $F_iu_C$.

\subsection{Contraction bounds}
\label{subsec:preservation-contractions}

\begin{claim}[Contraction bounds]
\label{clm:noise-contractions}
For the filters $F_i$ from \Cref{def:tech-filter},
every stage $i\ge0$ satisfies
\begin{enumerate}[label=\textbf{(\arabic*)},ref=\arabic*,leftmargin=*]
\item\label{item:noise-damped-contractions} \textbf{Contractions with diagonal factors}
\[
 \|F_i D_i^{1/2}\|_{\op}\le1,\qquad
 \|F_i D_{i+1}\|_{\op}\le1.
\]
\item\label{item:noise-full-filter-bound} \textbf{Nearly a contraction in the weighted norm}
With the Euclidean norm on the input and the weighted norm on the output,
\[
 \|F_i f\|_{\mathrm F,w}^2\le\bigl(1+9a^{40}\bigr)\|f\|_2^2\qquad(f\in\mathbb R^V).
\]
\item\label{item:noise-full-filter-retention} \textbf{The refined bound}
More precisely, for $i\ge1$,
\[
 \|F_i f\|_{\mathrm F,w}^2\le\|D_i^{1/2}M^tf\|_2^2+9a^{40}\|f\|_2^2.
\]
\end{enumerate}
\end{claim}

\begin{proof}[Proof of \Cref{clm:noise-contractions}]
Recall that $D_0=I$ and
$0\preceq D_{i+1}\preceq D_i\preceq I$:
the cumulative update in \Cref{alg:noise-keep},
line~\ref{line:noise-keep-product}, can only decrease
$\mathbb E[\keep(u,i)]$ for each $u$.

\paragraph{Contractions with diagonal factors (Proof of \resultpartref{clm:noise-contractions}{item:noise-damped-contractions}).}
We prove that $F_i D_i^{1/2}$ is a contraction by induction
on $i$.
At stage zero, $F_0=I$ and $D_0=I$, so the claim holds
with equality.

For $i\ge1$, define
\[
 K_i=D_i^{1/2}M^tD_i^{1/2}.
\]
This is a symmetric positive semidefinite contraction.
By \Cref{eq:tech-stage-matrix-factors}, the identity
$\mathsf A_i(\texttt{L})D_i^{1/2}=D_i^{1/2}K_i$ gives
$[\mathsf A_i(\texttt{L})]^kD_i^{1/2}=D_i^{1/2}K_i^k$.
Applying it to the convergent series for
$\mathsf A_i(\texttt{H})$ in \Cref{eq:tech-stage-matrix-factors} yields
\[
 \mathsf A_i(\texttt{H})D_i^{1/2}
 =D_i^{1/2}\left(I-\sum_{s\ge1}d_sK_i^{2s}\right)
 =D_i^{1/2}\sqrt{I-K_i^2}.
\]
Consequently, the recursion for $F_i$ (\Cref{eq:tech-filter-recursion}) gives
\begin{equation}\label{eq:Frecursion}
\begin{aligned}
 F_i D_i^{1/2}
 &=F_{i-1}D_i^{1/2}K_i\oplus F_{i-1}D_i^{1/2}\sqrt{I-K_i^2},
\end{aligned}
\end{equation}
We have
\[
 F_{i-1}D_i^{1/2}
 =[F_{i-1}D_{i-1}^{1/2}]
   [(D_{i-1}^{1/2})^+D_i^{1/2}].
\]
The first factor is a contraction by the induction hypothesis.
The second is diagonal with entries in $[0,1]$, since
$D_i\preceq D_{i-1}$.
Here $+$ denotes the pseudoinverse, which inverts nonzero
diagonal entries and leaves zero entries unchanged.
The factorization also holds at zero entries because
$D_i$ is zero wherever $D_{i-1}$ is zero.

Thus both preceding-stage filters in \Cref{eq:Frecursion}
are contractions. Their outputs occupy disjoint first-letter
blocks, so their squared norms add:
\[
 \|F_i D_i^{1/2}f\|^2
 \le\|K_if\|^2+\|\sqrt{I-K_i^2}\,f\|^2
 =\|f\|^2.
\]
The last equality follows from
$K_i^2+(\sqrt{I-K_i^2})^2=I$.

The second contraction follows, for every $i\ge0$, from the factorization
\[
 F_i D_{i+1}
 =[F_i D_i^{1/2}][(D_i^{1/2})^+D_{i+1}].
\]
The first factor is a contraction by the first bound.
The second is a diagonal contraction because
$D_{i+1}\preceq D_i\preceq D_i^{1/2}$.

\paragraph{The full weighted filter.}
At stage zero, $F_0=I$ and the empty filter path has weight one
(\Cref{def:tech-filter}), so $\|F_0f\|_{\mathrm F,w}^2=\|f\|_2^2$.
Suppose the squared weighted operator norm at stage $i-1$ is at most two.
Since $\mathsf A_i(\texttt{L})=D_iM^t$ is a contraction and $\sum_{s\ge1}d_s=1$,
\[
\|\mathsf A_i(\texttt{H})\|_{\op} =\left\|I-\sum_{s\ge1}d_s[\mathsf A_i(\texttt{L})]^{2s}\right\|_{\op} \le1+\sum_{s\ge1}d_s\|\mathsf A_i(\texttt{L})\|_{\op}^{2s}\le2.
\]
With these bounds, we can now bound $\|F_if\|_{\mathrm F,w}$.
Applying the operator identity in \Cref{eq:tech-filter-recursion} to $f$
and substituting $\mathsf A_i(\texttt{L})=D_iM^t$ from
\Cref{eq:tech-stage-matrix-factors} gives the low-pass block $F_{i-1}D_iM^tf$, prefixed by $\texttt{L}$,
and the high-pass block $F_{i-1}\mathsf A_i(\texttt{H})f$,
prefixed by $\texttt{H}$.
Using $a^{40\theta(\texttt{L}\boldsymbol{\sigma})}\le1$ and $\theta(\texttt{H}\boldsymbol{\sigma})=\theta(\boldsymbol{\sigma})+1-a$, we obtain
\[
\begin{aligned}
 \|F_i f\|_{\mathrm F,w}^2&\le\|F_{i-1}D_iM^tf\|_2^2+a^{40(1-a)}\|F_{i-1}\mathsf A_i(\texttt{H})f\|_{\mathrm F,w}^2\\
 &\le\|f\|_2^2+2a^{40(1-a)}\|\mathsf A_i(\texttt{H})f\|_2^2\le\bigl(1+9a^{40}\bigr)\|f\|_2^2\le2\|f\|_2^2.
\end{aligned}
\]
Here the low-pass term uses the contraction of $F_{i-1}D_i$ proved above
and the fact that $M$ is a contraction.
The high-pass term uses the induction hypothesis. Since $0<a\le10^{-4}$,
\[
 a^{-40a}\le\exp\!\bigl(40\cdot10^{-4}\log(10^4)\bigr)<\frac98,
\]
so $8a^{40(1-a)}\le9a^{40}$ and $1+9a^{40}\le2$. This proves \resultpartref{clm:noise-contractions}{item:noise-full-filter-bound} and closes the induction.
For the sharper bound, the proof of the first assertion established that $F_{i-1}D_i^{1/2}$ is a contraction. Hence
\[
 \|F_{i-1}D_iM^tf\|_2^2=\|[F_{i-1}D_i^{1/2}]D_i^{1/2}M^tf\|_2^2\le\|D_i^{1/2}M^tf\|_2^2.
\]
Substituting this estimate for the low-pass term and using the bound $9a^{40}\|f\|_2^2$ for the high-pass term proves \resultpartref{clm:noise-contractions}{item:noise-full-filter-retention}.
\end{proof}

\subsection{Preserving directions over stages}Next, we prove \Cref{lem:preservation}, which shows that $F_iD_i^{1/2}f$
retains the norm of $f$ if $K_if$ does, where
$K_i=D_i^{1/2}M^tD_i^{1/2}$.
We apply this lemma to a cluster mean $f$ in \Cref{cor:preservation-cluster}.
For a large cluster, we expect $K_i$ to change its mean only slightly:
$D_i$ should be close to $I$ on average over the cluster, and the sparse
boundary limits the effect of $M^t$.
The required bound on $D_i = (1-\delta)\operatorname{diag}(\mathbb E[\keep(z,i-1)])$ follows from
\resultpartref{lem:noise-protection}{item:noise-protected-retention}
in \Cref{sec:local}.

\begin{lemma}[Preservation by the full filter]
\label{lem:preservation}
Let $F_i$ be the filter from \Cref{def:tech-filter}, with $D_0=I$ and
$D_j=(1-\delta)\operatorname{diag}(\mathbb E[\keep(z,j-1)])$
for $j\ge1$ as in \Cref{subsec:tech-recursion}.
Put $K_i=D_i^{1/2}M^tD_i^{1/2}$.
For every stage $i\ge0$ and $f\in\mathbb R^V$, define
\begin{equation}\label{eq:preservation-energy}
\begin{aligned}
 \mathcal E_i(f):={}&
 \left(\|f\|_2^2-\sum_{\boldsymbol{\sigma}}
                   \|(F_iD_i^{1/2}f)_{\boldsymbol{\sigma}}\|_2^2\right)+\underbrace{\sum_{\boldsymbol{\sigma}:\,\theta(\boldsymbol{\sigma})>0}
                   \|(F_iD_i^{1/2}f)_{\boldsymbol{\sigma}}\|_2^2}_{\text{supercritical leaves}},
\end{aligned}
\end{equation}
where both sums range over $\boldsymbol{\sigma}\in\{\texttt{L},\texttt{H}\}^i$.
Here $(F_iD_i^{1/2}f)_{\boldsymbol{\sigma}}\in\mathbb R^V$ denotes the block corresponding to filter path $\boldsymbol{\sigma}$.
A leaf is supercritical if some prefix contains more than
an $a$-fraction of high-pass symbols, equivalently if
$\theta(\boldsymbol{\sigma})>0$.  Then
\[
\begin{aligned}
 0\le\|f\|_2^2-\|F_iD_i^{1/2}f\|_{\mathrm F,w}^2
 &\le\mathcal E_i(f)\le\frac5a\|\sqrt{I-K_i^2}f\|_2^2.
\end{aligned}
\]
\end{lemma}

\begin{remark}[An eigenvector of $K$]
\label{rem:preservation-eigenvector}
The proof of \Cref{lem:preservation} applies to any diagonal sequence
$I=D_0\succeq D_1\succeq D_2\succeq\cdots\succeq0$,
with $F_i$ constructed from that sequence as in \Cref{def:tech-filter}.
For this example, we will therefore take $D_j=I$ for every $j$, fix $i\ge1$, and write $K=M^t$.
In this case, the upper bound in \Cref{lem:preservation} is the same
for every $i$. For an eigenvector, we can improve the factor $5/a$ to $1/a$.
Moreover, we will see that the dependence on $1/a$ is necessary.

Let $Kf_\lambda=\lambda f_\lambda$, where $\lambda\in[0,1]$ and
$\|f_\lambda\|_2=1$, and put $p=1-\lambda^2$.
For a filter path $\boldsymbol{\sigma}$ containing $k$ high-pass symbols,
\begin{equation}\label{eq:preservation-eigenvector-word-probability}
 \|(F_if_\lambda)_{\boldsymbol{\sigma}}\|_2^2
 =\lambda^{2(i-k)}(1-\lambda^2)^k=(1-p)^{i-k}p^k.
\end{equation}
We can view the numbers $\|(F_if_\lambda)_{\boldsymbol{\sigma}}\|_2^2$
as a probability distribution on filter paths: choose each symbol independently,
with probability $p$ for $\texttt{H}$ and $1-p$ for $\texttt{L}$.
The number of $\texttt{H}$ symbols then has the binomial distribution
with parameters $i$ and $p$, so the typical counts are
\[
 \#\texttt{H}\approx pi,\qquad \#\texttt{L}\approx(1-p)i.
\]
We will now bound $1-\|F_if_\lambda\|_{\mathrm F,w}^2$ by
$\mathcal E_i(f_\lambda)$.
Let $Z_1,\ldots,Z_i$ be independent Bernoulli-$p$ variables, with
$Z_r=1$ when $\sigma_{i-r+1}=\texttt H$ and $Z_r=0$ otherwise.
Put $N_h=\sum_{r=1}^hZ_r$, with $N_0=0$, so $N_h$ counts the high-pass
symbols in the first $h$ positions.
Since $D_i=I$ and
$\|f_\lambda\|_2^2=\sum_{\boldsymbol{\sigma}}\|(F_if_\lambda)_{\boldsymbol{\sigma}}\|_2^2=1$,
the first parenthesized term in \Cref{eq:preservation-energy} is zero.
The remaining sum is over filter paths with $\theta(\boldsymbol{\sigma})>0$.
Recall that \Cref{eq:tech-allowance} defined the filter path weights used in
collisions and in the weighted norm, reducing the weight of filter paths with
too many high-pass symbols in some prefix:
\[
 \theta(\boldsymbol\sigma)
 =\max_{0\le h\le i}
   \left(|\sigma_i\cdots\sigma_{i-h+1}|-ah\right)_+,
 \qquad
 \omega(\boldsymbol\sigma)=a^{40\theta(\boldsymbol\sigma)},
\]
where $|\sigma_i\cdots\sigma_{i-h+1}|$ counts high-pass symbols and
$(x)_+=\max\{x,0\}$.
For our random filter path, this count is $N_h$, so
$\theta(\boldsymbol\sigma)>0$ exactly when $N_h>ah$ for some
$1\le h\le i$. Each summand is the probability of that filter path, so
\begin{equation}\label{eq:preservation-energy-probability}
 \mathcal E_i(f_\lambda)
 =\sum_{\boldsymbol{\sigma}:\,\theta(\boldsymbol{\sigma})>0}
   \|(F_if_\lambda)_{\boldsymbol{\sigma}}\|_2^2
 =\Pr\!\left[\max_{1\le h\le i}\frac{N_h}{h}>a\right].
\end{equation}
For the weighted norm, we multiply the probability of each filter path
by its weight $\omega(\boldsymbol\sigma)$ and sum. Consequently,
\begin{equation}\label{eq:preservation-eigenvector-loss}
\begin{aligned}
 1-\|F_if_\lambda\|_{\mathrm F,w}^2
 &=\sum_{\boldsymbol\sigma}(1-\omega(\boldsymbol\sigma))
       \|(F_if_\lambda)_{\boldsymbol\sigma}\|_2^2=1-\mathbb E\!\left[
 a^{40\max_{0\le h\le i}(N_h-ah)_+}
 \right].
\end{aligned}
\end{equation}
Here the expectation is over the independent Bernoulli-$p$ variables
$Z_1,\ldots,Z_i$, with $p=1-\lambda^2$ and $N_h=\sum_{r=1}^h Z_r$.
Since $0<\omega(\boldsymbol\sigma)\le1$ and
$\omega(\boldsymbol\sigma)=1$ when $\theta(\boldsymbol\sigma)=0$,
only supercritical filter paths contribute to the sum, each with
coefficient at most one. Thus the decrease in squared norm is at most
$\mathcal E_i(f_\lambda)$.

We will now prove the final inequality in
\[
 0\le1-\|F_if_\lambda\|_{\mathrm F,w}^2
 \le\mathcal E_i(f_\lambda)
 \le\min\{1,p/a\}.
\]
We examine the fractions $N_i/i,N_{i-1}/(i-1),\ldots,N_1$ in that order,
successively conditioning on
\[
 N_i,\qquad (N_i,Z_i),\qquad (N_i,Z_i,Z_{i-1}),\quad\ldots.
\]
For example, conditioning on $N_i=k$ restricts us to filter paths with exactly
$k$ high-pass symbols. Conditioning additionally on $Z_i=1$ restricts
us to those ending in a high-pass symbol, so their first $i-1$ positions
contain exactly $k-1$ high-pass symbols.
In general, conditioning on $(N_i,Z_i,\ldots,Z_{h+1})$ is equivalent
to conditioning on $(N_h,Z_{h+1},\ldots,Z_i)$, since
$N_h=N_i-\sum_{r=h+1}^iZ_r$.
Under this conditioning, all arrangements of $N_h$ ones among the
first $h$ positions are equally likely, so
\[
 \Pr[Z_h=1\mid N_h,Z_{h+1},\ldots,Z_i]=\frac{N_h}{h}.
\]
Since $N_{h-1}=N_h-Z_h$, for $h\ge2$ this gives
\[
 \mathbb E\!\left[
 \frac{N_{h-1}}{h-1}\,\middle|\,N_h,Z_{h+1},\ldots,Z_i
 \right]
 =\frac{N_h-N_h/h}{h-1}=\frac{N_h}{h}.
\]
Thus, in this order, the fractions form a nonnegative martingale.
The final fraction is $N_1=Z_1$, with $\mathbb E[N_1]=p$, so
Doob's maximal inequality (\Cref{thm:doob-maximal}) gives
\[
 \Pr\!\left[\max_{1\le h\le i}\frac{N_h}{h}>a\right]
 \le\frac{\mathbb E[N_1]}{a}=\frac pa.
\]
Consequently, by \Cref{eq:preservation-energy-probability},
\[
 1-\|F_if_\lambda\|_{\mathrm F,w}^2
 \le\mathcal E_i(f_\lambda)
 \le\frac{1-\lambda^2}{a}
 =\frac1a\|\sqrt{I-K^2}f_\lambda\|_2^2.
\]

To see why the factor $1/a$ is necessary, suppose $M^t$ has a unit
eigenvector $f_\lambda$ with $\lambda=\sqrt{1-a}$, so $p=a$, and take
$i\ge m:=\lfloor1/(2a)\rfloor$.
Filter paths $\boldsymbol\sigma$ containing an $\texttt{H}$ among their first
$m$ symbols satisfy $\theta(\boldsymbol\sigma)\ge1-am\ge1/2$ and hence
$\omega(\boldsymbol\sigma)\le a^{20}$.
By \Cref{eq:preservation-eigenvector-word-probability}, the squared block
norm $\|(F_if_\lambda)_{\boldsymbol\sigma}\|_2^2$ is the probability of
that filter path. Summing over these filter paths gives
\[
\begin{aligned}
 \sum_{\boldsymbol\sigma:\,|\sigma_i\cdots\sigma_{i-m+1}|\ge1}
 \|(F_if_\lambda)_{\boldsymbol\sigma}\|_2^2
 &=\Pr[N_m\ge1]=1-\prod_{r=1}^m\Pr[Z_r=0]=1-(1-a)^m,
\end{aligned}
\]
since $N_m=0$ means $Z_1=\cdots=Z_m=0$, and these variables are
independent with $\Pr[Z_r=0]=1-a$.
Thus \Cref{eq:preservation-eigenvector-loss} gives, for sufficiently small $a$,
\[
\begin{aligned}
 1-\|F_if_\lambda\|_{\mathrm F,w}^2
 &\ge(1-a^{20})
 \sum_{\boldsymbol\sigma:\,|\sigma_i\cdots\sigma_{i-m+1}|\ge1}
 \|(F_if_\lambda)_{\boldsymbol\sigma}\|_2^2=(1-a^{20})\bigl[1-(1-a)^m\bigr]
 \ge\frac1{4a}\|\sqrt{I-K^2}f_\lambda\|_2^2.
\end{aligned}
\]
\end{remark}

\begin{proof}[Proof of \Cref{lem:preservation}]
\leavevmode
\paragraph{Lower bound.}
By \resultpartref{clm:noise-contractions}{item:noise-damped-contractions}
and $\omega(\boldsymbol\sigma)\le1$,
\[
 \|F_iD_i^{1/2}f\|_{\mathrm F,w}^2
 \le\|F_iD_i^{1/2}f\|_2^2
 \le\|f\|_2^2.
\]

\paragraph{Upper bound.}
The cases $i=0$ and $f=0$ are immediate.
By homogeneity, assume $i\ge1$ and $\|f\|_2=1$.

For $j\ge1$, let $R_j=(D_{j-1}^{1/2})^+D_j^{1/2}$.
This is a diagonal contraction, and $K_j=R_jK_{j-1}R_j$.
Applying \Cref{eq:Frecursion} at stage $j$ to $f$ and substituting
$D_j^{1/2}=D_{j-1}^{1/2}R_j$ gives
\begin{equation}\label{eq:Frecursion-local}
 F_jD_j^{1/2}f
 =\bigl(F_{j-1}D_{j-1}^{1/2}\bigr)\bigl(R_jK_jf\bigr)
 \;\oplus\;
 \bigl(F_{j-1}D_{j-1}^{1/2}\bigr)
 \bigl(R_j\sqrt{I-K_j^2}\,f\bigr).
\end{equation}
The two blocks are indexed by filter paths beginning with $\texttt{L}$
and $\texttt{H}$, respectively.

\paragraph{The filter recursion tree.}
Let $\mathcal B$ be the full binary tree of depth $i$, with nodes indexed
by filter paths in $\bigcup_{r=0}^i\{\texttt{L},\texttt{H}\}^r$.
The root is at stage $i$, and the leaves are at stage $0$.
A filter path $\boldsymbol\sigma$ of length $r$ labels
a node at depth $r$ and remaining stage $j=i-r$.
For each $j=1,\ldots,i$, the two edges from a node at stage $j$ to its children
at stage $j-1$ are labeled with the following matrices:
\[
 \texttt{L}\text{ edge}:\quad R_jK_j,
 \qquad
 \texttt{H}\text{ edge}:\quad R_j\sqrt{I-K_j^2}.
\]
Starting with $h_\varnothing=f$ at the root, apply these matrices
successively along each path from the root.
The resulting vector at node $\boldsymbol\sigma$ is
$h_{\boldsymbol\sigma}\in\mathbb R^V$; explicitly, at stage $j$,
\[
 h_{\boldsymbol\sigma\texttt{L}}=R_jK_jh_{\boldsymbol\sigma},
 \qquad
 h_{\boldsymbol\sigma\texttt{H}}
 =R_j\sqrt{I-K_j^2}\,h_{\boldsymbol\sigma}.
\]
Thus $h_{\boldsymbol\sigma}$ includes every matrix along the path to
$\boldsymbol\sigma$, applied in order to $f$.
By repeatedly applying \Cref{eq:Frecursion-local} and using $F_0=D_0=I$,
the direct sum of the vectors at all leaves is
\[
 F_iD_i^{1/2}f
 =\bigoplus_{\boldsymbol\sigma\in\{\texttt{L},\texttt{H}\}^i}
 h_{\boldsymbol\sigma}.
\]

Before applying $R_j$, the squared norms of $K_jh_{\boldsymbol\sigma}$
and $\sqrt{I-K_j^2}\,h_{\boldsymbol\sigma}$ sum to
$\|h_{\boldsymbol\sigma}\|_2^2$.
Since $R_j$ is a contraction, the decrease in squared norm at this node is
\[
 \|h_{\boldsymbol\sigma}\|_2^2
 -\|h_{\boldsymbol\sigma\texttt{L}}\|_2^2
 -\|h_{\boldsymbol\sigma\texttt{H}}\|_2^2\ge0.
\]

\paragraph{A bound using the subcritical leaves.}
Call a leaf $\boldsymbol{\sigma}$ \emph{subcritical} if
$\theta(\boldsymbol{\sigma})=0$, equivalently if
$|\sigma_i\cdots\sigma_{i-r+1}|\le ar$ for every $0\le r\le i$;
call it \emph{supercritical} otherwise.
By \Cref{eq:tech-allowance}, every subcritical leaf has filter path weight
$\omega(\boldsymbol{\sigma})=a^{40\theta(\boldsymbol{\sigma})}=1$
in the weighted norm $\|\cdot\|_{\mathrm F,w}$.
The supercritical leaves contribute nonnegative terms, so the squared
weighted norm is at least the sum of squared norms of the subcritical leaves.
Hence
\begin{equation}\label{eq:preservation-tree-loss}
\begin{aligned}
 0\le1-\|F_iD_i^{1/2}f\|_{\mathrm F,w}^2
 &\le\mathcal E_i(f)=\left(1-\sum_{\boldsymbol{\sigma}}\|h_{\boldsymbol{\sigma}}\|_2^2\right)
   +\sum_{\boldsymbol{\sigma}:\,\theta(\boldsymbol{\sigma})>0}
         \|h_{\boldsymbol{\sigma}}\|_2^2=1-\sum_{\boldsymbol{\sigma}:\,\theta(\boldsymbol{\sigma})=0}
         \|h_{\boldsymbol{\sigma}}\|_2^2.
\end{aligned}
\end{equation}
All sums here are over leaves of $\mathcal B$.

\paragraph{A random path representing squared energy.}
Consider an auxiliary random path on $\mathcal B$, sampled as follows.
At an internal node $\boldsymbol{\sigma}$ with input
$h=h_{\boldsymbol{\sigma}}$ and remaining stage $j$, choose
$\texttt{L}$ or $\texttt{H}$ with probabilities
\[
 \frac{\|K_jh\|_2^2}{\|h\|_2^2},
 \qquad
 \frac{\|\sqrt{I-K_j^2}\,h\|_2^2}{\|h\|_2^2},
\]
respectively. Conditional on the choice $b$, continue to that child
with probability
\[
 \begin{cases}
 \|h_{\boldsymbol{\sigma}\texttt{L}}\|_2^2/\|K_jh\|_2^2,
       &b=\texttt{L},\\[2pt]
 \|h_{\boldsymbol{\sigma}\texttt{H}}\|_2^2/
       \|\sqrt{I-K_j^2}\,h\|_2^2,
       &b=\texttt{H};
 \end{cases}
\]
otherwise terminate the path.
The probability of moving from $\boldsymbol{\sigma}$ to
$\boldsymbol{\sigma}b$ is therefore
$\|h_{\boldsymbol{\sigma}b}\|_2^2/\|h_{\boldsymbol{\sigma}}\|_2^2$.
Since $\|h_\varnothing\|_2^2=\|f\|_2^2=1$, multiplying the transition
probabilities along a path and cancelling consecutive squared norms gives
\begin{equation}\label{eq:preservation-leaf-probability}
 \Pr[\text{reach leaf }\boldsymbol{\sigma}]
 =\|h_{\boldsymbol{\sigma}}\|_2^2.
\end{equation}
The events of reaching distinct leaves are disjoint, and every path
either terminates or reaches a leaf.
Thus \Cref{eq:preservation-tree-loss,eq:preservation-leaf-probability} give
\begin{equation}\label{eq:preservation-bad-path}
\begin{aligned}
 \mathcal E_i(f)
 &=1-\sum_{\boldsymbol\sigma:\,\theta(\boldsymbol\sigma)=0}
       \|h_{\boldsymbol\sigma}\|_2^2=1-\sum_{\boldsymbol\sigma:\,\theta(\boldsymbol\sigma)=0}
       \Pr[\text{reach leaf }\boldsymbol\sigma]\\
 &=1-\Pr[\text{arrival at a subcritical leaf}]=\Pr[\text{termination/arrival at a supercritical leaf}].
\end{aligned}
\end{equation}

\paragraph{The conditional high-pass probability.}
Let $\mathcal F_r$ record all branch choices and continuation or termination
decisions made in the first $r$ steps.
For $0\le r\le i$, if the path reaches a node $\boldsymbol\sigma$
at depth $r$ without terminating, put $h=h_{\boldsymbol\sigma}$ and
$j=i-r$, and define
\[
 p_r=\frac{\|h\|_2^2-\|K_jh\|_2^2}{\|h\|_2^2}.
\]
Set $p_r=1$ after termination. If the path has reached an internal node
($r<i$), the sampling rule gives
\[
 \Pr[\text{step }r+1\text{ chooses }\texttt{H}\mid\mathcal F_r]
 =\frac{\|\sqrt{I-K_j^2}\,h\|_2^2}{\|h\|_2^2}=p_r.
\]
Thus the conditioning fixes the path to $\boldsymbol\sigma$ and the vector
$h$; only the next branch choice is random in this probability.
We claim that $(p_r)_{r=0}^i$ is a nonnegative supermartingale.

Suppose the path has reached $\boldsymbol\sigma$ at depth $r<i$.
All sums below are over $b\in\{\texttt{L},\texttt{H}\}$.
The transition probabilities are
\[
\begin{aligned}
 \Pr[\text{termination at step }r+1\mid\mathcal F_r]
 =\frac{\|h\|_2^2-\sum_b\|h_{\boldsymbol\sigma b}\|_2^2}{\|h\|_2^2},\quad\Pr[\text{reach child }\boldsymbol\sigma b\mid\mathcal F_r]
 =\frac{\|h_{\boldsymbol\sigma b}\|_2^2}{\|h\|_2^2}.
\end{aligned}
\]
Using the definition of $p_{r+1}$, we obtain
\begin{equation}\label{eq:preservation-frequency-supermartingale}
\begin{aligned}
 \mathbb E[p_{r+1}\mid\mathcal F_r]
 &=\frac{\|h\|_2^2-\sum_b\|h_{\boldsymbol\sigma b}\|_2^2}{\|h\|_2^2}\cdot1+\sum_{b:\,\|h_{\boldsymbol\sigma b}\|_2>0}
 \frac{\|h_{\boldsymbol\sigma b}\|_2^2}{\|h\|_2^2}
 \frac{\|h_{\boldsymbol\sigma b}\|_2^2-\|K_{j-1}h_{\boldsymbol\sigma b}\|_2^2}
      {\|h_{\boldsymbol\sigma b}\|_2^2}\\
 &=1-\frac{\sum_b\|K_{j-1}h_{\boldsymbol\sigma b}\|_2^2}{\|h\|_2^2}
 \le1-\frac{\sum_b\|R_jK_{j-1}h_{\boldsymbol\sigma b}\|_2^2}{\|h\|_2^2}\\
 &=1-\frac{\|K_j^2h\|_2^2+\|K_j\sqrt{I-K_j^2}\,h\|_2^2}{\|h\|_2^2}=1-\frac{\|K_jh\|_2^2}{\|h\|_2^2}=p_r.
\end{aligned}
\end{equation}
The inequality in \Cref{eq:preservation-frequency-supermartingale}
uses that $R_j$ is a contraction. The next equality substitutes
$h_{\boldsymbol\sigma\texttt{L}}=R_jK_jh$ and
$h_{\boldsymbol\sigma\texttt{H}}=R_j\sqrt{I-K_j^2}\,h$, and uses
$R_jK_{j-1}R_j=K_j$.
Since $K_j$ commutes with $\sqrt{I-K_j^2}$,
\[
 \|K_j^2h\|_2^2+\|K_j\sqrt{I-K_j^2}\,h\|_2^2
 =h^\top\bigl(K_j^4+K_j^2(I-K_j^2)\bigr)h
 =\|K_jh\|_2^2.
\]
After termination, $p_r$ stays equal to one, so the
supermartingale assertion also holds there.
\paragraph{Bounding high-frequency prefixes.}
Let $\nu$ be the first $r\in\{0,\ldots,i\}$ with $p_r>a/2$,
with $\nu=\infty$ if there is no such $r$.
The event $\{\nu>r\}=\bigcap_{s=0}^r\{p_s\le a/2\}$ is determined
by $\mathcal F_r$. Summing the increments of $p_r$ only until
$\min\{\nu,i\}$, we obtain
\begin{equation}\label{eq:preservation-stopped-expectation}
\begin{aligned}
 \mathbb E[p_{\min\{\nu,i\}}]
 =p_0+\sum_{r=0}^{i-1}
   \mathbb E\!\left[\mathbbm{1}_{\{\nu>r\}}(p_{r+1}-p_r)\right]=p_0+\sum_{r=0}^{i-1}
   \mathbb E\!\left[\mathbbm{1}_{\{\nu>r\}}
     \bigl(\mathbb E[p_{r+1}\mid\mathcal F_r]-p_r\bigr)\right]
 \le p_0.
\end{aligned}
\end{equation}
The last inequality uses the supermartingale bound
$\mathbb E[p_{r+1}\mid\mathcal F_r]\le p_r$ proved in
\Cref{eq:preservation-frequency-supermartingale}.
On $\{\nu\le i\}$ we have $p_{\min\{\nu,i\}}=p_\nu>a/2$,
whereas on $\{\nu>i\}$ we have $p_{\min\{\nu,i\}}=p_i\ge0$.
Thus $\frac a2\mathbbm{1}_{\{\nu\le i\}}\le p_{\min\{\nu,i\}}$.
Taking expectations and using \Cref{eq:preservation-stopped-expectation} gives
\begin{equation}\label{eq:preservation-large-frequency}
 \Pr[\nu\le i]
 \le\frac2a\mathbb E[p_{\min\{\nu,i\}}]
 \le\frac{2p_0}{a}.
\end{equation}
If the path terminates during step $r+1$, where $0\le r<i$,
then $p_{r+1}=1>a/2$. Thus $\nu\le r+1\le i$, so the event
$\{\nu\le i\}$ includes every terminated path.

For $1\le r\le i$, define
\[
 Y_r=\mathbbm{1}_{\{\nu\ge r\}}
       \mathbbm{1}_{\{\text{step }r\text{ chooses }\texttt{H}\}},
 \qquad N_\ell=\sum_{r=1}^\ell Y_r,\qquad N_0=0.
\]
Thus $N_\ell$ counts the high-pass choices made in the first $\ell$ steps,
up to and including step $\nu$; choices after $\nu$ are not counted.
If the path has terminated before step $r$, we define the second
indicator to be zero, since no further branch choice is made.
If the path terminates during step $r$, the indicator still
records the branch choice made at that step.
The event $\{\nu\ge r\}$ is determined by $\mathcal F_{r-1}$,
and on this event $p_{r-1}\le a/2$. Hence
\[
 \mathbb E[Y_r\mid\mathcal F_{r-1}]
 =\mathbbm{1}_{\{\nu\ge r\}}p_{r-1}\le a/2.
\]
Define $Q_\ell\coloneqq2^{N_\ell-a\ell}$ for $0\le\ell\le i$.
Then $(Q_\ell)_{\ell=0}^i$ is a nonnegative supermartingale: indeed,
\[
\begin{aligned}
 \mathbb E[Q_\ell\mid\mathcal F_{\ell-1}]
 &=Q_{\ell-1}2^{-a}\bigl(1+\mathbb E[Y_\ell\mid\mathcal F_{\ell-1}]\bigr)\le Q_{\ell-1}2^{-a}(1+a/2)\le Q_{\ell-1}.
\end{aligned}
\]
The last inequality uses $1+a/2\le2^a$.

Let $T$ be the first $r$ with $Y_r=1$, with $T=\infty$ if there is none.
Since $(p_r)$ is a supermartingale,
\[
 \Pr[T=r]\le\Pr[Y_r=1]\le\mathbb E[p_{r-1}]\le p_0.
\]
On $\{T=r\}$, no prefix has crossed the threshold before $r$,
and $Q_r=2^{1-ar}$. Conditional on $\mathcal F_r$, the maximal
inequality for a nonnegative supermartingale bounds the probability
of a subsequent crossing of $Q_\ell>1$, including at $\ell=r$, by
$\min\{1,2^{1-ar}\}$. Therefore
\begin{equation}\label{eq:preservation-prefix-tail}
\begin{aligned}
 \Pr[\exists\ell\le i:N_\ell>a\ell]
 &\le p_0\sum_{r=1}^i\min\{1,2^{1-ar}\}\le p_0\int_0^\infty\min\{1,2^{1-ax}\}\,dx=\left(1+\frac1{\ln2}\right)\frac{p_0}{a}
 \le\frac{3p_0}{a}.
\end{aligned}
\end{equation}
The second inequality bounds the sum by the integral of the
decreasing summand.

\paragraph{Putting it together.}
On $\{\nu>i\}$, the path reaches a leaf and $N_\ell$ counts its actual
high-pass choices in every prefix. Thus a terminated path or a
supercritical leaf requires either $\nu\le i$ or $N_\ell>a\ell$ for some $\ell$.
Hence $\mathcal E_i(f)$ is at most the sum of the two probabilities
bounded in \Cref{eq:preservation-large-frequency,eq:preservation-prefix-tail}:
\[
 \mathcal E_i(f)
 \le\Pr[\nu\le i]+\Pr[\exists\ell\le i:N_\ell>a\ell]
 \le\frac{2p_0}{a}+\frac{3p_0}{a}=\frac{5p_0}{a}.
\]
At the root, $h_\varnothing=f$ and $\|f\|_2=1$, so
$p_0=1-\|K_if\|_2^2=\|\sqrt{I-K_i^2}f\|_2^2$.
Substitution proves the desired upper bound for unit vectors;
homogeneity gives it for every $f$.
\end{proof}

\subsection{Preserving the cluster center}
\begin{definition}[Walk restricted to a cluster]
\label{def:noise-restricted-walk}
For $C\in\mathcal C$, define
\[
 M_{C\times C}:=(M_{vu})_{v,u\in C}\in\mathbb R^{C\times C}.
\]
In particular, for every $u\in C$, $(M_{C\times C})_{uu}=M_{uu},\qquad
 \sum_{v\in C}(M_{C\times C})_{vu}
 =1-\sum_{v\notin C}M_{vu}.$
\end{definition}

\begin{definition}[Walks confined to clusters]
\label{def:noise-confined-block}
Define $M^\circ\in\mathbb R^{V\times V}$ by
\[
 (M^\circ)_{vu}=
 \begin{cases}
 M_{vu},&u,v\in C\text{ for some }C\in\mathcal C,\\
 0,&\text{otherwise}.
 \end{cases}
\]
In other words, $M^\circ=\sum_{C\in\mathcal C}M_{C\times C}$,
where each summand is extended by zero outside $C\times C$ to a matrix
in $\mathbb R^{V\times V}$.
\end{definition}

\begin{lemma}[Spielman--Teng~{\cite[proof of Proposition~2.5]{spielman2013local}}]
\label{lem:average-exit}
For every cluster $C$,
\[
 \sum_{u\in C,v\in V}\bigl(M^t-(M^\circ)^t\bigr)_{vu}
 \le\epsilon t|C|,
 \qquad
 \frac1{|C|}\sum_{u\in C}
     \Pr_u[\text{exit }C\text{ by time }t]\le\epsilon t.
\]
\end{lemma}
\begin{proof}
For the $1/2$-lazy random walk on an undirected graph $H$, the proof of
\cite[Proposition~2.5]{spielman2013local} gives, for every integer $t\ge0$
and every set $S$ with $\sum_{v\in S}\deg_H(v)>0$,
\begin{equation}\label{eq:average-exit-degree-weighted}
 \sum_{u\in S}\frac{\deg_H(u)}{\sum_{v\in S}\deg_H(v)}
     \Pr_u[\text{exit }S\text{ by time }t]
 \le\frac{t|\partial_H S|}{2\sum_{v\in S}\deg_H(v)}.
\end{equation}
The left-hand side is the probability of leaving $S$ within $t$ steps
when the starting vertex in $S$ is chosen proportionally to its degree;
$\partial_H S$ is the set of edges with exactly one endpoint in $S$.
Apply \Cref{eq:average-exit-degree-weighted} with $S=C$ and $H=G$.
Since $G$ is $d$-regular, the starting distribution on $C$ is uniform.
Using
\resultpartref{def:noise-model}{item:noise-model-outer}, we obtain
\[
 \frac1{|C|}\sum_{u\in C}
     \Pr_u[\text{exit }C\text{ by time }t]
 \le\frac{t|\partial_G C|}{2d|C|}
 \le\frac{\epsilon t}{2}\le\epsilon t.
\]
By \Cref{def:noise-confined-block}, $(M^\circ)^t$ counts
exactly the walks that stay in their starting cluster.
Thus the matrix bound is the same statement multiplied by $|C|$.
\end{proof}

Recall from \Cref{lem:preservation} that, for
$K_i=D_i^{1/2}M^tD_i^{1/2}$,
\[
 \|f\|_2^2-\|F_iD_i^{1/2}f\|_{\mathrm F,w}^2
 \le\frac5a\|\sqrt{I-K_i^2}f\|_2^2.
\]
In the next claim, think of $P=M^t$ and $D=D_i$, so $K=K_i$.
To bound $\|\sqrt{I-K_i^2}f\|_2^2$, it suffices to bound
$f^\top(I-D_i)f$ and $f^\top(I-M^t)f$ separately.
For $f=u_C$, we will bound the first term by the average diagonal loss
on $C$ and the second by \Cref{lem:average-exit}, using the sparse boundary of $C$.

\begin{claim}[Decrease in squared norm under diagonal scaling]
\label{lem:diagonal-damping-loss}
Let $P\in\mathbb R^{V\times V}$ be symmetric with
$0\preceq P\preceq I$, and let $D\in\mathbb R^{V\times V}$
be diagonal with entries in $[0,1]$.
Set $K=D^{1/2}PD^{1/2}$. Then, for every $f\in\mathbb R^V$,
\[
 \|\sqrt{I-K^2}f\|_2^2
 \le8f^\top(I-D)f+4f^\top(I-P)f.
\]
Both terms on the right are nonnegative, since $I-D,I-P\succeq0$.
\end{claim}

\begin{proof}
Since $0\preceq I-P\preceq I$, for every $f$ we have
\[
\begin{aligned}
 \|\sqrt{I-P}\,D^{1/2}f\|_2^2
 &=\|\sqrt{I-P}\,(f-(I-D^{1/2})f)\|_2^2\le2\|\sqrt{I-P}\,f\|_2^2
       +2\|\sqrt{I-P}\,(I-D^{1/2})f\|_2^2\\
 &\le2f^\top(I-P)f+2\|(I-D^{1/2})f\|_2^2.
\end{aligned}
\]
The diagonal entries of $D$ lie in $[0,1]$, so
$(I-D^{1/2})^2\preceq I-D^{1/2}$,
$I-D\preceq2(I-D^{1/2})$, and $I-D^{1/2}\preceq I-D$.
Using $I-K=I-D+D^{1/2}(I-P)D^{1/2}$ and the bound on
$\|\sqrt{I-P}\,D^{1/2}f\|_2^2$ above, valid for every $f$, we obtain
\[
\begin{aligned}
 I-K&\preceq I-D+2(I-P)+2(I-D^{1/2})^2\\
 &\preceq4(I-D^{1/2})+2(I-P)
 \preceq4(I-D)+2(I-P).
\end{aligned}
\]
Finally, $0\preceq K\preceq I$ implies
\[
 0\preceq I-K^2\preceq2(I-K)
 \preceq8(I-D)+4(I-P).
\]
Taking the quadratic form at $f$ gives the stated bound on
$\|\sqrt{I-K^2}f\|_2^2$.
\end{proof}

The following corollary shows that if the discounted expected keep scores
$D_i(u,u)$ stay close to one on average over $C$, then $F_i$ approximately
preserves the norm of the cluster mean $u_C$.
We first apply \Cref{lem:preservation} to bound
$\|F_iD_i^{1/2}u_C\|_{\mathrm F,w}$.
We then remove $D_i^{1/2}$ by the triangle inequality, bounding the correction
$F_i(I-D_i^{1/2})u_C$  in
\resultpartref{clm:noise-contractions}{item:noise-full-filter-bound}.

\begin{corollary}[Preservation of a cluster mean]
\label{cor:preservation-cluster}
For every cluster $C$ and stage $i\ge0$,
if $|C|^{-1}\sum_{u\in C}(1-D_i(u,u))\le\beta$, then the following bounds hold.
\begin{enumerate}[label=\textbf{(\arabic*)},ref=\arabic*,leftmargin=*]
\item\label{item:cluster-preservation-damped} \textbf{Preservation of the cluster mean with the factor $D_i^{1/2}$.}
\[
 0 \leq \frac1{|C|}-\|F_iD_i^{1/2}u_C\|_{\mathrm F,w}^2
 \le\frac{48\beta+24\epsilon t}{a|C|}.
\]
\item\label{item:cluster-preservation-full} \textbf{Preservation of the cluster mean.}
Consequently,
\[
 \frac{1-(48\beta+24\epsilon t)/a-3\sqrt\beta}{|C|}\le\|F_iu_C\|_{\mathrm F,w}^2\le\frac{1+9a^{40}}{|C|}.
\]
\end{enumerate}
\end{corollary}

\begin{proof}
\leavevmode
\paragraph{Proving {\bf (1)}}
Put $K_i=D_i^{1/2}M^tD_i^{1/2}$.
By \Cref{lem:preservation} and \Cref{lem:diagonal-damping-loss},
applied with $P=M^t$, $D=D_i$, and $f=u_C$,
\begin{equation}\label{eq:cluster-mean-preservation-reduction}
\begin{aligned}
 0\le\frac1{|C|}-\|F_iD_i^{1/2}u_C\|_{\mathrm F,w}^2
 &\le\frac5a\|\sqrt{I-K_i^2}u_C\|_2^2\\
 &\le\frac{40}{a}u_C^\top(I-D_i)u_C
       +\frac{20}{a}u_C^\top(I-M^t)u_C.
\end{aligned}
\end{equation}
Since $u_C=\1_C/|C|$ and $D_i$ is diagonal, the assumption gives
\begin{equation}\label{eq:cluster-mean-damping-loss}
 u_C^\top(I-D_i)u_C
 =\frac1{|C|^2}\sum_{u\in C}(1-D_i(u,u))\le\frac{\beta}{|C|}.
\end{equation}
Moreover, stochasticity of $M$ and \Cref{lem:average-exit} imply
\begin{equation}\label{eq:cluster-mean-walk-loss}
\begin{aligned}
 u_C^\top(I-M^t)u_C
 &=\frac1{|C|^2}\sum_{u\in C,v\notin C}(M^t)_{vu}\le\frac1{|C|^2}\sum_{u\in C}\Pr_u[\text{exit }C\text{ by time }t]
 \le\frac{\epsilon t}{|C|}.
\end{aligned}
\end{equation}
Substituting \Cref{eq:cluster-mean-damping-loss,eq:cluster-mean-walk-loss}
into \Cref{eq:cluster-mean-preservation-reduction} gives
\[
 0\le\frac1{|C|}-\|F_iD_i^{1/2}u_C\|_{\mathrm F,w}^2
 \le\frac{40\beta+20\epsilon t}{a|C|}
 \le\frac{48\beta+24\epsilon t}{a|C|}.
\]

\paragraph{Proving {\bf (2)}}
To transfer the lower bound from $F_iD_i^{1/2}u_C$  to $F_iu_C$, write
\[
 F_iu_C=F_iD_i^{1/2}u_C+F_i(I-D_i^{1/2})u_C.
\]
By \resultpartref{clm:noise-contractions}{item:noise-full-filter-bound},
applied with $f=(I-D_i^{1/2})u_C$,
\begin{equation}\label{eq:cluster-mean-damping-perturbation}
\begin{aligned}
 \|F_i(I-D_i^{1/2})u_C\|_{\mathrm F,w}^2
 &\le(1+9a^{40})\|(I-D_i^{1/2})u_C\|_2^2
 \le2\|(I-D_i^{1/2})u_C\|_2^2\\
 &=2u_C^\top(I-D_i^{1/2})^2u_C
 \le2u_C^\top(I-D_i)u_C\le\frac{2\beta}{|C|}.
\end{aligned}
\end{equation}
Here $a\le10^{-4}$ gives $1+9a^{40}\le2$.
The diagonal comparison $(I-D_i^{1/2})^2\preceq I-D_i$ follows
from $(1-\sqrt d)^2\le1-d$ for $d\in[0,1]$, and the final
inequality is \Cref{eq:cluster-mean-damping-loss}.
Also, \textbf{(1)} gives $\|F_iD_i^{1/2}u_C\|_{\mathrm F,w}\le1/\sqrt{|C|}$.
Expanding the squared norm of the decomposition above and applying
Cauchy--Schwarz, we obtain
\[
\begin{aligned}
 \|F_iu_C\|_{\mathrm F,w}^2
 &=\|F_iD_i^{1/2}u_C\|_{\mathrm F,w}^2
   +2\langle F_iD_i^{1/2}u_C,F_i(I-D_i^{1/2})u_C\rangle_w
   +\|F_i(I-D_i^{1/2})u_C\|_{\mathrm F,w}^2\\
 &\ge\|F_iD_i^{1/2}u_C\|_{\mathrm F,w}^2-2\|F_iD_i^{1/2}u_C\|_{\mathrm F,w}\|F_i(I-D_i^{1/2})u_C\|_{\mathrm F,w}\\
 &\ge\frac{1-(48\beta+24\epsilon t)/a-2\sqrt{2\beta}}{|C|}\ge\frac{1-(48\beta+24\epsilon t)/a-3\sqrt\beta}{|C|}.
\end{aligned}
\]
The second inequality uses \textbf{(1)} and
\Cref{eq:cluster-mean-damping-perturbation}.
Finally, applying
\resultpartref{clm:noise-contractions}{item:noise-full-filter-bound}
with $f=u_C$ and using $\|u_C\|_2^2=1/|C|$ gives the upper bound in \textbf{(2)}:
\[
 \|F_iu_C\|_{\mathrm F,w}^2
 \le(1+9a^{40})\|u_C\|_2^2=\frac{1+9a^{40}}{|C|}.
\]
\end{proof}

\section{Variation and geometry within clusters}
\label{sec:local}

Recall that our test checks whether
$\|F_i(\1_u-\1_v)\|_{\mathrm F,w}^2$ is small compared with
$\|F_i\1_u\|_{\mathrm F,w}^2$ and $\|F_i\1_v\|_{\mathrm F,w}^2$
at a suitable stage $i$.
In \Cref{sec:classification}, we will show that, with accurate estimates,
this test correctly classifies pairs outside a small exceptional set
whenever at least one vertex belongs to a cluster
(\resultpartref{lem:noise-one-cluster-decision}{item:noise-one-cluster-correctness}).

Here we prove one direction: typical vertices in the same cluster satisfy
this condition. Our main result, \Cref{cor:noise-cluster-geometry}, shows
that, outside a small exceptional set, the vectors $F_{i_C}\1_u$ for $u\in C$
have comparable norms and pairwise distances much smaller than these norms,
at a stage $i_C$ determined by $|C|$.

\begin{lemma}[Comparable norms and small distances in $C$]
\label{cor:noise-cluster-geometry}
Recall from \Cref{def:noise-model} that
$S=\bigcup_{C\in\mathcal C}C$ is the union of the clusters.
There is an absolute
constant $c_{\mathrm{loc}}>0$ and a deterministic set $B_{\mathrm{clusters}}\subseteq S$
satisfying
\[
 |B_{\mathrm{clusters}}\cap C|\le2c_{\mathrm{loc}}a^{26}|C|
 \qquad\text{for every cluster }C.
\]
Outside $B_{\mathrm{clusters}}$, the deviation from the filtered cluster mean
$F_iu_C$, where $u_C=\1_C/|C|$, is bounded at every stage:
\begin{equation}\label{eq:noise-good-vertex-deviation}
 \left\|F_i\1_u-F_iu_C\right\|_{\mathrm F,w}
 \le\frac{a^{10}}{\sqrt{\alpha^i}}
 \qquad(u\in C\setminus B_{\mathrm{clusters}},\ i\ge1).
\end{equation}
For each $C$, set
\[
 i_C=\max\{1,\lfloor\log_\alpha(a^{10}|C|)\rfloor\}.
\]
Then, for every $u,v\in C\setminus B_{\mathrm{clusters}}$,
\[
 \|F_{i_C}\1_u\|_{\mathrm F,w}^2=\frac{1\pm O(a)}{|C|},
 \qquad
 \|F_{i_C}(\1_u-\1_v)\|_{\mathrm F,w}^2\le\frac{20a^8}{|C|}.
\]
\end{lemma}

\paragraph{Proof outline.}
At each stage, $\keep(u,i)$ multiplies an independent copy of
$\keep(u,i-1)$ by a new factor $\tau_u(i)\in[0,1]$, starting
from $\keep(u,0)=1$. We will show that $\mathbb E[\keep(u,i)]$
remains close to one on average over $u\in C$ while $\alpha^i$
is small compared with $|C|$.

\begin{definition}[Average expected output of \keep{}]
\label{def:average-keep-score}
For a cluster $C$ and stage $i\ge0$, define
\begin{equation}\label{eq:average-keep-score}
 k_i(C)=\frac1{|C|}\sum_{u\in C}\mathbb E[\keep(u,i)].
\end{equation}
\end{definition}

In the proof of
\resultpartref{lem:noise-protection}{item:noise-protected-retention},
we obtain
\begin{equation}\label{eq:noise-retention-profile}
 0\le1-k_i(C)
 \le8192\frac{\alpha^i}{|C|}+32c_{\mathrm{loc}}a^{62}
 \qquad(i\ge1,\ \alpha^i\le|C|).
\end{equation}
In particular, the choice of $c_0$ in \Cref{tab:noise-parameters} gives
\begin{equation}\label{eq:noise-retention-before-scale}
 1-a^2<k_i(C)\le1
 \qquad\text{whenever }\alpha^i\le a^{10}|C|.
\end{equation}

Recall that \Cref{alg:noise-keep} sets
\[
 \tau_u(i)=(1+64\alpha^{2i}s)^{-1/4},
 \qquad
 s=\frac1B\sum_{\ell=1}^B
       \langle X_{u,i,\ell},X'_{u,i,\ell}\rangle_w^2,
\]
where $B=\lceil19200\log(6400\alpha^2)\rceil$ and all $2B$ vectors
are independent copies of $X_{u,i}$.
The expected scaled statistic is the collision moment studied in
\Cref{sec:moments}:
\begin{equation}\label{eq:noise-collision-profile-definition}
 \alpha^{2i}\mathbb E[s]
 =\alpha^{2i}\mathbb E\!\left[
       \langle X_{u,i},X'_{u,i}\rangle_w^2\right]
 =\alpha^{2i}\left\|\mathbb E[X_{u,i}^{\otimes2}]\right\|_{\mathrm F,w}^2.
\end{equation}
Here $X_{u,i}$ and $X'_{u,i}$ are independent copies.
For fixed $u$, we call the sequence of scaled collision moments in
\Cref{eq:noise-collision-profile-definition}, indexed by $i\ge1$,
the \emph{collision profile} of $u$.
This collision profile is bounded at each stage by
\Cref{lem:noise-moment-bounds} and summed over stages in
\Cref{lem:noise-occupation}.
The one-stage loss bound in
\resultpartref{lem:noise-fractional-gate}{item:noise-gate-loss} is
\begin{equation}\label{eq:noise-one-stage-keep-loss}
 1-\mathbb E[\tau_u(j)]
 \le1-\mathbb E[\tau_u(j)^2]
 \le32\alpha^{2j}\left\|\mathbb E[X_{u,j}^{\otimes2}]\right\|_{\mathrm F,w}^2.
\end{equation}
We now average the telescoping identity in
\Cref{eq:noise-total-keep-loss} over $C$. Using the independent
update in \Cref{eq:noise-expected-keep-decrease}, we obtain
\begin{equation}\label{eq:noise-average-keep-loss}
\begin{aligned}
 1-k_i(C)
 &=\frac1{|C|}\sum_{u\in C}\sum_{j=1}^i
   \bigl(\mathbb E[\keep(u,j-1)]-\mathbb E[\keep(u,j)]\bigr)\\
 &=\frac1{|C|}\sum_{u\in C}\sum_{j=1}^i
   \mathbb E[\keep(u,j-1)]\bigl(1-\mathbb E[\tau_u(j)]\bigr)\\
 &\le\frac1{|C|}\sum_{u\in C}\sum_{j=1}^i
   \bigl(1-\mathbb E[\tau_u(j)^2]\bigr)\le\frac{32}{|C|}\sum_{u\in C}\sum_{j=1}^i
   \alpha^{2j}\left\|\mathbb E[X_{u,j}^{\otimes2}]\right\|_{\mathrm F,w}^2.
\end{aligned}
\end{equation}
The first inequality uses $0\le\mathbb E[\keep(u,j-1)]\le1$
and $\mathbb E[\tau_u(j)^2]\le\mathbb E[\tau_u(j)]$;
the second is \Cref{eq:noise-one-stage-keep-loss}.
By \Cref{eq:noise-average-keep-loss}, to obtain
\Cref{eq:noise-retention-profile} it suffices to prove the following
profile estimate, since $\alpha\ge2$ gives
$\sum_{j=1}^i\alpha^j\le2\alpha^i$:
\begin{equation}\label{eq:noise-collision-profile-estimate}
\begin{gathered}
 \alpha^{2i}\left\|\mathbb E[X_{u,i}^{\otimes2}]\right\|_{\mathrm F,w}^2
 \le128\frac{\alpha^i}{|C|}+e_i(u)
 \quad(i\ge1,\ \alpha^i\le|C|),\quad
 e_i(u)\ge0,\quad
 \sum_{i\ge1}\sum_{u\in C}e_i(u)\le c_{\mathrm{loc}}a^{62}|C|.
\end{gathered}
\end{equation}
We prove \Cref{eq:noise-collision-profile-estimate} in
\resultpartref{lem:noise-local-bounds}{item:noise-local-profile}.

We then use retention to preserve the cluster mean. When
$\alpha^i\le a^{10}|C|$, the matrix $D_i$ uses keep outputs from
stage $i-1$ (with $k_0(C)=1$), which also lies in the range of
\Cref{eq:noise-retention-before-scale}. This lets us apply
\resultpartref{cor:preservation-cluster}{item:cluster-preservation-full}
to preserve the cluster mean.\footnote{The cluster-mean bound also
holds at stage one without the size condition. Since $\keep_u(0)=1$,
we have $D_1=(1-\delta)I$, and the low-pass block alone gives
$\|F_1u_C\|_{\mathrm F,w}^2\ge(1-2\delta-2\epsilon t)/|C|\ge(1-100a)/|C|$.
This covers clusters below the first scale, for which
$a^{10}|C|<\alpha$.}
For every $1\le i\le H$, with $H$ from \Cref{tab:noise-parameters}, we obtain
\begin{equation}\label{eq:noise-cluster-center}
 \begin{gathered}
 \frac{1-100a}{|C|}
 \le\left\|F_iu_C\right\|_{\mathrm F,w}^2
 \le\frac{1+9a^{40}}{|C|}
 \qquad\text{if }i=1\ \text{or}\ \alpha^i\le a^{10}|C|.
 \end{gathered}
\end{equation}
To pass from the cluster mean to individual vertices, we also bound
the deviations $F_i\1_u-F_iu_C$. By
\resultpartref{lem:noise-local-bounds}{item:noise-local-geometry},
we can choose a single deterministic exceptional set $B_{\mathrm{clusters}}\subseteq S$
(\Cref{def:noise-exceptions}) such that, simultaneously at all stages,
\begin{equation}\label{eq:noise-pointwise}
 \begin{gathered}
 |B_{\mathrm{clusters}}\cap C|\le2c_{\mathrm{loc}}a^{26}|C|,\qquad
 \left\|F_i\1_u-F_iu_C\right\|_{\mathrm F,w}
 \le\frac{a^{10}}{\sqrt{\alpha^i}}
 \quad(u\in C\setminus B_{\mathrm{clusters}},\ i\ge1),
 \end{gathered}
\end{equation}
We construct $B_{\mathrm{clusters}}$ by thresholding the sum over stages of the weighted
fourth powers of these deviations.

Finally, the stage $i_C$ in \Cref{cor:noise-cluster-geometry}
satisfies the condition in \Cref{eq:noise-cluster-center},
and $\alpha^{i_C}>a^{10}|C|/\alpha$. Thus
\Cref{eq:noise-pointwise} and $\alpha\le5a^{-2}$ give
\[
 \left\|F_{i_C}\1_u-F_{i_C}u_C\right\|_{\mathrm F,w}
 \le\frac{\sqrt5\,a^4}{\sqrt{|C|}}
 \qquad(u\in C\setminus B_{\mathrm{clusters}}).
\]
Combining this with \Cref{eq:noise-cluster-center}, the triangle
and reverse triangle inequalities give the norm and distance
bounds in \Cref{cor:noise-cluster-geometry}.

\subsection{Variation around the cluster center}
\label{subsec:noise-local-bounds}
\begin{lemma}[Local variation and the moments used to choose keep factors]
\label{lem:noise-local-bounds}
There is an absolute constant $c_{\mathrm{loc}}>0$ such that,
for every cluster $C$, the following hold.
\begin{enumerate}[label=\textbf{(\arabic*)},ref=\arabic*,leftmargin=*]
\item\label{item:noise-local-geometry} \textbf{Local variation}
\[
 \sum_{i\ge1}\alpha^{2i}\sum_{u\in C}
 \left\|F_i\left(\1_u-u_C\right)\right\|_{\mathrm F,w}^4
 \le2c_{\mathrm{loc}}a^{66}|C|.
\]
\item\label{item:noise-local-profile} \textbf{Collision-moment profile}
For every $u\in V$, there exists a sequence
$\{e_i(u)\}_{i\ge1}$ of non-negative numbers such that
\[
\begin{gathered}
 \alpha^{2i}\left\|\mathbb E[X_{u,i}^{\otimes2}]\right\|_{\mathrm F,w}^2
 \le128\frac{\alpha^i}{|C|}+e_i(u)
 \quad(i\ge1,\ \alpha^i\le|C|),\quad \sum_{i\ge1}\sum_{u\in C}e_i(u)\le c_{\mathrm{loc}}a^{62}|C|.
\end{gathered}
\]
\end{enumerate}
The constant $c_{\mathrm{loc}}$ does not depend on $V\setminus C$.
\end{lemma}

To prove \resultpartref{lem:noise-local-bounds}{item:noise-local-geometry},
we first decompose $F_i(\1_u-u_C)$ into its low-pass and high-pass
blocks using \Cref{eq:tech-filter-recursion}:
\begin{equation}\label{eq:noise-local-block-decomposition}
\begin{aligned}
 F_i\left(\1_u-u_C\right)
 &=F_{i-1}D_iM^t\left(\1_u-u_C\right)\oplus F_{i-1}\left(I-\sum_{s\ge1}d_s(D_iM^t)^{2s}\right)
       \left(\1_u-u_C\right).
\end{aligned}
\end{equation}
The two blocks prepend $\texttt{L}$ and $\texttt{H}$, respectively.
We bound their contributions separately in the proof of
\resultpartref{lem:noise-local-bounds}{item:noise-local-geometry}.
For the low-pass block, the dependence on $u$ is
\[
 F_{i-1}D_iM^t\left(\1_u-u_C\right)=\sum_{z\in V}\left((M^t)_{zu}-\frac1{|C|}\sum_{v\in C}(M^t)_{zv}\right)F_{i-1}D_i\1_z.
\]
We bound these coefficients using fast mixing inside the expander $C$
(\Cref{clm:noise-local-walk-variation}) and the small average probability
of leaving $C$ across its sparse boundary (\Cref{lem:average-exit}).
For the high-pass block, we combine the summed mean bound with the
small weight of the $\texttt{H}$ prefix.

If $C$ had no boundary edges, Cheeger's inequality
(\Cref{lem:cheeger-gap}) would give
$\|(M_{C\times C})^t-|C|u_Cu_C^\top\|_{\op}\le(1-\phi^2/8)^t$,
where $|C|u_Cu_C^\top$ is the averaging operator on $C$.
In our graph, boundary edges allow some mass to escape, but for
$t=4000\phi^{-2}\log(1/a)$ from
\Cref{tab:noise-parameters}, the probability of leaving $C$,
averaged over starting vertices in $C$, is at most
$\epsilon t\le a^{999}$ by \Cref{lem:average-exit}.

\begin{restatable}[Mixing within a cluster]{claim}{noiselocalwalkvariation}
\label{clm:noise-local-walk-variation}
For every cluster $C$, there is $0\le\zeta_C\le1$ such that
\[
\begin{aligned}
 \|(M_{C\times C})^t-\zeta_C|C|u_Cu_C^*\|_{\op}
 &\le\sqrt{16\epsilon/\phi^2}+(1-\phi^2/8)^t
 \le\sqrt6\,a^{500},\\
 \|(M_{C\times C})^t-\zeta_C|C|u_Cu_C^*\|_{4\to4}^4
 &\le24a^{1000}.
\end{aligned}
\]
\end{restatable}

The proof is deferred to \Cref{app:noise-local-walk-variation}.

To prove the collision-moment profile in
\resultpartref{lem:noise-local-bounds}{item:noise-local-profile},
we must control the second moment of a single child in
\Cref{eq:noise-sample-second-expansion}, not only its mean.
In the low-pass branch, the walk reaches $v$ and continues with
$X^{\mathrm{keep}}_{v,i-1}$ (\Cref{eq:noise-child-contribution}).
Its second moment therefore involves
$\sum_v(M^t)_{vu}\mathbb E[(X^{\mathrm{keep}}_{v,i-1})^{\otimes2}]$.
For the nearly uniform part of the endpoint distribution inside $C$,
we need the next claim's bound
\[
 \left\|\frac1{|C|}\sum_{v\in C}
       \mathbb E[(X^{\mathrm{keep}}_{v,i-1})^{\otimes2}]\right\|_{\mathrm F,w}^2
 \le\frac3{|C|\alpha^{i-1}}.
\]
After including the sampling coefficient and the factor $\alpha^{2i}$
in the collision profile, this gives a contribution of order
$\alpha^i/|C|$ (\Cref{eq:noise-collision-profile-decomposition}),
which is small when $|C|\gg\alpha^i$.
In contrast, the pointwise bound in
\resultpartref{lem:noise-moment-bounds}{item:noise-moment-endpoint-second}
and the triangle inequality give only $\alpha^{-2(i-1)}$
for the squared norm above, with no improvement as $|C|$ grows.

\begin{restatable}[Average endpoint-weighted second moment]{claim}{noiseaveragesource}
\label{claim:noise-average-source}
For every nonempty $U\subseteq V$ and stage $i\ge0$, the endpoint-weighted samples
$X^{\mathrm{keep}}_{u,i}$ satisfy
\[
 \left\|\frac1{|U|}\sum_{u\in U}
       \mathbb E[\bigl(X^{\mathrm{keep}}_{u,i}\bigr)^{\otimes2}]\right\|_{\mathrm F,w}
 \le \sqrt{\frac{3}{|U|\alpha^i}}.
\]
\end{restatable}

The proof is deferred to \Cref{app:noise-average-source}.

\begin{remark}[Comparison with ordinary random walks]
For ordinary walks, let $p_u=M^t\1_u$ be the endpoint
distribution, and suppose $\|p_u\|_2^2\lesssim\alpha^{-i}$
for every $u\in U$. Since $M$ is symmetric and a contraction,
$\sum_{v\in V}p_vp_v^\top=M^{2t}\preceq I$. Hence
\[
\left\|\frac1{|U|}\sum_{u\in U}p_u^{\otimes2}\right\|_{\mathrm F}^2 =\frac1{|U|^2}\sum_{u,v\in U}\langle p_u,p_v\rangle^2 \le\frac1{|U|^2}\sum_{u\in U}p_u^\top M^{2t}p_u \le\frac1{|U|^2}\sum_{u\in U}\|p_u\|_2^2 \lesssim\frac1{|U|\alpha^i}.
\]
Thus a bound on each walk's self-collisions also bounds the
average of these tensor products. \Cref{claim:noise-average-source}
gives the analogous bound for the random kept walks
$X^{\mathrm{keep}}_{u,i}$, using the weighted Frobenius norm.
\end{remark}

\begin{proof}[Proof of \Cref{lem:noise-local-bounds}]
Throughout the proof, $c>0$ is an absolute constant that may increase
from one occurrence to the next.

\paragraph{Proof of \resultpartref{lem:noise-local-bounds}{item:noise-local-geometry}.}
We start from the decomposition in \Cref{eq:noise-local-block-decomposition}:
\[
\begin{aligned}
 F_i\left(\1_u-u_C\right)
 &=\underbracket{F_{i-1}D_iM^t\left(\1_u-u_C\right)}_{\text{low-pass block}}
 \oplus\underbracket{F_{i-1}\left(I-\sum_{s\ge1}d_s(D_iM^t)^{2s}\right)
       \left(\1_u-u_C\right)}_{\text{high-pass block}}.
\end{aligned}
\]
We bound the fourth powers of these two blocks separately.

\paragraph{The low-pass block.}
Let $\zeta_C\in[0,1]$ be as in \Cref{clm:noise-local-walk-variation}.
Since $u_C=|C|^{-1}\sum_{v\in C}\1_v$, we have
\[
\begin{aligned}
 F_{i-1}D_iM^t\left(\1_u-u_C\right)
 &=F_{i-1}D_i\left(M^t\1_u-\frac1{|C|}\sum_{v\in C}M^t\1_v\right)\\
 &=F_{i-1}D_i\left(M^t\1_u-\zeta_C u_C\right)-\frac1{|C|}\sum_{v\in C}
 F_{i-1}D_i\left(M^t\1_v-\zeta_C u_C\right).
\end{aligned}
\]
The last equality is exact: the two copies of
$F_{i-1}D_i\zeta_Cu_C$ cancel. The mixing estimate enters only when
we bound the residual term below.
We apply
$\|f-g\|_{\mathrm F,w}^4\le(\|f\|_{\mathrm F,w}+\|g\|_{\mathrm F,w})^4
\le8(\|f\|_{\mathrm F,w}^4+\|g\|_{\mathrm F,w}^4)$
with
\[
 f=F_{i-1}D_i\left(M^t\1_u-\zeta_C u_C\right),
 \qquad
 g=\frac1{|C|}\sum_{v\in C}F_{i-1}D_i
       \left(M^t\1_v-\zeta_C u_C\right).
\]
These are the two terms of the preceding difference.
Summing over $u\in C$ and then applying Jensen's inequality to
$g$, the cluster average, gives
\begin{equation}\label{eq:noise-lowpass-centering}
\begin{aligned}
 &\sum_{u\in C}\left\|F_{i-1}D_iM^t
       \left(\1_u-u_C\right)\right\|_{\mathrm F,w}^4\\
       \le8&\sum_{u\in C}\left\|F_{i-1}D_i
       \left(M^t\1_u-\zeta_C u_C\right)\right\|_{\mathrm F,w}^4+8|C|\left\|\frac1{|C|}\sum_{v\in C}F_{i-1}D_i
       \left(M^t\1_v-\zeta_C u_C\right)\right\|_{\mathrm F,w}^4\\
 \le8&\sum_{u\in C}\left\|F_{i-1}D_i
       \left(M^t\1_u-\zeta_C u_C\right)\right\|_{\mathrm F,w}^4+8\sum_{v\in C}\left\|F_{i-1}D_i
       \left(M^t\1_v-\zeta_C u_C\right)\right\|_{\mathrm F,w}^4\\
 =16&\sum_{u\in C}\left\|F_{i-1}D_i
       \left(M^t\1_u-\zeta_C u_C\right)\right\|_{\mathrm F,w}^4.
\end{aligned}
\end{equation}
For $u\in C$, we split the deviation into two terms:
\begin{equation}\label{eq:noise-local-endpoint-decomposition}
 M^t\1_u-\zeta_C u_C
 =\underbrace{\sum_{z\in C}\bigl[(M_{C\times C})^t-\zeta_C|C|u_Cu_C^*\bigr]_{zu}\1_z}_{\text{residual term}}
   +\underbrace{(M^t-(M^\circ)^t)\1_u}_{\text{exit term}}.
\end{equation}

\emph{The residual term.}
Apply $F_{i-1}D_i$ to \Cref{eq:noise-local-endpoint-decomposition}.
Since the residual matrix is
symmetric, \Cref{eq:noise-residual-four-norm} means that every vector
$x=(x_z)_{z\in C}\in\mathbb R^C$ satisfies
\[
 \sum_{u\in C}\left|\sum_{z\in C}
 \bigl[(M_{C\times C})^t-\zeta_C|C|u_Cu_C^*\bigr]_{zu}x_z\right|^4
 \le24a^{1000}\sum_{z\in C}|x_z|^4.
\]
Here each $x_z$ is one real number. In our sum, each index $z$
instead carries the entire vector $F_{i-1}D_i\1_z$, whose coordinates
are indexed by $(\boldsymbol\sigma,v)$. We need the same inequality
with $x_z$ replaced by this vector and absolute values replaced
by $\|\cdot\|_{\mathrm F,w}$. 
We justify this extension using the following Gaussian identity.

Let $g_{\boldsymbol\sigma,v}$, for
$(\boldsymbol\sigma,v)\in\{\texttt L,\texttt H\}^{i-1}\times V$,
be independent $N(0,1)$ variables. For any matrix $\xi$ with these
indices, define the scalar
\[
 \ell_g(\xi)\coloneqq\sum_{\boldsymbol\sigma,v}
 g_{\boldsymbol\sigma,v}a^{20\theta(\boldsymbol\sigma)}
 \xi(\boldsymbol\sigma,v).
\]
This is a centered Gaussian with variance
$\sum_{\boldsymbol\sigma,v}a^{40\theta(\boldsymbol\sigma)}
\xi(\boldsymbol\sigma,v)^2=\|\xi\|_{\mathrm F,w}^2$
by \Cref{def:noise-weighted-collisions,def:tech-allowance}.
A centered Gaussian has fourth moment equal to three times the
square of its variance, so
\begin{equation}\label{eq:noise-gaussian-fourth-moment}
 \mathbb E_g|\ell_g(\xi)|^4=3\|\xi\|_{\mathrm F,w}^4.
\end{equation}
For each fixed $g$, apply \Cref{eq:noise-residual-four-norm}
to the scalar vector $(\ell_g(F_{i-1}D_i\1_z))_{z\in C}$.
We use the same $g$ for every $z$, so $\ell_g$ commutes with the
sum over $z$. Since the residual matrix is symmetric, averaging
the scalar inequality over $g$ and using
\Cref{eq:noise-gaussian-fourth-moment} gives
\begin{equation}\label{eq:noise-residual-vector-fourth}
\begin{aligned}
 &\sum_{u\in C}\left\|\sum_{z\in C}
 \bigl[(M_{C\times C})^t-\zeta_C|C|u_Cu_C^*\bigr]_{zu}
 F_{i-1}D_i\1_z\right\|_{\mathrm F,w}^4\\
 &=\frac13\mathbb E_g\sum_{u\in C}\left|\sum_{z\in C}
 \bigl[(M_{C\times C})^t-\zeta_C|C|u_Cu_C^*\bigr]_{zu}
 \ell_g(F_{i-1}D_i\1_z)\right|^4\\
 &\le\frac{24a^{1000}}3\mathbb E_g\sum_{z\in C}
 |\ell_g(F_{i-1}D_i\1_z)|^4
 =24a^{1000}\sum_{z\in C}\|F_{i-1}D_i\1_z\|_{\mathrm F,w}^4.
\end{aligned}
\end{equation}
To sum \Cref{eq:noise-residual-vector-fourth} over stages, we now use
\resultpartref{lem:noise-occupation}{item:noise-mean-occupation}:
for every endpoint $z\in V$,
\begin{equation}\label{eq:noise-local-kept-mean-sum}
 \sum_{i\ge1}\alpha^{2i}\|F_{i-1}D_i\1_z\|_{\mathrm F,w}^4
 =\alpha^2\sum_{j\ge0}\alpha^{2j}\|F_jD_{j+1}\1_z\|_{\mathrm F,w}^4
 \le c\alpha^2a^{-6}.
\end{equation}
Consequently,
\begin{equation}\label{eq:noise-local-lowpass-residual}
\begin{aligned}
 &\sum_{i\ge1}\alpha^{2i}\sum_{u\in C}\left\|\sum_{z\in C}
 \bigl[(M_{C\times C})^t-\zeta_C|C|u_Cu_C^*\bigr]_{zu}
 F_{i-1}D_i\1_z\right\|_{\mathrm F,w}^4\\
 &\qquad\le24a^{1000}\sum_{z\in C}\sum_{i\ge1}\alpha^{2i}
       \|F_{i-1}D_i\1_z\|_{\mathrm F,w}^4
 \le c\alpha^2a^{-6}a^{1000}|C|.
\end{aligned}
\end{equation}

\emph{The exit term.}
In \Cref{eq:noise-local-endpoint-decomposition}, the coefficients
$(M^t-(M^\circ)^t)_{zu}$ are nonnegative and sum to at most one over
$z$. We bound the exit contribution in three steps:
\begin{equation}\label{eq:noise-local-lowpass-exit}
\begin{aligned}
 &\sum_{i\ge1}\alpha^{2i}\sum_{u\in C}
 \|F_{i-1}D_i(M^t-(M^\circ)^t)\1_u\|_{\mathrm F,w}^4\\
 &\le\sum_{u\in C,z\in V}(M^t-(M^\circ)^t)_{zu}
       \sum_{i\ge1}\alpha^{2i}\|F_{i-1}D_i\1_z\|_{\mathrm F,w}^4
 &&\text{(by Jensen's inequality)}\\
 &\le c\alpha^2a^{-6}\sum_{u\in C,z\in V}(M^t-(M^\circ)^t)_{zu}
 &&\text{(by \Cref{eq:noise-local-kept-mean-sum})}\\
 &\le c\alpha^2a^{-6}\epsilon t|C|
 &&\text{(by \Cref{lem:average-exit}).}
\end{aligned}
\end{equation}
Summing the residual and exit contributions in
\Cref{eq:noise-local-lowpass-residual,eq:noise-local-lowpass-exit}
using $\|g+f\|_{\mathrm F,w}^4\le8(\|g\|_{\mathrm F,w}^4+\|f\|_{\mathrm F,w}^4)$
gives the final low-pass bound
\begin{equation}\label{eq:noise-local-walk-variation}
 \sum_{i\ge1}\alpha^{2i}\sum_{u\in C}
 \left\|F_{i-1}D_iM^t\left(\1_u-u_C\right)\right\|_{\mathrm F,w}^4
 \le c\alpha^2a^{-6}(a^{1000}+\epsilon t)|C|.
\end{equation}

\paragraph{The high-pass block.}
The centering argument in \Cref{eq:noise-lowpass-centering} gives
the factor $16$ below. For the remaining difference, the triangle
inequality and $(r+s)^4=16((r+s)/2)^4\le8(r^4+s^4)$ for $r,s\ge0$
give
\begin{equation}\label{eq:noise-local-highpass-split}
\begin{aligned}
 \sum_{u\in C}\left\|F_{i-1}\left(I-\sum_{s\ge1}d_s(D_iM^t)^{2s}\right)
       \left(\1_u-u_C\right)\right\|_{\mathrm F,w}^4\le16\sum_{u\in C}\left\|
       \underbrace{F_{i-1}\1_u}_{\text{identity term}}
       -\underbrace{F_{i-1}\sum_{s\ge1}d_s(D_iM^t)^{2s}\1_u}_{\text{negative term}}
       \right\|_{\mathrm F,w}^4\\
       \le128\sum_{u\in C}\left(
       \|F_{i-1}\1_u\|_{\mathrm F,w}^4
       +\left\|F_{i-1}\sum_{s\ge1}d_s(D_iM^t)^{2s}\1_u\right\|_{\mathrm F,w}^4\right).
\end{aligned}
\end{equation}
For the negative term, $0\le D_i\le I$ entrywise implies
\begin{equation}\label{eq:noise-local-highpass-kernel}
 0\le\sum_{s\ge1}d_s(D_iM^t)^{2s}\le\sum_{s\ge1}d_sM^{2st}
 \quad\text{entrywise},\qquad
 \sum_{z\in V}\sum_{s\ge1}d_s(M^{2st})_{zu}=1.
\end{equation}
The coefficients of the original sum therefore have total mass at
most one. Applying Jensen's inequality, with any missing mass assigned
to the zero vector, and then \Cref{eq:noise-local-highpass-kernel} gives
\begin{equation}\label{eq:noise-local-highpass-jensen}
\begin{aligned}
 &\left\|F_{i-1}\sum_{s\ge1}d_s(D_iM^t)^{2s}\1_u\right\|_{\mathrm F,w}^4\\
 &\le\sum_{z\in V}\left[\sum_{s\ge1}d_s(D_iM^t)^{2s}\right]_{zu}
       \|F_{i-1}\1_z\|_{\mathrm F,w}^4
 &&\text{(by Jensen's inequality)}\\
 &\le\sum_{z\in V}\left(\sum_{s\ge1}d_s(M^{2st})_{zu}\right)
       \|F_{i-1}\1_z\|_{\mathrm F,w}^4
 &&\text{(by \Cref{eq:noise-local-highpass-kernel}).}
\end{aligned}
\end{equation}
The coefficients in the last line of \Cref{eq:noise-local-highpass-jensen}
are independent of $i$. Summing over vertices and stages gives
\begin{equation}\label{eq:noise-local-highpass-negative-sum}
\begin{aligned}
 &\sum_{i\ge1}\alpha^{2i}\sum_{u\in C}
 \left\|F_{i-1}\sum_{s\ge1}d_s(D_iM^t)^{2s}\1_u\right\|_{\mathrm F,w}^4\\
 &\le\sum_{u\in C,z\in V}\left(\sum_{s\ge1}d_s(M^{2st})_{zu}\right)
       \sum_{i\ge1}\alpha^{2i}\|F_{i-1}\1_z\|_{\mathrm F,w}^4
 &&\text{(by \Cref{eq:noise-local-highpass-jensen})}\\
 &\le c\alpha^2a^{-10}\sum_{u\in C,z\in V}
       \left(\sum_{s\ge1}d_s(M^{2st})_{zu}\right)
 &&\text{(by \resultpartref{lem:noise-occupation}{item:noise-mean-occupation})}\\
 &=c\alpha^2a^{-10}|C|
 &&\text{(by \Cref{eq:noise-local-highpass-kernel}).}
\end{aligned}
\end{equation}
Summing \Cref{eq:noise-local-highpass-split} over stages and using
\Cref{eq:noise-local-highpass-negative-sum} for the negative term gives
\begin{equation}\label{eq:noise-local-highpass-variation}
\begin{aligned}
 &\sum_{i\ge1}\alpha^{2i}\sum_{u\in C}
 \left\|F_{i-1}\left(I-\sum_{s\ge1}d_s(D_iM^t)^{2s}\right)
       \left(\1_u-u_C\right)\right\|_{\mathrm F,w}^4\\
 &\le128\sum_{i\ge1}\alpha^{2i}\sum_{u\in C}
       \|F_{i-1}\1_u\|_{\mathrm F,w}^4+128c\alpha^2a^{-10}|C|\\
 &\le c\alpha^2a^{-10}|C|
 \qquad\text{(by \resultpartref{lem:noise-occupation}{item:noise-mean-occupation}, increasing $c$).}
\end{aligned}
\end{equation}

\emph{Combining the two blocks.}
For every pair of matrices $\xi,\eta$ indexed by
$(\boldsymbol\sigma,z)\in\{\texttt{L},\texttt{H}\}^{i-1}\times V$,
$\xi\oplus\eta$ prepends $\texttt{L}$ to the filter paths of $\xi$
and $\texttt{H}$ to those of $\eta$. Their supports are disjoint.
Using $\theta(\texttt{L}\boldsymbol\sigma)\ge\theta(\boldsymbol\sigma)-a$
and $\theta(\texttt{H}\boldsymbol\sigma)=\theta(\boldsymbol\sigma)+1-a$
from \Cref{def:tech-allowance}, we obtain
\begin{equation}\label{eq:noise-local-block-norm}
\begin{aligned}
 \|\xi\oplus\eta\|_{\mathrm F,w}^4
 =\bigl(\|\xi\oplus0\|_{\mathrm F,w}^2
          +\|0\oplus\eta\|_{\mathrm F,w}^2\bigr)^2\le2a^{-80a}\|\xi\|_{\mathrm F,w}^4
       +2a^{80(1-a)}\|\eta\|_{\mathrm F,w}^4.
\end{aligned}
\end{equation}

Apply \Cref{eq:noise-local-block-norm} to the low-pass and high-pass
bounds in \Cref{eq:noise-local-walk-variation,eq:noise-local-highpass-variation}.
Since $\alpha^2\le25a^{-4}$, $\epsilon t\le a^{999}$, and
$a^{-80a}\le2$ by \Cref{tab:noise-parameters}, we obtain
\begin{equation}\label{eq:noise-discounted-variation}
\begin{aligned}
 &\sum_{i\ge1}\alpha^{2i}\sum_{u\in C}
 \left\|F_i\left(\1_u-u_C\right)\right\|_{\mathrm F,w}^4\le c\alpha^2\left[a^{-80a}a^{-6}(a^{1000}+\epsilon t)
              +a^{80(1-a)}a^{-10}\right]|C|\\
 &\quad\le c(a^{989}+a^{66})|C|\le2ca^{66}|C|.
\end{aligned}
\end{equation}
This proves \resultpartref{lem:noise-local-bounds}{item:noise-local-geometry}
for a sufficiently large choice of $c_{\mathrm{loc}}$.

\paragraph{Proof of \resultpartref{lem:noise-local-bounds}{item:noise-local-profile}.}
We must find $e_i(u)\ge0$ such that
\[
 \alpha^{2i}\left\|\mathbb E[X_{u,i}^{\otimes2}]\right\|_{\mathrm F,w}^2
 \le128\frac{\alpha^i}{|C|}+e_i(u)
 \quad(\alpha^i\le|C|),\qquad
 \sum_{i\ge1}\sum_{u\in C}e_i(u)\le c_{\mathrm{loc}}a^{62}|C|.
\]
For every $u\in V$, define
\begin{equation}\label{eq:noise-local-profile-error-definition}
 e_i(u)\coloneqq
 \begin{cases}
 \displaystyle\max\left\{0,\,
 \alpha^{2i}\left\|\mathbb E[X_{u,i}^{\otimes2}]\right\|_{\mathrm F,w}^2
 -128\frac{\alpha^i}{|C|}\right\},&\alpha^i\le|C|,\\[3pt]
 0,&\alpha^i>|C|.
 \end{cases}
\end{equation}
The first inequality then holds by definition.
It remains to bound the sum over $u\in C$; fix $u\in C$ for the rest of the proof.

\emph{Separating the cluster mean and one child's contribution.}
Use the summands $Z_{u,\ell}$ from
\Cref{eq:noise-child-contribution}, with the starting vertex $u$
included in the notation. Thus
$X_{u,i}\overset{\mathrm d}=q^{-1}\sum_{\ell=1}^qZ_{u,\ell}$,
where the $Z_{u,\ell}$ are independent copies.
Using \Cref{eq:noise-sample-second-expansion} and
$\mathbb E[Z_{u,1}]=\mathbb E[X_{u,i}]=F_i\1_u$ by
\resultpartref{lem:means}{item:noise-mean-raw}, we obtain
\begin{equation}\label{eq:noise-local-second-split}
\begin{aligned}
 \mathbb E[X_{u,i}^{\otimes2}]
 &=\left(1-\frac1q\right)(F_i\1_u)^{\otimes2}
   +\frac1q\mathbb E[Z_{u,1}^{\otimes2}]\\
 &\preceq2\left(F_iu_C\right)^{\otimes2}
 +2\left(F_i\left(\1_u-u_C\right)\right)^{\otimes2}
 +\frac1q\mathbb E[Z_{u,1}^{\otimes2}],
\end{aligned}
\end{equation}
using $(g+f)^{\otimes2}\preceq2g^{\otimes2}+2f^{\otimes2}$.
All tensors in this inequality are positive semidefinite, so the
inequality also holds for their weighted Frobenius norms.
For its first term,
\begin{equation}\label{eq:noise-local-profile-mean}
 2\left\|\left(F_iu_C\right)^{\otimes2}\right\|_{\mathrm F,w}
 =2\left\|F_iu_C\right\|_{\mathrm F,w}^2
 \le\frac4{|C|}
 \qquad\text{by \resultpartref{clm:noise-contractions}{item:noise-full-filter-bound}.}
\end{equation}
We next split the last term of \Cref{eq:noise-local-second-split}
according to whether $Z_{u,1}$ chooses $\texttt{L}$ or $\texttt{H}$.

\emph{The low-pass contribution.}
Taking $\rho=\1_u$ in \Cref{eq:noise-average-lowpass-unconditional}
and dividing by $q$ gives
\begin{equation}\label{eq:noise-local-profile-lowpass}
 \frac1q\left\|\mathbb E[Z_{u,1}^{\otimes2}\mathbbm{1}_{\{\sigma=\texttt{L}\}}]\right\|_{\mathrm F,w}
 \le\frac2q\left\|\sum_v(M^t)_{vu}\mathbb E[(X^{\mathrm{keep}}_{v,i-1})^{\otimes2}]\right\|_{\mathrm F,w}.
\end{equation}
Applying
\Cref{eq:noise-local-endpoint-decomposition} to the sum on the right gives
\begin{equation}\label{eq:noise-local-profile-endpoints}
\begin{aligned}
 \sum_v(M^t)_{vu}\mathbb E[(X^{\mathrm{keep}}_{v,i-1})^{\otimes2}]=\underbrace{\frac{\zeta_C}{|C|}\sum_{v\in C}
       \mathbb E[(X^{\mathrm{keep}}_{v,i-1})^{\otimes2}]}_{\text{uniform cluster term}}&+\underbrace{\sum_{v\in C}\left([(M_{C\times C})^t]_{vu}-\frac{\zeta_C}{|C|}\right)
       \mathbb E[(X^{\mathrm{keep}}_{v,i-1})^{\otimes2}]}_{\text{residual term}}\\
 &\quad+\underbrace{\sum_{v\in V}(M^t-(M^\circ)^t)_{vu}
       \mathbb E[(X^{\mathrm{keep}}_{v,i-1})^{\otimes2}]}_{\text{exit term}}.
\end{aligned}
\end{equation}
Since $0\le\zeta_C\le1$, \Cref{claim:noise-average-source} bounds
the first term by
\begin{equation}\label{eq:noise-average-selected-moment}
 \left\|\frac{\zeta_C}{|C|}\sum_{v\in C}\mathbb E[(X^{\mathrm{keep}}_{v,i-1})^{\otimes2}]\right\|_{\mathrm F,w}
 \le\left\|\frac1{|C|}\sum_{v\in C}\mathbb E[(X^{\mathrm{keep}}_{v,i-1})^{\otimes2}]\right\|_{\mathrm F,w}
 \le\sqrt{\frac3{|C|\alpha^{i-1}}}.
\end{equation}
Substituting \Cref{eq:noise-local-profile-endpoints,eq:noise-average-selected-moment}
into \Cref{eq:noise-local-profile-lowpass}, and then using
\Cref{eq:noise-local-second-split,eq:noise-local-profile-mean}, gives
\begin{equation}\label{eq:noise-collision-profile-decomposition}
\begin{aligned}
 \left\|\mathbb E[X_{u,i}^{\otimes2}]\right\|_{\mathrm F,w}
 &\le\frac4{|C|}+\frac2q\sqrt{\frac3{|C|\alpha^{i-1}}}+2\left\|F_i\left(\1_u-u_C\right)\right\|_{\mathrm F,w}^2\\
 &\quad+\frac2q\left\|\sum_{v\in C}
       \left([(M_{C\times C})^t]_{vu}-\frac{\zeta_C}{|C|}\right)
       \mathbb E[(X^{\mathrm{keep}}_{v,i-1})^{\otimes2}]\right\|_{\mathrm F,w}\\
 &\quad+\frac2q\left\|\sum_{v\in V}(M^t-(M^\circ)^t)_{vu}
       \mathbb E[(X^{\mathrm{keep}}_{v,i-1})^{\otimes2}]\right\|_{\mathrm F,w}+\frac1q\left\|\mathbb E[Z_{u,1}^{\otimes2}\mathbbm{1}_{\{\sigma=\texttt{H}\}}]\right\|_{\mathrm F,w}.
\end{aligned}
\end{equation}

\emph{Bounding the error by four contributions.}
The first two summands in \Cref{eq:noise-collision-profile-decomposition}
account for the required $128\alpha^i/|C|$: when $\alpha^i\le|C|$,
\begin{equation}\label{eq:noise-local-profile-main-term}
\begin{aligned}
 2\alpha^{2i}\left(\frac4{|C|}+\frac2q\sqrt{\frac3{|C|\alpha^{i-1}}}\right)^2
 &\le64\frac{\alpha^{2i}}{|C|^2}
       +\frac{48\alpha}{q^2}\frac{\alpha^i}{|C|}\le128\frac{\alpha^i}{|C|},
\end{aligned}
\end{equation}
since $\alpha/q^2=10^{-6}$ (\Cref{tab:noise-parameters}).
Apply $(r+s)^2\le2r^2+2s^2$ with $r$ the sum of the first two summands in
\Cref{eq:noise-collision-profile-decomposition} and $s$ the sum of
its remaining four terms. Then use
$(s_1+s_2+s_3+s_4)^2\le4\sum_{k=1}^4s_k^2$ on those four terms.
By \Cref{eq:noise-local-profile-error-definition,eq:noise-local-profile-main-term},
\begin{equation}\label{eq:noise-local-profile-error-bound}
\begin{aligned}
 e_i(u)\le8\alpha^{2i}\Bigg[&\underbrace{4\left\|F_i\left(\1_u-u_C\right)\right\|_{\mathrm F,w}^4}_{\text{mean deviation}}
 +\underbrace{\frac4{q^2}\left\|\sum_{v\in C}
       \left([(M_{C\times C})^t]_{vu}-\frac{\zeta_C}{|C|}\right)
       \mathbb E[(X^{\mathrm{keep}}_{v,i-1})^{\otimes2}]\right\|_{\mathrm F,w}^2}_{\text{residual term}}\\
 &+\underbrace{\frac4{q^2}\left\|\sum_{v\in V}(M^t-(M^\circ)^t)_{vu}
       \mathbb E[(X^{\mathrm{keep}}_{v,i-1})^{\otimes2}]\right\|_{\mathrm F,w}^2}_{\text{exit term}}
 +\underbrace{\frac1{q^2}\left\|\mathbb E[Z_{u,1}^{\otimes2}\mathbbm{1}_{\{\sigma=\texttt{H}\}}]\right\|_{\mathrm F,w}^2}_{\text{high-pass contribution}}\Bigg].
\end{aligned}
\end{equation}
This also holds when $\alpha^i>|C|$, because then $e_i(u)=0$.
We sum the four contributions in \Cref{eq:noise-local-profile-error-bound}
over $u\in C$ and $i\ge1$, in their displayed order.

\emph{The mean deviation.}
The first contribution is already bounded by
\Cref{eq:noise-discounted-variation}:
\begin{equation}\label{eq:noise-local-profile-deviation}
 4\sum_{i\ge1}\alpha^{2i}\sum_{u\in C}
 \left\|F_i\left(\1_u-u_C\right)\right\|_{\mathrm F,w}^4
 \le8ca^{66}|C|.
\end{equation}

\emph{The residual term.}
Apply the operator-norm bound in \Cref{clm:noise-local-walk-variation}
to each weighted matrix entry, and sum over entries. This gives the
first inequality below; the second sums the kept second moments
using \resultpartref{lem:noise-occupation}{item:noise-sample-occupation}:
\begin{equation}\label{eq:noise-local-profile-residual}
\begin{aligned}
 &\sum_{i\ge1}\alpha^{2i}\sum_{u\in C}
 \left\|\sum_{v\in C}
       \left([(M_{C\times C})^t]_{vu}-\frac{\zeta_C}{|C|}\right)
       \mathbb E[(X^{\mathrm{keep}}_{v,i-1})^{\otimes2}]\right\|_{\mathrm F,w}^2\\
 &\quad\le6a^{1000}\sum_{v\in C}\sum_{i\ge1}\alpha^{2i}
       \left\|\mathbb E[(X^{\mathrm{keep}}_{v,i-1})^{\otimes2}]\right\|_{\mathrm F,w}^2
       &&\text{by \Cref{clm:noise-local-walk-variation}}\\
 &\quad\le c\alpha^2a^{-6}a^{1000}|C|
       &&\text{by \resultpartref{lem:noise-occupation}{item:noise-sample-occupation}.}
\end{aligned}
\end{equation}
Here the factor $\alpha^2$ comes from replacing $i-1$ by $j\ge0$
in the sum over stages.

\emph{The exit term.}
The coefficients $(M^t-(M^\circ)^t)_{vu}$ are nonnegative and
sum to at most one over $v$. Jensen's inequality, assigning any
missing mass to the zero tensor, therefore gives
\begin{equation}\label{eq:noise-local-profile-exit}
\begin{aligned}
 &\sum_{i\ge1}\alpha^{2i}\sum_{u\in C}
 \left\|\sum_{v\in V}(M^t-(M^\circ)^t)_{vu}
       \mathbb E[(X^{\mathrm{keep}}_{v,i-1})^{\otimes2}]\right\|_{\mathrm F,w}^2\\
 &\quad\le\sum_{u\in C,v\in V}(M^t-(M^\circ)^t)_{vu}
       \sum_{i\ge1}\alpha^{2i}
       \left\|\mathbb E[(X^{\mathrm{keep}}_{v,i-1})^{\otimes2}]\right\|_{\mathrm F,w}^2
       &&\text{by Jensen's inequality}\\
 &\quad\le c\alpha^2a^{-6}\sum_{u\in C,v\in V}(M^t-(M^\circ)^t)_{vu}
       &&\text{by \resultpartref{lem:noise-occupation}{item:noise-sample-occupation}}\\
 &\quad\le c\alpha^2a^{-6}\epsilon t|C|
       &&\text{by \Cref{lem:average-exit}.}
\end{aligned}
\end{equation}

\emph{The high-pass contribution.}
By \Cref{eq:noise-average-highpass-unconditional},
\begin{equation}\label{eq:noise-local-profile-highpass-pointwise}
\begin{aligned}
 &\left\|\mathbb E[Z_{u,1}^{\otimes2}\mathbbm{1}_{\{\sigma=\texttt{H}\}}]\right\|_{\mathrm F,w}\le4a^{37}\left(
 \underbrace{\left\|\mathbb E[X_{u,i-1}^{\otimes2}]\right\|_{\mathrm F,w}}_{\text{identity term}}
 +\underbrace{\sum_{s\ge1}d_s\sum_v(M^{2st})_{vu}
       \left\|\mathbb E[X_{v,i-1}^{\otimes2}]\right\|_{\mathrm F,w}}_{\text{negative term}}\right).
\end{aligned}
\end{equation}
To square \Cref{eq:noise-local-profile-highpass-pointwise}, use
$(r+s)^2\le2(r^2+s^2)$ and Jensen's inequality with the weights
$d_s(M^{2st})_{vu}$, whose sum over $s,v$ is one. Thus
\begin{equation}\label{eq:noise-local-profile-highpass}
\begin{aligned}
 &\frac1{q^2}\sum_{i\ge1}\alpha^{2i}\sum_{u\in C}
 \left\|\mathbb E[Z_{u,1}^{\otimes2}\mathbbm{1}_{\{\sigma=\texttt{H}\}}]\right\|_{\mathrm F,w}^2\\
 &\quad\le\frac{32a^{74}}{q^2}\sum_{u\in C}\left(
 \sum_{i\ge1}\alpha^{2i}\left\|\mathbb E[X_{u,i-1}^{\otimes2}]\right\|_{\mathrm F,w}^2+\sum_{s\ge1}d_s\sum_v(M^{2st})_{vu}
       \sum_{i\ge1}\alpha^{2i}\left\|\mathbb E[X_{v,i-1}^{\otimes2}]\right\|_{\mathrm F,w}^2\right)\\
 &\quad\le c\frac{\alpha^2}{q^2}a^{64}
       \sum_{u\in C}\left(1+\sum_{s\ge1}d_s\sum_v(M^{2st})_{vu}\right)
       \qquad\text{by \resultpartref{lem:noise-occupation}{item:noise-sample-occupation}}\\
 &\quad\le c\frac{\alpha^2}{q^2}a^{64}|C|.
\end{aligned}
\end{equation}
The occupation bound applies at every endpoint $v$, including
those outside $C$.

\emph{Summing the four contributions.}
Substitute \Cref{eq:noise-local-profile-deviation,eq:noise-local-profile-residual,eq:noise-local-profile-exit,eq:noise-local-profile-highpass}
into \Cref{eq:noise-local-profile-error-bound}, with the displayed
coefficients $4/q^2$ for the residual and exit terms. We obtain
\[
\begin{aligned}
 \sum_{i\ge1}\sum_{u\in C}e_i(u)
 &\le c\left[a^{66}
       +\frac{\alpha^2}{q^2}a^{-6}(a^{1000}+\epsilon t)
       +\frac{\alpha^2}{q^2}a^{64}\right]|C|\\
 &\le c\left[a^{66}+a^{-8}(a^{1000}+a^{999})+a^{62}\right]|C|
 \le ca^{62}|C|.
\end{aligned}
\]
The second line uses $\alpha^2/q^2=10^{-6}\alpha\le5\cdot10^{-6}a^{-2}$
and $\epsilon t\le a^{999}$ from \Cref{tab:noise-parameters}.
Taking $c_{\mathrm{loc}}$ large enough proves the required sum bound
and completes \resultpartref{lem:noise-local-bounds}{item:noise-local-profile}.
\end{proof}

\subsection{Every cluster is preserved before its size scale}
\label{subsec:noise-protection}
\begin{lemma}[No premature loss on a cluster]
\label{lem:noise-protection}
Fix a cluster $C$ and a stage $i\ge0$, with the parameters in
\Cref{tab:noise-parameters}.
\begin{enumerate}[label=\textbf{(\arabic*)},ref=\arabic*,leftmargin=*]
\item\label{item:noise-protected-retention} \textbf{Retention}
If $\alpha^i\le a^{10}|C|$, then
\[
 \frac1{|C|}\sum_{u\in C}(1-\mathbb E\keep_u(i)^2)<a^2,
 \qquad k_i(C)>1-a^2.
\]
\item\label{item:noise-protected-center} \textbf{Cluster mean}
If $i\le1$ or $\alpha^i\le a^{10}|C|$, then
\[
 \frac{1-100a}{|C|}\le\|F_iu_C\|_{\mathrm F,w}^2\le\frac{1+9a^{40}}{|C|}.
\]
\end{enumerate}
\end{lemma}

\begin{proof}
The case $i=0$ follows from $\keep_u(0)=1$ and $F_0=I$; assume $i\ge1$.

\paragraph{Proof of \resultpartref{lem:noise-protection}{item:noise-protected-retention}.}
We now carry out the retention argument described in the proof outline.
Let $\tau_u(i)$ be as defined in \Cref{alg:noise-keep},
line~\ref{line:noise-tau}. By
\resultpartref{lem:noise-fractional-gate}{item:noise-gate-loss} and
\resultpartref{lem:noise-local-bounds}{item:noise-local-profile},
for $\alpha^i\le|C|$,
\begin{equation}\label{eq:noise-loss-with-error}
 \begin{aligned}
 1-\mathbb E[\tau_u(i)^2]
 &\le32\alpha^{2i}\left\|\mathbb E[X_{u,i}^{\otimes2}]\right\|_{\mathrm F,w}^2
 \le4096\frac{\alpha^i}{|C|}+32e_i(u).
 \end{aligned}
\end{equation}
Independence of the two factors in
$\keep_u(j)=\keep_u(j-1)\tau_u(j)$ gives
$\mathbb E[\keep_u(j)^2]=\mathbb E[\keep_u(j-1)^2]\mathbb E[\tau_u(j)^2]$;
telescoping from $\keep_u(0)=1$ and using $0\le\keep_u(j-1)\le1$ gives
\begin{equation}\label{eq:noise-retention-telescoping}
 1-\mathbb E[\keep_u(i)^2]
 =\sum_{j=1}^i\mathbb E[\keep_u(j-1)^2]
                       \bigl(1-\mathbb E[\tau_u(j)^2]\bigr)
 \le\sum_{j=1}^i\bigl(1-\mathbb E[\tau_u(j)^2]\bigr).
\end{equation}
Fix $i\ge1$ with $\alpha^i\le|C|$, so that
\Cref{eq:noise-loss-with-error} applies at every $1\le j\le i$.
Since $0\le\keep_u(i)\le1$, we have
$\mathbb E[\keep_u(i)^2]\le\mathbb E[\keep_u(i)]$.
Recall that $k_i(C)=|C|^{-1}\sum_{u\in C}\mathbb E[\keep_u(i)]$
by \Cref{def:average-keep-score}.
Using \Cref{eq:noise-retention-telescoping} and summing over
$u\in C$ and $1\le j\le i$, we obtain
\begin{equation}\label{eq:noise-retention-summed-loss}
\begin{aligned}
 0\le1-k_i(C)
 &\le\frac1{|C|}\sum_{u\in C}\bigl(1-\mathbb E[\keep_u(i)^2]\bigr)\le\frac1{|C|}\sum_{u\in C}\sum_{j=1}^i
       \bigl(1-\mathbb E[\tau_u(j)^2]\bigr)\\
 &\le\frac1{|C|}\sum_{u\in C}\sum_{j=1}^i
       \left(4096\frac{\alpha^j}{|C|}+32e_j(u)\right)\\
 &=\frac{4096}{|C|}\sum_{j=1}^i\alpha^j
       +\frac{32}{|C|}\sum_{u\in C}\sum_{j=1}^ie_j(u)\le8192\frac{\alpha^i}{|C|}
       +\frac{32}{|C|}\sum_{u\in C}\sum_{j\ge1}e_j(u).
\end{aligned}
\end{equation}
The last inequality uses $\alpha\ge2$ and $e_j(u)\ge0$.
We now apply \resultpartref{lem:noise-local-bounds}{item:noise-local-profile}
to bound the sum of $e_j(u)$ by $c_{\mathrm{loc}}a^{62}|C|$. Thus
\[
 \frac1{|C|}\sum_{u\in C}\bigl(1-\mathbb E[\keep_u(i)^2]\bigr)
 \le8192\frac{\alpha^i}{|C|}+32c_{\mathrm{loc}}a^{62}.
\]
When $\alpha^i\le a^{10}|C|$, the choice of $a$ in \Cref{tab:noise-parameters} gives
\[
\begin{aligned}
 \frac1{|C|}\sum_{u\in C}\bigl(1-\mathbb E[\keep_u(i)^2]\bigr)
 \le8192a^{10}+32c_{\mathrm{loc}}a^{62}\le a^2/2<a^2,\quad 
 k_i(C)\ge1-a^2/2>1-a^2.
\end{aligned}
\]
\paragraph{Proof of \resultpartref{lem:noise-protection}{item:noise-protected-center}.}
We first consider $i=1$. Since $\keep_u(0)=1$, we have $D_1=(1-\delta)I$.
The filter recursion therefore gives
\begin{equation}\label{eq:noise-startup-filter}
 F_1f=(1-\delta)M^tf
 \oplus\sqrt{I-(1-\delta)^2M^{2t}}\,f.
\end{equation}
The two filter paths are $\texttt{L}$ and $\texttt{H}$, with collision weights
$\omega(\texttt L)=1$ and $\omega(\texttt H)=a^{40(1-a)}$.
Consequently,
\[
 \|F_1f\|_{\mathrm F,w}^2
 =(1-\delta)^2\|M^tf\|_2^2
 +a^{40(1-a)}
   \left\|\sqrt{I-(1-\delta)^2M^{2t}}\,f\right\|_2^2.
\]
For every cluster, regardless of its size,
\[
 \frac1{|C|}-\|M^tu_C\|_2^2=u_C^\top(I-M^{2t})u_C\le2t u_C^\top(I-M)u_C\le\frac{2\epsilon t}{|C|}\le\frac{100a}{|C|}.
\]
Here $I-M^{2t}\preceq2t(I-M)$ follows from
$1-\lambda^{2t}\le2t(1-\lambda)$ for $0\le\lambda\le1$,
and $u_C^\top(I-M)u_C\le\epsilon/|C|$ is \Cref{eq:noise-boundary-rayleigh}.
Discarding the nonnegative high-pass contribution gives
\begin{equation}\label{eq:noise-startup-preservation}
 \|F_1u_C\|_{\mathrm F,w}^2
 \ge(1-\delta)^2\|M^tu_C\|_2^2
 \ge\frac{1-2\delta-2\epsilon t}{|C|}
 \ge\frac{1-100a}{|C|}.
\end{equation}

Now let $i\ge2$ with $\alpha^i\le a^{10}|C|$.
By the definition $D_i=(1-\delta)\operatorname{diag}_{u\in V}
(\mathbb E[\keep_u(i-1)])$ in \Cref{tab:noise-parameters},
\[
 \frac1{|C|}\sum_{u\in C}(1-D_i(u,u))=1-(1-\delta)k_{i-1}(C)\le a^2/2+\delta=3a^2/2.
\]
Applying \resultpartref{cor:preservation-cluster}{item:cluster-preservation-full} and using
$\epsilon t\le a^{999}$ gives
\[
 \|F_iu_C\|_{\mathrm F,w}^2
 \ge\frac{1-72a-24\epsilon t/a-3\sqrt{3/2}\,a}{|C|}
 \ge\frac{1-100a}{|C|}.
\]
The upper bound in both cases follows from
\resultpartref{clm:noise-contractions}{item:noise-full-filter-bound}.
\end{proof}

\subsection{Norms and distances outside the exceptional set}

We now combine the two guarantees. For every cluster $C$,
\begin{equation}\label{eq:noise-classifier-input}
 \begin{gathered}
 \sum_{i\ge1}\alpha^{2i}\sum_{u\in C}
 \left\|F_i\1_u-F_iu_C\right\|_{\mathrm F,w}^4
 \le2c_{\mathrm{loc}}a^{66}|C|,\\
 i=1\ \text{or}\ \alpha^i\le a^{10}|C|
 \quad\Longrightarrow\quad
 \|F_iu_C\|_{\mathrm F,w}^2\ge\frac{1-100a}{|C|},\\
 \|F_if\|_{\mathrm F,w}^2\le(1+9a^{40})\|f\|_2^2\quad(f\in\mathbb R^V).
 \end{gathered}
\end{equation}

\begin{definition}[Exceptional cluster vertices]
\label{def:noise-exceptions}
Let $B_{\mathrm{clusters}}\subseteq S$ consist of the vertices $u\in C\in\mathcal C$ for which
\[
 \sum_{i\ge1}\alpha^{2i}
 \left\|F_i\1_u-F_iu_C\right\|_{\mathrm F,w}^4>a^{40}.
\]
\end{definition}
\begin{remark}
The set $B_{\mathrm{clusters}}$ is the exceptional set within $S$, common to all clusters
and all stages. The full exceptional set in
\Cref{def:noise-exceptions-all} is $B=B_{\mathrm{clusters}}\cup B_{\mathrm{noise}}$,
where $B_{\mathrm{noise}}\subseteq V\setminus S$; thus $B\cap S=B_{\mathrm{clusters}}$.
\end{remark}

\begin{proof}[Proof of \Cref{cor:noise-cluster-geometry}]
Take $B_{\mathrm{clusters}}$ from \Cref{def:noise-exceptions} and fix a cluster $C$.

\emph{$B_{\mathrm{clusters}}$ occupies a small fraction of every cluster.}
We verify the bound on this fraction stated in \Cref{eq:noise-pointwise}.
Summing the defining inequality over $u\in B_{\mathrm{clusters}}\cap C$ gives
\[
\begin{aligned}
 a^{40}|B_{\mathrm{clusters}}\cap C|
 &\le\sum_{u\in B_{\mathrm{clusters}}\cap C}\sum_{i\ge1}\alpha^{2i}
       \left\|F_i\1_u-F_iu_C\right\|_{\mathrm F,w}^4\\
 &\le\sum_{i\ge1}\alpha^{2i}\sum_{u\in C}
       \left\|F_i\1_u-F_iu_C\right\|_{\mathrm F,w}^4\\
 &\le2c_{\mathrm{loc}}a^{66}|C|
       \qquad\text{by \Cref{eq:noise-classifier-input}}.
\end{aligned}
\]
Dividing by $a^{40}|C|$ yields
$|B_{\mathrm{clusters}}\cap C|/|C|\le2c_{\mathrm{loc}}a^{26}$.

\emph{Concentration outside $B_{\mathrm{clusters}}$.}
For every $u\in C\setminus B_{\mathrm{clusters}}$ and $i\ge1$, the definition of $B_{\mathrm{clusters}}$ gives
\[
 \alpha^{2i}\left\|F_i\1_u-F_iu_C\right\|_{\mathrm F,w}^4
 \le\sum_{j\ge1}\alpha^{2j}
       \left\|F_j\1_u-F_ju_C\right\|_{\mathrm F,w}^4
 \le a^{40}.
\]
Taking fourth roots proves \Cref{eq:noise-good-vertex-deviation}.
Now set $i=i_C$. The definition of $i_C$ gives
$\alpha^i>a^{10}|C|/\alpha$ in both cases of the maximum, so
\Cref{eq:noise-good-vertex-deviation} and $\alpha\le5a^{-2}$ give
\begin{equation}\label{eq:noise-good-vertex-at-scale}
 \left\|F_i\1_u-F_iu_C\right\|_{\mathrm F,w}
 \le\frac{a^{10}}{\sqrt{\alpha^i}}
 \le\frac{a^5\sqrt\alpha}{\sqrt{|C|}}
 \le\frac{\sqrt5\,a^4}{\sqrt{|C|}}
 \qquad(u\in C\setminus B_{\mathrm{clusters}}).
\end{equation}
Since $i=1$ or $\alpha^i\le a^{10}|C|$,
\resultpartref{lem:noise-protection}{item:noise-protected-center} gives
\[
 \frac{\sqrt{1-100a}}{\sqrt{|C|}}
 \le\left\|F_iu_C\right\|_{\mathrm F,w}
 \le\frac{\sqrt{1+9a^{40}}}{\sqrt{|C|}}.
\]
The triangle and reverse triangle inequalities, together with
\Cref{eq:noise-good-vertex-at-scale}, now give
\[
 \sqrt{1-100a}-\sqrt5\,a^4
 \le\sqrt{|C|}\,\|F_i\1_u\|_{\mathrm F,w}
 \le\sqrt{1+9a^{40}}+\sqrt5\,a^4.
\]
Squaring proves $\|F_i\1_u\|_{\mathrm F,w}^2=(1\pm O(a))/|C|$.
Finally, for $u,v\in C\setminus B_{\mathrm{clusters}}$, \Cref{eq:noise-good-vertex-at-scale} gives
\[
\begin{aligned}
 \|F_i(\1_u-\1_v)\|_{\mathrm F,w}^2
 &\le\left(
       \left\|F_i\1_u-F_iu_C\right\|_{\mathrm F,w}
       +\left\|F_i\1_v-F_iu_C\right\|_{\mathrm F,w}
       \right)^2\le\left(\frac{2\sqrt5\,a^4}{\sqrt{|C|}}\right)^2
 =\frac{20a^8}{|C|}.
\end{aligned}
\]
\end{proof}

\section{Variation inside clusters}
\label{sec:classification}
\label{subsec:noise-classifier}

\subsection{Near orthogonality of cluster means}
\label{subsec:noise-cluster-separation}

Recall that, outside a set $B_{\mathrm{clusters}}$ with
$|B_{\mathrm{clusters}}\cap C|\le2c_{\mathrm{loc}}a^{26}|C|$ in every cluster
(\Cref{cor:noise-cluster-geometry}), vertices stay close to their
filtered cluster mean. Specifically,
\resultpartref{lem:noise-protection}{item:noise-protected-center}
and \Cref{eq:noise-good-vertex-deviation} give, for $i\ge1$ and $u\in C\setminus B_{\mathrm{clusters}}$,
\begin{equation}\label{eq:noise-classification-geometry}
 \alpha^i\le a^{10}|C|
 \quad\Longrightarrow\quad
 \begin{cases}
 \displaystyle \|F_i\1_u\|_{\mathrm F,w}
 \ge\frac{\sqrt{1-100a}}{\sqrt{|C|}}
       -\frac{a^{10}}{\sqrt{\alpha^i}},\\[6pt]
 \displaystyle \left\|F_i\1_u-F_iu_C\right\|_{\mathrm F,w}
 \le\frac{a^{10}}{\sqrt{\alpha^i}}.
 \end{cases}
\end{equation}
At the selected stage $i_C$, \Cref{cor:noise-cluster-geometry} gives
$\|F_{i_C}\1_u\|_{\mathrm F,w}^2=(1\pm O(a))/|C|$.
Additionally, for every vertex $v\in V$, including those outside the
clusters, \resultpartref{lem:noise-moment-bounds}{item:noise-moment-second}
and the mean identity in \Cref{lem:means} give
\[
 \|F_i\1_v\|_{\mathrm F,w}\le\frac{\sqrt{8\alpha}}{\sqrt{\alpha^i}}.
\]

For graphs consisting entirely of clusters of the same size,
\cite[Section~2.1]{kapralov2026spectral} also builds a polynomial
filter, which we denote by $P$, and uses random walks to approximate
$\langle P\1_u,P\1_v\rangle$ in sublinear time.
Their test works because the cluster means $Pu_C$ are nearly
orthogonal and, for vertices $u,v\in C$ outside a small exceptional set,
\cite[Eq.~(5), Lemma~2.7, and Theorem~2.10]{kapralov2026spectral} gives
\[
 \|P(\1_u-\1_v)\|_2
 \ll\left\|Pu_C\right\|_2
 \approx\frac1{\sqrt{|C|}}.
\]
Our final geometric step is therefore also to prove near orthogonality
of the cluster means. The following lemma gives this property for $F_i$.

\begin{lemma}[Near orthogonality of cluster means]
\label{lem:noise-cluster-means}
Let $C,D$ be distinct clusters, and let $i\ge1$ satisfy either $i=1$
or $\alpha^i\le a^{10}\min\{|C|,|D|\}$. Then
\begin{equation}\label{eq:noise-cluster-means-orthogonal}
 \left|\left\langle F_iu_C,
                         F_iu_D\right\rangle_w\right|
 \le\frac{101a}{\sqrt{|C||D|}}.
\end{equation}
In particular, the cluster means are separated:
\begin{equation}\label{eq:noise-cluster-means-separated}
 \left\|F_iu_C-F_iu_D\right\|_{\mathrm F,w}^2
 \ge(1-202a)\left(\frac1{|C|}+\frac1{|D|}\right).
\end{equation}
\end{lemma}
\begin{proof}
Recall that $u_C=\1_C/|C|$ and $u_D=\1_D/|D|$.
Under the stated condition on $i$, both
$|C|\|F_iu_C\|_{\mathrm F,w}^2$ and $|D|\|F_iu_D\|_{\mathrm F,w}^2$
are at least $1-100a$, by
\resultpartref{lem:noise-protection}{item:noise-protected-center}.
Since $u_C\perp u_D$, we have $\|\sqrt{|C|}u_C\pm\sqrt{|D|}u_D\|_2^2=2$.
Applying \resultpartref{clm:noise-contractions}{item:noise-full-filter-bound}
to these two vectors gives
\[
\begin{aligned}
 2\sqrt{|C||D|}|\langle F_iu_C,F_iu_D\rangle_w|
 &=\max_{\pm}\|F_i(\sqrt{|C|}u_C\pm\sqrt{|D|}u_D)\|_{\mathrm F,w}^2
       -|C|\|F_iu_C\|_{\mathrm F,w}^2-|D|\|F_iu_D\|_{\mathrm F,w}^2\\
 &\le2(1+a)-2(1-100a)=202a.
\end{aligned}
\]
Dividing by $2\sqrt{|C||D|}$ proves
\Cref{eq:noise-cluster-means-orthogonal}.
Expanding the squared distance and using
$2/\sqrt{|C||D|}\le1/|C|+1/|D|$, we obtain
\[
\begin{aligned}
 \left\|F_iu_C-F_iu_D\right\|_{\mathrm F,w}^2
 \ge(1-100a)\left(\frac1{|C|}+\frac1{|D|}\right)
       -\frac{202a}{\sqrt{|C||D|}}\ge(1-201a)\left(\frac1{|C|}+\frac1{|D|}\right),
\end{aligned}
\]
which proves \Cref{eq:noise-cluster-means-separated}.
\end{proof}

\subsection{Correlation estimates}
\label{subsec:noise-correlation-guarantee}

Recall that, as in the birthday-paradox algorithm of
\cite{kapralov2026spectral}, we estimate filter inner products by
counting filter path collisions.
\Cref{alg:noise-sample-collision} samples these collisions using
$\SampleCollision$. For independent $X_{u,i}$ and $X'_{v,i}$,
\resultpartref{lem:means}{item:noise-mean-raw} gives
\[
 \mathbb E[\langle X_{u,i},X'_{v,i}\rangle_w]
 =\langle F_i\1_u,F_i\1_v\rangle_w.
\]
$\ComputeCorrelation$ (\Cref{alg:noise-correlation}) averages independent collision samples, repeats
this calculation independently, and returns the median of the averages
to increase the success probability.

\paragraph{Depth of a trial.} The size scale determines the sampling effort:
for typical vertices in a cluster $C$, the inner products we want to
resolve at the relevant stage are of order $1/|C|$.
Larger clusters therefore require smaller additive error and a larger
stage $i$, hence larger trees of filter path walks
(\Cref{subsec:tech-tree-idea}).
Since the relevant cluster size is unknown, $\Cluster$
(\Cref{alg:noise-pair}) tries the scales $\alpha,\alpha^2,\ldots$.
The pair is compared at the first stage that passes the norm test in
line~\ref{line:noise-pair-record}.
For two clustered vertices outside $B_{\mathrm{clusters}}$, with accurate estimates,
the scale at this stage is within a factor $16\alpha$ of
$a^{10}$ times the smaller cluster size, unless the test passes
already at stage one (\Cref{lem:noise-first-record}).

A \emph{depth-$h$ trial} of $\Cluster$ tests stages $1,\ldots,h$,
stopping earlier if it reaches a decision or exceeds its work cap
(\Cref{subsec:noise-classifier-pseudocode}). In
$\ComputeCorrelation(u,v,i,h)$, $i$ is the stage being sampled and
$h$ is this maximum trial depth. The number $b_h$ of independent
averages is chosen so that all returned estimates in the trial are
accurate with probability at least $99/100$
(\Cref{lem:noise-correlation-multiple}).

\begin{algorithm}[!htbp]
\caption{$\ComputeCorrelation(u,v,i,h)$: estimate an inner product}
\label{alg:noise-correlation}
\begin{algorithmic}[1]
\Statex \textbf{input:} $u,v\in V$ and $1\le i\le h$, under the current trial's work cap
\Statex \textbf{output:} the estimate $\langle F_i\1_u,F_i\1_v\rangle_{w,h}$
\State $N\gets\lceil16384\alpha^2a^{-40}\rceil$, $b_h\gets2\lceil\log_4(300(h+1))\rceil+1$
    \label{line:noise-correlation-counts}
\State Independently sample $\langle X_{r,\ell},X'_{r,\ell}\rangle_w\gets\SampleCollision(u,v,i)$ for $r\in[b_h]$, $\ell\in[N]$
    \label{line:noise-correlation-clouds}
\State $A_r\gets N^{-1}\sum_{\ell=1}^N\langle X_{r,\ell},X'_{r,\ell}\rangle_w$ for $r\in[b_h]$\Comment{Averaging; \Cref{def:noise-weighted-collisions}}
    \label{line:noise-correlation-product}\label{line:noise-correlation-average}
\State \Return $\langle F_i\1_u,F_i\1_v\rangle_{w,h}\coloneqq\operatorname{median}(A_1,\ldots,A_{b_h})$\Comment{Median trick}
    \label{line:noise-correlation-median}
\end{algorithmic}
\end{algorithm}

\begin{lemma}[Accuracy of $\ComputeCorrelation$]
\label{lem:noise-correlation-accuracy}
For every $u,v\in V$ and $1\le i\le h$, write
$\langle F_i\1_u,F_i\1_v\rangle_{w,h}$ for the output of the uncapped
call $\ComputeCorrelation(u,v,i,h)$. Then
\[
 \Pr\!\left[
  \left|\langle F_i\1_u,F_i\1_v\rangle_{w,h}
       -\langle F_i\1_u,F_i\1_v\rangle_w\right|
  >\frac{a^{20}}{2\alpha^i}
 \right]
 \le\frac{1}{4(300(h+1))^2}.
\]
\end{lemma}
\begin{proof}
By \Cref{alg:noise-sample-collision}, the pairs
$(X_{r,\ell},X'_{r,\ell})$ are independent copies of
$(X_{u,i},X'_{v,i})$. By \resultpartref{lem:means}{item:noise-mean-raw},
$\mathbb E[\langle X_{r,\ell},X'_{r,\ell}\rangle_w]=\langle F_i\1_u,F_i\1_v\rangle_w$.
By independence and the tensor Frobenius norm in
\Cref{def:noise-weighted-collisions},
$\mathbb E[\langle X_{r,\ell},X'_{r,\ell}\rangle_w^2]
=\langle\mathbb E[X_{u,i}^{\otimes2}],
\mathbb E[X_{v,i}^{\otimes2}]\rangle_{\mathrm F,w}$.
Cauchy--Schwarz and
\resultpartref{lem:noise-moment-bounds}{item:noise-moment-second}
therefore give
$\operatorname{Var}\langle X_{r,\ell},X'_{r,\ell}\rangle_w\le64\alpha^2/\alpha^{2i}$.
Recall that $A_r=N^{-1}\sum_{\ell=1}^N\langle X_{r,\ell},X'_{r,\ell}\rangle_w$
is the average of the $N$ independent collision samples in
line~\ref{line:noise-correlation-average}.
Chebyshev's inequality therefore gives
\[
 \Pr\!\left[|A_r-\langle F_i\1_u,F_i\1_v\rangle_w|
 >\frac{a^{20}}{2\alpha^i}\right]
 \le\frac{256\alpha^2a^{-40}}{N}\le\frac1{64}.
\]
For the median to fail the same tolerance, at least $(b_h+1)/2$
averages must fail. Their independence bounds this probability by
\[
 2^{b_h}(1/64)^{(b_h+1)/2}\le4^{-b_h}
 \le\frac1{4(300(h+1))^2}.
\]
\end{proof}

In \Cref{alg:noise-pair}, the tests of the squared norms
$\|F_i\1_z\|_{\mathrm F,w}^2$ for $z\in\{u,v\}$
(line~\ref{line:noise-pair-record}) and of the squared distance
$\|F_i(\1_u-\1_v)\|_{\mathrm F,w}^2$
(line~\ref{line:noise-pair-distance}) run sequentially:
earlier test results determine which calls are made next.
We need all these calls to succeed, so we extend
\Cref{lem:noise-correlation-accuracy} to an entire trial.

\begin{lemma}[Simultaneous accuracy of $\ComputeCorrelation$]
\label{lem:noise-correlation-multiple}
Fix $u,v\in V$ and $h\ge1$.
With probability at least $99/100$, every call to $\ComputeCorrelation$
in lines~\ref{line:noise-pair-norms} and
\ref{line:noise-pair-comparison-norms}--\ref{line:noise-pair-correlation}
of \Cref{alg:noise-pair} during one depth-$h$ trial of $\Cluster(u,v)$
succeeds in the following sense: if $z,z'\in\{u,v\}$ are the queried
vertices and $i$ is the stage, its returned estimate, if any, satisfies
\[
 \left|\langle F_i\1_z,F_i\1_{z'}\rangle_{w,h}
       -\langle F_i\1_z,F_i\1_{z'}\rangle_w\right|
 \le\frac{a^{20}}{\alpha^i}.
\]
\end{lemma}
\begin{proof}
Let $i$ be the stage and $z,z'$ the queried vertices of a call made
by the trial. Condition on all outcomes before this call; these fix
$i,z,z'$, and the call uses fresh samples.
If the call returns an estimate before the work cap is reached,
that estimate equals the output of the uncapped call using the same samples.
By \Cref{lem:noise-correlation-accuracy}, the conditional probability
of returning an estimate with error greater than $a^{20}/\alpha^i$
is at most $1/[4(300(h+1))^2]$.
The same bound holds without conditioning, since it holds for every
possible set of previous outcomes.
There are two calls per tested stage and at most three further calls
for the distance comparison, hence at most $2h+3\le5(h+1)$ calls.
The union bound gives
\[
\begin{aligned}
 \Pr[\text{some returned estimate violates the bound}]
 &\le\frac{2h+3}{4(300(h+1))^2}
 \le\frac{5(h+1)}{4(300(h+1))^2}\\
 &=\frac{1}{72000(h+1)}<\frac1{100}.
\end{aligned}
\]
\end{proof}

\subsection{$\Cluster$ and its correctness}
\label{subsec:noise-classifier-pseudocode}

$\Cluster(u,v)$ uses $\ComputeCorrelation$ to approximate
$\|F_i\1_u\|_{\mathrm F,w}^2$, $\|F_i\1_v\|_{\mathrm F,w}^2$,
and $\langle F_i\1_u,F_i\1_v\rangle_w$.
At each stage, it checks the norm condition in
\Cref{alg:noise-pair}, line~\ref{line:noise-pair-record}.
If the condition holds, it uses three fresh estimates to approximate
the squared distance (line~\ref{line:noise-pair-distance}):
\[
 \|F_i\1_u-F_i\1_v\|_{\mathrm F,w}^2
 \approx\langle F_i\1_u,F_i\1_u\rangle_{w,h}
       +\langle F_i\1_v,F_i\1_v\rangle_{w,h}
       -2\langle F_i\1_u,F_i\1_v\rangle_{w,h}.
\]
It returns \textbf{same} when this estimated distance is small.
The guarantee requires at least one endpoint in $S$ and both
endpoints outside the common exceptional set.

\paragraph{Capping the work.}
In $\Child$, the negative high-pass term requests a random number
$2s$ of walk blocks, with no fixed upper bound
(\Cref{alg:noise-children}, line~\ref{line:noise-children-length}).
Each completed block calls $\keep$, which generates further walk trees.
Thus $\mathcal T$, $\keep$, and $\SampleCollision$, and hence
$\ComputeCorrelation$, also have random running times with no
deterministic upper bound. \Cref{lem:noise-sampling-work} bounds their
expected work. To prevent a trial from using much more than this
expectation bound, we impose a limit on its total work.

Each iteration of \Cref{alg:noise-pair},
line~\ref{line:noise-pair-batch}, is one depth-$h$ trial.
For a sufficiently large absolute constant $c_{\mathrm w}$ chosen
in \Cref{sec:work}, its work cap is
\begin{equation}\label{eq:noise-work-cap}
 W_h=\left\lceil100c_{\mathrm w}(\phi^{-1}a^{-1})^{c_{\mathrm w}}[c_{\mathrm w}q\lceil\log_2(2\alpha)\rceil]^h\log(h+2)\right\rceil.
\end{equation}
Work counts all operations, including walk steps, node updates,
recursive calls, random choices, forming and sorting coordinate
lists, and counting filter path collisions, also inside $\keep$.
A trial that exceeds $W_h$ returns \textbf{unfinished}
(line~\ref{line:noise-pair-abort}).

\begin{algorithm}[!htb]
\caption{$\Cluster(u,v)$: classify a pair}
\label{alg:noise-pair}
\begin{algorithmic}[1]
\Statex \textbf{input:} vertices $u,v\in V$
\State \textbf{if~}$u=v$ \textbf{return same}

\State $h\gets1$, $s\gets\alpha$
\Loop
    \State $m_h\gets\left\lceil100\log\!\left(100(h+2)c_{\mathrm w}q\lceil\log_2(2\alpha)\rceil\right)\right\rceil$
    \For{$r=1,\ldots,m_h$}\Comment{one depth-$h$ trial}
        \label{line:noise-pair-batch}
        \State $A_r\gets\textbf{unfinished}$
        \State if this trial exceeds the work cap $W_h$, continue to the next $r$
            \label{line:noise-pair-cap}\label{line:noise-pair-abort}
        \For{$i=1,\ldots,h$}
            \State For $z\in\{u,v\}$, set $\langle F_i\1_z,F_i\1_z\rangle_{w,h}\gets\ComputeCorrelation(z,z,i,h)$
                \label{line:noise-pair-norms}
            \If{$\alpha^i\max_{z\in\{u,v\}}\langle F_i\1_z,F_i\1_z\rangle_{w,h}\ge a^{10}/(4\alpha)$}
                \label{line:noise-pair-record}
                \State $\langle F_i\1_u,F_i\1_u\rangle_{w,h}\gets\ComputeCorrelation(u,u,i,h)$\Comment{Fresh samples}
                    \label{line:noise-pair-comparison-norms}
                \State $\langle F_i\1_v,F_i\1_v\rangle_{w,h}\gets\ComputeCorrelation(v,v,i,h)$
                \State $\langle F_i\1_u,F_i\1_v\rangle_{w,h}\gets\ComputeCorrelation(u,v,i,h)$
                    \label{line:noise-pair-correlation}
                \State \textbf{if} $\langle F_i\1_u,F_i\1_u\rangle_{w,h}+\langle F_i\1_v,F_i\1_v\rangle_{w,h}-2\langle F_i\1_u,F_i\1_v\rangle_{w,h}<\frac{a^{10}}{64\alpha^{i+1}}$ \textbf{then }
                    \label{line:noise-pair-distance}
                \State \qquad $A_r\gets\textbf{same}$ \textbf{ else } $A_r\gets\textbf{different}$
                    \label{line:noise-pair-decision}
                \State leave the loop over $i$
            \EndIf
        \EndFor
    \EndFor
\State \textbf{if }$|\{r\in[m_h]:A_r=\textbf{same}\}|>m_h/2$ \textbf{then return same}
    \label{line:noise-pair-majority}
\State \textbf{if }$|\{r\in[m_h]:A_r=\textbf{different}\}|>m_h/2$ \textbf{then return different}

    \State \textbf{if} $s\ge n$ \textbf{then return different}
        \label{line:noise-pair-stop}
    \State $h\gets h+1$, $s\gets\alpha s$
        \label{line:noise-pair-next-depth}
\EndLoop
\end{algorithmic}
\end{algorithm}
At each depth $h$, the loop in \Cref{alg:noise-pair},
line~\ref{line:noise-pair-batch}, runs $m_h$ independent trials.
Each trial searches stages $1,\ldots,h$ and records its outcome as $A_r$.
The majority in line~\ref{line:noise-pair-majority} counts all
$m_h$ trials, including those marked \textbf{unfinished}.
If neither answer has a strict majority, the algorithm increases
the depth (line~\ref{line:noise-pair-next-depth}), unless
$s=\alpha^h\ge n$, in which case it returns \textbf{different}
(line~\ref{line:noise-pair-stop}). This occurs at the terminal depth
$H$ from \Cref{tab:noise-parameters}.

\paragraph{Preserving the target cluster (the norm test, line~\ref{line:noise-pair-record}).}
\Cref{lem:noise-correlation-multiple} bounds the additive error of
all returned estimates by $a^{20}/\alpha^i$ at stage $i$.
At stage $i$, $\Cluster$ checks whether
\begin{equation}\label{eq:noise-record}
 \alpha^i\max_{z\in\{u,v\}}\langle F_i\1_z,F_i\1_z\rangle_{w,h}
 \ge\frac{a^{10}}{4\alpha}.
\end{equation}
If neither endpoint passes, it continues to the next stage without
comparing the pair. If no stage through $h$ passes, the trial remains
\textbf{unfinished}.

Recall \Cref{eq:noise-classification-geometry}: for
$u,v\in C\setminus B_{\mathrm{clusters}}$, we want
\[
 \|F_i(\1_u-\1_v)\|_{\mathrm F,w}
 \ll\min\{\|F_i\1_u\|_{\mathrm F,w},\|F_i\1_v\|_{\mathrm F,w}\},
\]
while $F_i$ still preserves the cluster mean.
If the norm estimates show that at least one of $u,v$ has a large norm
under $F_i$ (line~\ref{line:noise-pair-record}), $\Cluster$ tests the
\emph{closeness of $u$ and $v$} using fresh estimates
(line~\ref{line:noise-pair-distance}).
With accurate estimates,
\resultpartref{lem:noise-first-record}{item:noise-first-record-decision}
shows that this test correctly classifies two vertices in
$S\setminus B_{\mathrm{clusters}}$: it returns \textbf{same} when they
belong to the same cluster and \textbf{different} when they belong to
different clusters. \Cref{lem:noise-one-cluster-decision}
extends correctness to a pair with one endpoint in the noise,
outside a small exceptional set.

\begin{lemma}[The comparison stage and correctness]
\label{lem:noise-first-record}
Let $B_{\mathrm{clusters}}$ be the exceptional set from \Cref{def:noise-exceptions}.
Fix distinct $u,v\in S\setminus B_{\mathrm{clusters}}$ and one depth-$h$
trial of $\Cluster(u,v)$ in \Cref{alg:noise-pair}.
Fix the values $\langle F_i\1_z,F_i\1_{z'}\rangle_{w,h}$ returned by its
calls to $\ComputeCorrelation(z,z',i,h)$ in
lines~\ref{line:noise-pair-norms} and
\ref{line:noise-pair-comparison-norms}--\ref{line:noise-pair-correlation}.
Here $z,z'\in\{u,v\}$ and $1\le i\le h$; repeated calls have separate values.
Assume that each returned value satisfies the bound from
\Cref{lem:noise-correlation-multiple}, namely
\begin{equation}\label{eq:noise-pair-accuracy-assumption}
 \left|\langle F_i\1_z,F_i\1_{z'}\rangle_{w,h}
       -\langle F_i\1_z,F_i\1_{z'}\rangle_w\right|
 \le\frac{a^{20}}{\alpha^i}.
\end{equation}
Write $C(z)$ for the cluster containing $z$.
\begin{enumerate}[label=\textbf{(\arabic*)},ref=\arabic*,leftmargin=*]
\item\label{item:noise-first-record-crossing} \textbf{Stage of the norm test (line~\ref{line:noise-pair-record})}
If $j\le h$ is the first stage at which the norm condition in
\Cref{eq:noise-record} holds, then
\[
 \frac{\alpha^j}{\min\{|C(u)|,|C(v)|\}}\ge\frac{a^{10}}{16\alpha},
 \qquad
 j>1\ \Longrightarrow\
 \frac{\alpha^j}{\min\{|C(u)|,|C(v)|\}}<a^{10}.
\]
\item\label{item:noise-first-record-decision} \textbf{Pair decision}
Whenever $\Cluster$ tests the closeness of $u$ and $v$
(line~\ref{line:noise-pair-distance}), it sets
$A_r=\textbf{same}$ if $C(u)=C(v)$ and $A_r=\textbf{different}$ otherwise.
If the trial does not exceed the work cap (line~\ref{line:noise-pair-cap}) and
\[
 h\ge h_*:=\min\left\{k\ge1:\alpha^k\ge (a^{10}/\alpha)
                  \min\{|C(u)|,|C(v)|\}\right\},
\]
then $\Cluster$ tests the closeness of $u$ and $v$ at a stage $j\le h_*$
(line~\ref{line:noise-pair-distance}).
\end{enumerate}
\end{lemma}
\begin{proof}
\leavevmode

\paragraph{Proof of \textbf{(\ref{item:noise-first-record-crossing})}.}
The parameters in \Cref{tab:noise-parameters} satisfy
$a\le10^{-4}$ and $\alpha\le5a^{-2}$; in particular,
$a^{20}\le a^{10}/(16384\alpha)$ and $202a\le1/4$.

Consider either endpoint $u\in C\setminus B_{\mathrm{clusters}}$.
By \Cref{cor:noise-cluster-geometry}, its deviation from the filtered
cluster mean satisfies
$\|F_i\1_u-F_iu_C\|_{\mathrm F,w}\le a^{10}/\sqrt{\alpha^i}$
at every stage $i\ge1$.
By \resultpartref{clm:noise-contractions}{item:noise-full-filter-bound},
the mean satisfies
$\|F_iu_C\|_{\mathrm F,w}^2\le(1+a)/|C|$, since $9a^{40}\le a$.
Combining these two bounds with
$\|f+g\|_{\mathrm F,w}^2\le2\|f\|_{\mathrm F,w}^2+2\|g\|_{\mathrm F,w}^2$
and the estimation error in \Cref{eq:noise-pair-accuracy-assumption}
gives, for every estimate returned in line~\ref{line:noise-pair-norms},
\begin{equation}\label{eq:noise-pair-norm-below-threshold}
\begin{aligned}
 \alpha^i\langle F_i\1_u,F_i\1_u\rangle_{w,h}
 &\le\alpha^i\|F_i\1_u\|_{\mathrm F,w}^2+a^{20}\\
 &\le2\alpha^i\left\|F_iu_C\right\|_{\mathrm F,w}^2
      +2\alpha^i\left\|F_i\left(\1_u-u_C\right)\right\|_{\mathrm F,w}^2+a^{20}\\
 &\le2(1+a)\frac{\alpha^i}{|C|}+3a^{20}\\
 &<\left(\frac{1+a}{8}+\frac3{16384}\right)\frac{a^{10}}{\alpha}
 <\frac{a^{10}}{4\alpha}
 \qquad\left(\frac{\alpha^i}{|C|}<\frac{a^{10}}{16\alpha}\right).
\end{aligned}
\end{equation}
Thus this endpoint cannot pass the norm test
(line~\ref{line:noise-pair-record}) while
$\alpha^i/|C|<a^{10}/(16\alpha)$.

For this endpoint's cluster $C$, define
\[
 i_*:=\min\left\{i\ge1:\frac{\alpha^i}{|C|}\ge\frac{a^{10}}{\alpha}\right\}.
\]
We show that, if the trial evaluates the norm test
(line~\ref{line:noise-pair-record}) at $i=i_*$, the estimate for $u$
passes its threshold. If $i_*>1$, minimality gives
$\alpha^{i_*-1}/|C|<a^{10}/\alpha$, hence
$\alpha^{i_*}/|C|<a^{10}$.
Thus either $i_*=1$ or $\alpha^{i_*}<a^{10}|C|$, so
\resultpartref{lem:noise-protection}{item:noise-protected-center} gives
$\|F_{i_*}u_C\|_{\mathrm F,w}^2\ge(1-100a)/|C|$.
Using $\|f+g\|_{\mathrm F,w}^2\ge\frac12\|f\|_{\mathrm F,w}^2-\|g\|_{\mathrm F,w}^2$
for the same decomposition into the mean and the deviation, and
using \Cref{eq:noise-pair-accuracy-assumption}, we obtain
\begin{equation}\label{eq:noise-pair-norm-above-threshold}
\begin{aligned}
 \alpha^{i_*}\langle F_{i_*}\1_u,F_{i_*}\1_u\rangle_{w,h}
 &\ge\alpha^{i_*}\|F_{i_*}\1_u\|_{\mathrm F,w}^2-a^{20}\\
 &\ge\frac{\alpha^{i_*}}2\left\|F_{i_*}u_C\right\|_{\mathrm F,w}^2
      -\alpha^{i_*}\left\|F_{i_*}\left(\1_u-u_C\right)\right\|_{\mathrm F,w}^2-a^{20}\\
 &\ge\frac{1-100a}{2}\frac{\alpha^{i_*}}{|C|}-2a^{20}\ge\left(\frac{1-100a}{2}-\frac2{16384}\right)\frac{a^{10}}{\alpha}
 >\frac{a^{10}}{4\alpha}.
\end{aligned}
\end{equation}
Consequently, if the norm test (line~\ref{line:noise-pair-record})
first passes at stage $j$, then
$j\le i_*$ for each endpoint: a trial reaching $i_*$ must already
pass the test there by \Cref{eq:noise-pair-norm-above-threshold}.
If $j>1$, then $i_*>1$ for both endpoints, so
$\alpha^j/|C|\le\alpha^{i_*}/|C|<a^{10}$ for both clusters.
At least one endpoint passes at $j$, so
\Cref{eq:noise-pair-norm-below-threshold} gives
$\alpha^j/|C|\ge a^{10}/(16\alpha)$ for its cluster.
Replacing $|C|$ by $\min\{|C(u)|,|C(v)|\}\le|C|$ proves the lower bound.

\paragraph{Proof of \textbf{(\ref{item:noise-first-record-decision})}.}
Let $j$ be the stage at which the distance test
(line~\ref{line:noise-pair-distance}) is reached, and write $C=C(u)$
and $D=C(v)$. This is the first stage at which either endpoint passes
the norm test (line~\ref{line:noise-pair-record}).
By \Cref{cor:noise-cluster-geometry}, each filtered vertex is within
$a^{10}/\sqrt{\alpha^j}$ of its filtered cluster mean. Thus the
triangle inequality gives
\begin{equation}\label{eq:noise-pair-deviation}
 \left\|F_j(\1_u-\1_v)
       -\left(F_ju_C-F_ju_D\right)\right\|_{\mathrm F,w}^2
 \le\frac{4a^{20}}{\alpha^j}.
\end{equation}
If $C=D$, their means cancel, so
$\|F_j(\1_u-\1_v)\|_{\mathrm F,w}^2\le4a^{20}/\alpha^j$.

If $C\ne D$, \textbf{(\ref{item:noise-first-record-crossing})} gives either
$j=1$ or $\alpha^j<a^{10}\min\{|C|,|D|\}$.
By \Cref{lem:noise-cluster-means}, the cluster means are therefore separated:
\[
\begin{aligned}
 \left\|F_ju_C-F_ju_D\right\|_{\mathrm F,w}^2
 &\ge(1-202a)\left(\frac1{|C|}+\frac1{|D|}\right)\ge\frac3{4\min\{|C|,|D|\}}
 \ge\frac{3a^{10}}{64\alpha^{j+1}}.
\end{aligned}
\]
The second inequality uses $202a\le1/4$; the last uses the lower
bound on $\alpha^j/\min\{|C|,|D|\}$ from
\textbf{(\ref{item:noise-first-record-crossing})}.
Apply
$\|f+g\|_{\mathrm F,w}^2\ge\frac34\|f\|_{\mathrm F,w}^2-3\|g\|_{\mathrm F,w}^2$
with $f=F_ju_C-F_ju_D$ and
$g=F_j(\1_u-\1_v)-f$.
Combining the separation bound with \Cref{eq:noise-pair-deviation} yields
\[
 \|F_j(\1_u-\1_v)\|_{\mathrm F,w}^2
 \ge\frac{9a^{10}}{256\alpha^{j+1}}-\frac{12a^{20}}{\alpha^j}
 \ge\left(\frac9{256}-\frac{12}{16384}\right)\frac{a^{10}}{\alpha^{j+1}}
 >\frac{a^{10}}{32\alpha^{j+1}}.
\]

It remains to account for the three fresh estimates in
lines~\ref{line:noise-pair-comparison-norms}--\ref{line:noise-pair-correlation}.
By \Cref{eq:noise-pair-accuracy-assumption}, their errors in the
squared-distance expression sum to at most
$(1+1+2)a^{20}/\alpha^j=4a^{20}/\alpha^j$.
Therefore the quantity tested in line~\ref{line:noise-pair-distance} satisfies
\[
\begin{aligned}
 &\langle F_j\1_u,F_j\1_u\rangle_{w,h}
  +\langle F_j\1_v,F_j\1_v\rangle_{w,h}
  -2\langle F_j\1_u,F_j\1_v\rangle_{w,h}\\
 &\qquad\begin{cases}
 \displaystyle\le\frac{8a^{20}}{\alpha^j}
 \le\frac{a^{10}}{2048\alpha^{j+1}}
 <\frac{a^{10}}{64\alpha^{j+1}},&C=D,\\[6pt]
 \displaystyle>\frac{a^{10}}{32\alpha^{j+1}}-\frac{4a^{20}}{\alpha^j}
 \ge\left(\frac1{32}-\frac1{4096}\right)\frac{a^{10}}{\alpha^{j+1}}
 >\frac{a^{10}}{64\alpha^{j+1}},&C\ne D.
 \end{cases}
\end{aligned}
\]
Thus line~\ref{line:noise-pair-decision} returns \textbf{same} exactly
when $C=D$.
Finally, for an endpoint in the smaller cluster, the stage $i_*$ in
\textbf{(\ref{item:noise-first-record-crossing})} is precisely $h_*$.
If $h\ge h_*$ and the trial does not exceed the work cap,
\Cref{eq:noise-pair-norm-above-threshold} forces the norm test
(line~\ref{line:noise-pair-record}) to pass by stage $h_*$, so the
distance test (line~\ref{line:noise-pair-distance}) and decision occur
at some $j\le h_*$.
\end{proof}

A noise vertex $v\notin S$ may have $F_j\1_v$ close to the filtered
cluster mean $F_ju_C$, so the distance test
(line~\ref{line:noise-pair-distance}) could mistake it for a vertex of $C$.
When the cluster mean is preserved, such closeness gives a large
inner product with $F_ju_C$;
we use this inner product to define the exceptional noise vertices below.

\begin{definition}[Exceptional noise vertices]
\label{def:noise-exceptions-all}
Let $H$ be the terminal depth from \Cref{tab:noise-parameters}.
For each cluster $C$, let $J_C$ be the set consisting of stage one
and the stages $2\le j\le H$ for which the ratio $\alpha^j/|C|$
lies in the following range:
\[
 J_C=\{1\}\cup\left\{2\le j\le H:\frac{a^{10}}{16\alpha}\le\frac{\alpha^j}{|C|}<a^{10}\right\}.
\]
Let $B_{\mathrm{noise}}\subseteq V\setminus S$ consist of the vertices $v$
for which
\[
 |\langle F_ju_C,F_j\1_v\rangle_w|\ge\frac1{4|C|}
 \qquad\text{for some }C\in\mathcal C\text{ and }j\in J_C.
\]
The full exceptional set is $B=B_{\mathrm{clusters}}\cup B_{\mathrm{noise}}$.
\end{definition}

\begin{lemma}[The number of exceptional noise vertices]
\label{lem:noise-exception-count}
The sets in \Cref{def:noise-exceptions-all} satisfy
\[
 |B_{\mathrm{noise}}|\le5000a|S|,\qquad |B|\le Ca|S|.
\]
\end{lemma}
\begin{proof}
Fix $C\in\mathcal C$ and $j\in J_C$. By the definition of $J_C$,
either $j=1$ or $\alpha^j<a^{10}|C|$, so
\resultpartref{lem:noise-protection}{item:noise-protected-center}
gives $\|F_ju_C\|_{\mathrm F,w}^2\ge(1-100a)/|C|$.
By \resultpartref{clm:noise-contractions}{item:noise-full-filter-bound},
\begin{equation}\label{eq:noise-correlation-deficit-bounds}
 0\preceq(1+a)I-F_j^*W_j^2F_j\preceq(1+a)I.
\end{equation}
For $v\notin C$, the coordinate $(u_C)_v$ is zero. By the definition
of the weighted inner product, the $v$-th coordinate of
$((1+a)I-F_j^*W_j^2F_j)u_C$ is therefore
\[
\begin{aligned}
 \bigl[((1+a)I-F_j^*W_j^2F_j)u_C\bigr]_v
 &=(1+a)(u_C)_v-\1_v^\top F_j^*W_j^2F_ju_C=-\langle F_ju_C,F_j\1_v\rangle_w.
\end{aligned}
\]
Squaring and summing over $v\notin C$, then adding the nonnegative
squared coordinates for $v\in C$, gives
\begin{equation}\label{eq:noise-outside-correlation-sum}
\begin{aligned}
 \sum_{v\notin C}|\langle F_ju_C,F_j\1_v\rangle_w|^2
 =\sum_{v\notin C}\left|\bigl[((1+a)I-F_j^*W_j^2F_j)u_C\bigr]_v\right|^2\le\|((1+a)I-F_j^*W_j^2F_j)u_C\|_2^2.
\end{aligned}
\end{equation}

By \Cref{eq:noise-correlation-deficit-bounds}, every eigenvalue $\lambda$
of $(1+a)I-F_j^*W_j^2F_j$ lies in $[0,1+a]$, so
$\lambda^2\le(1+a)\lambda$. Applying this inequality in an orthonormal
eigenbasis and using $\|u_C\|_2^2=1/|C|$, we obtain
\begin{equation}\label{eq:noise-correlation-deficit-norm}
\begin{aligned}
 \|((1+a)I-F_j^*W_j^2F_j)u_C\|_2^2
 &=u_C^\top\bigl((1+a)I-F_j^*W_j^2F_j\bigr)^2u_C\\
 &\le(1+a)u_C^\top\bigl((1+a)I-F_j^*W_j^2F_j\bigr)u_C\\
 &=(1+a)\left(\frac{1+a}{|C|}-\|F_ju_C\|_{\mathrm F,w}^2\right)\le\frac{101a(1+a)}{|C|}\le\frac{102a}{|C|}.
\end{aligned}
\end{equation}
The last line uses $\|F_ju_C\|_{\mathrm F,w}^2\ge(1-100a)/|C|$ and
$a\le10^{-4}$ from \Cref{tab:noise-parameters}.
By \Cref{eq:noise-outside-correlation-sum,eq:noise-correlation-deficit-norm},
the sum of squared correlations is at most $102a/|C|$.
Each vertex satisfying the defining correlation threshold contributes
at least $1/(16|C|^2)$ to this sum. There are therefore at most
$1632a|C|$ such vertices for this $C,j$.

We first bound the number of stages in $J_C$. Suppose that it contained three
stages $2\le j_1<j_2<j_3$. Then $j_3-j_1\ge2$, while the bounds
in \Cref{def:noise-exceptions-all} give
\[
 \alpha^2\le\alpha^{j_3-j_1}
 =\frac{\alpha^{j_3}/|C|}{\alpha^{j_1}/|C|}
 <\frac{a^{10}}{a^{10}/(16\alpha)}=16\alpha.
\]
This contradicts $\alpha>16$, as chosen
\Cref{tab:noise-parameters}. Thus $J_C$ contains at most two stages
$j\ge2$; including stage one, we have $|J_C|\le3$.

By \Cref{def:noise-exceptions-all}, a noise vertex belongs to
$B_{\mathrm{noise}}$ if it satisfies the correlation threshold for
at least one pair $C\in\mathcal C$, $j\in J_C$.
Counting separately for each pair can count a vertex more than once,
so it gives an upper bound. Using the bound $1632a|C|$ just proved
for each fixed $C,j$, we obtain
\begin{equation}\label{eq:noise-exception-union-bound}
\begin{aligned}
 |B_{\mathrm{noise}}|
 &\le\sum_{C\in\mathcal C}\sum_{j\in J_C}
 \left|\left\{v\in V\setminus S:
 |\langle F_ju_C,F_j\1_v\rangle_w|\ge\frac1{4|C|}\right\}\right|\\
 &\le\sum_{C\in\mathcal C}\sum_{j\in J_C}1632a|C|
 =1632a\sum_{C\in\mathcal C}|J_C|\,|C|\le4896a\sum_{C\in\mathcal C}|C|
 =4896a|S|\le5000a|S|.
\end{aligned}
\end{equation}
Here $4896=3\cdot1632$, and $\sum_{C\in\mathcal C}|C|=|S|$
because the clusters are disjoint and their union is $S$.

Finally, summing the per-cluster exceptional-set bound in
\Cref{cor:noise-cluster-geometry} gives
$|B_{\mathrm{clusters}}|\le2c_{\mathrm{loc}}a^{26}|S|$.
Since $B_{\mathrm{clusters}}\subseteq S$ and
$B_{\mathrm{noise}}\subseteq V\setminus S$, these two sets are disjoint.
Combining their bounds, we obtain
\[
\begin{aligned}
 |B|&=|B_{\mathrm{noise}}|+|B_{\mathrm{clusters}}|\le\bigl(5000a+2c_{\mathrm{loc}}a^{26}\bigr)|S|
 \le(5000+2c_{\mathrm{loc}})a|S|.
\end{aligned}
\]
The last inequality uses $a\le1$; since $c_{\mathrm{loc}}$ is an
absolute constant, this proves the claimed bound on $B$.
\end{proof}

\begin{lemma}[Pair classification with one clustered endpoint]
\label{lem:noise-one-cluster-decision}
Let distinct $u,v\in V\setminus B$ satisfy $\{u,v\}\cap S\ne\varnothing$, and set
\[
 k=\min\{|C(z)|:z\in\{u,v\}\cap S\},\qquad
 h_*=\min\{h\ge1:\alpha^h\ge a^{10}k/\alpha\}.
\]
Fix one depth-$h$ trial $r$ of $\Cluster(u,v)$ in \Cref{alg:noise-pair}
and the values $\langle F_i\1_z,F_i\1_{z'}\rangle_{w,h}$ returned by its
calls in lines~\ref{line:noise-pair-norms} and
\ref{line:noise-pair-comparison-norms}--\ref{line:noise-pair-correlation}.
Assume that each returned value satisfies the bound from
\Cref{lem:noise-correlation-multiple}:
\begin{equation}\label{eq:noise-one-cluster-accuracy}
 \left|\langle F_i\1_z,F_i\1_{z'}\rangle_{w,h}
       -\langle F_i\1_z,F_i\1_{z'}\rangle_w\right|
 \le\frac{a^{20}}{\alpha^i}
 \qquad(z,z'\in\{u,v\},\ 1\le i\le h).
\end{equation}
\begin{enumerate}[label=\textbf{(\arabic*)},ref=\arabic*,leftmargin=*]
\item\label{item:noise-one-cluster-correctness} \textbf{Correctness at every depth}
Whenever $\Cluster$ tests the closeness of $u$ and $v$
(line~\ref{line:noise-pair-distance}),
\[
 A_r=\textbf{same}
 \quad\Longleftrightarrow\quad
 \exists C\in\mathcal C:\ \{u,v\}\subseteq C.
\]
\item\label{item:noise-one-cluster-completion} \textbf{Completion at the cluster scale}
If $h\ge h_*$ and the trial does not exceed the work cap
(line~\ref{line:noise-pair-cap}), then $\Cluster$ tests the closeness of
$u$ and $v$ at a stage $j\le h_*$ (line~\ref{line:noise-pair-distance}).
\end{enumerate}
\end{lemma}
\begin{proof}
\leavevmode
\paragraph{Two clustered endpoints.}
If $u,v\in S$, then $u,v\in S\setminus B_{\mathrm{clusters}}$ because
$B=B_{\mathrm{clusters}}\cup B_{\mathrm{noise}}$.
The fixed estimates satisfy exactly the accuracy assumption of
\Cref{lem:noise-first-record}, and now
$k=\min\{|C(u)|,|C(v)|\}$, so its depth $h_*$ is the one defined here.
Thus \resultpartref{lem:noise-first-record}{item:noise-first-record-decision}
gives $A_r=\textbf{same}$ exactly when $C(u)=C(v)$, proving
\textbf{(\ref{item:noise-one-cluster-correctness})}; it also gives a decision
by stage $h_*$ in every trial with $h\ge h_*$ that does not exceed the work cap, proving
\textbf{(\ref{item:noise-one-cluster-completion})}.

It remains to consider, after exchanging the endpoints if necessary,
$u\in C\setminus B_{\mathrm{clusters}}$ and
$v\in V\setminus(S\cup B_{\mathrm{noise}})$. In this case $k=|C|$.
The parameters in \Cref{tab:noise-parameters} satisfy $a\le10^{-4}$
and $a^{20}\le a^{10}/(16384\alpha)$; we use these inequalities below.

\paragraph{The comparison stage (Proof of \textbf{(\ref{item:noise-one-cluster-completion})}).}
If $h_*>1$, its minimality gives
$\alpha^{h_*-1}<a^{10}|C|/\alpha$, hence $\alpha^{h_*}<a^{10}|C|$.
Thus each $1\le i\le h_*$ satisfies either $i=1$ or
$\alpha^i<a^{10}|C|$. By
\resultpartref{lem:noise-protection}{item:noise-protected-center},
\begin{equation}\label{eq:noise-one-cluster-center}
 \left\|F_iu_C\right\|_{\mathrm F,w}^2
 \ge\frac{1-100a}{|C|}
 \qquad(1\le i\le h_*).
\end{equation}
Also, \Cref{cor:noise-cluster-geometry} bounds the deviation of $u$:
\begin{equation}\label{eq:noise-one-cluster-deviation}
 \left\|F_i\1_u-F_iu_C\right\|_{\mathrm F,w}
 \le\frac{a^{10}}{\sqrt{\alpha^i}}
 \qquad(i\ge1).
\end{equation}
If the trial reaches the norm test (line~\ref{line:noise-pair-record})
at $i=h_*$, apply
$\|f+g\|_{\mathrm F,w}^2\ge\frac12\|f\|_{\mathrm F,w}^2-\|g\|_{\mathrm F,w}^2$
with $f=F_{h_*}u_C$ and $g=F_{h_*}\1_u-f$.
Using \Cref{eq:noise-one-cluster-accuracy} first, then
\Cref{eq:noise-one-cluster-center,eq:noise-one-cluster-deviation}, gives
\[
\begin{aligned}
 \alpha^{h_*}\langle F_{h_*}\1_u,F_{h_*}\1_u\rangle_{w,h}
 &\ge\alpha^{h_*}\|F_{h_*}\1_u\|_{\mathrm F,w}^2-a^{20}\ge\frac{1-100a}{2}\frac{\alpha^{h_*}}{|C|}-2a^{20}\\
 &\ge\left(\frac{1-100a}{2}-\frac2{16384}\right)\frac{a^{10}}\alpha
 >\frac{a^{10}}{4\alpha}.
\end{aligned}
\]
The last line uses $\alpha^{h_*}/|C|\ge a^{10}/\alpha$.
Hence the norm test (line~\ref{line:noise-pair-record}) passes by stage
$h_*$ if the trial reaches that stage. Every comparison therefore has
$j\le h_*$, and a trial with $h\ge h_*$ that does not exceed the work cap reaches
lines~\ref{line:noise-pair-distance}--\ref{line:noise-pair-decision}.

\paragraph{Rejecting a noise endpoint (Proof of \textbf{(\ref{item:noise-one-cluster-correctness})}).}
Suppose, for a contradiction, that line~\ref{line:noise-pair-decision}
sets $A_r=\textbf{same}$ at stage $j$. We have just proved $j\le h_*$.
The norm test (line~\ref{line:noise-pair-record}) and
\Cref{eq:noise-one-cluster-accuracy} give
\begin{equation}\label{eq:noise-one-cluster-large-norm}
 \sqrt{\alpha^j}\max_{z\in\{u,v\}}\|F_j\1_z\|_{\mathrm F,w}
 \ge\sqrt{\frac{a^{10}}{4\alpha}-a^{20}}.
\end{equation}
For the distance test (line~\ref{line:noise-pair-distance}),
\Cref{eq:noise-one-cluster-accuracy} contributes errors with coefficients
$1,1,2$. Thus $A_r=\textbf{same}$ implies
\begin{equation}\label{eq:noise-one-cluster-small-distance}
\begin{aligned}
 \|F_j\1_u-F_j\1_v\|_{\mathrm F,w}^2
 \le\langle F_j\1_u,F_j\1_u\rangle_{w,h}
      +\langle F_j\1_v,F_j\1_v\rangle_{w,h}&-2\langle F_j\1_u,F_j\1_v\rangle_{w,h}
      +\frac{4a^{20}}{\alpha^j}\\
 &<\frac1{\alpha^j}\left(\frac{a^{10}}{64\alpha}+4a^{20}\right).
\end{aligned}
\end{equation}
Here the estimates are the fresh values from
lines~\ref{line:noise-pair-comparison-norms}--\ref{line:noise-pair-correlation}.

By the triangle inequality, the norm of either endpoint is at most
$\|F_ju_C\|_{\mathrm F,w}$ plus its distance to $F_j\1_u$ and the
deviation of $u$. Thus
\Cref{eq:noise-one-cluster-small-distance,eq:noise-one-cluster-deviation} give
\[
 \sqrt{\alpha^j}\max_{z\in\{u,v\}}\|F_j\1_z\|_{\mathrm F,w}
 \le\sqrt{\alpha^j}\left\|F_ju_C\right\|_{\mathrm F,w}
    +\sqrt{\frac{a^{10}}{64\alpha}+4a^{20}}+a^{10}.
\]
Combining with \Cref{eq:noise-one-cluster-large-norm} and rearranging gives
\begin{equation}\label{eq:noise-one-cluster-large-center}
 \sqrt{\alpha^j}\left\|F_ju_C\right\|_{\mathrm F,w}
 \ge\sqrt{\frac{a^{10}}{4\alpha}-a^{20}}
       -\sqrt{\frac{a^{10}}{64\alpha}+4a^{20}}-a^{10}
 \ge\frac23\sqrt{\frac{a^{10}}{4\alpha}}.
\end{equation}
By \resultpartref{clm:noise-contractions}{item:noise-full-filter-bound},
$\|F_ju_C\|_{\mathrm F,w}^2\le(1+a)/|C|$.
Squaring \Cref{eq:noise-one-cluster-large-center} therefore gives
\[
 (1+a)\frac{\alpha^j}{|C|}\ge\frac{a^{10}}{9\alpha},
 \qquad
 \frac{\alpha^j}{|C|}\ge\frac{a^{10}}{9\alpha(1+a)}
 >\frac{a^{10}}{16\alpha}.
\]
If $j>1$, then $h_*>1$ and $\alpha^j\le\alpha^{h_*}<a^{10}|C|$.
These two bounds show that $j\in J_C$ from \Cref{def:noise-exceptions-all}.

The triangle inequality also bounds the distance of the noise endpoint
from the cluster mean. By
\Cref{eq:noise-one-cluster-small-distance,eq:noise-one-cluster-deviation},
\[
\begin{aligned}
 \sqrt{\alpha^j}\left\|F_j\1_v-F_ju_C\right\|_{\mathrm F,w}
 &\le\sqrt{\frac{a^{10}}{64\alpha}+4a^{20}}+a^{10}
 \le\frac13\sqrt{\frac{a^{10}}{4\alpha}}\le\frac{\sqrt{\alpha^j}}2
       \left\|F_ju_C\right\|_{\mathrm F,w},
\end{aligned}
\]
where the last inequality uses \Cref{eq:noise-one-cluster-large-center}.
The numerical bounds $2/3$ in \Cref{eq:noise-one-cluster-large-center}
and $1/3$ above use $a^{20}\le a^{10}/(16384\alpha)$.
Cauchy--Schwarz now gives
\[
\begin{aligned}
 \langle F_ju_C,F_j\1_v\rangle_w
 &=\|F_ju_C\|_{\mathrm F,w}^2
   +\left\langle F_ju_C,F_j\1_v-F_ju_C\right\rangle_w\\
 &\ge\|F_ju_C\|_{\mathrm F,w}^2
   -\|F_ju_C\|_{\mathrm F,w}
      \left\|F_j\1_v-F_ju_C\right\|_{\mathrm F,w}\ge\frac12\|F_ju_C\|_{\mathrm F,w}^2
 \ge\frac{1-100a}{2|C|}\ge\frac1{4|C|}.
\end{aligned}
\]
The penultimate inequality is \Cref{eq:noise-one-cluster-center}, since
$j\le h_*$. Together with $j\in J_C$, this satisfies the definition of
$B_{\mathrm{noise}}$ in \Cref{def:noise-exceptions-all}, contrary to
$v\notin B_{\mathrm{noise}}$. Therefore every decision in this case is
$A_r=\textbf{different}$, proving \textbf{(\ref{item:noise-one-cluster-correctness})}.
\end{proof}

Thus, outside the common set $B$, every decision made from accurate
estimates is correct, and a completed trial reaches a decision once
$h\ge h_*$. \Cref{lem:noise-correlation-multiple} bounds statistical
failures. The work bounds below control the probability of exceeding the work cap, and
\resultpartref{lem:noise-batches}{item:noise-batches-correctness} shows that the majority in
line~\ref{line:noise-pair-majority} gives the success probability in
\Cref{thm:main}.

\section{Query and running-time bounds \& proof of Theorem~\ref*{thm:main}}
\label{sec:work}

Before proving \Cref{thm:main}, it remains to bound the query and
running time of $\Cluster$ and combine the results of
\Cref{sec:classification} into the correctness guarantee in
\Cref{lem:noise-batches}.

\subsection{Sampling and collision-processing work}
\label{subsec:noise-work}

Recall the graph access model in \Cref{sec:preliminaries}:
a query $(u,r)$ returns the $r$-th neighbor of $u$ in $O(1)$ time.
A lazy random-walk step uses at most
one query and $O(1)$ work. Arithmetic operations, scalar evaluations,
random choices, and operations on vertex identifiers and neighbor indices
each count as one unit of work.

\begin{lemma}[Work of the sampler for filter path walks]
\label{lem:noise-sampling-work}
For every $u,v\in V$ and $h\ge0$, each of the calls
$\mathcal T(u,h)$, $\keep(u,h)$, and $\SampleCollision(u,v,h)$
has expected work at most
\[
 c_{\mathrm w}(\phi^{-1}a^{-1})^{c_{\mathrm w}}
 \bigl[c_{\mathrm w}q\lceil\log_2(2\alpha)\rceil\bigr]^h,
\]
for a sufficiently large absolute constant $c_{\mathrm w}$.
This includes forming the coordinate lists and counting filter path collisions.
\end{lemma}
\begin{proof}
Write $W_h^{\rm cloud}$ and $W_h^{\rm keep}$ for the maximum expected
work of $\mathcal T(u,h)$ and $\keep(u,h)$, respectively, over $u\in V$.
Both stage-zero work bounds are $O(1)$.

\paragraph{The keep recurrence.}
By \Cref{alg:noise-keep}, lines~\ref{line:noise-keep-older}--\ref{line:noise-keep-clouds},
$\keep(u,h)$ makes one call to $\keep(u,h-1)$ and $B$ calls to
$\SampleCollision(u,u,h)$. Each collision uses two independent
stage-$h$ trees (\Cref{alg:noise-sample-collision},
line~\ref{line:noise-sample-collision-clouds}). Each tree has at most $q^h$ depth-$h$ leaves, since each node has at
most $q$ children (\Cref{alg:noise-cloud}); their filter paths have length $h$. To count a
filter path collision, sort each list by $(\boldsymbol\sigma,z)$,
combine equal coordinates, and merge the two lists
(\Cref{alg:noise-sample-collision},
lines~\ref{line:noise-keep-aggregate}--\ref{line:noise-keep-aggregate-prime}).
A coordinate comparison and the computation of a filter path weight
(\Cref{def:tech-allowance}) each take $O(h+1)$ operations.
Sorting uses $O(h\log(2q))$ comparisons per record, so the work
beyond generating the two trees is $O((h+1)^2q^h\log(2q))$.
Since $B=\lceil19200\log(6400\alpha^2)\rceil$, this gives
\begin{equation}\label{eq:noise-keep-work-recurrence}
 W_h^{\rm keep}
 \le W_{h-1}^{\rm keep}
     +O(\log(2\alpha))\bigl(W_h^{\rm cloud}+(h+1)^2q^h\log(2q)\bigr).
\end{equation}

\paragraph{The tree recurrence.}
Recall that our walks consist of $t$-step walks in the graph,
each followed by multiplication by a fresh keep score at its endpoint
(\Cref{alg:noise-block,fig:tech-walk-tree}). We call each such
$t$-step walk a \emph{walk block}. A \emph{block attempt} means a
call to $\WalkBlock$, including a call that returns $\bot$ under the
discounting rule and takes no graph steps
(\Cref{alg:noise-block}, line~\ref{line:noise-block-stop}).

The negative high-pass choice in \Cref{alg:noise-children},
line~\ref{line:noise-children-length}, requests $2L$ blocks, where
$\Pr[L=s]=d_s$ and $d_s$ is defined in \Cref{eq:tech-stage-matrix-factors}.
This length can be sampled during the walk: after completing its
$s$-th pair of blocks, stop with probability $1/(2s)$; otherwise
start the next pair. Indeed,
\[
 \Pr[L\ge s]=\frac{\binom{2s-2}{s-1}}{4^{s-1}},\qquad
 \Pr[L=s\mid L\ge s]
 =\frac{d_s}{\Pr[L\ge s]}=\frac1{2s}.
\]
These choices are independent of the walk samples. If $\WalkBlock$
returns $\bot$, no further blocks or length choices are generated.
Each stop-or-continue choice is a random operation and therefore
counts toward the work cap in \Cref{eq:noise-work-cap}. There is at
most one such choice per completed pair of blocks, so generating
the length adds only $O(1)$ work per pair.

Conditional on $L=s$, block $m+1$ is attempted only if the
preceding $m$ blocks are not discounted. By
\Cref{alg:noise-block}, line~\ref{line:noise-block-stop}, this has
probability $(1-\delta)^m$. The identity
$\sum_{s\ge1}d_s z^s=1-\sqrt{1-z}$ from
\Cref{eq:tech-stage-matrix-factors} therefore gives
\begin{equation}\label{eq:noise-negative-block-work}
\begin{aligned}
 \mathbb E[\text{block attempts}\mid\text{negative high-pass choice}]
 &=\sum_{s\ge1}d_s\sum_{m=0}^{2s-1}(1-\delta)^m\\
 &=\frac{1-\sum_{s\ge1}d_s(1-\delta)^{2s}}{\delta}
 =\frac{\sqrt{1-(1-\delta)^2}}{\delta}
 =\sqrt{\frac{2-\delta}{\delta}}.
\end{aligned}
\end{equation}
The low-pass choice requests one block, and the identity choice
requests none. The low-pass, identity, and negative choices have probabilities
$1-a$, $a/2$, and $a/2$, respectively. Using $\delta=a^2$ from \Cref{tab:noise-parameters},
\Cref{eq:noise-negative-block-work} gives
\begin{equation}\label{eq:noise-child-block-work}
 \mathbb E[\text{block attempts in one }\Child]
 =(1-a)\cdot1+\frac a2\cdot0
     +\frac a2\sqrt{\frac{2-a^2}{a^2}}
 =1-a+\frac{\sqrt{2-a^2}}2<2.
\end{equation}

Each block that is not discounted makes one call to
$\keep(v,h-1)$ at its endpoint $v$
(\Cref{alg:noise-block}, line~\ref{line:noise-block-keeps}).
A negative high-pass choice can therefore make several keep calls.
Averaged over all three choices, their expected number is less than
two by \Cref{eq:noise-child-block-work}. Each block attempt requires
$O(t)$ additional work.
After a successful $\Child$ call at remaining stage $h$ returns its final endpoint $v$,
the continuation in \Cref{alg:noise-cloud},
line~\ref{line:noise-cloud-next-stage}, is one copy of
$\mathcal T(v,h-1)$. Hence each child requires at most one such
continuation. All work inside the preceding keep calls, including
the trees they generate, is counted by $W_{h-1}^{\rm keep}$.
Prefixing the returned filter paths and assembling the leaf list
takes at most $O((h+1)q^h)$ further operations. Since
\Cref{alg:noise-cloud}, line~\ref{line:noise-cloud-split},
makes $q$ child calls, we obtain
\begin{equation}\label{eq:noise-cloud-work-recurrence}
 W_h^{\rm cloud}
 \le O(q)\bigl(W_{h-1}^{\rm cloud}+W_{h-1}^{\rm keep}+t\bigr)
     +O((h+1)q^h).
\end{equation}
The maxima defining $W_{h-1}^{\rm cloud}$ and $W_{h-1}^{\rm keep}$
apply to every sampled endpoint, so these bounds also hold
conditional on the walk reaching that endpoint.

\paragraph{Solving the recurrence.}
Combining \Cref{eq:noise-keep-work-recurrence,eq:noise-cloud-work-recurrence}
gives a recurrence with multiplier $O(q\lceil\log_2(2\alpha)\rceil)$
and an additional term $O(\log(2\alpha)\log(2q)(h+1)^2q^h)$.
Choose the multiplier to be at least $2q$. After iteration, the
additional terms are bounded using
$\sum_{j\ge1}(j+1)^2 2^{-j}<\infty$. Thus, for a sufficiently large
absolute constant $c_{\mathrm w}$,
\[
 W_h^{\rm cloud}+W_h^{\rm keep}+t
 \le c_{\mathrm w}\bigl(t+\log(2\alpha)\log(2q)+1\bigr)
       \bigl[c_{\mathrm w}q\lceil\log_2(2\alpha)\rceil\bigr]^h.
\]
The same bound, after increasing $c_{\mathrm w}$, covers the two
trees and the collision-counting work of $\SampleCollision(u,v,h)$.
Finally, $t=O(\phi^{-2}\log(1/a)+1)$ and $q,\alpha$ are polynomial
in $a^{-1}$ by \Cref{tab:noise-parameters}, giving the claimed bound.
\end{proof}

Fix the absolute constant $c_{\mathrm w}$ in the work cap $W_h$
(\Cref{eq:noise-work-cap}) and in the number $m_h$ of independent
depth-$h$ trials (\Cref{alg:noise-pair}, line~\ref{line:noise-pair-batch})
large enough for the work bounds below, including all samples used
within a trial.
To write the expected work as a power of $\alpha^h$, define
\begin{equation}\label{eq:noise-work-exponent}
\begin{aligned}
 \gamma_{\rm noise}
 &:=\frac{\log\bigl(c_{\mathrm w}q\lceil\log_2(2\alpha)\rceil\bigr)}{\log\alpha}=\frac{\log q+O(\log\log q)}{2\log q-\log(10^6)}
 =\frac12+O\!\left(\frac{\log\log(1/a)}{\log(1/a)}\right).
\end{aligned}
\end{equation}
Here we used $\alpha=q^2/10^6$ and $q=2000/a$ from
\Cref{tab:noise-parameters}.
Since $[c_{\mathrm w}q\lceil\log_2(2\alpha)\rceil]^h=(\alpha^h)^{\gamma_{\rm noise}}$,
\Cref{lem:noise-sampling-work} bounds the expected work of one call
to $\mathcal T(u,h)$ or $\keep(u,h)$ by
\[
 \max\{W_h^{\rm cloud},W_h^{\rm keep}\}
 \le c_{\mathrm w}(\phi^{-1}a^{-1})^{c_{\mathrm w}}
       (\alpha^h)^{\gamma_{\rm noise}}.
\]

\subsection{Stopping at the queried cluster scale}
\label{subsec:noise-adaptive-work}

\Cref{lem:noise-sampling-work} bounds the expected work of one
sampling call at a fixed stage. It remains to bound the total expected work
of $\Cluster$, which runs $m_h$ independent trials at each depth $h$
and checks for a majority (\Cref{alg:noise-pair},
lines~\ref{line:noise-pair-batch} and~\ref{line:noise-pair-majority}).
The following lemma proves correctness and bounds this total work,
including the work at larger depths reached when no majority is obtained.

\begin{lemma}[Correctness and total work of $\Cluster$]
\label{lem:noise-batches}
Fix distinct $u,v\in V\setminus B$ with $\{u,v\}\cap S\ne\varnothing$.
As in \Cref{lem:noise-one-cluster-decision}, set
\[
 k=\min\{|C(z)|:z\in\{u,v\}\cap S\},\qquad
 h_*=\min\{i\ge1:\alpha^i\ge a^{10}k/\alpha\}.
\]
Let $A=\textbf{same}$ if $\exists C\in\mathcal C:\{u,v\}\subseteq C$,
and let $A=\textbf{different}$ otherwise.
Let $H$ be the terminal depth from \Cref{tab:noise-parameters}.
\begin{enumerate}[label=\textbf{(\arabic*)},ref=\arabic*,leftmargin=*]
\item\label{item:noise-batches-correctness} \textbf{Correctness}
\[
 \Pr[\Cluster(u,v)=A]\ge0.99.
\]
\item\label{item:noise-batches-tail} \textbf{Depth tail}
For every integer $r\ge0$,
\begin{equation}\label{eq:noise-batch-depth-tail}
 \Pr[\text{reach depth }h_*+r]
 \le\bigl[c_{\mathrm w}q\lceil\log_2(2\alpha)\rceil\bigr]^{-2r}.
\end{equation}
\item\label{item:noise-batches-work} \textbf{Query and running-time bounds}
With $\gamma_{\rm noise}=\frac12+O\!\left(\frac{\log\log(1/a)}{\log(1/a)}\right)$
as in \Cref{eq:noise-work-exponent}, the expected number of graph
queries and the expected running time are both at most
\begin{equation}\label{eq:noise-adaptive-cost}
 (\phi^{-1}a^{-1})^{O(1)} k^{\gamma_{\rm noise}}\log^{O(1)}(k+2).
\end{equation}
With probability at least $0.99$, the answer is $A$ and the query count
and running time are both bounded by \Cref{eq:noise-adaptive-cost}.
The same bounds hold on every outcome with $k$ replaced by $n$.
\end{enumerate}
\end{lemma}
\begin{proof}
\leavevmode
\paragraph{The work and accuracy of one trial.}
A call to $\ComputeCorrelation(z,z',i,h)$ makes $Nb_h$ calls to
$\SampleCollision(z,z',i)$, where $N=\lceil16384\alpha^2a^{-40}\rceil$
and $b_h=2\lceil\log_4(300(h+1))\rceil+1$
(\Cref{alg:noise-correlation}, line~\ref{line:noise-correlation-counts}).
Forming the averages and selecting their median uses $O(Nb_h)$
additional operations. Thus \Cref{lem:noise-sampling-work} bounds
its expected work without the cap by
\[
 Nb_h\,(\phi^{-1}a^{-1})^{O(1)}
 \bigl[c_{\mathrm w}q\lceil\log_2(2\alpha)\rceil\bigr]^i.
\]
The bound is uniform in $z,z'$, so it also applies conditional on
the earlier outcomes that determine a call's inputs.
A trial makes at most two calls at each stage in
line~\ref{line:noise-pair-norms}, and at most three more at its
comparison stage in lines~\ref{line:noise-pair-comparison-norms}--\ref{line:noise-pair-correlation}.
Bounding this by five calls per stage gives
\begin{equation}\label{eq:noise-trial-expected-work}
\begin{aligned}
 \mathbb E[\text{work of the uncapped depth-$h$ trial}]
 &\le5Nb_h\,(\phi^{-1}a^{-1})^{O(1)}
       \sum_{i=1}^h\bigl[c_{\mathrm w}q\lceil\log_2(2\alpha)\rceil\bigr]^i\\
 &\le c_{\mathrm w}(\phi^{-1}a^{-1})^{c_{\mathrm w}}
       \bigl[c_{\mathrm w}q\lceil\log_2(2\alpha)\rceil\bigr]^h\log(h+2).
\end{aligned}
\end{equation}
For the second line, the geometric sum is at most twice its last
term, $b_h=O(\log(h+2))$, and $N$ is polynomial in $a^{-1}$ by
\Cref{tab:noise-parameters}. The absolute constant in the work cap
is chosen to cover these factors.
The cap in \Cref{eq:noise-work-cap} is at least one hundred times
\Cref{eq:noise-trial-expected-work}. Markov's inequality gives
\begin{equation}\label{eq:noise-trial-abort}
 \Pr[\text{trial exceeds the work cap (line~\ref{line:noise-pair-cap})}]
 \le\frac{\mathbb E[\text{work of the uncapped depth-$h$ trial}]}{W_h}
 \le\frac1{100}.
\end{equation}

By \Cref{lem:noise-correlation-multiple}, with probability at least
$99/100$ every returned estimate satisfies
\Cref{eq:noise-one-cluster-accuracy}.
On this event, \resultpartref{lem:noise-one-cluster-decision}{item:noise-one-cluster-correctness}
ensures that a trial can return only $A$ or \textbf{unfinished}.
If $h\ge h_*$ and the trial does not exceed the work cap, part~\textbf{(\ref{item:noise-one-cluster-completion})}
of that lemma ensures that it returns $A$.
Together with \Cref{eq:noise-trial-abort}, the union bound gives
\begin{equation}\label{eq:noise-trial-success}
 \Pr[A_r\notin\{A,\textbf{unfinished}\}]\le\frac1{100},
 \qquad
 \Pr[A_r\ne A]\le\frac2{100}\quad(h\ge h_*).
\end{equation}

\paragraph{A correct majority (Proof of \textbf{(\ref{item:noise-batches-correctness})}).}
At depth $h$, \Cref{alg:noise-pair}, line~\ref{line:noise-pair-batch},
runs
\[
 m_h=\left\lceil100\log\!\left(
 100(h+2)c_{\mathrm w}q\lceil\log_2(2\alpha)\rceil\right)\right\rceil
\]
independent trials, with fresh randomness even after conditioning on
reaching this depth. A wrong majority requires more than $m_h/2$
wrong trials. When $h\ge h_*$, failure to obtain a majority for $A$
requires at least $m_h/2$ trials with $A_r\ne A$; this counts
\textbf{unfinished} trials as well.
By \Cref{eq:noise-trial-success}, either event requires at least
$m_h/2$ independent events, each of probability at most $2/100$.
There are at most $2^{m_h}$ possible sets of such trials. The union
bound therefore bounds each conditional probability by
\[
 2^{m_h}(2/100)^{m_h/2}
 \le e^{-m_h/50}
 \le\frac1{[100(h+2)c_{\mathrm w}q\lceil\log_2(2\alpha)\rceil]^2}.
\]
Thus, for $1\le h\le H$,
\begin{equation}\label{eq:noise-majority-failure}
\begin{aligned}
 \Pr[\text{wrong majority}\mid\text{reach depth }h]
 &\le\frac1{[100(h+2)c_{\mathrm w}q\lceil\log_2(2\alpha)\rceil]^2},\\
 \Pr[\text{no majority for }A\mid\text{reach depth }h]
 &\le\frac1{[100(h+2)c_{\mathrm w}q\lceil\log_2(2\alpha)\rceil]^2}
 \quad(h\ge h_*).
\end{aligned}
\end{equation}

The terminal depth $H$ from \Cref{tab:noise-parameters} satisfies
$\alpha^H\ge n\ge k>a^{10}k/\alpha$, so $h_*\le H$.
If $\Cluster(u,v)$ has not returned $A$ by depth $h_*$, then either
it obtained a wrong majority at some depth $h<h_*$, or it reached
$h_*$ and the $m_{h_*}$ trials did not give a majority for $A$. The union bound therefore gives
\begin{equation}\label{eq:noise-correct-by-target-depth}
\begin{aligned}
 &\Pr[\Cluster(u,v)\text{ has not returned }A\text{ by depth }h_*]\\
 &\le\sum_{h=1}^{h_*-1}\Pr[\text{reach depth }h]\,
       \Pr[\text{wrong majority}\mid\text{reach depth }h]\\
 &\quad+\Pr[\text{reach depth }h_*]\,
       \Pr[\text{no majority for }A\mid\text{reach depth }h_*]\\
 &\le\frac{1}{10^4[c_{\mathrm w}q\lceil\log_2(2\alpha)\rceil]^2}
       \sum_{h=1}^{h_*}\frac1{(h+2)^2}<0.01.
\end{aligned}
\end{equation}
The second inequality applies the first bound in
\Cref{eq:noise-majority-failure} at each $h<h_*$ and the second
at $h=h_*$, and uses $\Pr[\text{reach depth }h]\le1$.
The contribution at depth $h_*$ is the last summand. For the last inequality,
$\sum_{h=1}^{h_*}(h+2)^{-2}\le
\sum_{h\ge1}((h+1)(h+2))^{-1}=1/2$.
The event at depth $h_*$ also covers a wrong terminal answer when
$h_*=H$, since a majority for $A$ would return $A$ before
line~\ref{line:noise-pair-stop}.
In particular, this proves \textbf{(\ref{item:noise-batches-correctness})}.

\paragraph{Reaching later depths (Proof of \textbf{(\ref{item:noise-batches-tail})}).}
For $h_*\le h<H$, continuing to depth $h+1$ requires that neither
answer have a strict majority among the $m_h$ trials at depth $h$.
In particular, $A$ must fail to obtain a majority. By
\Cref{eq:noise-majority-failure},
\[
 \Pr[\text{reach depth }h+1\mid\text{reach depth }h]
 \le\bigl[100(h+2)c_{\mathrm w}q\lceil\log_2(2\alpha)\rceil\bigr]^{-2}
 \le\bigl[c_{\mathrm w}q\lceil\log_2(2\alpha)\rceil\bigr]^{-2}.
\]
Reaching $h_*+r$ requires all $r$ of these continuations. Therefore,
for $h_*+r\le H$,
\[
\begin{aligned}
 \Pr[\text{reach depth }h_*+r]
 &=\Pr[\text{reach depth }h_*]
   \prod_{s=0}^{r-1}
   \Pr[\text{reach depth }h_*+s+1\mid\text{reach depth }h_*+s]\\
 &\le\bigl[c_{\mathrm w}q\lceil\log_2(2\alpha)\rceil\bigr]^{-2r}.
\end{aligned}
\]
For $r=0$ this is the bound by one. Depths greater than $H$ are
never reached, by line~\ref{line:noise-pair-stop}.

\paragraph{Total work (Proof of \textbf{(\ref{item:noise-batches-work})}).}
The work cap bounds all operations of a trial by $W_h+1$, including
the first step that exceeds the cap. Multiplying by $m_h$ bounds the
queries and running time of all trials at depth $h$ by
\begin{equation}\label{eq:noise-batch-cost}
 O(m_hW_h)
 \le (\phi^{-1}a^{-1})^{O(1)}
       [c_{\mathrm w}q\lceil\log_2(2\alpha)\rceil]^h(h+2)^{c_2},
\end{equation}
where $c_2$ is an absolute constant. The second bound follows by
substituting $W_h$ from \Cref{eq:noise-work-cap} and $m_h$ from
\Cref{alg:noise-pair}, line~\ref{line:noise-pair-batch}.
This bound holds for every outcome, including trials that exceed the work cap.

For depths at most $h_*$, the polynomial factor in
\Cref{eq:noise-batch-cost} is at most $(h_*+2)^{c_2}$, and the
remaining sum is geometric. Hence their total work is at most
\begin{equation}\label{eq:noise-cost-through-cluster-scale}
 (\phi^{-1}a^{-1})^{O(1)}
 [c_{\mathrm w}q\lceil\log_2(2\alpha)\rceil]^{h_*}(h_*+2)^{c_2}.
\end{equation}
At later depths, multiply \Cref{eq:noise-batch-cost} by the
probability of reaching that depth from \Cref{eq:noise-batch-depth-tail}.
Since $h_*+r+2\le(h_*+2)(r+1)$, this gives
\[
\begin{aligned}
 \mathbb E[\text{total queries or running time}]
 &\le (\phi^{-1}a^{-1})^{O(1)}
 [c_{\mathrm w}q\lceil\log_2(2\alpha)\rceil]^{h_*}(h_*+2)^{c_2}\\
 &\quad\times\left(1+\sum_{r\ge1}(r+1)^{c_2}
          [c_{\mathrm w}q\lceil\log_2(2\alpha)\rceil]^{-r}\right)\\
 &\le (\phi^{-1}a^{-1})^{O(1)}
 [c_{\mathrm w}q\lceil\log_2(2\alpha)\rceil]^{h_*}(h_*+2)^{c_2}.
\end{aligned}
\]
The series is bounded by the absolute constant
$1+\sum_{r\ge1}(r+1)^{c_2}2^{-r}$.

It remains to express this work bound in terms of $k$.
If $h_*=1$, then $\alpha^{h_*}=\alpha$; otherwise its minimality
gives $\alpha^{h_*}<a^{10}k$. Using
\Cref{eq:noise-work-exponent}, we obtain
\[
\begin{aligned}
 [c_{\mathrm w}q\lceil\log_2(2\alpha)\rceil]^{h_*}
 &=(\alpha^{h_*})^{\gamma_{\rm noise}}
 \le\max\{\alpha^{\gamma_{\rm noise}},(a^{10}k)^{\gamma_{\rm noise}}\}\le c_{\mathrm w}q\lceil\log_2(2\alpha)\rceil\,k^{\gamma_{\rm noise}},
 \ h_*\le1+\log_\alpha k.
\end{aligned}
\]
The factor $c_{\mathrm w}q\lceil\log_2(2\alpha)\rceil$ is bounded by a
polynomial in $a^{-1}$, so it only increases the constant exponent in
$(\phi^{-1}a^{-1})^{O(1)}$. Since $h_*+2=O(\log(k+2))$, the remaining
factor contributes at most $\log^{O(1)}(k+2)$, giving
\Cref{eq:noise-adaptive-cost}.
The same calculation bounds \Cref{eq:noise-cost-through-cluster-scale}
by \Cref{eq:noise-adaptive-cost}. By \Cref{eq:noise-correct-by-target-depth},
with probability at least $0.99$ the algorithm has returned $A$
by depth $h_*$, hence within this work budget.
This proves the joint correctness and work guarantee.

Finally, sum \Cref{eq:noise-batch-cost} through the terminal depth
$H$ from \Cref{tab:noise-parameters}. Since
$H\le1+\log_\alpha n$ and
$\alpha^H\le\alpha n$, the same calculation with $n$ in place of
$k$ bounds all possible outcomes.
\end{proof}

The logarithmic factor in \Cref{eq:noise-adaptive-cost} can be absorbed
into the exponent. For each fixed positive integer $p$ and $0<a\le1$,
\[
 \log^p(k+2)\le3\left(\frac{p}{ea}\right)^p k^a.
\]
Indeed, $y^pe^{-ay}\le(p/(ea))^p$ for $y\ge0$; take
$y=\log(k+2)$ and use $(k+2)^a\le3k^a$ for $k\ge1$.
Thus all three work guarantees in
\resultpartref{lem:noise-batches}{item:noise-batches-work} also hold
with the bound
\begin{equation}\label{eq:noise-cost-power-form}
 (\phi^{-1}a^{-1})^{O(1)}
 k^{\,1/2+O(\log\log(1/a)/\log(1/a))},
\end{equation}
using \Cref{eq:noise-work-exponent} and
$a=O(\log\log(1/a)/\log(1/a))$ for the parameter range in
\Cref{tab:noise-parameters}.

\subsection{Proof of Theorem~\ref*{thm:main}}
\label{subsec:noise-main-proofs}

\mainpairclassifier*

\begin{proof}
Take $c_0$ as specified in \Cref{tab:noise-parameters}.
For the given $\epsilon,\phi$, set the parameters as in that table and run
$\Cluster$ from \Cref{alg:noise-pair}.

\paragraph{The exceptional set.}
Take $B=B_{\mathrm{clusters}}\cup B_{\mathrm{noise}}$ from
\Cref{def:noise-exceptions-all}.
By \Cref{cor:noise-cluster-geometry},
$|B_{\mathrm{clusters}}\cap C|\le2c_{\mathrm{loc}}a^{26}|C|$ for every
cluster $C$. Since $B_{\mathrm{noise}}\subseteq V\setminus S$, it
adds no vertices to $B\cap C$.
Also, \Cref{lem:noise-exception-count} gives $|B|\le O(a)|S|$.
Using $a\le1$ and
$a=(8\epsilon/\phi^2)^{1/1000}$ from \Cref{tab:noise-parameters},
we obtain
\[
\begin{aligned}
 |B\cap C|
 &=|B_{\mathrm{clusters}}\cap C|
 \le2c_{\mathrm{loc}}a^{26}|C|
 \le O(a^{20})|C|
 \le O\!\left((\epsilon/\phi^2)^{1/50}\right)|C|,\\
 |B|&\le O(a)|S|
 \le O\!\left((\epsilon/\phi^2)^{1/1000}\right)|S|.
\end{aligned}
\]
This set depends only on the graph and the parameters, and is common
to all queried pairs.

\paragraph{Correctness.}
Fix $u,v\notin B$ with $\{u,v\}\cap S\ne\varnothing$.
If $u=v$, the first line of \Cref{alg:noise-pair} returns
\textbf{same} immediately. Otherwise,
\resultpartref{lem:noise-batches}{item:noise-batches-correctness}
gives, for this pair,
\[
 \Pr\!\left[
 \bigl(\Cluster(u,v)=\textbf{same}\bigr)
 \ \Longleftrightarrow\
 \bigl(\exists C\in\mathcal C:\{u,v\}\subseteq C\bigr)
 \right]\ge0.99>0.9.
\]

\paragraph{Queries and running time.}
By \resultpartref{lem:noise-batches}{item:noise-batches-work}, the
expected query count and running time are bounded by
\Cref{eq:noise-adaptive-cost}, and hence by its power form
\Cref{eq:noise-cost-power-form}.
The parameter bounds in \Cref{tab:noise-parameters} give
\[
 \log(1/a)=\frac1{1000}\log(\phi^2/\epsilon)+O(1),
 \qquad a^{-1}=(\phi^2/(8\epsilon))^{1/1000}.
\]
Consequently, for the choice of $c_0$ in \Cref{tab:noise-parameters},
\[
 \frac{\log\log(1/a)}{\log(1/a)}
 =O\!\left(\frac{\log\log(\phi^2/\epsilon)}{\log(\phi^2/\epsilon)}\right),
 \qquad
 (\phi^{-1}a^{-1})^{O(1)}=(\phi^{-1}\epsilon^{-1})^{O(1)}.
\]
Substituting these inequalities into \Cref{eq:noise-cost-power-form}
gives the claimed work bound. Choose a single absolute constant $C_0$
large enough to cover this bound and both exceptional-set bounds.
The algorithm uses only the supplied parameters and neighbor queries;
it does not need the clusters, $S$, or $k$, and performs no preprocessing.
\end{proof}

\bibliographystyle{alpha}
\bibliography{constant_eps+noise}

\clearpage
\appendix
\section{Analysis of the weighted filtering polynomial}
\label{app:tech-filter-polynomial}

\begin{proof}[Proof of \Cref{clm:tech-filter-polynomial}]
The case $i=0$ is immediate. For $i\ge1$, put
$p=1-\lambda^2$ and let $X\sim\operatorname{Bin}(i,p)$. Then
$\widehat F_i(\lambda)=\mathbb E[a^{\max\{0,X-ai\}}]\in[0,1]$;
its degree is at most $2i$ by \Cref{eq:tech-filter-polynomial}.
If $\lambda\ge1-2a^4$, then $p\le4a^4$, and Markov's inequality gives
\[
 1-\widehat F_i(\lambda)\le\Pr[X>ai]\le\frac{\mathbb EX}{ai}
 =\frac pa\le4a^3.
\]

Since $a\le1/2$, we have
$a^{\max\{0,s-ai\}}\le2^{ai-s}$ for every $s\ge0$.
For $\lambda\le\sqrt{1-2a}$, we have $p\ge2a$, so
\[
 \widehat F_i(\lambda)\le2^{ai}\mathbb E[2^{-X}]
 =2^{ai}(1-p/2)^i\le e^{ai\ln2-ip/2}\le e^{-ai/4}.
\]

Finally, expanding $(1-\lambda^2)^s$ and summing absolute
coefficients gives
\[
 \sum_k|\widehat f_{i,k}|
 \le\sum_{s=0}^i\binom is2^sa^{\max\{0,s-ai\}}
 \le a^{-ai}(1+2a)^i\le(e^2/a)^{ai}.
\]
\end{proof}

\section{Proofs from \texorpdfstring{\Cref{sec:general-cloud-keep}}{Section~\ref*{sec:general-cloud-keep}}}
\label{app:noise-moment-proofs}

This appendix gives the unbiasedness proof and the intermediate steps
used in the moment induction of \Cref{subsec:noise-complete-induction}.
We use the notation of \Cref{sec:general-cloud-keep}, including the weighted
subtrees and their fixed last choices from \Cref{def:noise-weighted-subtree}.

\subsection{Unbiased estimation of the filter (Proof of \texorpdfstring{\Cref{lem:means}}{Lemma~\ref*{lem:means}})}
\label{subsec:noise-means}
\noisefiltermeans*

\begin{proof}[Proof of \Cref{lem:means}]
We argue by induction on $i$.
At $i=0$, $X_{0}=X^{\mathrm{keep}}_{0}=\1_u=F_0\1_u$,
since $\mathcal T(u,0)$ returns just the root and $\keep(0)=1$.
Fix $i\ge1$. In \Cref{def:tech-filter}, fixing the first sampled
symbol $\sigma_i=b$ leaves the products
$\mathsf A_1(\sigma_1)\cdots\mathsf A_{i-1}(\sigma_{i-1})$
acting on $\mathsf A_i(b)f$.
As $\sigma_{i-1}\cdots\sigma_1$ ranges over all length-$(i-1)$ filter paths,
these products define exactly $F_{i-1}$, so this block is
$F_{i-1}\mathsf A_i(b)f$. Grouping the rows by $b=\texttt L$ or
$b=\texttt H$ therefore gives the recursion
\begin{equation}\label{eq:tech-filter-recursion}
 F_i=
 \begin{pmatrix}
 F_{i-1}\mathsf A_i(\texttt{L})\\
 F_{i-1}\mathsf A_i(\texttt{H})
 \end{pmatrix}.
\end{equation}
Suppose now that, for every vertex $v$,
\[
 \mathbb E[X_{v,i-1}]=F_{i-1}\1_v,\qquad
 \mathbb E[X^{\mathrm{keep}}_{v,i-1}]
 =\mathbb E[\keep(v,i-1)]F_{i-1}\1_v.
\]
The second identity follows from the first by independence in
\Cref{def:kept-walks}.

We relate $\mathbb E[X_i]$ to $\mathbb E[X_{v,i-1}]$ and
$\mathbb E[X^{\mathrm{keep}}_{v,i-1}]$ through the three sums in
\Cref{eq:noise-contribution-recursion}, with discounted walks contributing zero.
For the low-pass sum,
\[
\begin{aligned}
 \mathbb E\!\left[\frac1{q(1-a)}
   \sum_{\ell:\,b_\ell=\texttt L}
   (X^{\mathrm{keep},(\ell)}_{v_{\ell,1},i-1}\oplus0)\right]
 &=(1-\delta)\sum_{z\in V}(M^t)_{zu}\mathbb E[\keep(z,i-1)]
   (F_{i-1}\1_z\oplus0)\\
 &=F_{i-1}\mathsf A_i(\texttt L)\1_u\oplus0.
\end{aligned}
\]
In the first equality, the $q$ calls to $\Child$ from the initial node of
$\mathcal T(u,i)$, together with their recursive samples, give identically
distributed contributions, so summing their expectations cancels $1/q$.
The probability $\Pr[b_\ell=\texttt L]=1-a$ cancels $1/(1-a)$.
Conditional on this choice, the walk is not discounted and reaches
$v_{\ell,1}=z$ with probability $(1-\delta)(M^t)_{zu}$; the induction
hypothesis gives
$\mathbb E[X^{\mathrm{keep},(\ell)}_{z,i-1}]
=\mathbb E[\keep(z,i-1)]F_{i-1}\1_z$.
The second equality uses $\mathsf A_i(\texttt L)=D_iM^t$ from
\Cref{eq:tech-stage-matrix-factors}.

For the second sum, $\Pr[b_\ell=\texttt H,\eta_\ell=1]=a/2$
cancels $2/a$. There is no walk or keep call before
$X^{(\ell)}_{i-1}$, so
\[
 \mathbb E\!\left[\frac2{qa}
   \sum_{\ell:\,b_\ell=\texttt H,\,\eta_\ell=1}
   (0\oplus X^{(\ell)}_{i-1})\right]
 =0\oplus F_{i-1}\1_u.
\]
For the third sum, fix $b_\ell=\texttt H$, $\eta_\ell=-1$
and $s_\ell=s$, and put $z_0=u$. The probability that all $2s$
walks are not discounted and have endpoints $z_1,\ldots,z_{2s}$ is
$(1-\delta)^{2s}\prod_{m=1}^{2s}(M^t)_{z_mz_{m-1}}$.
Given these endpoints, the keep calls are independent, so each
$\kappa_{\ell,m}$ contributes $\mathbb E[\keep(z_m,i-1)]$.
The induction hypothesis gives
$\mathbb E[X^{\mathrm{keep}}_{z_{2s},i-1}]
=\mathbb E[\keep(z_{2s},i-1)]F_{i-1}\1_{z_{2s}}$,
supplying the last of the $2s$ keep factors. Summing over the endpoints gives
\[
\begin{aligned}
 &\mathbb E\!\left[
   \left(\prod_{m=1}^{2s-1}\kappa_{\ell,m}\right)
   X^{\mathrm{keep},(\ell)}_{v_{\ell,2s},i-1}
   \,\middle|\,b_\ell=\texttt H,\eta_\ell=-1,s_\ell=s\right]\\
 &\quad=\sum_{z_1,\ldots,z_{2s}\in V}
   \left(\prod_{m=1}^{2s}
   (1-\delta)(M^t)_{z_mz_{m-1}}\mathbb E[\keep(z_m,i-1)]\right)
   F_{i-1}\1_{z_{2s}}\\
 &\quad=F_{i-1}(D_iM^t)^{2s}\1_u
   =F_{i-1}[\mathsf A_i(\texttt L)]^{2s}\1_u.
\end{aligned}
\]
Indeed, each factor inside the product is
$(D_iM^t)_{z_mz_{m-1}}$, so the sum is exactly the expansion
of the matrix power $(D_iM^t)^{2s}$ applied to $\1_u$,
followed by $F_{i-1}$.
This choice has probability $ad_s/2$, which multiplies $-2/a$
to give $-d_s$. Hence the expectation of the third sum is
\[
\begin{aligned}
 &\mathbb E\!\left[-\frac2{qa}
   \sum_{\ell:\,b_\ell=\texttt H,\,\eta_\ell=-1}
   \left(\prod_{m=1}^{2s_\ell-1}\kappa_{\ell,m}\right)
   (0\oplus X^{\mathrm{keep},(\ell)}_{v_{\ell,2s_\ell},i-1})\right]=-\sum_{s\ge1}d_s
   \bigl(0\oplus F_{i-1}[\mathsf A_i(\texttt L)]^{2s}\1_u\bigr).
\end{aligned}
\]
Adding these three expectations in
\Cref{eq:noise-contribution-recursion}, we obtain
\[
 \mathbb E[X_{i}]
 =\begin{pmatrix}
 F_{i-1}\mathsf A_i(\texttt L)\1_u\\
 F_{i-1}\left(I-\sum_{s\ge1}d_s[\mathsf A_i(\texttt L)]^{2s}\right)\1_u
 \end{pmatrix}
 =F_i\1_u,
\]
by \Cref{eq:tech-filter-recursion}.
Finally, multiplying by the independent output of $\keep(i)$ in
\Cref{def:kept-walks} gives
\[
 \mathbb E[X^{\mathrm{keep}}_{i}]
 =\mathbb E[\keep(i)]\mathbb E[X_{i}]
 =\mathbb E[\keep(i)]F_i\1_u
 =\frac1{1-\delta}F_iD_{i+1}\1_u.
\]
\end{proof}

\subsection{The fourth moment of one child}
\label{app:noise-one-summand-fourth}

\noiseonesummandfourth*

\begin{proof}
Let $K_i$ be the endpoint keep score in $\Pi_i$, with $K_i=1$
at the root or when $\chi_i=+$.
As in \Cref{eq:noise-child-contribution}, we split $\Pi_{i-1}$ into
its low-pass, identity high-pass, and negative high-pass contributions.
Let $E_{\texttt L}$, $E_+$, and $E_-$ specify only the corresponding
term choice, and write $\Pi_{i-1}^{\chi}=\1_{E_\chi}\Pi_{i-1}$.
Discounted outcomes contribute zero throughout.
For $\boldsymbol{\sigma}'\in\{\texttt L,\texttt H\}^{i-1}$ and $v\in V$,
we have
\[
\begin{aligned}
 \Pi_{i-1}^{\texttt L}(\boldsymbol\sigma_i\texttt L\boldsymbol{\sigma}',v)
 &=\1_{E_{\texttt L}}\frac{\beta_iK_i}{q(1-a)}
           X^{\mathrm{keep}}_{v_1,i-1}(\boldsymbol{\sigma}',v),\\
 \Pi_{i-1}^{+}(\boldsymbol\sigma_i\texttt H\boldsymbol{\sigma}',v)
 &=\1_{E_+}\frac{2\beta_iK_i}{qa}X_{z_i,i-1}(\boldsymbol{\sigma}',v),\\
 \Pi_{i-1}^{-}(\boldsymbol\sigma_i\texttt H\boldsymbol{\sigma}',v)
 &=-\1_{E_-}\frac{2\beta_iK_i}{qa}\left(\prod_{m=1}^{2s-1}\kappa_m\right)
           X^{\mathrm{keep}}_{v_{2s},i-1}(\boldsymbol{\sigma}',v),
\end{aligned}
\]
with all other entries zero.  Since $0\le K_i\le1$, the weight bounds in
\Cref{clm:noise-path-weights} still apply. We have
\begin{equation}\label{eq:noise-prefixed-contribution-cases}
 \Pi_{i-1}
 =\1_{E_{\texttt L}}\Pi_{i-1}
  +\1_{E_+}\Pi_{i-1}+\1_{E_-}\Pi_{i-1}
 =\Pi_{i-1}^{\texttt L}+\Pi_{i-1}^{+}+\Pi_{i-1}^{-}.
\end{equation}

\paragraph{Applying the stage-$(i-1)$ bounds.}
On $E_\chi$, the child extends its parent's filter path by
$\texttt L$ or $\texttt H$ and inherits its weight, multiplied by
$K_i$ and the coefficient from $\Child$. Its remaining sample is a
fresh $X^{\mathrm{keep}}_{v,i-1}$ at the returned endpoint $v$ for
$\chi=\texttt L,-$, or $X_{z_i,i-1}$ for $\chi=+$. Thus, conditional on $E_\chi$,
it is a weighted subtree with last choice $\chi$, as in
\Cref{def:noise-weighted-subtree}, and we can apply
\Cref{lem:noise-recursive-fourth} at stage $i-1$.
Each child already contains $1/q$, so we bound $q\Pi_{i-1}^{\chi}$:
these are the contributions whose average is the parent in
\Cref{eq:noise-subtree-child-sum}.
For the low-pass choice, write $\rho_{i-1}(\mathcal F,E_{\texttt L})$
for the maximum in \Cref{eq:noise-rho-definition} with the additional
conditioning on $E_{\texttt L}$. Each permitted child path extends a
parent path by $\texttt L$, so \Cref{eq:noise-word-weight-bound} gives
\[
 \rho_{i-1}(\mathcal F,E_{\texttt L})
 \le\frac4{q^2}\rho_i(\mathcal F).
\]
Using this bound and $\Pi_{i-1}^{\texttt L}=\1_{E_{\texttt L}}\Pi_{i-1}$,
we apply \resultpartref{lem:noise-recursive-fourth}{item:noise-recursive-fourth-keep}
conditional on $E_{\texttt L}$ to obtain
\[
\begin{aligned}
 &\left\|\mathbb E[(q\Pi_{i-1}^{\texttt L})^{\otimes4}\mid\mathcal F]\right\|_{\mathrm F,w}=q^4\Pr[E_{\texttt L}\mid\mathcal F]\,
       \left\|\mathbb E[\Pi_{i-1}^{\otimes4}\mid\mathcal F,E_{\texttt L}]\right\|_{\mathrm F,w}\\
 &\quad\le q^4\Pr[E_{\texttt L}\mid\mathcal F]\,
       \frac{4\rho_i(\mathcal F)}{q^2}\frac{10^5}{\alpha^{i-1}}
       \left\|\mathbb E[\Pi_{i-1}^{\otimes2}\mid\mathcal F,E_{\texttt L}]\right\|_{\mathrm F,w}\qquad\text{(by \resultpartref{lem:noise-recursive-fourth}{item:noise-recursive-fourth-keep})}\\
 &\quad=\frac{4\cdot10^5\rho_i(\mathcal F)}{\alpha^{i-1}}\,
       q^2\Pr[E_{\texttt L}\mid\mathcal F]\,
       \left\|\mathbb E[\Pi_{i-1}^{\otimes2}\mid\mathcal F,E_{\texttt L}]\right\|_{\mathrm F,w}\\
 &\quad=\frac{4\cdot10^5\rho_i(\mathcal F)}{\alpha^{i-1}}
       \left\|\mathbb E[(q\Pi_{i-1}^{\texttt L})^{\otimes2}\mid\mathcal F]\right\|_{\mathrm F,w}.
\end{aligned}
\]
The first equality extracts $q^4$ and the probability of $E_{\texttt L}$;
the last absorbs $q^2\Pr[E_{\texttt L}\mid\mathcal F]$ back into the
second moment of $q\Pi_{i-1}^{\texttt L}$.

For either high-pass choice, the child weight bound is
$\rho_i(\mathcal F)/(2\alpha q^2)$. The same calculation, using
\resultpartref{lem:noise-recursive-fourth}{item:noise-recursive-fourth-raw}
for $+$ and
\resultpartref{lem:noise-recursive-fourth}{item:noise-recursive-fourth-keep}
for $-$, gives
\[
\begin{aligned}
 \left\|\mathbb E[(q\Pi_{i-1}^{+})^{\otimes4}\mid\mathcal F]\right\|_{\mathrm F,w}
 &\le\frac{400\rho_i(\mathcal F)}{\alpha^{i-1}}
       \left\|\mathbb E[(q\Pi_{i-1}^{+})^{\otimes2}\mid\mathcal F]\right\|_{\mathrm F,w},\\
 \left\|\mathbb E[(q\Pi_{i-1}^{-})^{\otimes4}\mid\mathcal F]\right\|_{\mathrm F,w}
 &\le\frac{10^5\rho_i(\mathcal F)}{2\alpha\,\alpha^{i-1}}
       \left\|\mathbb E[(q\Pi_{i-1}^{-})^{\otimes2}\mid\mathcal F]\right\|_{\mathrm F,w}.
\end{aligned}
\]

\paragraph{Combining the bounds.}
Only the chosen term can be nonzero, so for $p=2,4$,
\[
 \mathbb E[(q\Pi_{i-1})^{\otimes p}\mid\mathcal F]
 =\sum_{\chi\in\{\texttt{L},+,-\}}
   \mathbb E[(q\Pi_{i-1}^{\chi})^{\otimes p}\mid\mathcal F].
\]
The contributions $q\Pi_{i-1}^{\texttt L}$ and $q\Pi_{i-1}^{-}$ occupy
disjoint rows: their filter paths have $\texttt L$ and $\texttt H$,
respectively, at stage $i$. Their tensor powers also have disjoint
supports, even after taking expectations, so for $p=2,4$,
\[
 \left\|
   \mathbb E[(q\Pi_{i-1}^{\texttt L})^{\otimes p}\mid\mathcal F]
   +\mathbb E[(q\Pi_{i-1}^{-})^{\otimes p}\mid\mathcal F]
 \right\|_{\mathrm F,w}^2
 =
 \sum_{\chi\in\{\texttt{L},-\}}
 \left\|\mathbb E[(q\Pi_{i-1}^{\chi})^{\otimes p}\mid\mathcal F]
       \right\|_{\mathrm F,w}^2.
\]

The second-moment matrices have nonnegative pairwise weighted inner
products, since applying the coordinate weights preserves positive
semidefiniteness. Hence
\[
 \sum_{\chi\in\{\texttt{L},+,-\}}
 \left\|\mathbb E[(q\Pi_{i-1}^{\chi})^{\otimes2}\mid\mathcal F]
       \right\|_{\mathrm F,w}^2
 \le
 \left\|\mathbb E[(q\Pi_{i-1})^{\otimes2}\mid\mathcal F]
       \right\|_{\mathrm F,w}^2.
\]
Together with the three bounds above, this gives
\begin{equation}\label{eq:noise-one-summand-fourth}
\begin{aligned}
 \left\|\mathbb E[(q\Pi_{i-1})^{\otimes4}\mid\mathcal F]
       \right\|_{\mathrm F,w}\! &\le
 \left(
   \sum_{\chi\in\{\texttt{L},-\}}
   \left\|\mathbb E[(q\Pi_{i-1}^{\chi})^{\otimes4}\mid\mathcal F]
         \right\|_{\mathrm F,w}^2
 \right)^{1/2}
 +
 \left\|\mathbb E[(q\Pi_{i-1}^{+})^{\otimes4}\mid\mathcal F]
       \right\|_{\mathrm F,w}\\
 &\le
 \frac{4\cdot10^5\rho_i(\mathcal F)}{\alpha^{i-1}}
 \left(
   \sum_{\chi\in\{\texttt{L},-\}}
   \left\|\mathbb E[(q\Pi_{i-1}^{\chi})^{\otimes2}\mid\mathcal F]
         \right\|_{\mathrm F,w}^2
 \right)^{1/2}\\
 &\quad+
 \frac{400\rho_i(\mathcal F)}{\alpha^{i-1}}
 \left\|\mathbb E[(q\Pi_{i-1}^{+})^{\otimes2}\mid\mathcal F]
       \right\|_{\mathrm F,w}\le
 \frac{400400\rho_i(\mathcal F)}{\alpha^{i-1}}
 \left\|\mathbb E[(q\Pi_{i-1})^{\otimes2}\mid\mathcal F]
       \right\|_{\mathrm F,w}.
\end{aligned}
\end{equation}
\end{proof}

\subsection{Fourth moments before applying \keep}
\label{subsec:noise-fourth-averaging}

\noiseaveragefourth*

\begin{proof}[Proof of \Cref{lem:noise-average-fourth}]
Let $\Pi_i$ and $\rho_i(\mathcal F)$ be as in the statement.
Throughout this proof, $\mathcal F=\mathcal F_{i_0}$ stays fixed;
expectations average only the path extension and the fresh remaining
sample.

Let $\Pi_{i-1}^{(\ell)}$ be the weighted subtree from
\Cref{def:noise-weighted-subtree} obtained by following child $\ell$
of the same sampled tree defining $\Pi_i$.
By \Cref{eq:noise-subtree-child-sum},
\[
 \Pi_i=\sum_{\ell=1}^q\Pi_{i-1}^{(\ell)}
       =\frac1q\sum_{\ell=1}^q q\Pi_{i-1}^{(\ell)}.
\]
Conditional on $\mathcal F_i$, the common path data
$\beta_i$, $\boldsymbol\sigma_i$, and $z_i$ are fixed.
The only randomness the children could still share is the output
of $\keep(z_i,i)$. This output is absent because $\chi_i=+$ or
$\Pi_i=\Pi_h=X_h$.
The child calls and their remaining subtrees use independent fresh
randomness, so the matrices $q\Pi_{i-1}^{(\ell)}$ are independent
and identically distributed conditional on $\mathcal F_i$.
\Cref{lem:noise-one-summand-fourth} bounds the fourth moment of
one summand:
\[
 \left\|\mathbb E[(q\Pi_{i-1})^{\otimes4}\mid\mathcal F]\right\|_{\mathrm F,w}
 \le\frac{400400\rho_i(\mathcal F)}{\alpha^{i-1}}
       \left\|\mathbb E[(q\Pi_{i-1})^{\otimes2}\mid\mathcal F]\right\|_{\mathrm F,w}.
\]

\paragraph{Comparing one child with its parent.}
To replace the child second moment in the preceding bound, we prove
\[\|\mathbb E[(q\Pi_{i-1})^{\otimes2}\mid\mathcal F]\|_{\mathrm F,w}
 \le q\|\mathbb E[\Pi_i^{\otimes2}\mid\mathcal F]\|_{\mathrm F,w}.\]
 
The child matrices share the sampled terms, walks, and $\keep$
outputs on the path to their parent
(\Cref{def:noise-weighted-subtree}). These earlier choices can
still be random given $\mathcal F$, so the child matrices need not
be independent. Conditioning on $\mathcal F_i$ fixes these shared choices.
Each child then uses fresh randomness
(\Cref{alg:noise-cloud}, line~\ref{line:noise-cloud-split}), so the
child matrices are independent and identically distributed.

Expanding the second moment of their average gives $q$ terms
using the same child twice and $q(q-1)$ terms using two different
children. Independence lets us factor the latter terms into
products of conditional means. Dividing by $q^2$ gives
\[
 \mathbb E[\Pi_i^{\otimes2}\mid\mathcal F_i]
 =\frac1q\mathbb E[(q\Pi_{i-1})^{\otimes2}\mid\mathcal F_i]
  +\left(1-\frac1q\right)
   \bigl(\mathbb E[q\Pi_{i-1}\mid\mathcal F_i]\bigr)^{\otimes2}.
\]
The last term is positive semidefinite, so dropping it and multiplying
by $q$ gives
\begin{equation}\label{eq:noise-child-parent-second-psd}
 \mathbb E[(q\Pi_{i-1})^{\otimes2}\mid\mathcal F_i]
 \preceq q\,\mathbb E[\Pi_i^{\otimes2}\mid\mathcal F_i].
\end{equation}
Since $i\le i_0$, we have $\mathcal F=\mathcal F_{i_0}\subseteq\mathcal F_i$.
Taking $\mathbb E[\,\cdot\mid\mathcal F]$ preserves this inequality,
and the tower property gives
\[
 \mathbb E[(q\Pi_{i-1})^{\otimes2}\mid\mathcal F]
 \preceq q\,\mathbb E[\Pi_i^{\otimes2}\mid\mathcal F].
\]
Taking the weighted Frobenius norm, which respects
this positive semidefinite order, and substituting into the
one-child fourth-moment bound in
\Cref{eq:noise-one-summand-fourth}, we obtain
\begin{equation}\label{eq:noise-average-second-comparison}
\begin{aligned}
 \left\|\mathbb E[(q\Pi_{i-1})^{\otimes2}\mid\mathcal F]
       \right\|_{\mathrm F,w}
 &\le q
       \left\|\mathbb E[\Pi_i^{\otimes2}\mid\mathcal F]
       \right\|_{\mathrm F,w},\\
 \left\|\mathbb E[(q\Pi_{i-1})^{\otimes4}\mid\mathcal F]
       \right\|_{\mathrm F,w}
 &\le\frac{400400\rho_i(\mathcal F)}{\alpha^{i-1}}
       \left\|\mathbb E[(q\Pi_{i-1})^{\otimes2}\mid\mathcal F]
       \right\|_{\mathrm F,w}\le\frac{400400\rho_i(\mathcal F) q}{\alpha^{i-1}}
       \left\|\mathbb E[\Pi_i^{\otimes2}\mid\mathcal F]
       \right\|_{\mathrm F,w}.
\end{aligned}
\end{equation}

\paragraph{Products of conditional means and second moments.}
To bound the terms with distinct child indices in
$\mathbb E[\Pi_i^{\otimes4}\mid\mathcal F_i]$, where
$\Pi_i=q^{-1}\sum_{\ell=1}^q q\Pi_{i-1}^{(\ell)}$,
suppose that $B\ge0$ satisfies
\begin{equation}\label{eq:noise-average-conditional-second}
 \left\|\mathbb E[\Pi_i^{\otimes2}\mid\mathcal F_i]\right\|_{\mathrm F,w}
 \le\rho_i(\mathcal F) B\alpha^{-i}
\end{equation}
almost surely under $\mathbb P(\,\cdot\mid\mathcal F)$, where
$\mathcal F=\mathcal F_{i_0}\subseteq\mathcal F_i$.
Here $B$ does not depend on the path extension from depth $h-i_0$ to depth $h-i$.
We keep $B$ arbitrary until the final step.

Independently repeat all sampling after $\mathcal F$, and write
$\mathcal F_i'$, $\Pi_i'$, and $\Pi_{i-1}'$ for the resulting
history, parent matrix, and child matrix. Given $\mathcal F$,
the complete primed and unprimed constructions are independent
and have the same conditional distribution. Their histories satisfy
\begin{equation}\label{eq:noise-conditional-copies}
 \mathcal F_{i_0}'=\mathcal F_{i_0}=\mathcal F
 \subseteq\mathcal F_i\cap\mathcal F_i'.
\end{equation}
By \Cref{eq:noise-average-conditional-second} and Cauchy--Schwarz,
\[
\begin{aligned}
 &0\le
 \mathbb E\!\left[
   \langle \Pi_i,\Pi_i'\rangle_w^2
   \,\middle|\,\mathcal F_i,\mathcal F_i'
 \right]=\left\langle
   \mathbb E[\Pi_i^{\otimes2}\mid\mathcal F_i],
   \mathbb E[(\Pi_i')^{\otimes2}\mid\mathcal F_i']
 \right\rangle_{\mathrm F,w}\le \rho_i(\mathcal F)^2 B^2\alpha^{-2i}.
\end{aligned}
\]
Bounding one factor by $\rho_i(\mathcal F)^2 B^2\alpha^{-2i}$ and averaging the other,
\begin{equation}\label{eq:noise-conditional-collision-square}
\begin{aligned}
 \mathbb E\!\left[
   \mathbb E\!\left[
     \langle \Pi_i,\Pi_i'\rangle_w^2
     \,\middle|\,\mathcal F_i,\mathcal F_i'
   \right]^2
 \,\middle|\,\mathcal F\right] &\le
 \rho_i(\mathcal F)^2 B^2\alpha^{-2i}
 \mathbb E\!\left[
   \langle \Pi_i,\Pi_i'\rangle_w^2
 \,\middle|\,\mathcal F\right]=\rho_i(\mathcal F)^2 B^2\alpha^{-2i}
 \left\|\mathbb E[\Pi_i^{\otimes2}\mid\mathcal F]
       \right\|_{\mathrm F,w}^2.
\end{aligned}
\end{equation}

We next compare the conditional means and second moments of
$q\Pi_{i-1}$ and $q\Pi_{i-1}'$ with those of their parents,
allowing us to apply \Cref{eq:noise-conditional-collision-square}.
Since the $q$ child contributions have the same conditional distribution,
\Cref{eq:noise-subtree-child-sum} gives
\[
 \mathbb E[\Pi_i\mid\mathcal F_i]
 =\frac1q\sum_{\ell=1}^q
   \mathbb E[q\Pi_{i-1}^{(\ell)}\mid\mathcal F_i]
 =\mathbb E[q\Pi_{i-1}\mid\mathcal F_i].
\]
The same holds for the primed construction. The two constructions are
independent conditional on $\mathcal F_i,\mathcal F_i'$, which gives
the equality below; Jensen's inequality gives the final inequality.
\begin{equation}\label{eq:noise-mean-collision-comparison}
\begin{aligned}
 \left|
 \left\langle
   \mathbb E[q\Pi_{i-1}\mid\mathcal F_i],
   \mathbb E[q\Pi_{i-1}'\mid\mathcal F_i']
 \right\rangle_w
 \right|^2=
 \left|\mathbb E\!\left[
   \langle \Pi_i,\Pi_i'\rangle_w
   \,\middle|\,\mathcal F_i,\mathcal F_i'
 \right]\right|^2
 \le
 \mathbb E\!\left[
   \langle \Pi_i,\Pi_i'\rangle_w^2
   \,\middle|\,\mathcal F_i,\mathcal F_i'
 \right].
\end{aligned}
\end{equation}

\Cref{eq:noise-child-parent-second-psd} implies that, for every fixed vector $f$,
\begin{equation}\label{eq:noise-child-parent-quadratic}
 \mathbb E\!\left[
   \langle q\Pi_{i-1},f\rangle_w^2
   \,\middle|\,\mathcal F_i
 \right]
 \le q\,\mathbb E\!\left[
   \langle \Pi_i,f\rangle_w^2
   \,\middle|\,\mathcal F_i
 \right].
\end{equation}
We now condition also on $\mathcal F_i'$ and $\Pi_{i-1}'$,
so $f=q\Pi_{i-1}'$ is fixed. For this fixed $f$, conditional independence
(\Cref{eq:noise-conditional-copies}) means that the extra conditioning
changes neither side of \Cref{eq:noise-child-parent-quadratic}. Hence
\[
\begin{aligned}
 &\mathbb E\!\left[
   \langle q\Pi_{i-1},q\Pi_{i-1}'\rangle_w^2
   \,\middle|\,\mathcal F_i,\mathcal F_i',\Pi_{i-1}'
 \right]\le q\,\mathbb E\!\left[
   \langle \Pi_i,q\Pi_{i-1}'\rangle_w^2
   \,\middle|\,\mathcal F_i,\mathcal F_i',\Pi_{i-1}'
 \right].
\end{aligned}
\]
The expectations above already average over the unprimed matrices,
including $\Pi_i$, with $\Pi_{i-1}'$ fixed. Taking
$\mathbb E[\,\cdot\mid\mathcal F_i,\mathcal F_i']$ then averages over
$\Pi_{i-1}'$ as well. By the tower property, this removes $\Pi_{i-1}'$
from the conditioning on both sides, giving the first inequality in
\Cref{eq:noise-contribution-collision-comparison}.
For the second inequality in
\Cref{eq:noise-contribution-collision-comparison}, condition
additionally on $\Pi_i$ instead, apply the primed version of
\Cref{eq:noise-child-parent-quadratic} with $f=\Pi_i$, and then
average out $\Pi_i$. Therefore
\begin{equation}\label{eq:noise-contribution-collision-comparison}
\begin{aligned}
 \mathbb E\!\left[
   \langle q\Pi_{i-1},q\Pi_{i-1}'\rangle_w^2
   \,\middle|\,\mathcal F_i,\mathcal F_i'
 \right]
 &\le q\,
 \mathbb E\!\left[
   \langle \Pi_i,q\Pi_{i-1}'\rangle_w^2
   \,\middle|\,\mathcal F_i,\mathcal F_i'
 \right]\le q^2\,
 \mathbb E\!\left[
   \langle \Pi_i,\Pi_i'\rangle_w^2
   \,\middle|\,\mathcal F_i,\mathcal F_i'
 \right].
\end{aligned}
\end{equation}

\paragraph{Expanding the fourth moment.}
Recall that our final goal is to prove the bound on
$\|\mathbb E[\Pi_i^{\otimes4}\mid\mathcal F]\|_{\mathrm F,w}$
stated in \Cref{lem:noise-average-fourth}.
To factor products involving different children, we first condition
on $\mathcal F_i$, which fixes their shared path and makes the
child summands independent. Since $\mathcal F\subseteq\mathcal F_i$,
the tower property gives
\begin{equation}\label{eq:noise-fourth-moment-tower}
 \mathbb E[\Pi_i^{\otimes4}\mid\mathcal F]
 =\mathbb E\!\left[
   \mathbb E[\Pi_i^{\otimes4}\mid\mathcal F_i]
   \,\middle|\,\mathcal F\right].
\end{equation}
We compute $\mathbb E[\Pi_i^{\otimes4}\mid\mathcal F_i]$ by expanding
$\Pi_i=q^{-1}\sum_{\ell=1}^q q\Pi_{i-1}^{(\ell)}$:
\[
 \mathbb E[\Pi_i^{\otimes4}\mid\mathcal F_i]
 =\frac1{q^4}\sum_{\ell_1,\ell_2,\ell_3,\ell_4=1}^q
 \mathbb E\!\left[
   \bigotimes_{r=1}^4(q\Pi_{i-1}^{(\ell_r)})
   \,\middle|\,\mathcal F_i\right].
\]
For pairwise distinct $\ell_1,\ell_2,\ell_3,\ell_4$, conditional
independence and identical distribution give
\begin{equation}\label{eq:noise-distinct-child-factorization}
\begin{aligned}
 \mathbb E\!\left[
   \bigotimes_{r=1}^4(q\Pi_{i-1}^{(\ell_r)})
   \,\middle|\,\mathcal F_i\right]
 =\bigotimes_{r=1}^4
   \mathbb E[q\Pi_{i-1}^{(\ell_r)}\mid\mathcal F_i]=\bigl(\mathbb E[q\Pi_{i-1}\mid\mathcal F_i]\bigr)^{\otimes4}.
\end{aligned}
\end{equation}
If one child occurs twice, its two factors stay inside the same
expectation. For distinct $a,b,c$,
\[
\begin{aligned}
 &\mathbb E\!\left[
   (q\Pi_{i-1}^{(a)})^{\otimes2}
   \otimes q\Pi_{i-1}^{(b)}\otimes q\Pi_{i-1}^{(c)}
   \,\middle|\,\mathcal F_i\right]=\mathbb E[(q\Pi_{i-1})^{\otimes2}\mid\mathcal F_i]
   \otimes\bigl(\mathbb E[q\Pi_{i-1}\mid\mathcal F_i]\bigr)^{\otimes2}.
\end{aligned}
\]
Grouping repeated indices in the same way gives the five cases below.
Each coefficient includes all permutations of the tensor factors.
Since these permutations have the same weighted Frobenius norm,
the triangle inequality lets us bound just the tensor shown in each row.
\[
\begin{array}{c|c}
 \text{conditional tensor}
 &\text{coefficient at most}\\ \hline
 \bigl(\mathbb E[q\Pi_{i-1}\mid\mathcal F_i]\bigr)^{\otimes4}
 &1\\[6pt]
 \mathbb E[(q\Pi_{i-1})^{\otimes2}\mid\mathcal F_i]
 \otimes
 \bigl(\mathbb E[q\Pi_{i-1}\mid\mathcal F_i]\bigr)^{\otimes2}
 &6/q\\[6pt]
 \bigl(\mathbb E[(q\Pi_{i-1})^{\otimes2}\mid\mathcal F_i]\bigr)^{\otimes2}
 &3/q^2\\[6pt]
 \mathbb E[(q\Pi_{i-1})^{\otimes3}\mid\mathcal F_i]
 \otimes
 \mathbb E[q\Pi_{i-1}\mid\mathcal F_i]
 &4/q^2\\[6pt]
 \mathbb E[(q\Pi_{i-1})^{\otimes4}\mid\mathcal F_i]
 &1/q^3
\end{array}
\]
After bounding these five terms, we will return to conditioning on
$\mathcal F$ by taking $\mathbb E[\,\cdot\mid\mathcal F]$, then combine
the bounds using the triangle inequality.

\paragraph{Four distinct indices.}
Squaring \Cref{eq:noise-mean-collision-comparison} and taking
$\mathbb E[\,\cdot\mid\mathcal F]$ on both sides gives the first inequality
below. For the second, \Cref{eq:noise-conditional-collision-square} bounds
one factor by $\rho_i(\mathcal F)^2B^2\alpha^{-2i}$ and averages the other.
Since $\mathcal F\subseteq\mathcal F_i\cap\mathcal F_i'$, the tower property
reduces the remaining nested expectation to
$\mathbb E[\langle\Pi_i,\Pi_i'\rangle_w^2\mid\mathcal F]$.
Independence of the two copies given $\mathcal F$ gives the final equality.
\[
\begin{aligned}
 \left\|\mathbb E\!\left[
   \bigl(\mathbb E[q\Pi_{i-1}\mid\mathcal F_i]\bigr)^{\otimes4}
 \,\middle|\,\mathcal F\right]\right\|_{\mathrm F,w}^2
 &=
 \mathbb E\!\left[
 \left\langle
   \mathbb E[q\Pi_{i-1}\mid\mathcal F_i],
   \mathbb E[q\Pi_{i-1}'\mid\mathcal F_i']
 \right\rangle_w^4
 \,\middle|\,\mathcal F\right]\\
 &\le
 \mathbb E\!\left[
 \left(
   \mathbb E\!\left[
     \langle \Pi_i,\Pi_i'\rangle_w^2
     \,\middle|\,\mathcal F_i,\mathcal F_i'
   \right]
 \right)^2
 \,\middle|\,\mathcal F\right]\\
 &\le \frac{\rho_i(\mathcal F)^2 B^2}{\alpha^{2i}}
 \mathbb E[\langle\Pi_i,\Pi_i'\rangle_w^2\mid\mathcal F]
 =\frac{\rho_i(\mathcal F)^2 B^2}{\alpha^{2i}}
 \left\|\mathbb E[\Pi_i^{\otimes2}\mid\mathcal F]
       \right\|_{\mathrm F,w}^2.
\end{aligned}
\]
Taking square roots and using the coefficient bound $1$ gives
\begin{equation}\label{eq:noise-four-distinct-bound}
 \left\|\mathbb E\!\left[
   \bigl(\mathbb E[q\Pi_{i-1}\mid\mathcal F_i]\bigr)^{\otimes4}
 \,\middle|\,\mathcal F\right]\right\|_{\mathrm F,w}
 \le \frac{\rho_i(\mathcal F) B}{\alpha^i}
 \left\|\mathbb E[\Pi_i^{\otimes2}\mid\mathcal F]
       \right\|_{\mathrm F,w}.
\end{equation}

\paragraph{One repeated pair.}
Apply \Cref{eq:noise-contribution-collision-comparison} to the conditional
second moment of $\langle q\Pi_{i-1},q\Pi_{i-1}'\rangle_w$, and
\Cref{eq:noise-mean-collision-comparison} to the squared inner product
of the conditional means. Both factors are nonnegative, so we can multiply
the bounds and take $\mathbb E[\,\cdot\mid\mathcal F]$, giving the first
inequality below. For the second, \Cref{eq:noise-conditional-collision-square}
bounds one factor of the remaining square; the tower property averages
the other down to $\mathcal F$, as in the preceding case.
\[
\begin{aligned}
 &\left\|\mathbb E\!\left[
   \mathbb E[(q\Pi_{i-1})^{\otimes2}\mid\mathcal F_i]
   \otimes
   \bigl(\mathbb E[q\Pi_{i-1}\mid\mathcal F_i]\bigr)^{\otimes2}
 \,\middle|\,\mathcal F\right]\right\|_{\mathrm F,w}^2\\
 &\quad=
 \mathbb E\!\left[
   \mathbb E\!\left[
     \langle q\Pi_{i-1},q\Pi_{i-1}'\rangle_w^2
     \,\middle|\,\mathcal F_i,\mathcal F_i'
   \right]
   \left\langle
     \mathbb E[q\Pi_{i-1}\mid\mathcal F_i],
     \mathbb E[q\Pi_{i-1}'\mid\mathcal F_i']
   \right\rangle_w^2
 \,\middle|\,\mathcal F\right]\\
 &\quad\le q^2
 \mathbb E\!\left[
 \left(
   \mathbb E\!\left[
     \langle \Pi_i,\Pi_i'\rangle_w^2
     \,\middle|\,\mathcal F_i,\mathcal F_i'
   \right]
 \right)^2
 \,\middle|\,\mathcal F\right]\\
 &\quad\le \frac{\rho_i(\mathcal F)^2q^2B^2}{\alpha^{2i}}
 \mathbb E[\langle\Pi_i,\Pi_i'\rangle_w^2\mid\mathcal F]
 =\frac{\rho_i(\mathcal F)^2q^2B^2}{\alpha^{2i}}
 \left\|\mathbb E[\Pi_i^{\otimes2}\mid\mathcal F]
       \right\|_{\mathrm F,w}^2.
\end{aligned}
\]
The final equality uses independence of the two copies given $\mathcal F$.
Taking square roots and multiplying by $6/q$ gives
\begin{equation}\label{eq:noise-one-pair-bound}
 \frac6q\left\|\mathbb E\!\left[
   \mathbb E[(q\Pi_{i-1})^{\otimes2}\mid\mathcal F_i]
   \otimes
   \bigl(\mathbb E[q\Pi_{i-1}\mid\mathcal F_i]\bigr)^{\otimes2}
 \,\middle|\,\mathcal F\right]\right\|_{\mathrm F,w}
 \le \frac{6\rho_i(\mathcal F) B}{\alpha^i}
 \left\|\mathbb E[\Pi_i^{\otimes2}\mid\mathcal F]
       \right\|_{\mathrm F,w}.
\end{equation}

\paragraph{Two repeated pairs.}
Square \Cref{eq:noise-contribution-collision-comparison}, whose two
sides are nonnegative, and take $\mathbb E[\,\cdot\mid\mathcal F]$.
This gives the first inequality below, with a factor $q^4$.
For the second, apply \Cref{eq:noise-conditional-collision-square}:
bound one factor of the square and use the tower property to average
the other down to $\mathcal F$.
\[
\begin{aligned}
 \left\|\mathbb E\!\left[
   \bigl(\mathbb E[(q\Pi_{i-1})^{\otimes2}
                 \mid\mathcal F_i]\bigr)^{\otimes2}
 \,\middle|\,\mathcal F\right]\right\|_{\mathrm F,w}^2
 &=
 \mathbb E\!\left[
 \left(
   \mathbb E\!\left[
     \langle q\Pi_{i-1},q\Pi_{i-1}'\rangle_w^2
     \,\middle|\,\mathcal F_i,\mathcal F_i'
   \right]
 \right)^2
 \,\middle|\,\mathcal F\right]\\
 &\le q^4
 \mathbb E\!\left[
 \left(
   \mathbb E\!\left[
     \langle \Pi_i,\Pi_i'\rangle_w^2
     \,\middle|\,\mathcal F_i,\mathcal F_i'
   \right]
 \right)^2
 \,\middle|\,\mathcal F\right]\\
 &\le \frac{\rho_i(\mathcal F)^2q^4B^2}{\alpha^{2i}}
 \mathbb E[\langle\Pi_i,\Pi_i'\rangle_w^2\mid\mathcal F]
 =\frac{\rho_i(\mathcal F)^2q^4B^2}{\alpha^{2i}}
 \left\|\mathbb E[\Pi_i^{\otimes2}\mid\mathcal F]
       \right\|_{\mathrm F,w}^2.
\end{aligned}
\]
The final equality again uses independence given $\mathcal F$.
Taking square roots and multiplying by $3/q^2$ gives
\begin{equation}\label{eq:noise-two-pairs-bound}
 \frac3{q^2}\left\|\mathbb E\!\left[
   \bigl(\mathbb E[(q\Pi_{i-1})^{\otimes2}
                 \mid\mathcal F_i]\bigr)^{\otimes2}
 \,\middle|\,\mathcal F\right]\right\|_{\mathrm F,w}
 \le \frac{3\rho_i(\mathcal F) B}{\alpha^i}
 \left\|\mathbb E[\Pi_i^{\otimes2}\mid\mathcal F]
       \right\|_{\mathrm F,w}.
\end{equation}

\paragraph{Three equal indices.}
Write $Y=\langle q\Pi_{i-1},q\Pi_{i-1}'\rangle_w$.
Conditional Cauchy--Schwarz gives
\[
 \left|\mathbb E[Y^3\mid\mathcal F_i,\mathcal F_i']\right|^2
 \le \mathbb E[Y^2\mid\mathcal F_i,\mathcal F_i']\,
      \mathbb E[Y^4\mid\mathcal F_i,\mathcal F_i'].
\]
First apply \Cref{eq:noise-mean-collision-comparison}, then use
conditional independence to write the collision moment as an inner
product of second-moment tensors. Cauchy--Schwarz bounds this inner
product by the product of their norms, and
\Cref{eq:noise-average-conditional-second} bounds each norm:
\[
\begin{aligned}
 \left|
 \left\langle
   \mathbb E[q\Pi_{i-1}\mid\mathcal F_i],
   \mathbb E[q\Pi_{i-1}'\mid\mathcal F_i']
 \right\rangle_w
 \right|^2
 &\le \mathbb E[\langle\Pi_i,\Pi_i'\rangle_w^2
                 \mid\mathcal F_i,\mathcal F_i']\\
 &=\left\langle
   \mathbb E[\Pi_i^{\otimes2}\mid\mathcal F_i],
   \mathbb E[(\Pi_i')^{\otimes2}\mid\mathcal F_i']
 \right\rangle_{\mathrm F,w}\\
 &\le
 \left\|\mathbb E[\Pi_i^{\otimes2}\mid\mathcal F_i]\right\|_{\mathrm F,w}
 \left\|\mathbb E[(\Pi_i')^{\otimes2}\mid\mathcal F_i']\right\|_{\mathrm F,w}\\
 &\le \rho_i(\mathcal F)^2 B^2\alpha^{-2i}.
\end{aligned}
\]
Express the squared tensor norm using an independent copy given
$\mathcal F$. Taking absolute values and applying the two bounds above
gives the first inequality below. For the second, apply Cauchy--Schwarz
conditional on $\mathcal F$, then use the tower property to replace
$\mathbb E[\mathbb E[Y^p\mid\mathcal F_i,\mathcal F_i']\mid\mathcal F]$
by $\mathbb E[Y^p\mid\mathcal F]$ for $p=2,4$:
\[
\begin{aligned}
 &\left\|
 \mathbb E\!\left[
   \mathbb E[(q\Pi_{i-1})^{\otimes3}\mid\mathcal F_i]
   \otimes\mathbb E[q\Pi_{i-1}\mid\mathcal F_i]
 \,\middle|\,\mathcal F\right]\right\|_{\mathrm F,w}^2\\
 &\quad=\mathbb E\!\left[
   \mathbb E[Y^3\mid\mathcal F_i,\mathcal F_i']
   \left\langle
     \mathbb E[q\Pi_{i-1}\mid\mathcal F_i],
     \mathbb E[q\Pi_{i-1}'\mid\mathcal F_i']
   \right\rangle_w
 \,\middle|\,\mathcal F\right]\\
 &\quad\le\frac{\rho_i(\mathcal F)B}{\alpha^i}
 \mathbb E\!\left[
   \sqrt{\mathbb E[Y^2\mid\mathcal F_i,\mathcal F_i']\,
         \mathbb E[Y^4\mid\mathcal F_i,\mathcal F_i']}
 \,\middle|\,\mathcal F\right]\\
 &\quad\le\frac{\rho_i(\mathcal F)B}{\alpha^i}
 \sqrt{\mathbb E[Y^2\mid\mathcal F]\,
       \mathbb E[Y^4\mid\mathcal F]}\\
 &\quad=\frac{\rho_i(\mathcal F)B}{\alpha^i}
 \left\|\mathbb E[(q\Pi_{i-1})^{\otimes2}\mid\mathcal F]
       \right\|_{\mathrm F,w}
 \left\|\mathbb E[(q\Pi_{i-1})^{\otimes4}\mid\mathcal F]
       \right\|_{\mathrm F,w}\\
 &\quad\le
 \frac{400400\rho_i(\mathcal F)^2 Bq^2}{\alpha^{2i-1}}
 \left\|\mathbb E[\Pi_i^{\otimes2}\mid\mathcal F]
       \right\|_{\mathrm F,w}^2.
\end{aligned}
\]
The second equality uses independence of the two copies given $\mathcal F$.
For the last inequality, the first line of
\Cref{eq:noise-average-second-comparison} bounds the second-moment norm,
and its second line bounds the fourth-moment norm.
Taking square roots and multiplying by $4/q^2$ gives
\begin{equation}\label{eq:noise-three-equal-bound}
\begin{aligned}
 &\frac4{q^2}\left\|\mathbb E\!\left[
   \mathbb E[(q\Pi_{i-1})^{\otimes3}\mid\mathcal F_i]
   \otimes\mathbb E[q\Pi_{i-1}\mid\mathcal F_i]
 \,\middle|\,\mathcal F\right]\right\|_{\mathrm F,w}\\
 &\quad\le
 \frac{4\rho_i(\mathcal F)\sqrt{400400B\alpha/q^2}}{\alpha^i}
 \left\|\mathbb E[\Pi_i^{\otimes2}\mid\mathcal F]
       \right\|_{\mathrm F,w}
 =
 \frac{4\rho_i(\mathcal F)\sqrt{0.4004B}}{\alpha^i}
 \left\|\mathbb E[\Pi_i^{\otimes2}\mid\mathcal F]
       \right\|_{\mathrm F,w},
\end{aligned}
\end{equation}
using $\alpha/q^2=10^{-6}$.

\paragraph{Four equal indices.}
Since $\mathcal F\subseteq\mathcal F_i$, the tower property removes the
inner conditioning on $\mathcal F_i$ in the first equality below.
We then apply the fourth-moment bound in the second line of
\Cref{eq:noise-average-second-comparison} and multiply by $1/q^3$;
the factor $q$ in that bound leaves $1/q^2$.
The last equality uses $\alpha/q^2=10^{-6}$.
\begin{equation}\label{eq:noise-four-equal-bound}
\begin{aligned}
 \frac1{q^3}
 \left\|\mathbb E\!\left[
   \mathbb E[(q\Pi_{i-1})^{\otimes4}\mid\mathcal F_i]
 \,\middle|\,\mathcal F\right]\right\|_{\mathrm F,w}&=\frac1{q^3}
 \left\|\mathbb E[(q\Pi_{i-1})^{\otimes4}\mid\mathcal F]
       \right\|_{\mathrm F,w}\\
 \le
 \frac{400400\rho_i(\mathcal F)}{q^2\alpha^{i-1}}
 \left\|\mathbb E[\Pi_i^{\otimes2}\mid\mathcal F]
       \right\|_{\mathrm F,w}&=
 \frac{0.4004\rho_i(\mathcal F)}{\alpha^i}
 \left\|\mathbb E[\Pi_i^{\otimes2}\mid\mathcal F]
       \right\|_{\mathrm F,w}.
\end{aligned}
\end{equation}
\paragraph{The fourth moment of the average.}
By \Cref{eq:noise-fourth-moment-tower}, the triangle inequality,
and the five bounds
\Cref{eq:noise-four-distinct-bound,eq:noise-one-pair-bound,eq:noise-two-pairs-bound,eq:noise-three-equal-bound,eq:noise-four-equal-bound},
we obtain
\begin{equation}\label{eq:noise-averaging-conclusion}
\begin{aligned}
 \left\|\mathbb E[\Pi_i^{\otimes4}\mid\mathcal F]\right\|_{\mathrm F,w}
 &=\left\|\mathbb E\!\left[
   \mathbb E[\Pi_i^{\otimes4}\mid\mathcal F_i]
 \,\middle|\,\mathcal F\right]\right\|_{\mathrm F,w}\\
 &\le\frac{\rho_i(\mathcal F)}{\alpha^i}
 \left(B+6B+3B+4\sqrt{\frac{400400B\alpha}{q^2}}
                  +\frac{400400\alpha}{q^2}\right)
 \left\|\mathbb E[\Pi_i^{\otimes2}\mid\mathcal F]\right\|_{\mathrm F,w}\\
 &=\frac{\rho_i(\mathcal F)(10B+4\sqrt{0.4004B}+0.4004)}{\alpha^i}
 \left\|\mathbb E[\Pi_i^{\otimes2}\mid\mathcal F]\right\|_{\mathrm F,w},
\end{aligned}
\end{equation}
where the last equality uses $\alpha/q^2=10^{-6}$.
Thus \Cref{eq:noise-averaging-conclusion} holds for every $B\ge0$
satisfying \Cref{eq:noise-average-conditional-second}.

\paragraph{Applying the second-moment hypothesis.}
\Cref{eq:noise-averaging-conclusion} gives the fourth-moment bound
conditional on $\mathcal F$ provided that
\[
 \left\|\mathbb E[\Pi_i^{\otimes2}\mid\mathcal F_i]\right\|_{\mathrm F,w}
 \le\rho_i(\mathcal F)B\alpha^{-i}
\]
holds with the same $B$ almost surely given $\mathcal F$
(\Cref{eq:noise-average-conditional-second}). We now verify this hypothesis
with $B=8\alpha$, keeping $\mathcal F=\mathcal F_{i_0}\subseteq\mathcal F_i$.

If the path has been discounted, then $\Pi_i=0$ and the bound is immediate.
Otherwise, conditional on $\mathcal F_i$, the endpoint $z_i$,
prefix $\boldsymbol\sigma_i$, and multiplier $\beta_i$ are fixed.
Let $\boldsymbol{\sigma}',\boldsymbol{\sigma}''\in\{\texttt L,\texttt H\}^i$ and $x,y\in V$.
The two coordinate pairs
$(\boldsymbol\sigma_i\boldsymbol{\sigma}',x)$ and
$(\boldsymbol\sigma_i\boldsymbol{\sigma}'',y)$ index an entry of
$\mathbb E[\Pi_i^{\otimes2}\mid\mathcal F_i]$.
Here $\chi_i=+$, or $\Pi_i=\Pi_h=X_h$ at the root, so the
remaining sample is $X_{z_i,i}$ with no additional output of
$\keep(z_i,i)$ (\Cref{def:noise-weighted-subtree}).
Thus \Cref{eq:noise-history-map} gives
\begin{equation}\label{eq:noise-prefixed-second-entry}
\begin{aligned}
 &\mathbb E\!\left[
   \Pi_i(\boldsymbol\sigma_i\boldsymbol{\sigma}',x)
   \Pi_i(\boldsymbol\sigma_i\boldsymbol{\sigma}'',y)
   \,\middle|\,\mathcal F_i\right]=\beta_i^2
   \left.\mathbb E\!\left[
     X_{v,i}(\boldsymbol{\sigma}',x)X_{v,i}(\boldsymbol{\sigma}'',y)
   \right]\right|_{v=z_i}.
\end{aligned}
\end{equation}
Both factors on the right are entries of the same sampled matrix
$X_{v,i}$. The expectation is over the fresh subtree at a fixed $v$,
and is then evaluated at $v=z_i$. All entries with a filter path not
beginning with $\boldsymbol\sigma_i$ are zero.

The squared tensor norm in \Cref{def:noise-weighted-collisions}
sums the square of each entry with the product of its two filter path
weights. Substituting \Cref{eq:noise-prefixed-second-entry} gives
\begin{equation}\label{eq:noise-prefixed-second-norm}
\begin{aligned}
 \left\|\mathbb E[\Pi_i^{\otimes2}\mid\mathcal F_i]\right\|_{\mathrm F,w}^2&=\sum_{\substack{\boldsymbol{\sigma}',\boldsymbol{\sigma}''\in\{\texttt L,\texttt H\}^i\\x,y\in V}}
   \beta_i^4\omega(\boldsymbol\sigma_i\boldsymbol{\sigma}')
   \omega(\boldsymbol\sigma_i\boldsymbol{\sigma}'')
   \left(\left.\mathbb E[
     X_{v,i}(\boldsymbol{\sigma}',x)X_{v,i}(\boldsymbol{\sigma}'',y)]
   \right|_{v=z_i}\right)^2\\
 &\quad\le\rho_i(\mathcal F)^2
   \sum_{\substack{\boldsymbol{\sigma}',\boldsymbol{\sigma}''\in\{\texttt L,\texttt H\}^i\\x,y\in V}}
   \omega(\boldsymbol{\sigma}')\omega(\boldsymbol{\sigma}'')
   \left(\left.\mathbb E[
     X_{v,i}(\boldsymbol{\sigma}',x)X_{v,i}(\boldsymbol{\sigma}'',y)]
   \right|_{v=z_i}\right)^2\\
   &\quad=\rho_i(\mathcal F)^2
   \left.\left\|\mathbb E[X_{v,i}^{\otimes2}]\right\|_{\mathrm F,w}^2
   \right|_{v=z_i}.
\end{aligned}
\end{equation}
The inequality in \Cref{eq:noise-prefixed-second-norm} applies
\Cref{eq:noise-history-normalization} once to $\boldsymbol{\sigma}'$ and once
to $\boldsymbol{\sigma}''$: their product bounds
$\beta_i^4\omega(\boldsymbol\sigma_i\boldsymbol{\sigma}')
\omega(\boldsymbol\sigma_i\boldsymbol{\sigma}'')$ by
$\rho_i(\mathcal F)^2\omega(\boldsymbol{\sigma}')\omega(\boldsymbol{\sigma}'')$ in each nonnegative
summand. Taking square roots in \Cref{eq:noise-prefixed-second-norm}
and using the second-moment bound assumed in
\Cref{lem:noise-average-fourth} at $v=z_i$ yields
\[
 \left\|\mathbb E[\Pi_i^{\otimes2}\mid\mathcal F_i]\right\|_{\mathrm F,w}
 \le\rho_i(\mathcal F)\left.\left\|\mathbb E[X_{v,i}^{\otimes2}]\right\|_{\mathrm F,w}\right|_{v=z_i}
 \le 8\alpha\rho_i(\mathcal F)\alpha^{-i}.
\]
The same $\rho_i(\mathcal F)$ applies to every path extension, since
\Cref{eq:noise-rho-definition} takes a maximum over all prefixes
permitted by $\mathcal F$. The bound
$\|\mathbb E[X_{v,i}^{\otimes2}]\|_{\mathrm F,w}\le8\alpha^{1-i}$
is assumed for every $v\in V$, so it applies at the random endpoint $z_i$. Consequently,
\[
 \mathbb P\!\left(
   \left\|\mathbb E[\Pi_i^{\otimes2}\mid\mathcal F_i]\right\|_{\mathrm F,w}
   \le 8\alpha\rho_i(\mathcal F)\alpha^{-i}
   \,\middle|\,\mathcal F\right)=1.
\]
This verifies \Cref{eq:noise-average-conditional-second} with the
same $B=8\alpha$ for the random path extension from $\mathcal F$
to $\mathcal F_i$.
It remains to apply \Cref{eq:noise-averaging-conclusion} with
$B=8\alpha$ and use $\alpha\ge1$ to obtain
\[
\begin{aligned}
 \left\|\mathbb E[\Pi_i^{\otimes4}\mid\mathcal F]\right\|_{\mathrm F,w}
 &=\left\|\mathbb E\!\left[
   \mathbb E[\Pi_i^{\otimes4}\mid\mathcal F_i]
   \,\middle|\,\mathcal F\right]\right\|_{\mathrm F,w}\\
 &\le\frac{\rho_i(\mathcal F)(80\alpha+4\sqrt{3.2032\alpha}+0.4004)}{\alpha^i}
       \left\|\mathbb E[\Pi_i^{\otimes2}\mid\mathcal F]\right\|_{\mathrm F,w}
 \le\frac{800\alpha\rho_i(\mathcal F)}{\alpha^i}
       \left\|\mathbb E[\Pi_i^{\otimes2}\mid\mathcal F]\right\|_{\mathrm F,w}.
\end{aligned}
\]

\end{proof}

\noiserawfourth*

\begin{proof}[Proof of \Cref{cor:noise-raw-fourth}]
Take $h=i$ and the empty path in \Cref{def:noise-weighted-subtree}.
Then $\Pi_i=X_i$, $z_i=u$, $\beta_i=1$,
$\boldsymbol\sigma_i=\varnothing$, $\rho_i(\mathcal F)=1$, and
$\mathcal F=\mathcal F_i$ is empty. Set
\[
 B=\alpha^i\left\|\mathbb E[X_i^{\otimes2}]\right\|_{\mathrm F,w}.
\]
Thus
$\|\mathbb E[\Pi_i^{\otimes2}\mid\mathcal F_i]\|_{\mathrm F,w}
 =B\alpha^{-i}$, so \Cref{eq:noise-average-conditional-second}
holds with equality. At the root,
\[
 X_i=\frac1q\sum_{\ell=1}^q q\Pi_{i-1}^{(\ell)},
 \qquad q\Pi_{i-1}^{(1)},\ldots,q\Pi_{i-1}^{(q)}\text{ are i.i.d.}
\]
For each summand, \Cref{eq:noise-one-summand-fourth} gives $\left\|\mathbb E[(q\Pi_{i-1}^{(\ell)})^{\otimes4}]\right\|_{\mathrm F,w}
 \le400400\alpha^{1-i}
       \left\|\mathbb E[(q\Pi_{i-1}^{(\ell)})^{\otimes2}]\right\|_{\mathrm F,w}.$
Thus \Cref{eq:noise-averaging-conclusion}, with $\rho_i(\mathcal F)=1$, gives
\[
\begin{aligned}
 \alpha^{2i}\left\|\mathbb E[X_i^{\otimes4}]\right\|_{\mathrm F,w}
 &\le\alpha^i\bigl(10B+4\sqrt{0.4004B}+0.4004\bigr)
       \left\|\mathbb E[X_i^{\otimes2}]\right\|_{\mathrm F,w}\\
 &=10\alpha^{2i}\left\|\mathbb E[X_i^{\otimes2}]\right\|_{\mathrm F,w}^2+4\sqrt{0.4004}\,\alpha^{3i/2}
       \left\|\mathbb E[X_i^{\otimes2}]\right\|_{\mathrm F,w}^{3/2}
       +0.4004\alpha^i\left\|\mathbb E[X_i^{\otimes2}]\right\|_{\mathrm F,w},
\end{aligned}
\]
where the equality substitutes $B=\alpha^i\|\mathbb E[X_i^{\otimes2}]\|_{\mathrm F,w}$.
Squaring the preceding bound and applying
$(\kappa+f+w)^2\le3(\kappa^2+f^2+w^2)$ gives
\[
\begin{aligned}
 \alpha^{4i}\left\|\mathbb E[X_{i}^{\otimes4}]\right\|_{\mathrm F,w}^2
 &\le300\alpha^{4i}\left\|\mathbb E[X_{i}^{\otimes2}]\right\|_{\mathrm F,w}^4
       +48(0.4004)\alpha^{3i}\left\|\mathbb E[X_{i}^{\otimes2}]\right\|_{\mathrm F,w}^3
       +3(0.4004)^2\alpha^{2i}\left\|\mathbb E[X_{i}^{\otimes2}]\right\|_{\mathrm F,w}^2.
\end{aligned}
\]
For the cubic term, we use
\[
 2(0.4004)\alpha^{3i}\left\|\mathbb E[X_{i}^{\otimes2}]\right\|_{\mathrm F,w}^3
 \le\alpha^{4i}\left\|\mathbb E[X_{i}^{\otimes2}]\right\|_{\mathrm F,w}^4+(0.4004)^2\alpha^{2i}\left\|\mathbb E[X_{i}^{\otimes2}]\right\|_{\mathrm F,w}^2.
\]
Multiplying this inequality by $24$ and substituting above yields
\[
\begin{aligned}
 \alpha^{4i}\left\|\mathbb E[X_{i}^{\otimes4}]\right\|_{\mathrm F,w}^2
 &\le324\alpha^{4i}\left\|\mathbb E[X_{i}^{\otimes2}]\right\|_{\mathrm F,w}^4
       +27(0.4004)^2\alpha^{2i}\left\|\mathbb E[X_{i}^{\otimes2}]\right\|_{\mathrm F,w}^2\\
 &\le1200\left(\alpha^{2i}\left\|\mathbb E[X_{i}^{\otimes2}]\right\|_{\mathrm F,w}^2+\alpha^{4i}\left\|\mathbb E[X_{i}^{\otimes2}]\right\|_{\mathrm F,w}^4\right).
\end{aligned}
\]
\end{proof}

\subsection{The keep step in the moment induction}
\label{subsec:noise-keep-step}

We show that applying $\keep(i)$ gives the second- and fourth-moment
bounds needed to continue the induction. We also bound the expected
loss $1-\mathbb E[\tau(i)]$, showing how much weight the new factor
$\tau(i)$ removes at stage $i$.

\noisekeepstep*

\begin{proof}[Proof of \Cref{lem:noise-keep-step}]
The pairs
$(X_{i,r},X'_{i,r})$, $r=1,\ldots,B$,
are independent copies of the pair
$(X_{i},X'_{i})$.

\paragraph{Detecting a large second moment.}
Suppose $\alpha^{2i}\left\|\mathbb E[X_{i}^{\otimes2}]\right\|_{\mathrm F,w}^2\ge1$.
The fourth-moment assumption gives
$\left\|\mathbb E[X_{i}^{\otimes4}]\right\|_{\mathrm F,w}^2\le2400\left\|\mathbb E[X_{i}^{\otimes2}]\right\|_{\mathrm F,w}^4$.
First apply $e^{-t}\le1-t+t^2/2$ inside the expectation, then use
\Cref{eq:noise-weighted-moments} to evaluate the collision moments:
\[
\begin{aligned}
 &\mathbb E\exp\left(-\frac{\langle X_i,X'_i\rangle_w^2}{4800\left\|\mathbb E[X_i^{\otimes2}]\right\|_{\mathrm F,w}^2}\right)\le\mathbb E\left[1-\frac{\langle X_i,X'_i\rangle_w^2}{4800\left\|\mathbb E[X_i^{\otimes2}]\right\|_{\mathrm F,w}^2}
       +\frac{\langle X_i,X'_i\rangle_w^4}{2\cdot4800^2\left\|\mathbb E[X_i^{\otimes2}]\right\|_{\mathrm F,w}^4}\right]\\
 &=1-\frac1{4800}
       +\frac{\left\|\mathbb E[X_i^{\otimes4}]\right\|_{\mathrm F,w}^2}
              {2\cdot4800^2\left\|\mathbb E[X_i^{\otimes2}]\right\|_{\mathrm F,w}^4}\le1-\frac1{4800}+\frac{1200}{4800^2}
 \le\exp\left(-\frac1{4800}+\frac{1200}{4800^2}\right).
\end{aligned}
\]
The last line uses the fourth-moment bound above and $1+x\le e^x$.
Since this exponential decreases as $\sum_{r=1}^B \langle{}X_{i,r},X'_{i,r}\rangle_w^2$ increases,
\begin{equation}\label{eq:tech-collision-detection}
\begin{aligned}
 &\Pr\left[\frac1B\sum_{r=1}^B \langle{}X_{i,r},X'_{i,r}\rangle_w^2<\frac12\left\|\mathbb E[X_{i}^{\otimes2}]\right\|_{\mathrm F,w}^2\right]=\Pr\left[\exp\left(-\frac{\sum_{r=1}^B \langle{}X_{i,r},X'_{i,r}\rangle_w^2}{4800\left\|\mathbb E[X_{i}^{\otimes2}]\right\|_{\mathrm F,w}^2}\right)>e^{-B/9600}\right] \\
 &\le e^{B/9600}\mathbb E\exp\left(-\frac{\sum_{r=1}^B \langle{}X_{i,r},X'_{i,r}\rangle_w^2}{4800\left\|\mathbb E[X_{i}^{\otimes2}]\right\|_{\mathrm F,w}^2}\right)
 =e^{B/9600}\left(\mathbb E\exp\left(-\frac{\langle{}X_{i},X'_{i}\rangle_w^2}{4800\left\|\mathbb E[X_{i}^{\otimes2}]\right\|_{\mathrm F,w}^2}\right)\right)^B\\
 &\le\exp\left(B\left(\frac1{9600}-\frac1{4800}+\frac{1200}{4800^2}\right)\right)
 =e^{-B/19200}\le\frac1{6400\alpha^2}\le\frac1{100\alpha^{2i}\left\|\mathbb E[X_{i}^{\otimes2}]\right\|_{\mathrm F,w}^2}.
\end{aligned}
\end{equation}
The first bound follows by an application of Markov's inequality. The remaining bounds use 
$B\ge19200\log(6400\alpha^2)$ and
$\alpha^{2i}\left\|\mathbb E[X_{i}^{\otimes2}]\right\|_{\mathrm F,w}^2\le64\alpha^2$. 

With probability at least $1-1/(100\alpha^{2i}\left\|\mathbb E[X_{i}^{\otimes2}]\right\|_{\mathrm F,w}^2)$, therefore, we have
$\frac1B\sum_{r=1}^B \langle{}X_{i,r},X'_{i,r}\rangle_w^2\ge\frac12\left\|\mathbb E[X_{i}^{\otimes2}]\right\|_{\mathrm F,w}^2$, and hence
\[
 \tau(i)^2=\left(1+\frac{64\alpha^{2i}}{B}\sum_{r=1}^B \langle{}X_{i,r},X'_{i,r}\rangle_w^2\right)^{-1/2}
 \le(1+32\alpha^{2i}\left\|\mathbb E[X_{i}^{\otimes2}]\right\|_{\mathrm F,w}^2)^{-1/2}.
\]
Let $A$ be the event that the sample average
$B^{-1}\sum_{r=1}^B\langle X_{i,r},X'_{i,r}\rangle_w^2$
is at least $\frac12\|\mathbb E[X_i^{\otimes2}]\|_{\mathrm F,w}^2$.
On $A$, we use the bound above; on $A^c$, we use $\tau(i)^2\le1$.
Splitting the expectation gives
\[
\begin{aligned}
 \mathbb E[\tau(i)^2]
 &=\mathbb E[\tau(i)^2\mathbbm{1}_A]
   +\mathbb E[\tau(i)^2\mathbbm{1}_{A^c}]\le\left(1+32\alpha^{2i}\left\|\mathbb E[X_i^{\otimes2}]\right\|_{\mathrm F,w}^2\right)^{-1/2}\Pr[A]
   +\Pr[A^c]\\
 &\le\left(1+32\alpha^{2i}\left\|\mathbb E[X_i^{\otimes2}]\right\|_{\mathrm F,w}^2\right)^{-1/2}
   +\frac1{100\alpha^{2i}\left\|\mathbb E[X_i^{\otimes2}]\right\|_{\mathrm F,w}^2},
\end{aligned}
\]
where the last inequality uses $\Pr[A]\le1$ and \Cref{eq:tech-collision-detection}.
Consequently,
\[
\begin{aligned}
 \alpha^i\left\|\mathbb E[X_{i}^{\otimes2}]\right\|_{\mathrm F,w}\,\mathbb E[\tau(i)^2]\le
 \frac{\alpha^i\left\|\mathbb E[X_{i}^{\otimes2}]\right\|_{\mathrm F,w}}
      {\sqrt{1+32\alpha^{2i}\left\|\mathbb E[X_{i}^{\otimes2}]\right\|_{\mathrm F,w}^2}}
 +\frac1{100\alpha^i\left\|\mathbb E[X_{i}^{\otimes2}]\right\|_{\mathrm F,w}}\le\frac1{\sqrt{32}}+\frac1{100}<1.
\end{aligned}
\]
When $\alpha^{2i}\left\|\mathbb E[X_{i}^{\otimes2}]\right\|_{\mathrm F,w}^2\le1$,
we instead use $\tau(i)\le1$. Thus in both cases,
\begin{equation}\label{eq:noise-gate-second-cap}
 \mathbb E[\tau(i)^2]\left\|\mathbb E[X_{i}^{\otimes2}]\right\|_{\mathrm F,w}
 \le\alpha^{-i}.
\end{equation}
We will use \Cref{eq:noise-gate-second-cap} in the proof of
\Cref{lem:noise-selected-moments}.

\paragraph{The fourth moment of $\tau(i)$.}
Since $t\mapsto(1+64t)^{-1/2}$ is convex on $[0,\infty)$,
Jensen's inequality gives
\[
\begin{aligned}
 \mathbb E[\tau(i)^2]
 &=\mathbb E\!\left[\left(1+\frac{64\alpha^{2i}}{B}\sum_{r=1}^B \langle{}X_{i,r},X'_{i,r}\rangle_w^2\right)^{-1/2}\right]\\&\ge\left(1+\frac{64\alpha^{2i}}B\sum_{r=1}^B\left\|\mathbb E[X_{i,r}^{\otimes2}]\right\|_{\mathrm F,w}^2\right)^{-1/2}
 =(1+64\alpha^{2i}\left\|\mathbb E[X_{i}^{\otimes2}]\right\|_{\mathrm F,w}^2)^{-1/2}.
 \end{aligned}
\]
If $\alpha^{2i}\left\|\mathbb E[X_{i}^{\otimes2}]\right\|_{\mathrm F,w}^2\le1$, then $\tau(i)^4\le\tau(i)^2$, so
\[
 \frac{\mathbb E[\tau(i)^4]}{(\mathbb E[\tau(i)^2])^2}
 \le\frac1{\mathbb E[\tau(i)^2]}
 \le\sqrt{1+64\alpha^{2i}\left\|\mathbb E[X_{i}^{\otimes2}]\right\|_{\mathrm F,w}^2}\le\sqrt{65}<12.
\]
If $\alpha^{2i}\left\|\mathbb E[X_{i}^{\otimes2}]\right\|_{\mathrm F,w}^2\ge1$, then
$\tau(i)^4\le(1+32\alpha^{2i}\left\|\mathbb E[X_{i}^{\otimes2}]\right\|_{\mathrm F,w}^2)^{-1}$ whenever
$B^{-1}\sum_{r=1}^B \langle{}X_{i,r},X'_{i,r}\rangle_w^2\ge\frac12\left\|\mathbb E[X_{i}^{\otimes2}]\right\|_{\mathrm F,w}^2$.
Since $\tau(i)^4\le1$ on the complementary event, splitting the
expectation and using \Cref{eq:tech-collision-detection} in the second
inequality gives
\[
\begin{aligned}
 \mathbb E[\tau(i)^4]
 &\le\frac1{1+32\alpha^{2i}\left\|\mathbb E[X_{i}^{\otimes2}]\right\|_{\mathrm F,w}^2}
       +\Pr\left[\frac1B\sum_{r=1}^B \langle{}X_{i,r},X'_{i,r}\rangle_w^2<\frac12\left\|\mathbb E[X_{i}^{\otimes2}]\right\|_{\mathrm F,w}^2\right]
\\
 &\le\frac1{1+32\alpha^{2i}\left\|\mathbb E[X_{i}^{\otimes2}]\right\|_{\mathrm F,w}^2}+\frac1{100\alpha^{2i}\left\|\mathbb E[X_{i}^{\otimes2}]\right\|_{\mathrm F,w}^2}.
 \end{aligned}
\]
Combining this with the lower bound on $\mathbb E[\tau(i)^2]$,
\[
\begin{aligned}
 \frac{\mathbb E[\tau(i)^4]}{(\mathbb E[\tau(i)^2])^2}\le
 \frac{1+64\alpha^{2i}\left\|\mathbb E[X_{i}^{\otimes2}]\right\|_{\mathrm F,w}^2}{1+32\alpha^{2i}\left\|\mathbb E[X_{i}^{\otimes2}]\right\|_{\mathrm F,w}^2}
 +\frac{1+64\alpha^{2i}\left\|\mathbb E[X_{i}^{\otimes2}]\right\|_{\mathrm F,w}^2}{100\alpha^{2i}\left\|\mathbb E[X_{i}^{\otimes2}]\right\|_{\mathrm F,w}^2}\le2+\frac{65}{100}<12.
\end{aligned}
\]
This proves \Cref{eq:noise-gate-fourth-comparison}.

\paragraph{The expected loss.}
The function $t\mapsto1-(1+64t)^{-1/4}$ is increasing and
concave, vanishes at zero, and has derivative $16$ there.
For $0\le t\le1$, concavity bounds it below by the chord
joining its values at zero and one; for $t\ge1$, monotonicity
bounds it below by its value at one.
The tangent at zero gives an upper bound for every $t\ge0$.
Since $1-65^{-1/4}\ge1/4$, we obtain
\[
 \frac14\min\{1,t\}
 \le(1-65^{-1/4})\min\{1,t\}
 \le1-(1+64t)^{-1/4}\le16t
 \qquad(t\ge0).
\]
Substituting $t=\alpha^{2i}B^{-1}\sum_{r=1}^B \langle{}X_{i,r},X'_{i,r}\rangle_w^2$, we obtain
\begin{equation}\label{eq:noise-loss-pointwise}
 \frac14\min\left\{1,\frac{\alpha^{2i}}B\sum_{r=1}^B \langle{}X_{i,r},X'_{i,r}\rangle_w^2\right\}
 \le1-\tau(i)
 \le\frac{16\alpha^{2i}}{B}\sum_{r=1}^B \langle{}X_{i,r},X'_{i,r}\rangle_w^2.
\end{equation}
Taking expectations in the upper bound and applying
\Cref{eq:noise-weighted-moments} gives
\begin{equation}\label{eq:noise-loss-upper}
 1-\mathbb E[\tau(i)]\le16\alpha^{2i}\left\|\mathbb E[X_{i}^{\otimes2}]\right\|_{\mathrm F,w}^2.
\end{equation}
This proves the upper bound in \Cref{lem:noise-fractional-gate}.

For the lower bound in \Cref{eq:noise-loss-pointwise}, we need to control
the loss from truncating the sample average at one. The fourth-moment
assumption lets us do this by bounding the average's second moment.

For brevity in this calculation only, write
\[
 Z_r=\langle{}X_{i,r},X'_{i,r}\rangle_w
 \qquad(r=1,\ldots,B).
\]
By \Cref{eq:noise-weighted-moments},
\begin{equation}\label{eq:noise-loss-batch-mean}
 \mathbb E\left[\frac{\alpha^{2i}}B\sum_{r=1}^B Z_r^2\right]
 =\alpha^{2i}\left\|\mathbb E[X_{i}^{\otimes2}]\right\|_{\mathrm F,w}^2.
\end{equation}
Expanding the square gives $B$ diagonal terms with expectation
$\mathbb E[Z_r^4]$ and $B(B-1)$ off-diagonal terms.
For distinct $r,r'$, independence gives
$\mathbb E[Z_r^2Z_{r'}^2]=\mathbb E[Z_r^2]\mathbb E[Z_{r'}^2]$.
Using \Cref{eq:noise-weighted-moments} again and then the
fourth-moment assumption, we obtain
\begin{equation}\label{eq:noise-loss-batch-second}
\begin{aligned}
 \mathbb E\left[
   \left(\frac{\alpha^{2i}}B\sum_{r=1}^B Z_r^2\right)^2
 \right]&=\frac{\alpha^{4i}}B\left\|\mathbb E[X_{i}^{\otimes4}]\right\|_{\mathrm F,w}^2
   +\left(1-\frac1B\right)\alpha^{4i}\left\|\mathbb E[X_{i}^{\otimes2}]\right\|_{\mathrm F,w}^4\\
 &\le1200\left(
   \alpha^{2i}\left\|\mathbb E[X_{i}^{\otimes2}]\right\|_{\mathrm F,w}^2+\alpha^{4i}\left\|\mathbb E[X_{i}^{\otimes2}]\right\|_{\mathrm F,w}^4
 \right).
\end{aligned}
\end{equation}
Here the coefficients after substitution are $1200/B\le1200$
and $1200/B+1-1/B\le1200$.

For this step, write the sample average as
\[
 T=\frac{\alpha^{2i}}B\sum_{r=1}^B Z_r^2\ge0.
\]
We want a lower bound on $\mathbb E\min\{1,T\}$.
Since $\min\{1,T\}\ge T/(1+T)$, it suffices to bound
$\mathbb E[T/(1+T)]$ from below.
To obtain this quantity from Cauchy--Schwarz, take
$U=\sqrt{T/(1+T)}$ and $V=\sqrt{T(1+T)}$.
Their product is $T$, so $(\mathbb E[UV])^2\le\mathbb E[U^2]\mathbb E[V^2]$ gives
\begin{equation}\label{eq:noise-loss-cauchy-schwarz}
\begin{aligned}
 (\mathbb E[T])^2
 &=\left(\mathbb E\left[\sqrt{\frac{T}{1+T}}\sqrt{T(1+T)}\right]\right)^2\le\mathbb E\left[\frac{T}{1+T}\right]\mathbb E[T(1+T)]=\mathbb E\left[\frac{T}{1+T}\right]
   \bigl(\mathbb E[T]+\mathbb E[T^2]\bigr).
\end{aligned}
\end{equation}
When $\mathbb E[T]>0$, dividing by $\mathbb E[T]+\mathbb E[T^2]$ gives the desired
lower bound in terms of the two moments computed in
\Cref{eq:noise-loss-batch-mean,eq:noise-loss-batch-second}.

Suppose $\left\|\mathbb E[X_{i}^{\otimes2}]\right\|_{\mathrm F,w}^2>0$.
Rearranging \Cref{eq:noise-loss-cauchy-schwarz}, using
$\min\{1,t\}\ge t/(1+t)$ for $t\ge0$, and substituting
\Cref{eq:noise-loss-batch-second} gives
\begin{equation}\label{eq:noise-loss-truncated-average}
\begin{aligned}
 \mathbb E\min\left\{1,\frac{\alpha^{2i}}B\sum_{r=1}^B Z_r^2\right\}
 &\ge
 \frac{\alpha^{4i}\left\|\mathbb E[X_{i}^{\otimes2}]\right\|_{\mathrm F,w}^4}
      {\alpha^{2i}\left\|\mathbb E[X_{i}^{\otimes2}]\right\|_{\mathrm F,w}^2+\mathbb E[(\alpha^{2i}B^{-1}\sum_{r=1}^B Z_r^2)^2]}
\\
&\ge\frac{\alpha^{2i}\left\|\mathbb E[X_{i}^{\otimes2}]\right\|_{\mathrm F,w}^2}{1201+1200\alpha^{2i}\left\|\mathbb E[X_{i}^{\otimes2}]\right\|_{\mathrm F,w}^2}
 \ge\frac{\min\{1,\alpha^{2i}\left\|\mathbb E[X_{i}^{\otimes2}]\right\|_{\mathrm F,w}^2\}}{2401}.
\end{aligned}
\end{equation}
The first inequality is the rearranged Cauchy--Schwarz bound.
For the second, \Cref{eq:noise-loss-batch-second} bounds the
denominator, after which we cancel the positive factor
$\alpha^{2i}\left\|\mathbb E[X_{i}^{\otimes2}]\right\|_{\mathrm F,w}^2$.
The last inequality uses
$1201+1200t\le2401$ for $0\le t\le1$ and
$1201+1200t\le2401t$ for $t\ge1$.

Finally, taking expectations in the lower bound of
\Cref{eq:noise-loss-pointwise} and then applying
\Cref{eq:noise-loss-truncated-average} yields
\[
 1-\mathbb E[\tau(i)]
 \ge\frac14\,\mathbb E\min\left\{1,\frac{\alpha^{2i}}B\sum_{r=1}^B \langle{}X_{i,r},X'_{i,r}\rangle_w^2\right\}
 \ge\frac1{9604}\min\{1,\alpha^{2i}\left\|\mathbb E[X_{i}^{\otimes2}]\right\|_{\mathrm F,w}^2\}.
\]
Together with \Cref{eq:noise-loss-upper}, this proves the two-sided bound in
\Cref{lem:noise-fractional-gate}. Finally, $0\le\tau(i)\le1$ gives
$1-\tau(i)\le1-\tau(i)^2=(1-\tau(i))(1+\tau(i))\le2(1-\tau(i))$.
Taking expectations and applying \Cref{eq:noise-loss-upper}
in the last inequality yields
\[
 1-\mathbb E[\tau(i)]\le1-\mathbb E[\tau(i)^2]
 \le2(1-\mathbb E[\tau(i)])\le32\alpha^{2i}\left\|\mathbb E[X_{i}^{\otimes2}]\right\|_{\mathrm F,w}^2.
\]

\end{proof}

\noiseselectedmoments*

\begin{proof}[Proof of \Cref{lem:noise-selected-moments}]
By \Cref{lem:noise-keep-step}, all bounds in
\Cref{lem:noise-fractional-gate} are available at stage $i$.

\paragraph{The second moment after applying $\keep(i)$.}
By independence in \Cref{eq:noise-endpoint-weighted-sample},
$\|\mathbb E[(X^{\mathrm{keep}}_{i})^{\otimes2}]\|_{\mathrm F,w}
=\mathbb E[\keep(i)^2]\|\mathbb E[X_{i}^{\otimes2}]\|_{\mathrm F,w}$.
Since $\keep(i)$ is the product of independent
$\keep(i-1)\le1$ and $\tau(i)$,
\[
 \left\|\mathbb E[(X^{\mathrm{keep}}_{i})^{\otimes2}]\right\|_{\mathrm F,w}
 \le\mathbb E[\tau(i)^2]
       \left\|\mathbb E[X_{i}^{\otimes2}]\right\|_{\mathrm F,w}
 \le\alpha^{-i},
\]
where the last inequality follows from
\Cref{eq:noise-gate-second-cap}.

\paragraph{Replacing $\tau_{z_i}(i)$ by its second-moment scale.}
The earlier averaging argument used the independent child contributions
of $X_i$. We now need it for $X_i^{\mathrm{keep}}=\keep(i)X_i$,
where the same random keep score multiplies all $q$ contributions,
so they need not remain independent.

Let $i<h$ and let $\Pi_i$ have
\hyperref[def:noise-weighted-subtree]{fixed last choice} $\chi_i=\texttt L$ or $-$.
The $q$ child contributions $q\Pi_{i-1}^{(\ell)}$ whose average is $\Pi_i$
(\Cref{eq:noise-subtree-child-sum}) share the endpoint factor $\keep(z_i,i)$.
They can therefore still be dependent given $\mathcal F_i$.
For the identity choice $+$, this factor is absent, so the children
are independent conditional on $\mathcal F_i$.

Keep $\mathcal F$ fixed and use $\rho_i(\mathcal F)$ from
\Cref{eq:noise-rho-definition}.
The endpoint factor decomposes as $\kappa\tau_{z_i}(i)$, where
$\kappa\gets\keep(z_i,i-1)$. Conditional on $\mathcal F_i$,
$\kappa$, $\tau_{z_i}(i)$, and $X_{z_i,i}$ are independent, and
\[
 \Pi_i(\boldsymbol\sigma\boldsymbol{\sigma}',v)
 =\beta\kappa\tau_{z_i}(i)X_{z_i,i}(\boldsymbol{\sigma}',v).
\]
To remove the dependence between the children and use the averaging
calculation in \Cref{eq:noise-averaging-conclusion}, we condition also on
$\kappa$ and replace $\tau_{z_i}(i)$ by
$\sqrt{\mathbb E[\tau_{z_i}(i)^2\mid\mathcal F_i]}$,
which is fixed given $\mathcal F_i$. This gives
\[
 \widetilde X(\boldsymbol\sigma\boldsymbol{\sigma}',v)
 =\beta\kappa\sqrt{\mathbb E[\tau_{z_i}(i)^2\mid\mathcal F_i]}
       X_{z_i,i}(\boldsymbol{\sigma}',v),
\]
with zero entries elsewhere. Conditioning on $\mathcal F_i$ fixes
$z_i$, so $\mathbb E[\tau_{z_i}(i)^2\mid\mathcal F_i]$ averages only
the fresh call to $\tau_{z_i}(i)$. By independence,
\[
 \mathbb E[\Pi_i^{\otimes2}\mid\mathcal F_i,\kappa]
 =\mathbb E[\widetilde X^{\otimes2}\mid\mathcal F_i,\kappa],
 \qquad
 \mathbb E[\Pi_i^{\otimes2}\mid\mathcal F]=\mathbb E[\widetilde X^{\otimes2}\mid\mathcal F].
\]

For this averaging calculation only, let $Y_0$ denote one
unscaled summand in $X_{z_i,i}$. Conditional on $\mathcal F_i,\kappa$,
make a fresh call to $\Child(\mu,i)$ with $\mu$ labelled
$(\varnothing,1,z_i)$.
If it returns $(b,c_1,v)$, take a fresh $X_{v,i-1}$ and undo the division
by $q$ in \Cref{alg:noise-children}, line~\ref{line:noise-children-normalize}, by setting
\[
 Y_0(b\boldsymbol{\sigma}',x)=q c_1 X_{v,i-1}(\boldsymbol{\sigma}',x)
 \qquad(\boldsymbol{\sigma}'\in\{\texttt{L},\texttt{H}\}^{i-1},\ x\in V),
\]
with zero entries at filter paths not beginning with $b$.
If the call stops, set $Y_0=0$.
All this sampling is independent of $\kappa$ and $\tau_{z_i}(i)$
conditional on $\mathcal F_i$. Put
\[
\begin{aligned}
 \widetilde Y(\boldsymbol\sigma\boldsymbol{\sigma}',v)
 &=\beta\kappa\sqrt{\mathbb E[\tau_{z_i}(i)^2\mid\mathcal F_i]}Y_0(\boldsymbol{\sigma}',v),\\
 Y(\boldsymbol\sigma\boldsymbol{\sigma}',v)
 &=\beta\kappa\tau_{z_i}(i)Y_0(\boldsymbol{\sigma}',v)
 =q\Pi_{i-1}(\boldsymbol\sigma\boldsymbol{\sigma}',v),
\end{aligned}
\]
with zero entries elsewhere. Thus $Y$ is the unnormalized weighted
subtree of one child of this kept parent.
The same independence identity gives
\[
 \mathbb E[Y^{\otimes2}\mid\mathcal F]
 =\mathbb E[\widetilde Y^{\otimes2}\mid\mathcal F].
\]
Since $Y=q\Pi_{i-1}$ is one sampled term of this kept parent,
\Cref{lem:noise-one-summand-fourth} gives
\[
 \left\|\mathbb E[Y^{\otimes4}\mid\mathcal F]\right\|_{\mathrm F,w}
 \le\frac{400400\rho_i(\mathcal F)}{\alpha^{i-1}}
       \left\|\mathbb E[Y^{\otimes2}\mid\mathcal F]\right\|_{\mathrm F,w}.
\]
For both pairs $(Y,\widetilde Y)$ and
$(\Pi_i,\widetilde X)$, restoring $\tau_{z_i}(i)$ multiplies
the fourth-moment tensor conditional on $\mathcal F_i,\kappa$ by
\[
 1\le
 \frac{\mathbb E[\tau_{z_i}(i)^4\mid\mathcal F_i]}
      {\bigl(\mathbb E[\tau_{z_i}(i)^2\mid\mathcal F_i]\bigr)^2}
 \le12.
\]
The lower bound is Jensen's inequality. For the upper bound,
\Cref{lem:noise-keep-step} gives \Cref{eq:noise-gate-fourth-comparison}
under the assumed second- and fourth-moment bounds on $X_{v,i}$.
It applies conditional on $\mathcal F_i$ because this history fixes $z_i$
and the call to $\tau_{z_i}(i)$ uses fresh randomness.
These comparisons also hold for the tensor norms after
averaging over the prefix and $\kappa$. Indeed, for independent copies,
\[
\begin{aligned}
 &\left\langle
   \mathbb E[\widetilde Y^{\otimes4}\mid \mathcal F_i,\kappa],
   \mathbb E[(\widetilde Y')^{\otimes4}\mid \mathcal F_i',\kappa']
 \right\rangle_{\mathrm F,w}=\mathbb E[\langle\widetilde Y,\widetilde Y'\rangle_w^4
             \mid \mathcal F_i,\kappa,\mathcal F_i',\kappa']\ge0,
\end{aligned}
\]
and the same identity holds for $\widetilde X$.
Averaging these nonnegative inner products gives
\[
 \left\|\mathbb E[\widetilde Y^{\otimes4}\mid\mathcal F]\right\|_{\mathrm F,w}
 \le\left\|\mathbb E[Y^{\otimes4}\mid\mathcal F]\right\|_{\mathrm F,w},
 \qquad
 \left\|\mathbb E[\Pi_i^{\otimes4}\mid\mathcal F]\right\|_{\mathrm F,w}
 \le12\left\|\mathbb E[\widetilde X^{\otimes4}\mid\mathcal F]\right\|_{\mathrm F,w}.
\]
Consequently, the one-summand bound gives
\[
 \left\|\mathbb E[\widetilde Y^{\otimes4}\mid\mathcal F]\right\|_{\mathrm F,w}
 \le\frac{400400\rho_i(\mathcal F)}{\alpha^{i-1}}
       \left\|\mathbb E[Y^{\otimes2}\mid\mathcal F]\right\|_{\mathrm F,w}
 =\frac{400400\rho_i(\mathcal F)}{\alpha^{i-1}}
       \left\|\mathbb E[\widetilde Y^{\otimes2}\mid\mathcal F]\right\|_{\mathrm F,w}.
\]
\paragraph{Averaging the modified contributions.}
By \Cref{eq:noise-history-normalization},
$\beta^2\omega(\boldsymbol\sigma\boldsymbol{\sigma}')\le\rho_i(\mathcal F)\omega(\boldsymbol{\sigma}')$.
Applying this bound to both coordinates of the second-moment tensor
of $\widetilde X$, and using $\kappa\le1$, gives
\[
 \left\|\mathbb E[\widetilde X^{\otimes2}\mid \mathcal F_i,\kappa]
       \right\|_{\mathrm F,w}
 \le\rho_i(\mathcal F)\mathbb E[\tau_{z_i}(i)^2\mid\mathcal F_i]\,
       \left\|\mathbb E[X_{z_i,i}^{\otimes2}\mid\mathcal F_i]\right\|_{\mathrm F,w}
 \le\rho_i(\mathcal F)\alpha^{-i},
\]
where the last inequality follows from
\Cref{eq:noise-gate-second-cap}, applied at the vertex $z_i$
fixed by $\mathcal F_i$.
Conditional on $\mathcal F_i,\kappa$, $\widetilde X$ averages $q$
independent copies of $\widetilde Y$.
The bounds for $\widetilde Y$ and the conditional second moment
of $\widetilde X$ therefore allow us to use the averaging calculation
\Cref{eq:noise-averaging-conclusion} from the proof of
\Cref{lem:noise-average-fourth}, with its parameter $B=1$:
\[
 \left\|\mathbb E[\widetilde X^{\otimes4}\mid\mathcal F]\right\|_{\mathrm F,w}
 \le\frac{\rho_i(\mathcal F)(10+4\sqrt{0.4004}+0.4004)}{\alpha^i}
       \left\|\mathbb E[\widetilde X^{\otimes2}\mid\mathcal F]\right\|_{\mathrm F,w}
 \le24\rho_i(\mathcal F)\alpha^{-i}
       \left\|\mathbb E[\widetilde X^{\otimes2}\mid\mathcal F]\right\|_{\mathrm F,w}.
\]
This application uses only the two moment bounds just obtained;
it does not require the modified multiplier in $\widetilde X$
to be an actual prefix.
Restoring $\tau_{z_i}(i)$ and using equality of the second-moment
tensors gives
\[
\begin{aligned}
 \left\|\mathbb E[\Pi_i^{\otimes4}\mid\mathcal F]\right\|_{\mathrm F,w}
 &\le12\left\|\mathbb E[\widetilde X^{\otimes4}\mid\mathcal F]\right\|_{\mathrm F,w}\le288\rho_i(\mathcal F)\alpha^{-i}
       \left\|\mathbb E[\Pi_i^{\otimes2}\mid\mathcal F]\right\|_{\mathrm F,w}\le10^5\rho_i(\mathcal F)\alpha^{-i}
       \left\|\mathbb E[\Pi_i^{\otimes2}\mid\mathcal F]\right\|_{\mathrm F,w}.
\end{aligned}
\]
\end{proof}

\section{Proofs from \texorpdfstring{\Cref{sec:local}}{Section~\ref*{sec:local}}}
\label{app:noise-local-proofs}

\subsection{Mixing within a cluster}
\label{app:noise-local-walk-variation}

\noiselocalwalkvariation*

\begin{proof}
Consider the walk on $C$ obtained by replacing every step leaving
$C$ by a holding step. Its transition matrix is
\[
 R=M_{C\times C}+\operatorname{diag}\left(
       \sum_{z\notin C}M_{zu}\right)_{u\in C}.
\]
This is the $1/2$-lazy walk on $G[C]$ with degrees padded to $d$:
each internal edge is traversed with probability $1/(2d)$, and
all remaining probability is assigned to holding steps.
For $|C|\ge2$, apply \Cref{lem:cheeger-gap} with $H=G[C]$ and $P=R$:
its cut condition is the internal expansion assumption in
\resultpartref{def:noise-model}{item:noise-model-inner}.
Together with $R-M_{C\times C}\succeq0$, this gives
\begin{equation}\label{eq:noise-cluster-gap}
 I_C-M_{C\times C}\succeq I_C-R\succeq\frac{\phi^2}{8}(I_C-|C|u_Cu_C^\top).
\end{equation}
For $|C|=1$, $R=I_C$ and \Cref{eq:noise-cluster-gap} holds directly.
The sparse-boundary condition in
\resultpartref{def:noise-model}{item:noise-model-outer} gives
\begin{equation}\label{eq:noise-boundary-rayleigh}
 u_C^\top(I_C-M_{C\times C})u_C
 =\frac{|\partial_G C|}{2d|C|^2}
 \le\frac{\epsilon}{2|C|}\le\frac{\epsilon}{|C|},
\end{equation}
because each boundary edge is traversed from $C$ with probability
$1/(2d)$ in one lazy step.

Let $\psi$ be a unit eigenvector of $M_{C\times C}$ for its largest
eigenvalue $\lambda$. Evaluating the quadratic forms in
\Cref{eq:noise-cluster-gap} at $\psi$ gives
\begin{equation}\label{eq:noise-leading-gap}
 \frac{\phi^2}{8}\bigl(1-|C|\,|\langle\psi,u_C\rangle|^2\bigr)
 \le\psi^\top(I_C-M_{C\times C})\psi=1-\lambda.
\end{equation}
To bound $1-\lambda$ from above, use the first formula in
\Cref{lem:rayleigh-minmax}: the largest eigenvalue is the maximum
of $f^\top M_{C\times C}f$ over unit vectors $f$.
Since $\|\sqrt{|C|}\,u_C\|_2=1$, we may take $f=\sqrt{|C|}\,u_C$, giving
\[
 \lambda=\max_{\|f\|_2=1}f^\top M_{C\times C}f
 \ge |C|u_C^\top M_{C\times C}u_C.
\]
Subtracting from one yields
$1-\lambda\le |C|u_C^\top(I_C-M_{C\times C})u_C$.
By \Cref{eq:noise-boundary-rayleigh}, the right-hand side is at most
$\epsilon$. Substituting this bound into \Cref{eq:noise-leading-gap}
shows that $\psi$ is close to the constant direction:
\begin{equation}\label{eq:noise-leading-eigenvector}
 1-|C|\,|\langle\psi,u_C\rangle|^2\le\frac{8\epsilon}{\phi^2}.
\end{equation}
For $|C|\ge2$, \Cref{eq:noise-cluster-gap} also gives
$f^\top M_{C\times C}f\le(1-\phi^2/8)\|f\|_2^2$ for $f\perp u_C$.
Taking $g=\sqrt{|C|}\,u_C$ in \Cref{lem:rayleigh-minmax} therefore bounds all
remaining eigenvalues by $1-\phi^2/8$.
Since $M_{C\times C}$ is a principal submatrix of the lazy walk matrix,
$0\preceq M_{C\times C}\preceq I_C$.
Set $\zeta_C=\lambda^t\in[0,1]$.
The spectral theorem says that a real symmetric matrix has an
orthonormal basis of eigenvectors. Choose such a basis
$\psi_1=\psi,\psi_2,\ldots,\psi_{|C|}$ for $M_{C\times C}$,
with corresponding eigenvalues $\lambda_1=\lambda,\lambda_2,\ldots,\lambda_{|C|}$.
Raising the matrix to the $t$th power raises each eigenvalue to the
$t$th power. Subtracting $\zeta_C\psi\psi^\top$ removes the first
of these components, leaving
\begin{equation}\label{eq:noise-cluster-spectral-remainder}
 (M_{C\times C})^t-\zeta_C\psi\psi^\top
 =\sum_{r=2}^{|C|}\lambda_r^t\psi_r\psi_r^\top.
\end{equation}
For $|C|\ge2$, the operator norm in
\Cref{eq:noise-cluster-spectral-remainder} is the largest remaining
eigenvalue, since the eigenvectors are orthonormal and all
eigenvalues are nonnegative. Thus
\begin{equation}\label{eq:noise-cluster-spectral-decay}
 \|(M_{C\times C})^t-\zeta_C\psi\psi^\top\|_{\op}
 =\max_{2\le r\le|C|}\lambda_r^t\le(1-\phi^2/8)^t.
\end{equation}
For $|C|=1$, the sum in \Cref{eq:noise-cluster-spectral-remainder}
is empty, so the same upper bound holds with zero on the left.

To replace the leading eigenspace projector by the averaging
operator on $C$, the rank-one projector identity and
\Cref{eq:noise-leading-eigenvector} give
\begin{equation}\label{eq:noise-leading-projector}
 \|\psi\psi^\top-|C|u_Cu_C^\top\|_{\op}
 =\sqrt{1-|C|\,|\langle\psi,u_C\rangle|^2}
 \le\sqrt{8\epsilon/\phi^2}.
\end{equation}
The triangle inequality separates the contribution of the remaining
eigenvalues from the change of leading direction:
\begin{equation}\label{eq:noise-local-spectral-approximation}
\begin{aligned}
 \|(M_{C\times C})^t-\zeta_C|C|u_Cu_C^\top\|_{\op}
 &\le\|(M_{C\times C})^t-\zeta_C\psi\psi^\top\|_{\op}
      +\zeta_C\|\psi\psi^\top-|C|u_Cu_C^\top\|_{\op}\\
 &\le(1-\phi^2/8)^t+\sqrt{8\epsilon/\phi^2}\\
 &\le(1-\phi^2/8)^t+\sqrt{16\epsilon/\phi^2}
 \le\sqrt6\,a^{500}.
\end{aligned}
\end{equation}
The second inequality uses
\Cref{eq:noise-cluster-spectral-decay,eq:noise-leading-projector}
and $\zeta_C\le1$.
The last inequality uses
$\epsilon/\phi^2\le a^{1000}/8$ and
$(1-\phi^2/8)^t\le a^{500}$ from
\Cref{tab:noise-parameters}, together with
$1+\sqrt2\le\sqrt6$.

\paragraph{The fourth-norm bound.}
The $\ell_\infty$ operator norm is the maximum absolute row sum.
The matrices $(M_{C\times C})^t$ and $|C|u_Cu_C^\top$ have nonnegative
entries and row sums at most one. Since $0\le\zeta_C\le1$,
\begin{equation}\label{eq:noise-residual-infinity}
 \|(M_{C\times C})^t-\zeta_C|C|u_Cu_C^\top\|_{\infty\to\infty}
 \le\|(M_{C\times C})^t\|_{\infty\to\infty}
       +\zeta_C\||C|u_Cu_C^\top\|_{\infty\to\infty}
 \le2.
\end{equation}
Apply the Riesz--Thorin interpolation theorem (\Cref{thm:riesz-thorin}) to $T=(M_{C\times C})^t-\zeta_C|C|u_Cu_C^\top$ with
$p_0=q_0=2$, $p_1=q_1=\infty$, and $\vartheta=1/2$.
Then $p_\vartheta=q_\vartheta=4$, so
\[
 \|T\|_{4\to4}
 \le\|T\|_{2\to2}^{1/2}\|T\|_{\infty\to\infty}^{1/2}.
\]
The endpoint norms are unchanged when the real matrix $T$ is
viewed over $\mathbb C$: they are its spectral norm and maximum
absolute row sum, respectively. The interpolated bound therefore
also holds on real vectors. Taking fourth powers and using
\Cref{eq:noise-local-spectral-approximation,eq:noise-residual-infinity} gives
\begin{equation}\label{eq:noise-residual-four-norm}
 \|(M_{C\times C})^t-\zeta_C|C|u_Cu_C^\top\|_{4\to4}^4
 \le\|(M_{C\times C})^t-\zeta_C|C|u_Cu_C^\top\|_{\op}^2
       \|(M_{C\times C})^t-\zeta_C|C|u_Cu_C^\top\|_{\infty\to\infty}^2
 \le24a^{1000}.
\end{equation}
\end{proof}

\subsection{Average endpoint-weighted second moment}
\label{app:noise-average-source}

\noiseaveragesource*

\begin{proof}[Proof of \Cref{claim:noise-average-source}]
Write
\begin{equation}\label{eq:noise-average-sigma-definition}
 \Sigma_u(i)\coloneqq\mathbb E[(X^{\mathrm{keep}}_{u,i})^{\otimes2}].
\end{equation}
We prove by induction that, for every vector of weights $\rho\in[0,1]^V$,
\begin{equation}\label{eq:noise-average-fractional}
 \left\|\sum_u\rho_u\Sigma_u(i)\right\|_{\mathrm F,w}
 \le\frac{\sqrt{3\sum_u\rho_u}}{\sqrt{\alpha^i}}.
\end{equation}
This bound implies the claim by taking
$\rho_u=\mathbbm{1}_{\{u\in U\}}$ and dividing by $|U|$.

\paragraph{The base case.}
At stage zero, $\keep_u(0)=1$, and
$X_{u,0}=X^{\mathrm{keep}}_{u,0}=\1_u$ deterministically.
Consequently,
\[
 \Sigma_u(0)=\1_u\1_u^\top,\qquad
 \sum_u\Sigma_u(0)=I,\qquad
 \sum_u\rho_u\Sigma_u(0)=\operatorname{diag}(\rho).
\]
Since $0\le\rho_u\le1$,
$\left\|\sum_u\rho_u\Sigma_u(0)\right\|_{\mathrm F,w}^2
 =\sum_u\rho_u^2\le\sum_u\rho_u.$
This proves \Cref{eq:noise-average-fractional} at stage zero.

\paragraph{The mean contribution.}
For each starting vertex $u$, write $Z_{u,\ell}$ for the summands
$Z_\ell$ defined in \Cref{eq:noise-child-contribution}. Thus
$X_{u,i}\overset{\mathrm d}=q^{-1}\sum_{\ell=1}^qZ_{u,\ell}$,
with independent copies $Z_{u,\ell}$.
Suppose \Cref{eq:noise-average-fractional} holds at stage $i-1$.
Using \Cref{eq:noise-sample-second-expansion} and
$\mathbb E[Z_{u,1}]=\mathbb E[X_{u,i}]=F_i\1_u$ by
\resultpartref{lem:means}{item:noise-mean-raw}, we obtain
\[
 \mathbb E[X_{u,i}^{\otimes2}]
 =\frac1q\mathbb E[Z_{u,1}^{\otimes2}]
   +\left(1-\frac1q\right)(F_i\1_u)^{\otimes2}.
\]
Since $X^{\mathrm{keep}}_{u,i}$ is the product of an independent
$\keep_u(i)$ and $X_{u,i}$, this gives
\begin{equation}\label{eq:noise-average-split}
\begin{aligned}
 \Sigma_u(i)=N_u(i)+\frac{\mathbb E[\keep_u(i)^2]}q
       \mathbb E[Z_{u,1}^{\otimes2}],\quad 
 N_u(i)\coloneqq\left(1-\frac1q\right)\mathbb E[\keep_u(i)^2]
       (F_i\1_u)^{\otimes2}.
\end{aligned}
\end{equation}
Until the end of this paragraph, we bound
$\|\sum_u\rho_uN_u(i)\|_{\mathrm F,w}$.
We will then bound the other summand in
\Cref{eq:noise-average-split} and combine the two bounds
by the triangle inequality.
First, $0\preceq N_u(i)\preceq\Sigma_u(i)$, so
\begin{equation}\label{eq:noise-average-individual-mean}
\begin{aligned}
 \|N_u(i)\|_{\mathrm F,w}=\left(1-\frac1q\right)\mathbb E[\keep_u(i)^2]
       \|F_i\1_u\|_{\mathrm F,w}^2\le\|\Sigma_u(i)\|_{\mathrm F,w}\le\alpha^{-i},
\end{aligned}
\end{equation}
where the last step is
\resultpartref{lem:noise-moment-bounds}{item:noise-moment-endpoint-second}.
To control inner products between the means, we use
\begin{equation}\label{eq:noise-average-mean-inner-products}
\begin{aligned}
 \sum_{v\in V}\langle F_i\1_u,F_i\1_v\rangle_w^2
 &=\sup_{\|f\|_2=1}|\langle F_i\1_u,F_if\rangle_w|^2\le\|F_i\1_u\|_{\mathrm F,w}^2
       \sup_{\|f\|_2=1}\|F_if\|_{\mathrm F,w}^2
 \le2\|F_i\1_u\|_{\mathrm F,w}^2.
\end{aligned}
\end{equation}
The equality uses $F_if=\sum_v f(v)F_i\1_v$ and the dual formula
for the Euclidean norm. The first inequality is weighted
Cauchy--Schwarz; the last uses
$\|F_if\|_{\mathrm F,w}^2\le2\|f\|_2^2$ from
\resultpartref{clm:noise-contractions}{item:noise-full-filter-bound}.
Expanding the squared weighted Frobenius norm, using
$0\le(1-1/q)\rho_v\mathbb E[\keep_v(i)^2]\le1$, and then applying
\Cref{eq:noise-average-mean-inner-products}, we get
\begin{equation}\label{eq:noise-average-mean-contribution}
\begin{aligned}
 \left\|\sum_u\rho_uN_u(i)\right\|_{\mathrm F,w}^2
 &=\left(1-\frac1q\right)^2\sum_{u,v}\rho_u\rho_v
       \mathbb E[\keep_u(i)^2]\mathbb E[\keep_v(i)^2]
       \langle F_i\1_u,F_i\1_v\rangle_w^2\\
 &\le\left(1-\frac1q\right)\sum_u\rho_u\mathbb E[\keep_u(i)^2]
       \sum_v\langle F_i\1_u,F_i\1_v\rangle_w^2\\
 &\le2\sum_u\rho_u\|N_u(i)\|_{\mathrm F,w}
 \le2\alpha^{-i}\sum_u\rho_u,
\end{aligned}
\end{equation}
where the final step uses \Cref{eq:noise-average-individual-mean}.

\paragraph{Splitting the remainder into low-pass, negative high-pass, and identity terms.}
It remains to bound the contribution of the other summand in
\Cref{eq:noise-average-split}, namely
$\sum_u\rho_u(\Sigma_u(i)-N_u(i))$.
We split it according to the three choices defining $Z_{u,1}$ in
\Cref{eq:noise-child-contribution}:
\begin{equation}\label{eq:noise-average-three-cases}
\begin{aligned}
 \sum_u\rho_u(\Sigma_u(i)-N_u(i))
 &=\frac{1-a}{q}\sum_u\rho_u\mathbb E[\keep_u(i)^2]\,
       \mathbb E[Z_{u,1}^{\otimes2}\mid \sigma=\texttt{L}]\\
 &\quad+\frac{a}{2q}\sum_u\rho_u\mathbb E[\keep_u(i)^2]\,
       \mathbb E[Z_{u,1}^{\otimes2}\mid \sigma=\texttt{H},\eta=1]\\
 &\quad+\frac{a}{2q}\sum_{s\ge1}d_s
       \sum_u\rho_u\mathbb E[\keep_u(i)^2]\,
       \mathbb E[Z_{u,1}^{\otimes2}\mid \sigma=\texttt{H},\eta=-1,s].
\end{aligned}
\end{equation}
These expectations include discounted walks, which contribute
zero. We bound the three terms separately.

\paragraph{The low-pass term.}
Conditional on $\sigma=\texttt{L}$, the walk is discounted with
probability $\delta$ and then contributes zero. Otherwise, it takes
a walk of $t$ steps from $u$ to $v$ and returns
$Z_{u,1}=(X^{\mathrm{keep}}_{v,i-1}\oplus0)/(1-a)$,
as specified in \Cref{eq:noise-child-contribution}.
Including $\Pr[\sigma=\texttt{L}]=1-a$ gives
\begin{equation}\label{eq:noise-average-lowpass-expansion}
 \mathbb E[Z_{u,1}^{\otimes2}\mathbbm{1}_{\{\sigma=\texttt{L}\}}]
 =\frac{1-\delta}{1-a}\sum_v(M^t)_{vu}
       \mathbb E[(X^{\mathrm{keep}}_{v,i-1}\oplus0)^{\otimes2}].
\end{equation}
Here each filter path $\boldsymbol\sigma$ in the kept sample becomes
$\texttt{L}\boldsymbol\sigma$. Thus the two weights in each summand
of the squared weighted Frobenius norm change by the factor
\[
 \frac{\omega(\texttt{L}\boldsymbol\sigma)\omega(\texttt{L}\boldsymbol\sigma')}
      {\omega(\boldsymbol\sigma)\omega(\boldsymbol\sigma')}
 \le a^{-80a}
 \qquad\text{by \Cref{eq:noise-lowpass-second-moment-ratio}.}
\]
Summing \Cref{eq:noise-average-lowpass-expansion} with arbitrary
nonnegative coefficients $\rho_u$ and taking weighted Frobenius
norms therefore gives
\begin{equation}\label{eq:noise-average-lowpass-unconditional}
\begin{aligned}
 \left\|\sum_u\rho_u\mathbb E[Z_{u,1}^{\otimes2}
       \mathbbm{1}_{\{\sigma=\texttt{L}\}}]\right\|_{\mathrm F,w}
 &\le(1+a)a^{-40a}
       \left\|\sum_v(M^t\rho)_v\Sigma_v(i-1)\right\|_{\mathrm F,w}\le2\left\|\sum_v(M^t\rho)_v\Sigma_v(i-1)\right\|_{\mathrm F,w}.
\end{aligned}
\end{equation}
We used $\Sigma_v(i-1)=\mathbb E[(X^{\mathrm{keep}}_{v,i-1})^{\otimes2}]$
from \Cref{eq:noise-average-sigma-definition}.
Also, $(1-\delta)/(1-a)=1+a$ and $(1+a)a^{-40a}<2$ because
$\delta=a^2$ and $a\le10^{-4}$ in \Cref{tab:noise-parameters}.

For the conditional term in \Cref{eq:noise-average-three-cases},
first use $\mathbb E[\keep_u(i)^2]\le1$ in positive semidefinite order:
\[
 \sum_u\rho_u\mathbb E[\keep_u(i)^2]
       \mathbb E[Z_{u,1}^{\otimes2}\mid\sigma=\texttt{L}]
 \preceq\sum_u\rho_u\mathbb E[Z_{u,1}^{\otimes2}\mid\sigma=\texttt{L}].
\]
Both matrices are positive semidefinite, so this comparison also
holds for their weighted Frobenius norms. Dividing the first bound
in \Cref{eq:noise-average-lowpass-unconditional} by $1-a$,
and retaining $1-\delta$, gives
\begin{equation}\label{eq:noise-average-ordinary}
\begin{aligned}
 \left\|\sum_u\rho_u\mathbb E[\keep_u(i)^2]
       \mathbb E[Z_{u,1}^{\otimes2}\mid\sigma=\texttt{L}]\right\|_{\mathrm F,w}&\le\frac{a^{-40a}}{(1-a)^2}
       \left\|\sum_v(1-\delta)(M^t\rho)_v\Sigma_v(i-1)\right\|_{\mathrm F,w}\\
 &\le4\left\|\sum_v(1-\delta)(M^t\rho)_v\Sigma_v(i-1)\right\|_{\mathrm F,w},
\end{aligned}
\end{equation}
since $a^{-40a}/(1-a)^2\le4$ for $a$ in \Cref{tab:noise-parameters}.

\paragraph{The identity term of the high-pass branch.}
We now bound
$\sum_u\rho_u\mathbb E[\keep_u(i)^2]\,
\mathbb E[Z_{u,1}^{\otimes2}\mid\sigma=\texttt{H},\eta=1]$.
For this choice, $Z_{u,1}=(2/a)(0\oplus X_{u,i-1})$
by \Cref{eq:noise-child-contribution}. Substituting this expression gives
\begin{equation}\label{eq:noise-average-identity-expansion}
\begin{aligned}
 \sum_u\rho_u\mathbb E[\keep_u(i)^2]\,
       \mathbb E[Z_{u,1}^{\otimes2}\mid\sigma=\texttt{H},\eta=1]&=\frac4{a^2}\sum_u\rho_u\mathbb E[\keep_u(i)^2]\,
       \mathbb E[(0\oplus X_{u,i-1})^{\otimes2}]\\
 &\preceq\frac4{a^2}\sum_u\rho_u\,
       \mathbb E[(0\oplus X^{\mathrm{keep}}_{u,i-1})^{\otimes2}].
\end{aligned}
\end{equation}
For the inequality, use
$\mathbb E[\keep_u(i)^2]
=\mathbb E[\keep_u(i-1)^2]\mathbb E[\tau_u(i)^2]
\le\mathbb E[\keep_u(i-1)^2]$,
and then combine the independent factors $\keep_u(i-1)$ and
$X_{u,i-1}$ into $X^{\mathrm{keep}}_{u,i-1}$.

Similarly to the low-pass calculation, $0\oplus X^{\mathrm{keep}}_{u,i-1}$
prefixes each filter path with $\texttt{H}$.
Now $\omega(\texttt{H}\boldsymbol\sigma)=a^{40(1-a)}\omega(\boldsymbol\sigma)$,
so the squared weighted Frobenius norm gains the factor $a^{80(1-a)}$.
Taking square roots and including $4/a^2$ gives $4a^{38-40a}$.
Hence, by $4a^{38-40a}\le1/(2\alpha)\le4$ from
\Cref{eq:noise-prefix-weights},
\begin{equation}\label{eq:noise-average-staying}
\begin{aligned}
 &\left\|\sum_u\rho_u\mathbb E[\keep_u(i)^2]\,
       \mathbb E[Z_{u,1}^{\otimes2}\mid \sigma=\texttt{H},\eta=1]\right\|_{\mathrm F,w}\\
 &\qquad\le4a^{38-40a}\left\|\sum_u\rho_u\Sigma_u(i-1)\right\|_{\mathrm F,w}
 \le4\left\|\sum_u\rho_u\Sigma_u(i-1)\right\|_{\mathrm F,w}.
\end{aligned}
\end{equation}

\paragraph{The negative term of the high-pass branch.}
For each fixed $s\ge1$, we bound the matrix
\[
 \sum_u\rho_u\mathbb E[\keep_u(i)^2]\,
 \mathbb E[Z_{u,1}^{\otimes2}\mid\sigma=\texttt{H},\eta=-1,s].
\]
For this choice, the definition in \Cref{eq:noise-child-contribution} is
$Z_{u,1}=-(2/a)(\prod_{m=1}^{2s-1}\kappa_m)
(0\oplus X^{\mathrm{keep}}_{v_{2s},i-1})$
if none of the $2s$ walks of $t$ steps is discounted;
otherwise $Z_{u,1}=0$.
Substitute this expression into the target second moment.
The sign disappears, and dropping
$\mathbb E[\keep_u(i)^2]\le1$ and
$\prod_{m=1}^{2s-1}\kappa_m^2\le1$ in positive semidefinite order gives
\begin{equation}\label{eq:noise-average-negative-expansion}
\begin{aligned}
 &\sum_u\rho_u\mathbb E[\keep_u(i)^2]\,
       \mathbb E[Z_{u,1}^{\otimes2}\mid\sigma=\texttt{H},\eta=-1,s]\\
 &\quad\preceq\sum_u\rho_u
       \mathbb E[Z_{u,1}^{\otimes2}\mid\sigma=\texttt{H},\eta=-1,s]\\
 &\quad\preceq\frac4{a^2}\sum_{u,v}\rho_u(1-\delta)^{2s}(M^{2st})_{vu}\,
       \mathbb E[(0\oplus X^{\mathrm{keep}}_{v,i-1})^{\otimes2}]\\
 &\quad=\frac4{a^2}\sum_v(1-\delta)^{2s}(M^{2st}\rho)_v\,
       \mathbb E[(0\oplus X^{\mathrm{keep}}_{v,i-1})^{\otimes2}].
\end{aligned}
\end{equation}
Here $(1-\delta)^{2s}(M^{2st})_{vu}$ is the probability that
none of the $2s$ walks is discounted and the concatenated walk ends
at $v$. Conditional on $v$, the final kept sample is independent
of these walks and the earlier keep outputs.
Its second moment is $\Sigma_v(i-1)$ by
\Cref{eq:noise-average-sigma-definition}.
Prefixing $\texttt{H}$ changes the weighted norm by the same factor
as in \Cref{eq:noise-average-staying}, so
\begin{equation}\label{eq:noise-average-negative}
\begin{aligned}
 \left\|\sum_u\rho_u\mathbb E[\keep_u(i)^2]\,
       \mathbb E[Z_{u,1}^{\otimes2}\mid \sigma=\texttt{H},\eta=-1,s]\right\|_{\mathrm F,w}&\le4a^{38-40a}
       \left\|\sum_v(1-\delta)^{2s}(M^{2st}\rho)_v\Sigma_v(i-1)\right\|_{\mathrm F,w}\\
 &\qquad\le4\left\|\sum_v(1-\delta)^{2s}(M^{2st}\rho)_v\Sigma_v(i-1)\right\|_{\mathrm F,w}.
\end{aligned}
\end{equation}

The same calculation gives a bound without the outer keep factor.
For the identity choice, use $Z_{u,1}=(2/a)(0\oplus X_{u,i-1})$;
for the negative choice, take $\rho=\1_u$ in the bound for
$\sum_u\rho_u\mathbb E[Z_{u,1}^{\otimes2}\mid\sigma=\texttt{H},\eta=-1,s]$
in \Cref{eq:noise-average-negative-expansion}.
Including the choice probabilities $a/2$ and $ad_s/2$, respectively,
and applying the triangle inequality gives
\begin{equation}\label{eq:noise-average-highpass-unconditional}
\begin{aligned}
 &\left\|\mathbb E[Z_{u,1}^{\otimes2}\mathbbm{1}_{\{\sigma=\texttt{H}\}}]\right\|_{\mathrm F,w}\\
 &\quad\le2a^{39-40a}\left(
       \left\|\mathbb E[X_{u,i-1}^{\otimes2}]\right\|_{\mathrm F,w}
       +\sum_{s\ge1}d_s(1-\delta)^{2s}
       \left\|\sum_v(M^{2st})_{vu}\Sigma_v(i-1)\right\|_{\mathrm F,w}\right)\\
 &\quad\le4a^{37}\left(
       \left\|\mathbb E[X_{u,i-1}^{\otimes2}]\right\|_{\mathrm F,w}
       +\sum_{s\ge1}d_s\sum_v(M^{2st})_{vu}
       \left\|\mathbb E[X_{v,i-1}^{\otimes2}]\right\|_{\mathrm F,w}\right).
\end{aligned}
\end{equation}
For the last step, use $(1-\delta)^{2s}\le1$, $2a^{39-40a}\le4a^{37}$,
and
$\Sigma_v(i-1)=\mathbb E[\keep_v(i-1)^2]\mathbb E[X_{v,i-1}^{\otimes2}]
\preceq\mathbb E[X_{v,i-1}^{\otimes2}]$, followed by the triangle inequality.

\paragraph{Combining the three terms.}
Apply the triangle inequality to
\Cref{eq:noise-average-three-cases}, then substitute
\Cref{eq:noise-average-ordinary,eq:noise-average-staying,eq:noise-average-negative}:
\[
\begin{aligned}
 \left\|\sum_u\rho_u(\Sigma_u(i)-N_u(i))\right\|_{\mathrm F,w}
 &\le\frac{4(1-a)}q
       \left\|\sum_v(1-\delta)(M^t\rho)_v\Sigma_v(i-1)\right\|_{\mathrm F,w}+\frac{2a}{q}
       \left\|\sum_u\rho_u\Sigma_u(i-1)\right\|_{\mathrm F,w}\\
 &\quad+\frac{2a}{q}\sum_{s\ge1}d_s
       \left\|\sum_v(1-\delta)^{2s}(M^{2st}\rho)_v\Sigma_v(i-1)\right\|_{\mathrm F,w}.
\end{aligned}
\]
To bound these three norms, apply the induction hypothesis
\Cref{eq:noise-average-fractional} at stage $i-1$.
For every integer $k\ge0$, the matrix $M^{kt}$ has nonnegative
entries and row and column sums one. Since $\rho\in[0,1]^V$,
\[
 0\le(1-\delta)^k(M^{kt}\rho)_v\le1,\qquad
 \sum_v(1-\delta)^k(M^{kt}\rho)_v\le\sum_u\rho_u.
\]
These are admissible weights in the induction hypothesis, so
\begin{equation}\label{eq:noise-average-kernel-bound}
 \left\|\sum_v(1-\delta)^k(M^{kt}\rho)_v\Sigma_v(i-1)\right\|_{\mathrm F,w}
 \le\frac{\sqrt{3\sum_u\rho_u}}{\sqrt{\alpha^{i-1}}}
 \qquad(k\ge0).
\end{equation}
\Cref{eq:noise-average-kernel-bound}, applied with
$k=1$, $k=0$, and $k=2s$, respectively, bounds the three norms by $\frac{\sqrt{3\sum_u\rho_u}}{\sqrt{\alpha^{i-1}}}$.
Since $\sum_{s\ge1}d_s=1$, we obtain
\begin{equation}\label{eq:noise-average-remainder}
\begin{aligned}
 \left\|\sum_u\rho_u(\Sigma_u(i)-N_u(i))\right\|_{\mathrm F,w}
 &\le\frac4q\left(
 (1-a)+\frac a2
 +\frac a2\sum_{s\ge1}d_s
 \right)\frac{\sqrt{3\sum_u\rho_u}}{\sqrt{\alpha^{i-1}}}=\frac4q\frac{\sqrt{3\sum_u\rho_u}}{\sqrt{\alpha^{i-1}}}.
\end{aligned}
\end{equation}
Taking the square root of
\Cref{eq:noise-average-mean-contribution} and combining it with
\Cref{eq:noise-average-remainder}, using
\Cref{eq:noise-average-split} and the triangle inequality, gives
\[
\begin{aligned}
 \left\|\sum_u\rho_u\Sigma_u(i)\right\|_{\mathrm F,w}
 &\le\left\|\sum_u\rho_uN_u(i)\right\|_{\mathrm F,w}
       +\left\|\sum_u\rho_u(\Sigma_u(i)-N_u(i))\right\|_{\mathrm F,w}\\
 &\le\left(\sqrt2+\frac{4\sqrt{3\alpha}}q\right)
       \frac{\sqrt{\sum_u\rho_u}}{\sqrt{\alpha^i}}
 \le\frac{\sqrt{3\sum_u\rho_u}}{\sqrt{\alpha^i}},
\end{aligned}
\]
because $\sqrt\alpha/q=1/1000$ by
\Cref{tab:noise-parameters}.
This completes the induction. Taking
$\rho_u=\mathbbm{1}_{\{u\in U\}}$ in
\Cref{eq:noise-average-fractional} and dividing by $|U|$ proves the claim.
\end{proof}

\end{document}